\documentclass[11pt]{article}

\usepackage[utf8]{inputenc}
\usepackage[T1]{fontenc}
\usepackage{lmodern}
\usepackage{lipsum}
\usepackage{graphicx}
\usepackage{titlesec}
\usepackage{appendix}
\usepackage[breakwords]{truncate}
\usepackage{lastpage}
\usepackage{amsmath}
\usepackage{amssymb}
\usepackage{mathtools}
\usepackage{physics}
\usepackage{amsfonts}
\usepackage{amsthm}
\usepackage[font={small}]{caption}
\usepackage{cite}
\usepackage{graphicx,color}
\usepackage[dvipsnames]{xcolor}
\usepackage{parskip}

\usepackage[colorlinks,linkcolor=blue,urlcolor=blue, citecolor=blue]{hyperref}

\usepackage[bottom]{footmisc}
\usepackage{fancyhdr}
\usepackage{tikz}
\usetikzlibrary{positioning}
\usepackage{bm}
\usepackage{mathrsfs}
\usepackage[scr=boondox]{mathalpha}

\usepackage{caption}
\usepackage{enumitem}
\usepackage[a4paper, total={6.75in, 9.75in}]{geometry}
\usepackage{rotating}
\usepackage{comment}

\usepackage{leftidx}
\usepackage{wrapfig}
\usepackage{subcaption}
\usepackage{braket}

\newtheorem{theorem}{Theorem}[section]
\newtheorem{corollary}[theorem]{Corollary}
\newtheorem{lemma}[theorem]{Lemma}

\newtheorem{proposition}[theorem]{Proposition}

\newcommand{\F}{\mathcal{F}}
\newcommand{\J}{\mathcal{J}}

\newcommand{\mr}[1]{\mathrm{#1}}

\newcommand{\be}{\begin{equation}}
\newcommand{\ee}{\end{equation}}
\newcommand{\bc}{\begin{center}}
\newcommand{\ec}{\end{center}}

\newcommand{\ii}{\mathrm{i}}

\definecolor{dualblue}{RGB}{3,101,192}

\newcommand{\Qd}{Q^{(d)}_{ss}}
\def\H{\mathcal{H}}
\def\M{\mathcal{M}}

\def\Tr{\operatorname{Tr}}

\usepackage[bottom]{footmisc}
\usepackage{authblk}

\usepackage[nottoc,notlof,notlot]{tocbibind}

\title{Symmetric-Side Channels, Fisher Informations and Dimensionality}
\author[1,2]{Shreyas Iyer\thanks{Email: \href{mailto:s9natara@uwaterloo.ca}{s9natara@uwaterloo.ca}}}
\author[1,2,3]{Sukanya Ghosal}
\author[1,2]{Rabsan Galib Ahmed}
\author[1,2,3]{Alexander Meiburg}
\author[1,2]{Graeme Smith }

\affil[1]{Dept. of Applied Mathematics, University of Waterloo, 200 University Ave West, N2L 3G1}
\affil[2]{IQC, University of Waterloo, 200 University Ave West, N2L 3G1}
\affil[3]{Perimeter Institute for Theoretical Physics, 31 Caroline Street North, Waterloo, ON N2L 2Y5}

\date{\today}

\begin{document}

\maketitle
\begin{abstract}
The optimal rate of quantum communication over a channel is captured by its quantum capacity, $Q$. It is given by a formula that maximizes the coherent information over arbitrarily many copies of the channel, but it is unknown whether a finite number of copies always suffices. The symmetric-side channel-assisted quantum capacity, $Q_{ss}$, is the capacity of a channel augmented by an arbitrarily large symmetric quantum channel.
It has a single-letter formula, but again it was unknown whether a finite-dimensional symmetric channel suffices for the optimisation problem. In this work, we show that in many cases it does not suffice. Namely, for full Kraus rank quantum channels with a positive $Q_{ss}$, it is not attained. Moreover, it can take an arbitrarily large symmetric-side channel even to achieve some positive coherent information. This happens as one approaches a full Kraus rank channel on the anti-degradable boundary.  As a result, determining whether the $Q_{ss}$ of a channel is positive can be quite challenging.  Nevertheless, we show that $Q_{ss}>0$ for a surprising range of channels: any qubit to qubit channel that is not anti-degradable has positive $Q_{ss}$, as does  any non-anti-degradable depolarising channel in any finite dimensions. In fact, for depolarising channels near the anti-degradable boundary, we can make a reasonable estimate for the size of the symmetric-side channel required for a positive coherent information. We also discuss some implications for the (unassisted) quantum capacity, and provide a quantum channel on countably infinite dimensions that does have a non-attainable finite quantum capacity.

\end{abstract}

\noindent
\newpage
\tableofcontents
\newpage

\section{Introduction}
Noisy quantum Shannon theory is about the optimal rates of a quantum channel to transmit information with vanishing error. These are the capacities of the channel, and depending on the type of information that the channel is used to communicate, we can define different notions of capacity. Among them are the classical capacity \cite{holevo1998capacity,schumacher1997sending}, the private capacity \cite{cai2004quantum,Devetak2005} and the quantum capacity \cite{Lloyd1997,Shor2002,Devetak2005}. In this work, we focus on the faithful transmission of quantum information, and in particular we study a variant of the quantum capacity called the symmetric-side channel-assisted quantum capacity \cite{smith2008quantum}.

The action of a noisy quantum channel $\mathcal{N}$ on a quantum state $\rho$ can be understood in terms of its Stinespring isometry, $V:\mathcal{H}_A\to\mathcal{H}_B\otimes \mathcal{H}_E $, via the relation $\mathcal{N}(\rho)=\Tr_E V\rho V^*$. Information sent by $A$ is distributed between the receiver $B$ and the environment $E$. The quantum information lost to the environment is captured by the complementary channel, $\mathcal{N}^c(\rho)=\Tr_BV\rho V^*$. The information content of a quantum state is its entropy, $S(\rho)$, and the ability for $\mathcal{N}$ to transmit quantum information is quantified by the coherent information, which compares the receiver and environment outputs:
\[I_c(\mathcal{N})=\sup_\rho [S(\mathcal{N}(\rho))-S(\mathcal{N}^c(\rho))].\]
The LSD theorem states that the coherent information is an achievable rate \cite{Lloyd1997, Shor2002, Devetak2005} (see also \cite{hayden2008decoupling}). The optimal rate of transmitting quantum information, the \emph{quantum capacity}, is obtained by regularising the coherent information:
\begin{equation*}
    Q(\mathcal{N})=\lim_{n\to\infty} \frac{1}{n} I_c(\mathcal{N}^{\otimes n}).
\end{equation*}
The requirement to regularise is common in quantum Shannon theory, where the relevant quantities are often non-additive, with respect to tensor products. This  includes the classical and private capacities. This can make these quantities difficult to compute. This is in contrast to communicating via classical channels, because then the capacity is an optimisation problem involving only one copy of the channel \cite{shannon1948mathematical}; when this happens in the quantum setting, we say that the formula is \textit{single-letter}.

Degradable and anti-degradable channels have single-letter quantum capacities, as they satisfy $Q(\mathcal{N})=I_c(\mathcal{N})$, and their capacities are additive under tensor products \cite{devetak2005capacity,leditzky2017useful}. Anti-degradable channels are of the form $\mathcal{N}=\mathcal{M}\circ\mathcal{N}^c$, for some channel $\mathcal{M}$. They cannot transmit quantum information, $Q(\mathcal{N})=0$, because of no-cloning between $B$ and $E$. Conversely, degradable channels are characterised by $\mathcal{N}^c=\mathcal{M}\circ\mathcal{N}$, and they can have positive capacity. Some quantum channels, like the amplitude-damping channel, are either degradable or anti-degradable throughout their parameter range. 

Channels are known whose coherent information remains zero up to any prescribed number of channel copies, despite having a positive quantum capacity \cite{cubitt2015unbounded}, or whose coherent information per channel use strictly increases up to a prescribed number of copies \cite{elkouss2015superadditivity}. However, it is not known whether a fixed channel can have a quantum capacity strictly greater than the coherent information per channel use, for \textit{any} number of copies. It can even be difficult to determine whether the quantum capacity is positive, as in the case of qubit depolarising channels near the anti-degradable region \cite{agarwal2026enhanced,ahmed2026depolarizing}. Perturbative methods have recently arised as an attractive option for studying the positivity and superadditivity of the coherent information \cite{siddhu2021entropic, singh2022detecting,singh2022coherent,wu2026small}, though more progress will be necessary for them to address the aforementioned problems. Symmetric-side channel-assistance offers a setting where similar questions about positivity and attainment can be answered using perturbative methods.

A \textit{symmetric-side channel} is a resource that can augment quantum communication \cite{smith2008quantum}. Parametrised by its output Hilbert space dimension $d$, a symmetric quantum channel $\mathcal{A}_d$ is defined by a Stinespring isometry $W$ that is symmetric between the receiver and environment outputs. Because the same state is sent to both, $\mathcal{A}_d$ is both degradable and anti-degradable. It is a model of public (forward) communication in the quantum setting \cite{brandao2012public}. These channels have zero quantum capacity on their own. Nevertheless, when combined with another quantum channel, even another zero quantum capacity channel, they can strictly increase the achievable communication rate \cite{smith2008superactivation}. The optimal rate of quantum communication with access to arbitrarily large symmetric channels is called the \emph{symmetric-side channel-assisted quantum capacity}, and it has a simple formula:
\begin{equation} Q_{ss}(\mathcal{N})=\sup_{d\geq 1} \mathcal{Q}_d(\mathcal{N}),\quad \mathcal{Q}_d(\mathcal{N}):=I_c(\mathcal{N}\otimes \mathcal{A}_d). 
\label{Eq:Qss}
\end{equation}
$Q_{ss}(\mathcal{N})$ is an additive, convex upper bound on $Q(\mathcal{N})$, and they coincide when $\mathcal{N}$ is either degradable or anti-degradable \cite{smith2008quantum}. While this formula is single-letter, it is an optimisation over an unbounded dimension $d$, and whether $d$ can be bounded was an open question left by Smith, Smolin and Winter in \cite{smith2008quantum}. In this paper, we have resolved this problem through a perturbative method. We found that for full Kraus rank quantum channels, a positive $Q_{ss}$ cannot be attained by any finite $d$, and if they are near the anti-degradable boundary, a large $d$ is necessary for $\mathcal{Q}_d(\mathcal{N})>0$. We also found cases where non-anti-degradable quantum channels yield a positive $Q_{ss}$. 

Channel capacities can be studied via channel orders, which compare two quantum channels via the distinguishability of their outputs  \cite{hirche2022contraction,hirche2026quantum}. Different distinguishability measures have been considered, including the relative entropy and the quantum Fisher informations (i.e. $\chi^2$-divergences). By comparing a channel with its complementary channel, this method can be used to address the positivity of channel capacities. By considering the channel order of $\mathcal{N}$ vs $\mathcal{N}^c$ with respect to the SLD Fisher information (see e.g. \cite{petz1986quasi}), we found that all non-anti-degradable qubit channels and all non-anti-degradable depolarising channels have positive $Q_{ss}$. Recall that the depolarising channel on an $m$-dimensional Hilbert space is:
$$\mathcal{D}_q(\rho) = (1-q)\rho + q\frac{I_m}{m},\quad q\in\left[0,\frac{m^2}{m^2-1}\right].$$
Our claim is that $Q_{ss}(\mathcal{D}_q)>0$ if and only if $q<q_m:=\frac{m}{2(m+1)}$. This is precisely when the depolarising channel is not anti-degradable. 

Checking whether $\mathcal{Q}_d(\mathcal{N})>0$ can be inconvenient, because depending on the proximity of $\mathcal{N}$ to the anti-degradable boundary, a large $d$ may be necessary. Instead, for the previously mentioned cases, we add an ancilla system no larger than the input to the quantum channel, and we check that an input state $\rho$ and input traceless Hermitian operator $X$ gives a strictly positive gap between the output SLD Fisher informations of $\mathcal{N}$ vs $\mathcal{N}^c$. We show that this is a certificate for $Q_{ss}(\mathcal{N})>0$, via two methods that are both based on an ansatz. The first uses L\"{o}wner's theorem~\cite{simon2019loewner} to show that it is impossible for $Q_{ss}(\mathcal{N})=0$ while an SLD gap is positive. The second method uses a random-walk-based construction from $\rho,X$ that gives a positive rate in the optimisation problem for the $Q_{ss}$. 

In fact, the random-walk-based construction could be adapted to upper bound the $d$ required for $\mathcal{Q}_d(\mathcal{N})>0$ near a full Kraus rank channel on the anti-degradable boundary, using the positive SLD gap. An exact expression for the SLD gap exists for e.g. the depolarising and generalised amplitude damping channels, so we can determine the behaviour of $d$, as the parameters approach the anti-degradable range. A converse bound exists for the depolarising channels, derived by dealing with all of the ``extremal Fisher informations'' (see \cite{hiai2013families}). Combining the bounds, we realised that $\mathcal{Q}_d(\mathcal{D}_q)>0$ happens at around $d=\Theta(\epsilon^{-1/2})$ for $q_m-q=\epsilon>0$ small. The more general result, that $d\to\infty$ is required to have $\mathcal{Q}_d(\mathcal{N})>0$ as the channel approaches an anti-degradable, full Kraus rank channel, is obtained by reducing the problem from the extremal Fisher informations into the RLD Fisher information. 

The RLD Fisher information is also used to show that a positive assisted capacity  of a full Kraus rank quantum channel cannot be attained by a finite-dimensional symmetric-side channel. The perturbative method previously applied to the coherent information \cite{wu2026small} and the squashed entanglement \cite{ahmed2026} offers significant headway in our setting. We focus on the first and second order terms of the perturbed output entropies of $\mathcal{N}$ and $\mathcal{N}^c$, to show that there will be a strict improvement to $\mathcal{Q}_d$ when we enlarge the symmetric-side channel by $d\mapsto 3d$, for sufficiently large $d$. The RLD Fisher information is used to handle the second order terms. If a strict improvement is not possible, it can only be because the optimiser is a quantum Markov state, and thus $Q_{ss}(\mathcal{N})=0$. 

Our work recognises the importance of the SLD and RLD Fisher informations to handle these qualitative behaviours of the $Q_{ss}$, like the positivity and attainment. The outputs to the symmetric-side channels offer a convenient auxiliary system, which makes connecting to these Fisher informations possible, using perturbations of states. The SLD and RLD Fisher informations have been studied extensively in quantum information geometry, and they are interesting because they sandwich all other (normalised) quantum Fisher informations \cite{matsumoto2010reverse,temme2015quantum}. Their convenient expressions and their special properties are used to make this study of the $Q_{ss}$ tractable. 

We draw some connections to the (unassisted) quantum capacity. We show that $I_c(\mathcal{N}^{\otimes n})>0$ implies that $\mathcal{Q}_{d_n}(\mathcal{N})>0$ for a suitable choice of finite $d_n$. This implies that a positive coherent information, $I_c(\mathcal{N}^{\otimes n})>0$, requires a diverging number of channel copies, $n\to\infty$, as a channel approaches a full Kraus rank quantum channel. Finally, we construct a channel on a countably infinite-dimensional Hilbert space, whose coherent information per channel use is strictly less than the quantum capacity for every number of channel copies, i.e.
\[\frac{1}{n}I_c(\mathcal{N}^{\otimes n})<Q(\mathcal{N}),\quad\text{for all $n\in\mathbb
N$.}\]
This channel is based on an arbitrary full Kraus rank quantum channel with positive $Q_{ss}$. The corresponding question for finite-dimensional channels remains open.

The rest of this paper is organized as follows. Section~\ref{sec: prelims} offers a formal introduction to the formulae for the $Q_{ss}$ and provides the necessary background on the quantum Fisher informations and the relative entropy. Section~\ref{sec: positiveQss} develops the criteria for the positive $Q_{ss}$, based on the SLD Fisher information, and applies them to the qubit and depolarising channels. Section~\ref{sec: antidegboundarydivergence} studies the dimension $d$ required for the positivity in the single-letter formula of the $Q_{ss}$, including the more specific result for the depolarising channels, and it discusses some implications to the coherent information per channel use. Section~\ref{sec: non-attainment} proves the non-attainment of the positive $Q_{ss}$ of full Kraus rank quantum channels and constructs an infinite-dimensional channel with an unattained, finite quantum capacity.

\section{Notation}
The space of linear operators on a Hilbert space $\mathcal{H}$ is denoted $\mathcal{B}(\mathcal{H})$, whereas: $\mathcal{B}_{sa}(\mathcal{H})$ refers to the self-adjoint operators; $\mathcal{B}_+(\mathcal{H})$ to the positive semi-definite operators; $\mathcal{B}_{++}(\mathcal{H})$ to the positive definite operators; and $\mathcal{B}_\mathrm{sa,tr=0}(\mathcal{H})$ to the traceless self-adjoint operators. The set of density operators on $\mathcal{H}$ is $\mathcal{D}(\mathcal{H})$, and the set of full rank density operators is $\mathcal{D}_+(\mathcal{H})$. The system is indicated in the subscript. For a system $C$, we denote $d_C:=\dim\mathcal{H}_C$. For a bipartite state (i.e. a density operator) $\rho_{AB}\in\mathcal{D}(\mathcal{H}_{AB})$, we denote the reduced operator on system $A$ by $\rho_A=\Tr_B\rho_{AB}$. The entropy of a subsystem $K\subseteq\{A,B\}$ is denoted $S(K)_\rho$, the mutual information is denoted $I(A;B)_{\rho}:=S(A)_\rho+S(B)_\rho-S(AB)_\rho\equiv S(A)_\rho-S(A|B)_\rho$. The coherent information of a state is denoted $I(A\rangle B)_\rho=S(B)_\rho-S(AB)_\rho\equiv -S(A|B)_\rho$, and the coherent information of a state and channel is denoted $I_c(\rho_{AC},\mathcal{N})=S(BC)_{1_C\otimes\mathcal{N}(\rho)}-S(EC)_{1_C\otimes\mathcal{N}(\rho)}$. The Holevo information of an ensemble $\{p_x,\rho_x\}_x,\bar\rho=\sum_x p_x\rho_x$ is denoted $\chi(\{p_x,\rho_x\}_x):=S(\bar\rho)-\sum_x p_xS(\rho_x)$. Given a quantum channel $\mathcal{N}:\mathcal{B}(\mathcal{H}_A)\to\mathcal{B}(\mathcal{H}_B)$ and its complementary channel $\mathcal{N}^c:\mathcal{B}(\mathcal{H}_A)\to\mathcal{B}(\mathcal{H}_E)$, we implicitly use $\rho_{BC}:=1_C\otimes\mathcal{N}(\rho_{AC}),\rho_{EC}:=1_C\otimes\mathcal{N}^c(\rho_{AC})$; for example, this means that $S(EC)_\rho:=S(\rho_{EC})$. Note that we always write the identity operator first, irrespective of the order of the systems in the definition of the Hilbert space (i.e. $1_{A'}\otimes \mathcal{N}(\rho_{AA'})\equiv \mathcal{N}\otimes 1_{A'}(\rho_{AA'})$). The Choi state of the channel is $\mathcal{J}_\mathcal{N}:=1_{A'}\otimes\mathcal{N}(\ket{\Phi}\bra{\Phi}_{A'A}), \ket{\Phi}:=\sum_i\ket{i}_{A'}\otimes\ket{i}_A,\mathcal{H}_A\cong\mathcal{H}_{A'}$. A quantum channel $\mathcal{N}$ is said to have full Kraus rank if the Choi state is positive definite, $\mathcal{J}_\mathcal{N}>0$. We denote the Schur product, i.e. the entry-wise matrix product w.r.t. a basis, by $\odot$. Implicitly, $\log\equiv \log_2$, $\ln\equiv\log_e$, and for a positive semi-definite operator $M$, functions are evaluated on the non-zero eigenvalues. We will sometimes write an operator $M\in\mathcal{B}(\mathcal{H}_{AC}),\mathcal{H}_C\cong\mathbb{C}^2$ in its block decomposition, i.e. if $M=\sum_{ij}\ket{i}\bra{j}_C\otimes (M_{ij})_A$, we write this as $\begin{pmatrix}
    M_{11}&M_{12}\\ M_{21} &M_{22}
\end{pmatrix}_{C|A}$.

\section{Background and Preliminaries}\label{sec: prelims}
\subsection{The Symmetric-Side Channel-Assisted Quantum Capacity}\label{sec: Qss}
Fundamentally, the symmetric-side channel-assisted quantum capacity, $Q_{ss}$ of a quantum channel $\mathcal{N}:\mathcal{B}(\mathcal{H}_A)\to\mathcal{B}(\mathcal{H}_B)$ is the optimal transmission rate per channel use, if granted free access to the symmetric channels, $\mathcal{A}_d$:
\begin{equation}\label{eq: fundamentalQss}
    Q_{ss}(\mathcal{N})=\sup_d Q(\mathcal{N}\otimes \mathcal{A}_d)
\end{equation}
Formally, a symmetric-side channel $\mathcal{A}_d:\mathcal{B}(\mathbb{C}^{d(d+1)/2})\to\mathcal{B}(\mathcal{H}_F), \dim\mathcal{H}_F=d$, is defined by a symmetric Stinespring isometry $W: \mathcal{H}_{\tilde{A}}=\mathbb{C}^{d(d+1)/2}\to\mathcal{H}_{FG}$:
\begin{align*}
    \mathcal{A}_d(\rho)=\Tr_GW\rho W^*,\quad W: \ket{i,j}&\mapsto\frac{1}{\sqrt{2}}(\ket{i}_F\ket{j}_G+\ket{j}_F\ket{i}_G)\text{ if $i\neq j$ else }\ket{i,i}.
\end{align*}

Setting $d=1$, we immediately see that $Q(\mathcal{N})\leq Q_{ss}(\mathcal{N})$. If $\mathcal{N}$ is anti-degradable, as $\mathcal{A}_d$ is also anti-degradable, and by no-cloning: $Q(\mathcal{N}\otimes\mathcal{A}_d)=0$. Similarly, if $\mathcal{N}$ is degradable, $\mathcal{A}_d$ is also degradable, so $Q(\mathcal{N}\otimes\mathcal{A}_d)=Q(\mathcal{N})+Q(\mathcal{A}_d)=Q(\mathcal{N})$. Consequently, a symmetric-side channel can only improve the optimal transmission rate when $\mathcal{N}$ is neither degradable nor anti-degradable. They can simulate the anti-degradable channels, and in this sense they are the least noisy anti-degradable channels \cite{brandao2012public}.

While a qualitative description is useful, the following single-letter formula for the $Q_{ss}$ is more practical:
\begin{align}
    Q_{ss}(\mathcal{N}) &= \sup_{\rho_{RAF}} \frac{1}{2}[I(R\rangle BF)_\rho-I(R\rangle EF)_\rho]\label{eq: singleletter1coh}\\&=\sup_{\rho_{RAF}}\frac{1}{2}[I(R;B|F)_\rho-I(R;E|F)_\rho],\label{eq: singleletter1}
\end{align}

where the supremum is over all states $\rho_{RAF}$ with arbitrary system $F$ and reference $R$. For any state $\rho_{AC}$, with some auxiliary system $C$, we define the entropy difference between the channel output and environment output entropies, for the quantum channel $\mathcal{N}$: \[h(\rho_{AC}):=S(BC)_\rho-S(EC)_\rho.\] We can reduce this single-letter formula to an optimisation over pure states (see Lemma~\ref{lem: puresymm}), by embedding a system $F$ with $\dim F=d$ into a larger system $F'$. This leads to a simpler expression that is similar to the coherent information $I_c(\mathcal{N})$ of the channel, except that the optimisation is over pure states that are symmetric over $FG$, the output systems of $W$:
\begin{equation}\label{eq: singleletter2}
    Q_{ss}(\mathcal{N})=\sup_{\substack{R,F\cong G\\\ket\psi\in \mathcal{H}_{RAFG},F\leftrightarrow G}} I(R\rangle BF)_\psi=\sup_{\substack{R,F\cong G\\\ket\psi\in \mathcal{H}_{RAFG},F\leftrightarrow G}} h(\psi_{AF})
\end{equation}
where $F\leftrightarrow G$ denotes that $\ket{\psi}$ should be $FG$-symmetric, i.e. $\ket\psi=I_{RA}\otimes W\ket{\phi}$ for some $\ket{\phi}\in\mathcal{H}_{RA}\otimes\mathbb{C}^{d(d+1)/2}$. Indeed, any $FG$-symmetric $\ket{\psi}$ must have: \[I(R\rangle BF)_\psi=S(BF)_\psi-S(RBF)_\psi=S(BF)_\psi-S(EG)_\psi=S(BF)_\psi-S(EF)_\psi\equiv h(\psi_{AF})\]

For fixed $F$, with $\dim F=d$, the optimisation gives the coherent information of the channel $\mathcal{N}\otimes\mathcal{A}_d$:
\begin{equation*}
    \mathcal{Q}_d(\mathcal{N}):=I_c(\mathcal{N}\otimes\mathcal{A}_d)=\sup_{\substack{R,F\cong G\cong\mathbb{C}^d\\\ket\psi\in \mathcal{H}_{RAFG},F\leftrightarrow G}} h(\psi_{AF})
\end{equation*}
The optimisation only depends on $\psi_{AF}$, and does not depend on the reference system $R$ except to provide some $r$ orthonormal vectors in the Schmidt decomposition. Since $r\leq \dim A\otimes \mathrm{Sym}^2(\mathbb{C}^d)=\frac{d_Ad(d+1)}{2}$, WLOG we can take $R=\mathbb{C}^{d_Ad(d+1)/2}$. $\mathcal{Q}_d\geq0$, because we can consider an $FG$-symmetric product pure state $\ket\psi=\ket\psi_{R}\otimes\ket\psi_{AFG}$:
\begin{equation*}
    h(\psi_{AF})=S(BF)_\psi-S(EG)_\psi=0\quad \because \psi_{BEFG}\text{ is pure}.
\end{equation*}

This restriction to $R=\mathbb{C}^{d_Ad(d+1)/2}$ makes $\mathcal{Q}_d$ an optimisation of the continuous function $h(\psi_{AF})$ over the compact set of pure, normalised, $FG$-symmetric states $\ket{\psi}$. This means that $\mathcal{Q}_d$ is attained by an optimiser, say $\ket{\psi_*}$. $\ket{\psi_*}$ can be used for a code (an encoder and decoder) that uses $\mathcal{N}$ to transmit at a rate (per channel use) arbitrarily close to the coherent information, $\mathcal{Q}_d(\mathcal{N})=h((\psi_*)_{AF})$ (see, e.g. \cite{hayden2008decoupling}).

Further, $h(\psi_{AF})$ is jointly continuous over $\ket\psi$ and $\mathcal{N}$, so $\mathcal{Q}_d$ is also continuous in $\mathcal{N}$. Also, $\mathcal{Q}_{d+1}\geq \mathcal{Q}_d$ since the optimiser for $\mathcal{Q}_d$ can be embedded into the larger $R'F'$ via isometries $R\to R'$ and $F\to F'$, which doesn't affect the rate, though the state will then be sub-optimal. 

Note that
\eqref{eq: singleletter1} and \eqref{eq: singleletter2} make the additivity and convexity of the $Q_{ss}$ more evident (see \cite{smith2008quantum}). Respectively, this means that for any quantum channels $\mathcal{N},\mathcal{M}$ acting on the system $A$, and $p\in[0,1]$,
\begin{equation*}
    Q_{ss}(\mathcal{N}\otimes\mathcal{M})=Q_{ss}(\mathcal{N})+Q_{ss}(\mathcal{M}),\quad Q_{ss}(p\mathcal{N}+(1-p)\mathcal{M})\leq pQ_{ss}(\mathcal{N})+(1-p)Q_{ss}(\mathcal{M}).
\end{equation*}
Finally, we can re-interpret the $Q_{ss}$ in terms of Holevo information or relative entropy differences, and this can help to make connection to the Fisher informations possible (see Section~\ref{sec: nonlocalrelent}). Consider the Stinespring isometry $V:\mathcal{H}_A\to\mathcal{H}_{BE}$ of the quantum channel $\mathcal{N}$. For an ensemble of $FG$-symmetric pure states $\{p_x,\ket{\phi_x}\bra{\phi_x}\}_x\subseteq \mathcal{D}(\mathcal{H}_{AFG})$, let $\rho_{AFG}:=\sum_x p_x\ket{\phi_x}\bra{\phi_x}$. Define: \[\ket{\varphi_x}:=1_{FG}\otimes V\ket{\phi_x},\ket{\varphi}:=1_{RFG}\otimes V\ket\phi.\] 
By purity and $FG$-symmetry, $S(BF)_{\varphi_x}=S(EF)_{\varphi_x}$, so
\begin{align*}S(BF)_\rho-S(EF)_\rho&=\left[S(BF)_\rho-\sum_xS(BF)_{\phi_x}\right]-\left[S(EF)_\rho-\sum_xS(EF)_{\phi_x}\right]\\&\equiv \chi(\{p_x,(\varphi_x)_{BF}\})-\chi(\{p_x,(\varphi_x)_{EF}\})\end{align*}
Recall that $\chi(\{p_x,\rho_x\})=\sum_x p_x D(\rho_x\|\bar\rho)$, $\bar\rho:=\sum_x p_x\rho_x$, hence:
\begin{align}
    Q_{ss}(\mathcal{N})&=\sup_{\substack{\{p_x,\ket{\phi_x}\bra{\phi_x}\}_x\\F\leftrightarrow G}}[\chi(\{p_x,(\varphi_x)_{BF}\})-\chi(\{p_x,(\varphi_x)_{EF}\})]\label{eq: QssHolevo}\\
    &=\sup_{\substack{\{p_x,\ket{\phi_x}\bra{\phi_x}\}_x\\F\leftrightarrow G}}\sum_x p_x[D((\varphi_x)_{BF}\|\varphi_{BF})-D((\varphi_x)_{EF}\|\varphi_{EF})]\label{eq: QssRelent}
\end{align}
From \eqref{eq: QssRelent}, it is immediate that $Q_{ss}(\mathcal{N})>0$ implies 
\begin{equation*}
    D(1_F\otimes\mathcal{N}(\rho)\|1_F\otimes\mathcal{N}(\sigma))-D(1_F\otimes\mathcal{N}^c(\rho)\|1_F\otimes\mathcal{N}^c(\sigma))>0
\end{equation*}
for $\rho,\sigma\in\mathcal{D}(\mathcal{H}_{AF}),\operatorname{supp}\rho\leq\operatorname{supp}\sigma$, some system $F$. Conversely, there are convenient sufficient conditions for a positive $Q_{ss}$.

\begin{lemma}\label{lem:ent-to-qss}
    Fix a quantum channel $\mathcal{N}:\mathcal{B}(\mathcal{H}_A)\to\mathcal{B}(\mathcal{H}_B)$. Suppose, for a finite-dimensional auxiliary system $F$, there is an ensemble $\{p_x,\rho_x\}_x,\rho_x\in\mathcal{D}(\mathcal{H}_{AF}),\bar\rho:=\sum_x p_x\rho_x$ with a positive output Holevo information difference:
    \begin{equation*}
        \chi(\{p_x,(\rho_x)_{BF}\}_x)-\chi(\{p_x,(\rho_x)_{EF}\}_x)=h(\bar\rho_{AF})-\sum_x p_xh((\rho_x)_{AF})>0,
    \end{equation*}
    then, \[Q_{ss}(\mathcal{N})>0.\]
\end{lemma}
\begin{proof}
    Suppose the ensemble $\{p_x,\rho_x\}_{x=1}^n$ has a positive output Holevo information difference. In \eqref{eq: singleletter1coh}, set $d_R=\dim\mathcal{H}_R=n$ and let $\rho_{RAF}=\sum_{x=1} p_x\ket{x}\bra{x}_R\otimes (\rho_x)_{AF}$. Then,
    \begin{align*}
        I(R\rangle BF)_\rho=S(BF)_\rho-S(RBF)_\rho=S(BF)_{\bar\rho}-\sum_x p_xS(BF)_{\rho_x}-H(\mathbf{p})=\chi(\{p_x,(\rho_x)_{BF}\}_x)-H(\mathbf{p})
    \end{align*}
    where $H(\mathbf{p}):=-\sum_x p_x\log p_x$ is the classical entropy.
    
    Similarly, $I(R\rangle EF)_\rho=\chi(\{p_x,(\rho_x)_{EF}\}_x)-H(\mathbf{p})$. Therefore, 
    \[Q_{ss}(\mathcal{N})\geq \frac{1}{2}[I(R\rangle BF)_\rho-I(R\rangle EF)_\rho]\geq \frac{1}{2}[\chi(\{p_x,(\rho_x)_{BF}\}_x)-\chi(\{p_x,(\rho_x)_{EF}\}_x)]>0\]
\end{proof}
\textbf{Remark.} The contrapositive says that if $Q_{ss}(\mathcal{N})=0$, then $h(\rho_{AF})$ is convex for every auxiliary $F$.
\begin{lemma}\label{lem:rel-ent-to-qss}
    Fix a quantum channel $\mathcal{N}:\mathcal{B}(\mathcal{H}_A)\to\mathcal{B}(\mathcal{H}_B)$. Suppose, for a finite-dimensional auxiliary system $F$, there is a pair of states $\rho,\sigma\in\mathcal{D}(\mathcal{H}_{AF}),\operatorname{supp}\rho\leq\operatorname{supp}\sigma$ with a positive output relative entropy difference:
    \begin{equation*}
        D(\rho_{BF}\|\sigma_{BF})-D(\rho_{EF}\|\sigma_{EF})>0,
    \end{equation*}
    then, \[Q_{ss}(\mathcal{N})>0.\]
\end{lemma}
\begin{proof}
    Let $(\rho_\gamma)_{RAF}=(1-\gamma)\ket{0}\bra{0}_R\otimes\rho_{AF}+\gamma\ket{1}\bra{1}_R\otimes\sigma_{AF}$, $\gamma\in(0,1)$. 

    The relative entropy can in fact be written/defined in terms of the the Holevo information (see e.g. \cite{lindblad1975completely}). Indeed, for any $\rho,\sigma$
    \begin{equation*}
        D(\rho\|\sigma)=\lim_{\gamma\to 1^-}\frac{S((1-\gamma)\rho+\gamma\sigma)-(1-\gamma)S(\rho)-\gamma S(\sigma)}{1-\gamma}=\lim_{\gamma\to 1^-}\frac{\chi(\{(1-\gamma,\rho),(\gamma,\sigma)\})}{1-\gamma}.
    \end{equation*}
    Applying this to the output relative entropies:
    \begin{align*}
        0<D(\rho_{BF}\|\sigma_{BF})-D(\rho_{EF}\|\sigma_{EF})=\lim_{\gamma\to 1^-}\frac{\chi(\{(1-\gamma,\rho_{BF}),(\gamma,\sigma_{BF})\})-\chi(\{(1-\gamma,\rho_{EF}),(\gamma,\sigma_{EF})\})}{1-\gamma}
    \end{align*}
    For $\gamma\in(0,1)$ sufficiently close to $1$, the ensemble $\mathcal{E}:=\{(1-\gamma,\rho_{AF}),(\gamma,\sigma_{AF})\}$ gives a positive output Holevo information difference. By Lemma~\ref{lem:ent-to-qss}, we have the result.
\end{proof}

Depending on the problem, we will select an appropriate form for the $Q_{ss}$. When we study the behaviour of $\dim F$ in this paper, for positivity or attainment, bear in mind that when we move between the single-letter formulae of the $Q_{ss}$, $\dim F$ only changes by at most a factor of $2\dim\mathcal{H}_A+1$. This means that the behaviour of $\dim F$ will be roughly the same, and studying the finiteness of $\dim F$ in any single-letter formula is equivalent.

\subsection{The Relative Entropy and Fisher Informations}\label{sec: localFisher}
We are interested in the qualitative features of the $Q_{ss}$, namely its positivity and attainment. The key idea is that we take perturbations of the quantum state, from the optimisation, for manageable sufficient conditions to solve our problems. Whether we are trying to reduce our search space to demonstrate a positive $Q_{ss}$ or we are studying the optimisers for a particular $d:=\dim\mathcal{H}_F$, it's important to understand the behaviour of entropies and relative entropies under perturbations. Here, we lay the foundations for the quantum Fisher informations, and prepare the reader for Section~\ref{sec: nonlocalrelent}. 

The quantum Fisher informations arise in estimation theory, generalising the classical Fisher information \cite{petz2002covariance}. We begin with a smooth path of density operators parametrised over an interval $\gamma\in(-\epsilon,\epsilon)$, $(\rho_\gamma)_{\gamma\in(-\epsilon,\epsilon)}\subseteq\mathcal{D_+(\mathcal{H})}$. We can consider a notion of generalised variance, $I_F(X|\rho_0),X\in\mathcal{B}(\mathcal{H})$, such that provided an observable $\hat A\in\mathcal{B}_\mathrm{sa}(\mathcal{H})$ that is a locally-unbiased estimator for $\gamma$, i.e.
\[\langle  A\rangle_{\rho_\gamma}:=\Tr\rho_\gamma{A}=\gamma+o(\gamma),\text{ as }\gamma\to 0,\]
the following Cramér-Rao type inequality holds: 
\[I_F(A|\rho_0)\geq \frac{1}{I_F(X|\rho_0)},\quad X:=\left.\frac{\partial}{\partial\gamma}\right|_{\gamma=0}\rho_\gamma.\]
While the left hand side is interpreted as a variance of $A$, the \textit{Fisher information} $I_F(X|\rho_0)$ is independent of the observable and only depends on the state $\rho_0$ and tangent $X$ of the path at $\gamma=0$. We will usually consider a linear perturbation:
\[\rho_\gamma=\rho_0+\gamma X,\quad\rho_0\in\mathcal{D}_+(\mathcal{H}),X\in\mathcal{B}_\mathrm{sa,tr=0}(\mathcal{H}).\]
The Fisher information satisfies some axioms: $I_F(X|\rho_0)$ is a quadratic form w.r.t. $X$, for any $\rho_0\in\mathcal{D}_+(\mathcal{H})$; it is continuous w.r.t. $\rho_0$; and it decreases under any CPTP map $\mathcal{N}:\mathcal{B}(\mathcal{H_A})\to\mathcal{B}(\mathcal{H}_B)$:
\[I_F(\mathcal{N}(X)|\mathcal{N}(\rho_0))\leq I_F(X|\rho_0)\quad\forall\rho_0\in\mathcal{D}_+(\mathcal{H}_A),X\in\mathcal{B}_\mathrm{sa,tr=0}(\mathcal{H}_A).\]
This latter condition is known as a \textit{data-processing inequality}, which is required for a valid information measure. These axioms ensure that the Fisher information takes a specific form, parametrised by an operator monotone decreasing function $\kappa$. But first note that an operator monotone function $f:[a,b]\to\mathbb{R}$ is defined by:
\[f(A)\leq f(B)\quad\forall A,B:aI\leq A\leq B\leq bI,\]
And an operator monotone function $f:(0,\infty)\to\mathbb{R}$ requires the above to hold for all $0<a<b$. An operator monotone decreasing function $\kappa:(0,\infty)\to(0,\infty)$ is defined by an operator monotone $1/\kappa$. 

Also, consider the left multiplication operator $L_A(B):=AB$ and the right multiplication operator $R_A(B):=BA$. If $A,B\in\mathcal{B}_\mathrm{sa}(\mathcal{H})$ have spectral decompositions $A=\sum_i\lambda_i P_i,B=\sum_j\mu_j Q_j$ with spectra lying in the interval $[a,b]$, then we can define a function $f:[a,b]\times[a,b]\to\mathbb{R}$ of the left and right multiplication operators:
\[f(L_A,R_B):=\sum_{ij}f(\lambda_i,\mu_j)L_{P_i}R_{Q_j}.\]
We are now ready for the next result, which is a restatement of \cite[Theorem 2.1]{petz2002covariance}: 

\begin{theorem}\label{thm: Fisheraxiom}
    Provided that $I_F(X|\rho)$ defines a quadratic form on $X\in\mathcal{B}(\mathcal{H})$ that is continuous w.r.t. $\rho\in\mathcal{D}_+(\mathcal{H})$, and satisfies the data-processing inequality, then there exists a unique operator monotone decreasing function $\kappa:(0,\infty)\to\mathbb{R},\kappa(x)=x^{-1}\kappa(x^{-1})$ such that
    \begin{equation*}
        I_F(X|\rho)=I_\kappa(X|\rho):=\langle X,R_\rho^{-1}\kappa(L_\rho R_\rho^{-1})(X)\rangle_\mathrm{HS}.
    \end{equation*}
\end{theorem}
We will take the normalisation $\kappa(1)=1$. We call the set of all such $\kappa$ by $\mathcal{K}$. By \cite[Theorem 2.3]{hiai2013families}, there exists a probability measure $m$ on $[0,1]$ s.t. we can then write $\kappa\in\mathcal{K}$ as:
\begin{equation}\label{eq: kappabarycentre}\kappa(x)=\int_{[0,1]}\kappa_s(x)\:dm(s),\quad\kappa_s(x):=\frac{1+s}{2}\left(\frac{1}{x+s}+\frac{1}{1+sx}\right).\end{equation}
This means that:
\[I_\kappa(X|\rho)=\int_{[0,1]}\frac{1+s}{2}\left\langle X,\left(\frac{1}{L_\rho+sR_\rho}+\frac{1}{sL_\rho+R_\rho}\right)(X)\right\rangle_\mathrm{HS}\:dm(s)\equiv\int_{[0,1]}I_{\kappa_s}(X|\rho)\:dm(s).\]
We refer to the $I_{\kappa_s}$ as the \textit{extremal Fisher informations}. For all $s<s'\in[0,1]$, we have $\kappa_{s'}(x)<\kappa_s(x)$ for all $x\neq 1$, and the extremal Fisher information are ordered: \[I_{\kappa_{s'}}(X|\rho)\leq I_{\kappa_s}(X|\rho)\quad \forall\rho\in\mathcal{D}(\mathcal{H}),X\in\mathcal{B}_\mathrm{sa,tr=0}(\mathcal{H}).\]
We use a different parametrisation, $t:=\frac{s}{1+s}$ (i.e. $s=\frac{t}{1-t}$), so that:
\[I_t(X|\rho):=I_{\kappa_s}(X|\rho).\]
Note that $I_t(X|\rho)=I_{1-t}(X|\rho)$, so we take $t\in[0,1]$. Of particular importance to our work are the RLD and SLD Fisher informations, corresponding to $s=0,1$ respectively:
\[I_\mathrm{RLD}(X|\rho):=I_0(X|\rho)=\langle X,\rho^{-1}X\rangle_\mathrm{HS},\quad I_\mathrm{SLD}(X|\rho):=I_{1/2}(X|\rho)=\left\langle X,\frac{2}{L_\rho+R_\rho}(X)\right\rangle_\mathrm{HS}\]
 As a consequence of the integral representation:
\[I_\mathrm{SLD}(X|\rho)\leq I_\kappa(X|\rho)\leq I_\mathrm{RLD}(X|\rho),\quad\forall\rho\in\mathcal{D}_+(\mathcal{H}),X\in\mathcal{B}_\mathrm{sa,tr=0}(\mathcal{H}),\kappa\in\mathcal{K}.\]

It is because of this axiomatic view of the quantum Fisher informations that they entirely characterise the continuously differentiable divergences of quantum states that satisfy the data-processing inequality, under perturbations of a single state. The most relevant Fisher information to the relative entropy is the BKM Fisher information, corresponding to $\kappa_\mathrm{BKM}(x):=\frac{\ln x}{x-1}$:
\begin{proposition}{(BKM Fisher Information from the Relative Entropy)}\label{prop: localrelent}
    For a positive definite operator $\rho\in\mathcal{B}_{++}(\mathcal{H})$ and a traceless Hermitian operator $X\in\mathcal{B}_\mathrm{sa,tr=0}(\mathcal{H})$ then for sufficiently small $\gamma$, define the perturbation:
    \[\rho_\gamma:=\rho+\gamma X.\]
    
    Then, expanding w.r.t. $\gamma$ we have from \cite[Theorem 2.5]{lesniewski1999monotone}:
    \begin{equation}\label{eq: localrelent}
        D(\rho\|\rho_\gamma) = D(\rho_\gamma\|\rho)+o(\gamma^2) = \frac{\gamma^2}{2}(\log e)I_\mathrm{BKM}(X|\rho)+o(\gamma^2)
    \end{equation}
\end{proposition}

The BKM Fisher information also has a simple integral representation in terms of extremal Fisher information, since it corresponds to the following measure:
\begin{equation*}
    dm_\mathrm{BKM}(s) = \frac{2}{(1+s)^2} ds = 2dt.
\end{equation*}
Therefore,
\begin{equation}\label{eq: BKMintegral}
I_\mathrm{BKM}(X|\rho)=2\int_0^{1/2}I_t(X|\rho)\:dt=\int_0^1 I_t(X|\rho)\:dt.\end{equation}

One of the cleanest ways of viewing the quantum Fisher informations is their Schur product form, which we now introduce. The Schur product, denoted by $\odot$, is an entry-wise product of operators $A,B\in\mathcal{B}(\mathcal{H})$, w.r.t. a chosen basis. Both the left and right multiplication operators can be interpreted in terms of the Schur product, for example for $A\in\mathcal{B}_\mathrm{sa}(\mathcal{H}),A\in\sum_i \lambda_i\ket{i}\bra{i}$, we can use the orthonormal eigenbasis of $A$ for Schur product:
\[L_A(B)=[\lambda_i]_{i,j}\odot B=[\lambda_iB_{ij}]_{ij},\quad R_A(B)=[\lambda_j]_{i,j}\odot B=[\lambda_jB_{ij}]_{ij}.\]
Suppose we are provided $\rho\in \mathcal{D}_+(\mathcal{H}),X\in\mathcal{B}_\mathrm{sa,tr=0}(\mathcal{H})$. We can use the orthonormal eigenbasis of $\rho$, $\mathcal{C}=\{\ket{i}\}_i$ s.t. $\rho\ket{i}=\lambda_i\ket{i}$, to write an expression for the Fisher information in terms of the Schur product in the $\mathcal{C}$ basis:
\begin{align}
    I_\kappa(X|\rho)&=\left\langle X,\left(\frac{1}{\lambda_j}\kappa\left(\frac{\lambda_i}{\lambda_j}\right)\right)_{ij}\odot X\right\rangle_\mathrm{HS}=\sum_{ij} \frac{1}{\lambda_j}\kappa\left(\frac{\lambda_i}{\lambda_j}\right)|X_{ij}|^2,\label{eq: Fisherinfoformula}
\end{align}
For example, the BKM Fisher information is given as follows:
\begin{equation}
    I_\mathrm{BKM}(X|\rho)=\sum_{ij}\frac{\ln\lambda_i-\ln\lambda_j}{\lambda_i-\lambda_j}|X_{ij}|^2\label{eq: BKMformula}
\end{equation}
Also, importantly, the SLD and RLD Fisher informations are given as follows:
\begin{equation}
    I_\mathrm{SLD}(X|\rho)=\sum_{ij}\frac{2}{\lambda_i+\lambda_j}|X_{ij}|^2,\quad I_\mathrm{BKM}(X|\rho)=\sum_{ij}\frac{|X_{ij}|^2}{\lambda_i}.
\end{equation}
This subsection explored a traditional viewpoint of the quantum Fisher informations, and introduced some core ideas, but putting these ideas to use will require some more development.

\subsection{The Relative Entropy and Fisher Informations: Continued}\label{sec: nonlocalrelent}
The appearance of quantum Fisher informations usually relies on the perturbation of a single state, to arise axiomatically. This makes an interpretation of the second order behaviour of the relative entropy difficult when perturbing two different positive operators. Yet, the relative entropy, $D(\rho\|\sigma)=\Tr\rho(\log\rho-\log\sigma)$, is a standard $f$-divergence and this means that it nevertheless has an integral representation (again, see \cite[Theorem 2.5]{lesniewski1999monotone}) that can be used to connect it with the extremal Fisher informations. The relative entropy is also connected to the BKM Fisher information through the following integral relationship:
\[D(\rho\|\sigma)=\int_0^1 (1-t)I_\mathrm{BKM}(\rho-\sigma|t\rho+(1-t)\sigma)\:dt.\]
Although, our focus is to kill the zeroth and first order terms of the relative entropy to make the extremal Fisher informations relevant, through judicious use of an auxiliary system. This is how we will be able to incorporate the RLD and SLD Fisher informations into our theory.


We should begin with an integral formula for the quantum relative entropy. Suppose we have the following spectral decompositions for (not necessarily normalised) positive definite $\rho,\sigma\in\mathcal{B}_{++}(\mathcal{H})$:
\begin{equation*}
    \rho = \sum_a a P_a,\quad \sigma = \sum_b bQ_b
\end{equation*}
We can rewrite the relative entropy in terms of the left and right multiplication operators \cite{lesniewski1999monotone}:
\begin{align}
    \frac{D(\rho\|\sigma)}{\log e} &= -\left\langle\rho^{1/2},\ln(L_\sigma R_\rho^{-1})(\rho^{1/2})\right\rangle_\mathrm{HS} \\&= \sum_{ab}a\int_0^1 \frac{t(b/a-1)^2}{(b/a-1)t+1} dt\cdot \operatorname{Tr}{P_a Q_b}+\Tr(\rho-\sigma)\\
    &= \sum_{ab}\int_0^1 \frac{t}{(1-t)a + tb} dt\cdot \operatorname{Tr}{(\rho-\sigma)P_a (\rho-\sigma) Q_b} \:dt+\Tr(\rho-\sigma) \\ &= \int_0^1 t\left\langle(\rho-\sigma),\frac{1}{(1-t)L_\rho+tR_\sigma}(\rho-\sigma)\right\rangle dt +\Tr(\rho-\sigma)\label{usefulrelent}
\end{align}
Now, define the following superoperator:
\[\Gamma_t(A,B):=(1-t)L_A+tR_B.\]
\begin{lemma}{(Quantum Relative Entropy, Non-Locally)}\label{lem: nonlocalansatzrelent}
    Let $\rho,\sigma\in\mathcal{B}_{++}(\mathcal{H}),X,Y\in \mathcal{B}_\mathrm{sa,tr=0}(\mathcal{H})$. Let $\gamma\in \mathbb{R}$ sufficiently small to ensure the following perturbed operators are positive definite:
    \begin{equation*}
        \rho_\gamma=\rho+\gamma X,\quad \sigma_\gamma = \sigma+\gamma Y.
    \end{equation*}
    Then, defining $x_t:=\Gamma_t^{-1}(\rho,\sigma)(\rho-\sigma)$, $y_t:=(X-Y)-\Gamma_t(X,Y) x_t$:
    \begin{align*}
        D(\rho_\gamma\|\sigma_\gamma) &= D(\rho\|\sigma)+\gamma\log e\cdot \int_0^1 t(2\operatorname{Re}\langle x_t,X-Y\rangle_\mathrm{HS}-\langle x_t,\Gamma_t(X,Y) (x_t) \rangle_\mathrm{HS}\: dt\\&\qquad\qquad\qquad\qquad\qquad\qquad\qquad + \gamma^2\log e \cdot \int_0^1 t\langle y_t,\Gamma_t(\rho_\gamma,\sigma_\gamma)^{-1}(y_t)\rangle_\mathrm{HS})\: dt 
    \end{align*}
    where $z_{\rho,\sigma}(X,Y):=\log e\int_0^1 t(2\operatorname{Re}\langle x_t,X-Y\rangle_\mathrm{HS}+\langle x_t,\Gamma_t(X,Y) (x_t) \rangle_\mathrm{HS}\: dt$.
\end{lemma}
\begin{proof}
    $x_t,y_t$ are defined to ensure the following convenient expression:
    \begin{equation*}
        \rho_\gamma-\sigma_\gamma \equiv (\rho-\sigma)+\gamma (X-Y) = \Gamma_t(\rho_\gamma,\sigma_\gamma) x_t+\gamma y_t.
    \end{equation*}
    Through expanding the form \eqref{usefulrelent} of $D(\rho_\gamma\|\sigma_\gamma)$ w.r.t. $\gamma$ via this expression, we obtain the result. 
\end{proof}
\textbf{Remark.} The intention is to control the zeroth and second order terms, avoiding further terms. 

We will consider a complex Hilbert space $\mathcal{H}=\mathcal{H}_{AF}$. This result motivates the following ansatz for the quantum states $\rho_\gamma,\sigma_\gamma\in\mathcal{D}_+(\mathcal{H}_{AF})$: 
\begin{equation}\label{tensorform}
    \rho_\gamma = K_1\otimes \eta + \gamma K_2\otimes \xi,\quad \sigma_\gamma = L_1\otimes \eta +\gamma L_2\otimes \xi
\end{equation}
This pair is constructed from three positive definite states $K_1,L_1\in\mathcal{D}_+(\mathcal{H}_F),\eta\in\mathcal{D}_+(\mathcal{H}_A)$, a traceless Hermitian operator $\xi\in\mathcal{B}_\mathrm{sa,tr=0}(\mathcal{H}_A)$, and a couple Hermitian operators $K_2,L_2\in\mathcal{B}_\mathrm{sa}(\mathcal{H}_F)$. One can verify that every term of $z_{\rho,\sigma}(X,Y)$ is of the form $\operatorname{Tr} B\otimes \xi$ some operator $B\in\mathcal{B}(\mathcal{H}_F)$. But $\xi$ is traceless, and thus this choice ensures no first-order term:
\begin{equation*}
    z_{\rho,\sigma}(X,Y)=0.
\end{equation*}
For such states $\rho_\gamma,\sigma_\gamma$, the minimum is taken at $\gamma=0$ and the nearby behaviour is quadratic:
\begin{equation}\label{tensorrelent}
    D(\rho_\gamma\|\sigma_\gamma) = D(K_1\|L_1)+\gamma^2\log e\cdot \int_0^1 t\left\langle \Psi(t)\otimes \xi, \frac{1}{(1-t)L_{\rho_\gamma}+t R_{\sigma_\gamma}}(\Psi(t)\otimes \xi)\right\rangle_\mathrm{HS}\: dt.
\end{equation}

The $Q_{ss}$ can be interpreted in terms of relative entropy differences, and we will study them in terms of Fisher information differences. It will be useful to introduce the following notation, for $\rho,\sigma\in\mathcal{D}_+(\mathcal{H}_{AF}),\eta\in\mathcal{D}_+(\mathcal{H}_F),\xi\in\mathcal{B}_\mathrm{sa,tr=0}(\mathcal{H}_F)$ and the quantum channels $\mathcal{N},\mathcal{M}$ on the system $A$:
\begin{align}
    \Delta^{\mathcal{N},\mathcal{M}}(\rho,\sigma)&:=D(1_F\otimes\mathcal{N}(\rho_{AF})\|1_F\otimes\mathcal{N}(\sigma_{AF}))-D(1_F\otimes\mathcal{M}(\rho_{AF})\|1_F\otimes\mathcal{M}(\sigma_{AF})),\\
    \Delta_t^{\mathcal{N},\mathcal{M}}(\eta,\xi)&:=I_t(\mathcal{N}(\xi)|\mathcal{N}(\eta))-I_t(\mathcal{M}(\xi)|\mathcal{M}(\eta)), 
\end{align}
and for the SLD and RLD, $\Delta_\mathrm{SLD}^{\mathcal{N},\mathcal{M}}\equiv\Delta_{1/2}^{\mathcal{N},\mathcal{M}},\Delta_\mathrm{RLD}^{\mathcal{N},\mathcal{M}}\equiv\Delta_0^{\mathcal{N},\mathcal{M}}$. Sometimes we will fix a quantum channel $\mathcal{N}$. Then, setting $\mathcal{M}=\mathcal{N}^c$, we define $\Delta_D^\mathcal{N}:=\Delta_D^{\mathcal{N},\mathcal{N}^c}$ and $\Delta_t^\mathcal{N}:=\Delta_t^{\mathcal{N},\mathcal{N}^c}$; when the channel is clear from context, we may omit $\mathcal{N}$.

The entropy can also be thought of as a relative entropy, since $S(\rho)\equiv -D(\rho\|I)$. We generally obtain the following expansion for $\rho\in\mathcal{D}_+(\mathcal{H}),X\in\mathcal{B}_\mathrm{sa,tr=0}(\mathcal{H})$:
\begin{align}\label{eq: localentropy}
    S(\rho_\gamma)&\equiv -D(\rho_\gamma\|I)=S(\rho)-\gamma\cdot\Tr(X(\log \rho+(\log e) I))-D(\rho_\gamma\|\rho)\\
    &=S(\rho)-\gamma\cdot\Tr(X(\log \rho+(\log e) I))-\frac{\gamma^2}{2} (\log e)I_\mathrm{BKM}(X|\rho)+\mathcal{O}(\gamma^3)\label{eq: entropytaylor}\\
    &\equiv S(\rho)-\gamma\cdot z_{\rho,I}(X,0)-\frac{\gamma^2}{2}(\log e)I_\mathrm{BKM}(X|\rho)+\mathcal{O}(\gamma^3)\label{eq:entropy-perturb}
\end{align}
The first line uses the definition of the entropy and relative entropy to reduce it to a local perturbation of the relative entropy. When we choose $\rho_\gamma$ according to the ansatz, the first order term doesn't vanish:
\begin{equation*}
    z_{\rho,I}(X,0)=(\Tr K_2)\Tr( \xi\log \eta ).
\end{equation*}
However, this is affine in $(K_1,K_2)$, and in the proof by contradiction method of Section~\ref{sec: pick}, we consider the concavity of an entropy difference (of this perturbation), and this causes these first order terms to cancel. Again, the (second order) Fisher information term becomes relevant:
\begin{equation*}
    S(\rho_\gamma)=S(K_1)+(\Tr K_1)S(\eta)-\gamma\cdot(\Tr K_2)\Tr( \xi\log \eta )-\frac{\gamma^2}{2}(\log e)I_\mathrm{BKM}(K_2\otimes \xi|K_1\otimes \eta)+\mathcal{O}(\gamma^3)
\end{equation*}

Thus, this ansatz is the starting point for both of the methods of extracting the extremal Fisher informations, in Sections~\ref{sec: pick}, \ref{sec: filter}. This insight about choosing our perturbations to ensure the relevance of the Fisher informations is a theme in this work. 

\newpage
\section{The Positivity of the Qss}\label{sec: positiveQss}

\subsection{A Positive SLD Gap implies a Positive Qss}\label{sec: pick}

Determining whether a quantum channel $\mathcal{N}$ admits a positive $Q_{ss}$ can be difficult via the single-letter formulae, since the auxiliary system $F$ in the optimisation is sometimes large even despite a fixed input and output Hilbert space (see Section~\ref{sec: antidegboundarydivergence}). In this section, we prove Theorem~\ref{thm:sld-to-qss}, which states that a positive SLD advantage of a channel output vs the environment output, is sufficient for $Q_{ss}(\mathcal{N})>0$. This criterion is convenient because, as we'll see e.g. in Sections~\ref{sec: jacobi} and \ref{sec: qubits}, it is tractable in surprisingly many cases.  A key ingredient is Löwner's theorem, which says the following:
\begin{theorem}[Löwner's Theorem (see e.g. \cite{simon2019loewner})]
    A function $f:(a,b)\to\mathbb{R},-\infty \leq a<b\leq \infty$ is operator monotone iff there is a holomorphic function $F$ on $\mathbb{C}^+:=\{z\in\mathbb{C}:\operatorname{Im}z>0\}$ s.t. $F(\mathbb{C}^+)\subseteq\mathbb{C}^+$ and $\lim_{y\to 0^+}F(x+iy)=f(x)$ for all $x\in(a,b)$.
\end{theorem}
We use Löwner's theorem to show Theorem~\ref{thm:sld-to-qss}, in a proof by contradiction.

 
\begin{theorem}\label{thm:sld-to-qss}
    Fix a quantum channel $\mathcal{N}:\mathcal{B}(\mathcal{H}_A)\to\mathcal{B}(\mathcal{H}_B)$. Suppose that, for a finite-dimensional auxiliary system $F_0$, there is a state-tangent pair $\eta\in\mathcal{D}_+(\mathcal{H}_{AF_0}),\xi\in\mathcal{B}_\mathrm{sa,tr=0}(\mathcal{H}_{AF_0})$ that gives:
    \[\Delta_\mathrm{SLD}(\eta,\xi):=I_\mathrm{SLD}(\xi_{BF_0}|\eta_{BF_0})-I_\mathrm{SLD}(\xi_{EF_0}|\eta_{EF_0})>0.\]
    Then, 
    \[Q_{ss}(\mathcal{N})>0.\]
\end{theorem}
\begin{proof}
    \textit{Step 1 (Setup).}\\
    We will assume for contradiction that, despite the pair with $\Delta_\mathrm{SLD}(\eta,\xi)>0$, we have $Q_{ss}(\mathcal{N})=0$. 
    
    Define the output entropy difference $h(\rho_{AF_0}):=S(BF_0)_\rho-S(EF_0)_\rho$, then by Lemma~\ref{lem:ent-to-qss}
    \[Q_{ss}(\mathcal{N})=0\iff h(\rho_{AF_0})\text{ is convex for every finite }F_0.\]

    Add another auxiliary system $F_1$, $\mathcal{H}_{F_1}=\mathbb{C}^n\oplus\mathbb{C}$ and define a perturbed state according to the ansatz \eqref{tensorform} for small $\gamma\in\mathbb{R}$, but we parametrise it by an operator $M\in\mathcal{B}_{++}(\mathbb{C}^n)$ and a column vector $v\in\mathbb{C}^n$:
    \begin{equation*}
        \rho_\gamma(M,v)=K_1(M)\otimes\eta+\gamma K_2(v)\otimes\xi\in\mathcal{D}_+(\mathcal{H}_{AF_0F_1}),\quad K_1(M)=\begin{pmatrix}
            M & 0\\
            0 & 1
        \end{pmatrix},K_2(v)=\begin{pmatrix}
            0 & v\\
            v^* & 0
        \end{pmatrix}.
    \end{equation*}
    $K_1(M)\otimes\eta$ is positive definite, so \[\operatorname{supp}K_2(v)\otimes\xi_{BF}\leq \operatorname{supp}K_1(M)\otimes\eta_{BF},\quad \operatorname{supp}K_2(v)\otimes\xi_{EF}\leq \operatorname{supp}K_1(M)\otimes\eta_{EF}.\]
    so we can apply \eqref{eq: entropytaylor} to expand the perturbed output entropies. Written in the $F_1$-blocks, $K_1(M)\otimes\eta$ is block-diagonal while $K_2(v)\otimes\xi$ is block off-diagonal, so there are no first order terms:
    \begin{align*}
        S(BF_0F_1)_{\rho_\gamma}&=S(K_1(M))+(\Tr K_1)S(BF_0)_\eta-\frac{\gamma^2}{2}(\log e)I_\mathrm{BKM}(K_2(v)\otimes\xi_{BF_0}|K_1(M)\otimes\eta_{BF_0})+\mathcal{O}(\gamma^3)\\
        S(EF_0F_1)_{\rho_\gamma}&=S(K_1(M))+(\Tr K_1)S(EF_0)_\eta-\frac{\gamma^2}{2}(\log e)I_\mathrm{BKM}(K_2(v)\otimes\xi_{EF_0}|K_1(M)\otimes\eta_{EF_0})+\mathcal{O}(\gamma^3)
    \end{align*}
    Therefore, the perturbed output entropy difference has the following expansion:
    \begin{equation}\label{eq: pickperturb}
        h(\rho_\gamma(M,v))=(\Tr M+1)h(\eta_{AF_0})-\frac{\gamma^2}{2}(\log e)\Delta_\mathrm{BKM}(K_1(M)\otimes\eta_{AF_0},K_2(v)\otimes\xi_{AF_0})+\mathcal{O}(\gamma^3).
    \end{equation}

    \textit{Step 2 (Constructing an Operator Monotone Function).}\\
    Denote the output system by $Y=B,E$. Consider the spectral decomposition $\eta_{YF_0}=\sum_i \lambda_{i,Y}\ket{e_{Y,i}}\bra{e_{Y,i}}$ and define the functions $f_Y$:
    \[f_Y(x):=\sum_{ij}\frac{|(\xi_{YF_0})_{ij}|^2}{\lambda_{Y,j}}\kappa_\mathrm{BKM}\left(\frac{\lambda_{Y,i}}{\lambda_{Y,j}}x\right),\quad \kappa_\mathrm{BKM}(x):=\frac{\log x}{x-1}.\]
    
    By evaluating the output BKM Fisher informations, we can express them via $f:=f_B-f_E$:
    \begin{align*}
        I_\mathrm{BKM}&(K_2(v)\otimes\xi_{YF_0}|K_1(M)\otimes\eta_{YF_0})=2v^*f_Y(M)v,\quad Y=B,E\\
        &\implies \Delta_\mathrm{BKM}(K_1(M)\otimes\eta_{AF_0},K_2(v)\otimes\xi_{AF_0})=2v^*f(M)v.
    \end{align*}
    Since $h$ is convex, $h(\rho_\gamma(M,v))$ convex in $\gamma$. By \eqref{eq: pickperturb}, it is necessary that $2v^*f(M)v\leq 0$. As $v$ is arbitrary, $f(M)\leq 0$ for all $M\in\mathcal{B}_{++}(\mathbb{C}^n)$, so $f(x)\leq 0$ for $x\in(0,\infty)$.
    
     Further, for any $M_1,M_2\in\mathcal{B}_{++}(\mathbb{C}^n),p_1,p_2\in(0,1),p_1+p_2=1$ and any $v\in\mathbb{C}^n$:
    \begin{align*}
        h(\rho_\gamma(p_1M_1+p_2M_2,v))&-p_1h(\rho_\gamma(M_1))-p_2h(\rho_\gamma(M_2))\\
        &=-2v^*[f(p_1M_1+p_2M_2)-p_1f(M_1)-p_2f(M_2)]v\leq 0.
    \end{align*}
    Since this holds for arbitrary $v$, $f$ is operator concave on $(0,\infty)$, i.e.
    \[f(p_1M_1+p_2M_2)\geq p_1f(M_1)+p_2f(M_2)\quad \forall n\in\mathbb{N}, M_1,M_2\in\mathcal{B}_{++}(\mathbb{C}^n),p_1=1-p_2\in[0,1].\]
    Because $\xi_{YF_0}$ is Hermitian, $f_Y(x^{-1})=xf_Y(x)$. So, $f(x)$ is operator concave and non-positive on $(0,\infty)$ and $f(x^{-1})=xf(x)$. The operator convex function $f_\epsilon(x):=\frac{f(x)-2\epsilon/(1+x)}{f(1)-\epsilon},\epsilon>0,$ is in $\mathcal{K}$ by \cite[Proposition 2.1(ii)]{hiai2016contraction}. Recalling \eqref{eq: kappabarycentre}, taking $\epsilon\to 0^+$ gives $-f(x)\in\left[-f(1)\frac{2}{1+x},-f(1)\frac{1+x}{2x}\right]$ for all $x$, so either $f\equiv 0$ or $f(x)<0\;\forall x$. And by \cite[Theorem 2.4]{hiai2013families}, $f$ is operator monotone on $(0,\infty)$. 
    
    \textit{Step 3 (The Analytic Continuation of $f$ and Löwner's Theorem).}\\
    Let $\operatorname{Log}$ be the principal logarithm. One choice of analytic continuation of $f$, for $z\in\mathbb{C}\setminus(-\infty,0]$, is:
    \begin{align*}F(z)=\sum_{ij}|(\xi_{BF_0})_{ij}|^2\frac{\operatorname{Log}z+\ln\lambda_{B,i}-\ln\lambda_{B,j}}{\lambda_{B,i}z-\lambda_{B,j}}-\sum_{ij}|(\xi_{EF_0})_{ij}|^2\frac{\operatorname{Log}z+\ln \lambda_{E,i}-\ln\lambda_{E,j}}{\lambda_{E,i}z-\lambda_{E,j}},\end{align*}
    where we note that the singularities at $z=\frac{\lambda_{Y,j}}{\lambda_{Y,i}},Y=B,E$, are removable, as:
    \[\lim_{z\to b/a}\frac{\operatorname{Log}z-\operatorname{Log}(b/a)}{a(z-b/a)}=\frac{1}{b}\quad \forall a,b>0.\]
    As $f:(0,\infty)\to\mathbb{R}$ is operator monotone, by the above Löwner's theorem and \cite[Theorem 4.39]{Hiai2014-xj}, $f$ also admits a holomorphic extension $G$ to $\mathbb{C}\setminus(-\infty,0]$ s.t. \[\operatorname{Im}G(z)\geq 0\quad \forall z\in\mathbb{C}\setminus(-\infty,0].\] 
    $F$ and $G$ agree on $(0,\infty)\subseteq \mathbb{C}\setminus(-\infty,0]$, so by the identity theorem, 
    \[F(x)=G(x)=f(x)\quad\forall x\in(0,\infty)\implies F(z)=G(z)\quad\forall \mathbb{C}\setminus(-\infty,0].\]
    However, for any $s\in[0,1]$:
    \begin{align*}
    \lim_{\epsilon\to 0^+}\operatorname{Im}F(-s+i\epsilon)=
    \operatorname{Im}F(-s)=\pi\sum_{ij}\frac{|(\xi_{BF_0})_{ij}|^2}{-s\lambda_{B,i}-\lambda_{B,j}}-\pi\sum_{ij}\frac{|(\xi_{EF_0})_{ij}|^2}{-s\lambda_{E,i}-\lambda_{E,j}}=-\frac{\pi\Delta_{t(s)}(\eta_{AF_0},\xi_{AF_0})}{1+s}
    \end{align*}
    Setting $s=1$ gives $RHS=-\frac{\pi}{2}\Delta_\mathrm{SLD}(\eta_{AF_0},\xi_{AF_0})<0$. As a result, for sufficiently small $\epsilon>0$, $\operatorname{Im} G(-s+i\epsilon)=\operatorname{Im} F(-s+i\epsilon)<0$, which is a contradiction to Löwner's theorem. $Q_{ss}(\mathcal{N})$ must be positive whenever such a pair $\eta,\xi$ exists.
\end{proof}
\textbf{Remarks.} Indeed, by setting any other $s\in[0,1)$, or equivalently $t(s):=\frac{s}{1+s}$, we can show that $\Delta_t(\eta_{AF_0},\xi_{AF_0})>0$ implies a positive $Q_{ss}$, i.e. $Q_{ss}(\mathcal{N})>0$. This result does not offer any estimate for the size of auxiliary system, $d_{F_0}=\dim\mathcal{H}_{F_0}$, but the following section addresses this. 

\maketitle
\subsection{A Positive SLD Gap implies a Positive Qss: A Constructive Approach}\label{sec: filter}
Let's reflect on \eqref{eq: localrelent} and \eqref{eq: localentropy}. Taking perturbations around a single state, the entropy and relative entropy are approximately governed by the BKM Riemannian metric \cite{lesniewski1999monotone,hiai2016contraction} rather than the other Fisher informations. 

Perturbing two distinct states and applying the ansatz \eqref{tensorform} to Proposition~\ref{lem: nonlocalansatzrelent} reveals a more intricate relationship between the relative entropy and the extremal Fisher informations. Section~\ref{sec: pick} exploited the fact that the BKM Fisher information is supported on all of the extremal Fisher informations ($dm_\mathrm{BKM}(s)=2/(1+s)^2\cdot ds$) to prove the connection between the SLD and the $Q_{ss}$. On the other hand, the method here considers a modification of the ansatz using a random walk to extract the extremal Fisher informations from the relative entropy in a limit.

The consequence of this will be another proof of Theorem~\ref{thm:sld-to-qss}. The $Q_{ss}$ involves an optimisation over an auxiliary system $F$, making a selection over behaviours possible. The benefit of this approach is that we can upper bound the symmetric-side channel's output dimension $d=d_F$ by carefully choosing the stopping time distribution of the random walk. Moreover, for depolarising channels near the anti-degradable boundary, the construction is sharp, because it accurately reflects the necessary dimension $d$ for  $\mathcal{Q}_d>0$ (see Section~\ref{sec: antidegboundarydivergence}). Recognising the relative entropy as a Petz $f$-divergence is the key idea, and this method will also work for the Petz-Rényi divergences for $\alpha\in(0,1)$.

\subsubsection{Extracting Fisher Informations via a Random Walk}
Recall the ansatz \eqref{tensorform}, and the resulting expression for the relative entropy \eqref{tensorrelent}. The path $(\Psi(t))_{t\in[0,1]}$ $\subseteq\mathcal{B}(\mathcal{H}_F)$ can be concentrated, in the operator norm, at some $t=t'$ by choosing the $K_i$ and $L_i$ carefully. 

We consider three parameters: $d=d_F$, the perturbation parameter $\gamma$, and an extra parameter $\lambda$ that governs the auxiliary operators that act on the system $F$. $\lambda$ is connected to another expansion that we take, and the magnitude of $(\Psi(t))_{t\in[0,1]}$ will follow a distribution at leading order in $\lambda$ that converges to a delta function in the limit $d\to \infty$. When applied to the Petz-Rényi divergences, there is an extra contribution to the magnitude, but the concentration is still around $t=t'$. This establishes a connection between their complete channel orders and those of the extremal Fisher informations \cite{hirche2026quantum}. Our objective is to prove the following result:

\begin{theorem}{(Fisher Informations are a Relative Entropy Limit)}\label{thm: fisherfromrelent}\\
    Fix $\eta\in\mathcal{D}_+(\mathcal{H}_A),\xi\in\mathcal{B}_\mathrm{sa,tr=0}(\mathcal{H_A})$ and any $t'\in[0,1]$.  For $\lambda,\gamma\in\mathbb{R}^+$ sufficiently small, we consider the following ansatz, for a choice of operators $\rho'(d,\lambda),\sigma'(d,\lambda)\in\mathcal{D}_+(\mathcal{H}_F)$ and $Z(d,\lambda)\in\mathcal{B}_+(\mathcal{H}_F)$:
    \begin{equation}\label{eq: parametrisedansatz}
        \rho(d,\lambda,\gamma)=\rho'\otimes\eta+\frac{\gamma}{d-\lambda}Z\otimes \xi,\quad\sigma(d,\lambda,\gamma)=\sigma'\otimes\eta+\frac{\gamma}{d}Z\otimes\xi.
    \end{equation}
    We can make a choice, and a sequence of normalisations $\{N^{(d)}\}_d$, so that the extremal Fisher information $I_{t'}$ can be obtained from a relative entropy difference as follows:
    \begin{align*}
        \lim_{d\to\infty} \,\lim_{\lambda\to0} \,\lim_{\gamma\to0} \, &\frac{d}{\lambda^{2d}\gamma^2N^{(d)}\log e}(D(\rho\|\sigma)-D(\rho'\|\sigma'))=I_{t'}(\xi|\eta)
    \end{align*}
    $\Box$
\end{theorem}
\begin{corollary}\label{cor: fishergapfromrelentgap}
    Assume everything in Theorem~\ref{thm: fisherfromrelent}. For any quantum channels $\mathcal{N}:\mathcal{B}(\mathcal{H}_A)\to\mathcal{B}(\mathcal{H}_B)$:
    \begin{align*}
        \lim_{d\to\infty} \,\lim_{\lambda\to0} \,\lim_{\gamma\to0} \, &\frac{d}{\lambda^{2d}\gamma^2N^{(d)}\log e}(D(1_F\otimes\mathcal{N}(\rho)\|1_F\otimes\mathcal{N}(\sigma))-D(1_F\otimes\mathcal{M}(\rho)\|1_F\otimes\mathcal{M}(\sigma)))\\&\qquad\qquad\qquad\qquad =I_{t'}(\mathcal{N}(\xi)|\mathcal{N}(\eta))-I_{t'}(\mathcal{M}(\xi)|\mathcal{M}(\eta))
    \end{align*}
    In other words, $\lim_{d\to\infty} \,\lim_{\lambda\to0} \,\lim_{\gamma\to0} \, \frac{d}{\lambda^{2d}\gamma^2N^{(d)}\log e}\Delta_D^{\mathcal{N},\mathcal{M}}(\rho,\sigma)=\Delta_{t'}^{\mathcal{N},\mathcal{M}}(\rho,\sigma)$.
\end{corollary}
\textbf{Remark.} Set $\mathcal{M}=\mathcal{N}^c$ and $t'=\frac{1}{2}$ so that $\Delta_{t'}^{\mathcal{N},\mathcal{M}}=\Delta_\mathrm{SLD}$ and $\Delta_D^{\mathcal{N},\mathcal{M}}=\Delta_D$. If $\Delta_\mathrm{SLD}(\xi|\eta)>0$, there must exist values of $d,\lambda,\gamma$ such that $\Delta_D(\rho,\sigma)>0$. Also, the construction is independent of the channel $\mathcal{N}:\mathcal{B}(\mathcal{H}_A)\to\mathcal{B}(H_B)$, provided a state-tangent pair $\eta,\xi$ on its domain. This means that we could equally take $\widetilde{\mathcal{N}}=1_{F_0}\otimes \mathcal{N}$ for an arbitrary auxiliary system $F_0$, and the pair $\eta,\xi\in\mathcal{B}(\mathcal{H}_{AF_0})$. Via Lemma~\ref{lem:rel-ent-to-qss}, this proves Theorem~\ref{thm:sld-to-qss}. 

Our starting point is the following expression for $\Psi(t)$, based on \eqref{eq: parametrisedansatz} ($
y_t\equiv\Psi(t)\otimes\xi$ in Lemma~\ref{lem: nonlocalansatzrelent}):
\begin{equation}\label{eq: operatorpath}
    \Psi_{d,\lambda}(t) = \frac{\lambda}{d(d-\lambda)}Z-\frac{1-t}{d-\lambda}Zx_t'-\frac{t}{d}x_t'Z,\quad x_t':=\frac{1}{(1-t)L_{\rho'}+tR_{\sigma'}}(\rho'-\sigma')
\end{equation}
We take the following forms for the linear operators on $\mathcal{H}_F\cong\mathbb{C}^d$:
\begin{equation}\label{eq: randomwalkansatz1}
    \rho'=\frac{1}{d-\lambda}[ I+\lambda (W-\ket{0}\bra{0})],\quad \sigma'=\frac{1}{d}[I+\lambda W], \quad Z=\ket{v}\bra{v}.
\end{equation}
Our strategy is based on an expansion of $x_t'$ w.r.t. $\lambda$, which is interpreted as a 2D random walk on a $d\times d$ grid, where the ket-component is the `$x$-axis-coordinate' and the bra-component is the `$y$-axis-component'. The $\ket{0}\bra{0}$ term sets the starting coordinates for the random walk, on a corner of the grid. In this expansion, the coefficient of $\lambda^l$ corresponds to the state on the $l^\mathrm{th}$ step of the random walk. The following choices suffice to achieve our result:
\begin{equation}\label{eq: randomwalkansatz2}
    E = \sum_{j=0}^{d-2} \ket{j}\bra{j+1},\quad W = E+E^*,\quad \ket{v}=\sum_{k=0}^{d-1} a_{k,d}\lambda^k\ket{d-k-1}.
\end{equation}
$W$ is a generator that causes the computational basis state $\ket{i}$ to ``hop'' either to $\ket{i+1}$ or $\ket{i-1}$ in superposition, but it is cut-off to keep the states within $\mathcal{H}_F$. We will eventually take the (leading order) $\lambda^d$ coefficient of $\Psi_{d,\lambda}(t)$, and since $Z$ controls the $\lambda$-order in the expansion of $\Psi_{d,\lambda}(t)$, $\ket{v}$ can be interpreted as fixing a distribution of stopping times (the step at which we halt the random walk). A good strategy ultimately involves making a suitable choice of polynomial, $a_d(t)=\sum_{k=0}^{d-1}a_{k,d}(-t)^{d-k}, \left(a_{k,d}\right)_{k=1}^d\subseteq \mathbb{R}$, that offers a good concentration around $t=t'$ in the limit $d\to\infty$. The following result allows us to understand $x_t'$ in terms of the random walk explicitly:
\begin{proposition}[$x_t'$ at $c$ steps of the random walk]
    Fix $t\in[0,1]$. For $c,j\in\{0,...,d-1\}, c\geq j$, then for $p=\frac{t(d-\lambda)}{d-\lambda t}$:
    \begin{equation}\label{conebdry}
        \bra{c-j}x_t'\ket{j} = \frac{\lambda}{d-\lambda t}\left(\delta_{(c-j)j}-\frac{d(d-\lambda)}{d-\lambda t}\cdot (-\lambda)^c {\binom{c}{j}} p^j(1-p)^{c-j}+o(\lambda^c)\right).
    \end{equation}
\end{proposition}
\begin{proof}
    We evaluate $x_t'$. For sufficiently small $\lambda$, we perform the Neumann series expansion; each term is expanded as a binomial since the left and right multiplication operators commute. Let $p=\frac{t(d-\lambda)}{d-\lambda t}$, then:
    \begin{align*}
        x_t' &= \frac{\lambda}{ d(d-\lambda)}\cdot \frac{1}{(1-t)L_{\rho'}+tR_{\sigma'}}(I+\lambda W-d\ket{0}\bra{0}) \\
        &= \frac{\lambda}{d-\lambda t}\cdot \frac{1}{I+\lambda\{(1-p)L_{W-\ket{0}\bra{0}}+pR_{W}\}}(I+\lambda W-d\ket{0}\bra{0})\\&=\frac{\lambda}{d-\lambda t}\cdot \left(I-\frac{d(d-\lambda)}{d-\lambda t}\cdot\frac{1}{I+\lambda\{(1-p)L_{W-\ket{0}\bra{0}}+pR_{W}\}}\ket{0}\bra{0}\right)\\&= \frac{\lambda}{d-\lambda t}\left(I-\frac{d(d-\lambda)}{d-\lambda t}\cdot\sum_{l=0}^\infty (-\lambda)^l\sum_{k=0}^{l} {\binom{l}{k}} p^k(1-p)^{l-k}{(W-\ket{0}\bra{0})}^{l-k}(\ket{0}\bra{0})W^k\right)\label{stepexpansion}
    \end{align*}
    In the third equality we used the fact: 
    \begin{align*}
        I+\lambda W-d\ket{0}\bra{0}&=I+\lambda W-\lambda(1-p)\ket{0}\bra{0}-(d-\lambda(1-p))\ket{0}\bra{0}\\&=(I+\lambda\{(1-p)L_{W-\ket{0}\bra{0}}+pR_{W}\})(I)-\frac{d(d-\lambda)}{d-\lambda t}\ket{0}\bra{0}.
    \end{align*}
    In each term of $(W-\ket{0}\bra{0})^{l-k}(\ket{0}\bra{0})W^k$: there are $l-k$ steps made in the ket-direction, either ``sitting'' at $\ket{0}$ for another step (accumulating a -1 factor) or strictly incrementing/decrementing the coordinate by 1; and there are $k$ steps made in the bra-direction, which only allows for strictly incrementing/decrementing the coordinate by 1. The leading order contribution to $\bra{c-k}x_t'\ket{k},c\geq k$ arises from incrementing either coordinate by 1 during each step (i.e. the most efficient route to $\ket{c-k}\bra{k}$). Thus:
    \begin{equation*}
        \bra{c-j}x_t'\ket{j} = \frac{\lambda}{n-\lambda t}\left(\delta_{(c-j)j}-\frac{d(d-\lambda)}{d-\lambda t}\cdot (-\lambda)^c {\binom{c}{j}} p^j(1-p)^{c-j}+o(\lambda^c)\right).
    \end{equation*}
\end{proof}
\textbf{Remark.} $\ket{0}\bra{0}$ only sets the starting coordinate. While it is a term in the ket-direction generator $W-\ket{0}\bra{0}$, it does not contribute to the leading order behaviour. Only the leading order behaviour is considered for our random walk, which alternates between incrementing the ket- and bra- directions.

\begin{lemma}
    For any $t\in[0,1]$ and $d\in\mathbb{N},\lambda\in\mathbb{R}^+$:
    \begin{equation}\label{eq: operatorpathlambdalimit}
        \Psi_d'(t):=\lim_{\lambda\to 0}\frac{\Psi_{d,\lambda}(t)}{\lambda^d}=-\frac{a_{0,d}}{d}\{a_d(1-t)\ket{d-1}\bra{0}+a_d(t)\ket{0}\bra{d-1}\}
    \end{equation}
\end{lemma}
\begin{proof}
    Let $c(t,d,\lambda):=\frac{d(d-\lambda)}{(d-\lambda t)^2}$ and recall $p=\frac{t(d-\lambda)}{d-\lambda t}$:
    \begin{align*}
        x_t'\ket{v}&=\sum_{k=0}^{d-1} a_{k,d}\lambda^k x_t'\ket{d-k-1}=\frac{\lambda}{d-\lambda t}\ket{v}+\sum_{k=0}^{d-1} a_{k,d}\lambda^k \ket{0}\bra{0}\left(x_t'-\frac{\lambda}{d-\lambda t}I\right)\ket{d-k-1}+o(\lambda^d)\\
        &=\frac{\lambda}{d-\lambda t}\ket{v}-\frac{\lambda^d}{d-\lambda t}\cdot \frac{d(d-\lambda)}{d-\lambda t}\cdot \sum_{k=0}^{d-1}a_{k,d}(-p)^{d-k-1}\cdot\ket{0}+o(\lambda^d)\\
        &=\frac{\lambda}{d-\lambda t}\ket{v}+\frac{c(t,d,\lambda)}{p}\cdot \lambda^d\cdot a_d(p)\cdot \ket{0}+o(\lambda^d).
    \end{align*}
    Similarly,
    \begin{equation*}
        \bra{v}x_t'=\frac{\lambda}{d-\lambda t}\ket{v}+\frac{c(t,d,\lambda)}{1-p}\cdot\lambda^d\cdot a_d(1-p)\bra{0}+o(\lambda^d).
    \end{equation*}
    Therefore, using \eqref{eq: operatorpath} and noting $\frac{1-t}{d-\lambda}+\frac{t}{d}=\frac{d-\lambda t}{d(d-\lambda)}$:
    \begin{align*}
        \Psi_{d,\lambda}(t)&=\frac{\lambda}{d(d-\lambda)}Z-\frac{1-t}{d-\lambda}Zx_t'-\frac{t}{d}x_t'Z\\
        &=-\lambda^d\cdot c(t,d,\lambda)\cdot a_{0,d}\cdot \left\{\frac{1}{d-\lambda}\cdot\frac{1-t}{1-p}a_d(1-t)\ket{d-1}\bra{0}+\frac{1}{d}\cdot\frac{t}{p}a_d(t)\ket{0}\bra{d-1}\right\}+o(\lambda^d)
    \end{align*}
    Since $\lim_{\lambda\to 0}c(t,d,\lambda)=1$ and $\lim_{\lambda\to0} p = t$:
    \begin{equation*}
        \lim_{\lambda\to 0}\frac{\Psi_{d,\lambda}(t)}{\lambda^d}=-\frac{a_{0,d}}{d}\{a_d(1-t)\ket{d-1}\bra{0}+a_d(t)\ket{0}\bra{d-1}\}
    \end{equation*}
\end{proof}
\begin{proof}[Proof of Theorem~\ref{thm: fisherfromrelent}]
By \eqref{tensorrelent} and \eqref{eq: operatorpathlambdalimit}
\begin{align}
    \lim_{\lambda\to0}\lim_{\gamma\to0} \frac{D(\rho_\gamma\|\sigma_\gamma)-D(\rho'\|\sigma')}{\lambda^{2d}\gamma^2\log e}&=\int_0^1 \left\langle \Psi_d'(t)\otimes\xi, dI\otimes\frac{1}{(1-t)L_\eta+t R_\eta}(\Psi_d'(t)\otimes\xi)\right\rangle_\mathrm{HS}\: \cdot tdt\nonumber\\
    &= \frac{a_{0,d}^2}{d}\int_0^1 \{a_d(1-t)^2+a_d(t)^2\}\left\langle \xi, \frac{1}{(1-t)L_\eta+t R_\eta}(\xi)\right\rangle_\mathrm{HS}\: \cdot tdt\label{eq: lambdagammalimit1}\\ &= \frac{a_{0,d}^2}{d}\int_0^1 a_d(t)^2 I_t(\xi|\eta)\: dt\label{eq: lambdagammalimit2}
\end{align}
Pick $a_d(t)=\sum_{k=0}^{d-1}a_{k,d}(-t)^{d-k},|a_{0,d}|=1$, and define $N^{(d)}=\int_0^1 a_d(t)^2\: dt$. Consider any sequence of distributions $\left\{\frac{a_d(t)^2}{N^{(d)}}\right\}_d$ such that for the sequence of random variables $T_d\sim \frac{a_d(t)^2}{N^{(d)}}$:
\begin{equation*}
    \mathbb{E}[T_d]\to t',\quad \operatorname{Var}[T_d]\to 0, \quad\text{as }d\to\infty.
\end{equation*}

Since $I_t(\xi|\eta)\leq I_0(\xi|\eta)<\infty$, i.e. it is bounded and continuous w.r.t. $t$ as $\eta$ is positive definite, we can conclude that:
\begin{equation*}
    \lim_{d\to\infty}\int_0^1 \frac{a_d(t)^2}{N^{(d)}}\cdot I_t(\xi|\eta)\: dt = I_{t'}(\xi|\eta)
\end{equation*}
\end{proof}

For example, let $a=\lfloor t'd\rfloor,b=\lceil(1-t')d\rceil$ and $a_d(t)=t^b(1-t)^a$. Note that $a_d(0)=a_{d,d}=0$. Then, for the beta function $B(x,y):=\frac{\Gamma(x)\Gamma(y)}{\Gamma(x+y)}$, the distribution is the beta pdf:
\begin{equation*}
    p_d(t)=\frac{a_d(1-t)^2}{\int_0^1 a_d(1-t)^2\:dt}=\frac{t^{2a}(1-t)^{2b}}{B(2a+1,2b+1)}.
\end{equation*}
For the sequence of random variables $T_d\sim p_d$:
\[\mathbb{E}[T_d]=\frac{2a+1}{2d+1}\to t',\quad \operatorname{Var}[T_d]=\frac{(2a+1)(2b+1)}{(2d+1)^2(2d+3)}\to 0,\quad\text{as }d\to\infty.\]
This confirms that a sequence of distributions with the desired properties exists. 

\textbf{Remarks.} 
\begin{enumerate}
    \item This beta distribution example is convenient to obtain an analogous result for Petz-Rényi divergences, $\alpha\in(0,1)$. We work with \eqref{eq: lambdagammalimit1}, but for the Petz-Rényi divergences, the measure is $d\nu_\alpha(t)=\frac{\sin\pi\alpha}{\pi\alpha(1-\alpha)}\cdot t^\alpha(1-t)^{1-\alpha}dt$ instead of $tdt$.
    We obtain a mixture of beta pdfs:
    \begin{align}
    p_{d,\alpha}(t)
    &=\frac{t^{2a+\alpha}(1-t)^{2b+1-\alpha}+t^{2b+\alpha}(1-t)^{2a+1-\alpha}}{B(2a+1+\alpha,2b+2-\alpha)+B(2b+1+\alpha,2a+2-\alpha)}.\end{align}
    Then, dealing with the terms separately, we find that $d\to\infty$ still gives $I_{t'}$:
    \[\lim_{d\to\infty}\int_0^1 I_t(\xi|\eta)\:p_{d,\alpha}(t)dt=\int_0^1 \frac{t'^\alpha(1-t')^{1-\alpha}I_{t'}(\xi|\eta)+t'^{1-\alpha}(1-t')^\alpha I_{1-t'}(\xi|\eta)}{t'^\alpha(1-t')^{1-\alpha}+t'^{1-\alpha}(1-t')^\alpha}\:dt=I_{t'}(\xi|\eta)\]
    That is, setting $N^{(d)}=B(2a+1+\alpha,2b+2-\alpha)+B(2b+1+\alpha,2a+2-\alpha)$:
    \begin{equation*}
        \lim_{d\to\infty}\lim_{\lambda\to 0}\lim_{\gamma\to 0} \frac{d}{\lambda^{2d}\gamma^2N^{(d)}}[D_\alpha(\rho_\gamma\|\sigma_\gamma)-D(\rho'\|\sigma')]=I_{t'}(\xi|\eta)
    \end{equation*}
    \item Consider the previous remark and the converse for Petz $f$-divergences. For quantum channels $\mathcal{N},\mathcal{M}$ on the same input Hilbert space, the following partial orders are thus all equivalent:
    \begin{equation*}
        \mathcal{N}\succeq_{cp,D}\mathcal{M}\iff \mathcal{N}\succeq_{cp,D_\alpha}\mathcal{M}\iff\mathcal{N}\succeq_{cp,\mathrm{SLD}}\mathcal{M},\quad \alpha\in(0,1).
    \end{equation*}
    This extends the result from \cite{hirche2026quantum}. In this work, i.e. in Section~\ref{sec: qubits}, we concentrate on the reduction to the SLD. However, the reductions to the Petz-Rényi's, e.g. at $\alpha=1/2$, may offer simple sufficient conditions.
\end{enumerate}
\newpage
\subsubsection{Jacobi Polynomials and The Construction near the Anti-Degradable Boundary}\label{sec: jacobi}
For a variable quantum channel $\mathcal{M}$, let's concentrate on the relative entropy advantage $\Delta_D^\mathcal{M}$ and the SLD Fisher information advantage $\Delta_\mathrm{SLD}^\mathcal{M}$, which are the focus of Theorem~\ref{thm:sld-to-qss}. Corollary~\ref{cor: fishergapfromrelentgap} tells us that we can add an auxiliary system $F$ to an input state-tangent pair $(\eta,\xi)$ with a positive SLD advantage to construct a pair of input states $(\rho,\sigma)$ with a positive relative entropy advantage. While the corollary does not specify the values $d=d_F,\gamma$ and $\lambda$, part of our goal is to better understand the size $d$ of $F$, which determines the difficulty of the optimisation problem \eqref{eq: singleletter1}. 

The construction \eqref{eq: parametrisedansatz} is largely independent of the quantum channel, although the value of the parameters for the positive relative entropy advantage can depend on the channel. Any anti-degradable quantum channel $\mathcal{N}$ has $Q_{ss}(\mathcal{N})=0$, so we may predict that a large $d$ can be necessary in proximity to the anti-degradable channel boundary. There are exceptions to this, like the amplitude damping and dephasing channels. We study the behaviour of $d$ for our construction, for families of non-anti-degradable quantum channels $\{\mathcal{N}_\epsilon\}_\epsilon$, continuously parametrised by $\epsilon> 0$, where $\mathcal{N}=\lim_{\epsilon\to 0}\mathcal{N}_\epsilon$ is an anti-degradable, full Kraus rank quantum channel. Note that we have only tried one choice of $a_d(t)$ so far, which gave rise to the beta distribution, but this problem requires us to make a better choice. 

Since $\mathcal{N}$ is anti-degradable, $\Delta_t^\mathcal{N}(\eta,\xi)\leq0$ for any $t\in[0,1]$, by the data-processing inequality. We will make an assumption that $\Delta_\mathrm{SLD}^\mathcal{N}(\eta,\xi)=0$. It may be necessary to add an ancilla register $F_0$ to find a suitable pair $(\eta_{AF_0},\xi_{AF_0})$ for our purposes, i.e. we in practice take $\widetilde{\mathcal{N}}=1_{F_0}\otimes\mathcal{N}$, and usually $\dim F_0=\dim A$. The following result is our starting point. 

\begin{proposition}\label{prop: corebehaviourofd}
    Suppose we have a family of non-anti-degradable quantum channels $\{\mathcal{N}_\epsilon\}_{\epsilon\in(0,\epsilon')}$, $\epsilon'>0$, $\mathcal{B}(\mathcal{H}_A)\to\mathcal{B}(\mathcal{H}_B)$,  such that the channel $\mathcal{N}=\lim_{\epsilon\to 0}\mathcal{N_\epsilon}$ is anti-degradable and full Kraus rank. Let $\eta_{AF_0}\in\mathcal{D}_+(\mathcal{H}_{AF_0}),\xi_{AF_0}\in\mathcal{B}_\mathrm{sa,tr=0}(\mathcal{H}_{AF_0})$ be such that:
    \begin{equation*}
        \Delta_\mathrm{SLD}^{\mathcal{N}}(\eta,\xi)=0.
    \end{equation*}
    There exists a positive number $C$ depending only on $(\eta,\xi)$ and $\mathcal{N}$ such that:
    \begin{equation*}
        \Delta_{t}^{\mathcal{N}_\epsilon}(\eta,\xi)\geq \Delta_\mathrm{SLD}^{\mathcal{N}_\epsilon}(\eta,\xi)-C\left(t-\frac{1}{2}\right)^2\quad \text{for sufficiently small }\epsilon.
    \end{equation*}
\end{proposition}
\begin{proof}
    Consider the minimal Kraus representation of the quantum channel, and the formula for the minimal complementary channel: 
    \[\mathcal{N}(\sigma)=\sum_i K_i\sigma K_i^*, \quad [\mathcal{N}^c(\sigma)]_{ij}=[\Tr K_i\sigma K_j^*]_{ij},\quad \sigma\in\mathcal{D}(\mathcal{H}_A).\]
    Observe that $\eta_{AF_0}\geq \mu I_{AF_0},\mu=\lambda_{\min}(\eta)>0$, and since the Kraus operators form a basis for $\mathcal{B}(\mathcal{H}_A,\mathcal{H}_B)$ (so they are linearly independent), there are constants $\mu_B,\mu_E>0$ such that:
    \[1_{F_0}\otimes\mathcal{N}(I_{AF_0})\geq\mu_B I_{BF_0},\quad 1_{F_0}\otimes\mathcal{N}^c(I_{AF_0})\geq\mu_E I_{EF_0}.\]
    For sufficiently small $\epsilon$:
    \[1_{F_0}\otimes \mathcal{N}_\epsilon(I_{AF_0})\geq\frac{\mu_B}{2} I_{BF_0},\quad 1_{F_0}\otimes\mathcal{N}_\epsilon^c(I_{AF_0})\geq\frac{\mu_E}{2} I_{EF_0}.\]
    Therefore, both $1_{F_0}\otimes \mathcal{N}_\epsilon(\eta_{AF_0})$ and $1_{F_0}\otimes\mathcal{N}_\epsilon^c(\eta_{AF_0})$ are positive definite, which means that the extremal Fisher informations behave analytically w.r.t. $t$. 
    
    Let $\rho\in\mathcal{D}_+(\mathcal{H}),\rho\geq \mu' I,\mu'>0,$ be a state with spectral decomposition $\rho=\sum_i \lambda_i \ket{i}\bra i$, and take a tangent $X\in\mathcal{B}_\mathrm{sa,tr=0}(\mathcal{H})$. Since $\lambda_i\geq \mu'\;\forall i$ and $|\lambda_i-\lambda_j|\leq 1\;\forall i,j$, we have:
    \begin{align*}
        \left.\frac{\partial}{\partial t}\right|_{t=1/2}I_t(\rho,X)&=0\quad\because I_t\equiv I_{1-t}.\\
        \forall t:\frac{\partial^2}{\partial t^2}I_t(\rho,X)&=\frac{\partial^2}{\partial t^2}\sum_{ij}\frac{|X_{ij}|^2}{(1-t)\lambda_i+t\lambda_j}=\sum_{ij}\frac{2(\lambda_i-\lambda_j)^2|X_{ij}|_2^2}{((1-t)\lambda_i+t\lambda_j)^3}\in\left[0,\frac{2\|X\|_2^2}{\mu'^3}\right]
    \end{align*}
    By the Taylor expansion, up to second order:
    \[I_t(X|\rho)-I_\mathrm{SLD}(X|\rho)\in\left[0,\frac{\|X\|_2^2}{\mu'^3}\left(t-\frac{1}{2}\right)^2\right]\]

    We can apply this to $(\rho,X)=(1_{F_0}\otimes\mathcal{N}_\epsilon(\eta),1_{F_0}\otimes\mathcal{N}_\epsilon(\xi)),(1_{F_0}\otimes\mathcal{N}_\epsilon^c(\eta),1_{F_0}\otimes\mathcal{N}_\epsilon^c(\xi))$. First, define $\mu_B':=\frac{\mu_B\mu}{2},\mu_E':=\frac{\mu_E\mu}{2}$, and note that since the trace norm satisfies a data-processing inequality:
    \[\|1_{F_0}\otimes\mathcal{N}^c(\xi_{AF_0})\|_2\leq \|1_{F_0}\otimes\mathcal{N}^c(\xi_{AF_0})\|_1\leq \|\xi_{AF_0}\|_1.\]
    We conclude that for sufficiently small $\epsilon$:
    \begin{equation*}
        \Delta_t^{\mathcal{N}_\epsilon}(\eta,\xi)\geq \Delta_\mathrm{SLD}^{\mathcal{N}_\epsilon}(\eta,\xi)-\frac{\|\xi\|_1^2}{\mu_E'^3}\left(t-\frac{1}{2}\right)^2.
    \end{equation*}
\end{proof}

Having a lower bound for $\Delta_t^{\mathcal{N}_\epsilon}$ in terms of $t$ is useful. Recalling \eqref{eq: lambdagammalimit2}, the relevant quantity for a relative entropy advantage is a weighted integral of $\Delta_t^{\mathcal{N}_\epsilon}$ w.r.t. a polynomial $a_d(t)^2$. By evaluating this integral, for a carefully chosen polynomial, we can obtain the behaviour of $d$ required to ensure a positive relative entropy advantage, provided only the SLD advantage. Theorem~\ref{thm: boundarydfromSLD} addresses this. 

But first, we briefly introduce the \emph{Jacobi polynomials}. The Jacobi polynomials are monic polynomials $P_n^{(\alpha,\beta)}(y),\alpha,\beta>-1,$ defined on the interval $[-1,1]$. $n$ is the degree of the polynomial, and the fixed $\alpha,\beta$ give the following orthogonality condition that uniquely characterises these polynomials:
\begin{equation}
    \int_{-1}^1 (1-x)^\alpha(1+x)^\beta\: P_m^{(\alpha,\beta)}(x)P_n^{(\alpha,\beta)}(x)\:dx\propto \delta_{nm}.
\end{equation}
Consider the orthogonality of the degree $\leq n-1$ polynomial $P_n^{(\alpha,\beta)}(y)-(-1)^nP_n^{(\beta,\alpha)}(-y)$ with $P_m^{(\alpha,\beta)}$, $P_m^{(\beta,\alpha)}$, $m<n$. $\{P_m^{(\alpha,\beta)}\}_{m=0}^{n-1}$ and $\{P_m^{(\beta,\alpha)}\}_{m=0}^{n-1}$ each span the degree $\leq n-1$ polynomials, so $P_n^{(\alpha,\beta)}(y)\equiv(-1)^nP_n^{(\beta,\alpha)}(-y)$. If $\alpha=\beta$, $P_n^{(\alpha,\alpha)}(y)$ is even (odd) if $n$ is even (odd). 

\begin{proposition}[Minimal Second Moment]\label{prop: jacobipoly}
    For a monic degree $\leq d$ polynomial $a_d(t),a_d(0)=0$, we define the following probability distribution:
    \begin{equation*}
        p_d(t) = \frac{ a_d(t)^2}{\int_0^1 a_d(t)^2\:dt}.
    \end{equation*}
    Assume that $a_d(t)^2=a_d(1-t)^2$. For random variables $T_d\sim p_d$, we can WLOG take $d$ to be even, and the mean-squared error $\mathbb{E}\left[\left(T_d-\frac{1}{2}\right)^2\right]$ is minimised by the following choice of monic polynomial, where $y=2t-1\in[-1,1]$:
    \begin{equation}\label{eq: Jacobichoice}
        2^d\cdot a_d(t)=\frac{(y^2-1)P_d^{(2,2)}(y)}{y^2-r_1^2}
    \end{equation}
    Where $r_1$ is the smallest positive root of the Jacobi polynomial $P_d^{(2,2)}$. Then, we can fix a constant $C'>0$ such that, 
    \begin{align}\label{eq: Jacobivariancebound}
        \mathbb{E}[T_d]=\frac{1}{2},\quad \operatorname{Var}[T_d]=\mathbb{E}\left[\left(T_d-\frac{1}{2}\right)^2\right]=\frac{\pi^2}{4(2d+5)^2}+\mathcal{O}(d^{-3})<\frac{C'}{d^2}.
    \end{align}
\end{proposition}
\begin{proof} $ $\\
    \emph{Step 1 (Endpoint Roots and Symmetry).}\\
    We draw ideas from the variational method (i.e. the Rayleigh-Ritz quotient) in this proof. And WLOG, we will work directly with $p(y)=2^da_d(t)$, which is monic in $y$. As $p(y)^2=p(-y)^2$, $p$ has definite parity. Bearing this in mind, consider an odd polynomial for our distribution, for $y\in[-1,1]$:
    \begin{equation*}
        p(y) = yb(y),\quad\text{for some even polynomial }b.
    \end{equation*}
    Define $Y_d=2T_d-1\sim \frac{p(y)^2}{\int_{-1}^1p(y)^2\:dy}$. The mean-squared error based on such a polynomial is:
    \begin{equation*}
        4\mathbb{E}_{p^2}\left[\left(T_d-\frac{1}{2}\right)^2\right]=\mathbb{E}_{p^2}[Y^2]\equiv\frac{\int_{-1}^1y^2 p(y)^2\: dy}{\int_{-1}^1 p(y)^2\:dy}=\frac{\int_{-1}^1y^4 b(y)^2\: dy}{\int_{-1}^1 y^2b(y)^2\:dy}\equiv\frac{\mathbb{E}_b[Y^4]}{\mathbb{E}_b[Y^2]}\geq \mathbb{E}_b[Y^2]
    \end{equation*}
    The last inequality is the fact any variance is non-negative. Therefore, an odd polynomial $p$ cannot give a smaller second moment than even polynomial, and we henceforth restrict to considering even polynomials (i.e. $p(-y)=p(y)$).\\

    Take $p(y)=2^d a_d(t)$ to be an even polynomial. Since $a^{(d)}(0)=0$, 
    \[p(1)=p(-1)=2^d a^{(d)}(0)=0\]
    This means that we can write $p(y)=(y^2-1)c(y)$ for some even polynomial $c(y)$. This observation is how the Jacobi polynomials for $(\alpha,\beta)=(2,2)$ enter. We henceforth take $d$ to be even, and $a_d$ is exactly degree $d$. \\ 
    
    \emph{Step 2 (Optimality of Jacobi Polynomials)}\\
    Define the weighted inner product $\langle p,q\rangle_{(1-y^2)^2}:=\int_{-1}^1(1-y^2)^2p(y)q(y)\:dy$. The mean-squared error is now given by:
    \begin{equation*}
        \mathbb{E}_{p^2}[Y^2]\equiv\frac{\int_{-1}^1y^2 p(y)^2\: dy}{\int_{-1}^1 p(y)^2\:dy}=\frac{\langle c(y),y^2 c(y)\rangle_{(1-y^2)^2}}{\langle c(y),c(y)\rangle_{(1-y^2)^2}}=\frac{\langle c(y),\mathcal{E}_{d-2}(y^2 c(y))\rangle_{(1-y^2)^2}}{\langle c(y),c(y)\rangle_{(1-y^2)^2}}
    \end{equation*}
    $\mathcal{E}_{d-2}$ is the orthogonal projection, in the weighted inner product, onto the space of degree $\leq d-2$ polynomials, $\mathbb{P}_{d-2}$. Recall that the orthogonal polynomials of this inner product are the Jacobi polynomials, $P_m^{(2,2)}$, by definition.   Consider the above operator on the even subspace $\mathbb{P}_{n-2}^\mathrm{even}$:
    \begin{align*}
        \mathcal{F}:\mathbb{P}_{d-2}^\mathrm{even} \quad&\to\quad \mathbb{P}_{d-2}^\mathrm{even}\\
        p(y)\quad&\mapsto\quad \mathcal{E}_{d-2}(y^2p(y))
    \end{align*}
    The operator $\mathcal{F}$ is self-adjoint in the inner product, and  $\mathbb{P}_{d-2}^\mathrm{even}$ is $\frac{d}{2}$-dimensional. The eigenfunctions are $c_{2m}(y)=\frac{P_d^{(2,2)}(y)}{y^2-r_m^2},m\in \left\{1,...,\frac{d}{2}\right\}$, where $r_m$ is the $m^\mathrm{th}$ smallest positive root of $P_d^{(2,2)}$:
    \begin{equation*}
        \mathcal{F}(c_{2m}(y))=\mathcal{E}_{d-2}\left(\frac{y^2P_d^{(2,2)}(y)}{y^2-r_m^2}\right)=\mathcal{E}_{d-2}(P_d^{(2,2)}(y))+r_m^2\mathcal{E}_{d-2}(c_{2m}(y))=r_m^2c_{2m}(y).
    \end{equation*}
    Therefore, the minimum eigenfunction is $c_1(y)$. $\mathbb{E}_{p^2}\left[\left(T_d-\frac{1}{2}\right)^2\right]=\frac{1}{4}\mathbb{E}_{p^2}[Y^2]$ is minimised by:
    \[p(y)=(y^2-1)c_2(y)=\frac{(y^2-1)P_d^{(2,2)}(y)}{y^2-r_1^2},\]
    and thus $\mathbb{E}_{p^2}[T_d]=\frac{1}{2},\mathbb{E}_{p^2}\left[\left(T_d-\frac{1}{2}\right)^2\right]=\frac{1}{4}r_1^2$. \\\cite[Corollary 2]{frenzen1985uniform} gives an expansion for $\theta_1$ s.t. $r_1=\cos(\theta_1)$, which translates to $r_1=\frac{\pi}{2\left(d+\frac{5}{2}\right)}+\mathcal{O}(d^{-3})$. Since $r_1$ is finite, this means that we can pick a constant $C'>0$ s.t. $\frac{r_1^2}{4}<\frac{C'}{d^2}$.
\end{proof}

By making the choice \eqref{eq: Jacobichoice}, we have the necessary results to bound $d$ for our construction.
\begin{theorem}\label{thm: boundarydfromSLD}
    Suppose we have a family of non-anti-degradable quantum channels $\{\mathcal{N}_\epsilon\}_{\epsilon\in(0,\epsilon')}$, $\epsilon'>0$, $\mathcal{B}(\mathcal{H}_A)\to\mathcal{B}(\mathcal{H}_B)$,  such that the channel $\mathcal{N}=\lim_{\epsilon\to 0}\mathcal{N_\epsilon}$ is anti-degradable and full Kraus rank. For some $\epsilon''\in (0,\epsilon')$, let $\eta_{AF_0}\in\mathcal{D}_+(\mathcal{H}_{AF_0}),\xi_{AF_0}\in\mathcal{B}_\mathrm{sa,tr=0}(\mathcal{H}_{AF_0})$ be such that:
    \begin{equation*}
        \Delta_\mathrm{SLD}^{\mathcal{N}}(\eta,\xi)=0,\quad \Delta_\mathrm{SLD}^{\mathcal{N}_\epsilon}(\eta,\xi)>0,\quad \epsilon\in(0,\epsilon').
    \end{equation*}
    Take a variable auxiliary system $F$ with $d:=\dim F$ even. For $\lambda,\gamma\in\mathbb{R}^+$ sufficiently small, we consider the following ansatz, for the choice of random-walk-based operators $\rho'(d,\lambda),\sigma'(d,\lambda)\in\mathcal{D}_+(\mathcal{H}_F)$ and $Z(d,\lambda)\in\mathcal{B}_+(\mathcal{H}_F)$ stated in \eqref{eq: randomwalkansatz1}, \eqref{eq: randomwalkansatz2}:
    \begin{equation*}
        \rho(d,\lambda,\gamma)=\rho'\otimes\eta+\frac{\gamma}{d-\lambda}Z\otimes \xi,\quad\sigma(d,\lambda,\gamma)=\sigma'\otimes\eta+\frac{\gamma}{d}Z\otimes\xi,
    \end{equation*}
    with the polynomial $a_d(t)$ taken to be \eqref{eq: Jacobichoice}, to give a mean squared error of order $\mathcal{O}(d^{-2})$. Then there exists a value $C''>0$ depending only on the pair $(\eta,\xi)$, the quantum channel $\mathcal{N}$, and $\epsilon''$, such that:
    \begin{equation*}
        d=2\left\lceil\frac{C''}{2\sqrt{\Delta_\mathrm{SLD}^{\mathcal{N}_\epsilon}(\eta,\xi)}}\right\rceil\implies\Delta_D^{\mathcal{N}_\epsilon}(\rho,\sigma)>0,
    \end{equation*}
    for some sufficiently small $\lambda,\gamma$.
\end{theorem}
\begin{proof}
    For sufficiently small $\epsilon$, Proposition~\ref{prop: corebehaviourofd} tells us that the following bound holds for all $t\in[0,1]$, for some value $C>0$ depending only on $(\eta,\xi)$ and the quantum channel $\mathcal{N}$:
    \begin{equation}\label{eq: fisherinfoSLDboundary}
        \Delta_{t}^{\mathcal{N}_\epsilon}(\eta,\xi)\geq \Delta_\mathrm{SLD}^{\mathcal{N}_\epsilon}(\eta,\xi)-C\left(t-\frac{1}{2}\right)^2.
    \end{equation}
    For the random walk-based ansatz, we conclude from the proof of Theorem~\ref{thm: fisherfromrelent}, that by \eqref{tensorrelent} and \eqref{eq: operatorpathlambdalimit}:
\begin{equation*}
    \lim_{\lambda\to0}\lim_{\gamma\to0} \frac{\Delta_D^{\mathcal{N}_\epsilon}(\rho_\gamma,\sigma_\gamma)}{\lambda^{2d}\gamma^2\log e}= \frac{a_{0,d}^2}{d}\int_0^1  \Delta_t^{\mathcal{N}_\epsilon}(\eta,\xi)\cdot a_d(t)^2\: dt.
\end{equation*}
Recall that $a_d(t)=\sum_{k=0}^{d-1}a_{k,d}(-t)^{d-k}, \left(a_{k,d}\right)_{k=1}^d\subseteq \mathbb{R}$ is an arbitrary degree $\leq d$ real polynomial with $a_d(0)=0$. Also, we again define the normalisation $N^{(d)}=\int_0^1 a_d(t)^2\:dt$.

The choice \eqref{eq: Jacobichoice} (recall $y:=2t-1$), 
\[a_d(t)=2^{-d}\cdot\frac{(y^2-1)P_d^{(2,2)}(y)}{y^2-r_1^2},\]
is monic in $t$ and indeed $a_d(0)=0$. By Proposition~\ref{prop: jacobipoly}, this choice of $p_d(t)=\frac{a_d(t)^2}{N^{(d)}}$ gives a mean-squared error of order $\mathcal{O}(d^{-2})$ and by \eqref{eq: fisherinfoSLDboundary}, for $T_d\sim p_d$:
\begin{align*}
    \frac{1}{N^{(d)}}\int_0^1 \Delta_t^{\mathcal{N}_\epsilon}(\eta,\xi)\cdot a_d(t)^2\:dt&=\mathbb{E}_{p_d}[\Delta_{T_d}^{ \mathcal{N}_\epsilon}(\eta,\xi)]\\&\geq \Delta_\mathrm{SLD}^{\mathcal{N}_\epsilon}(\eta,\xi)-C\mathbb{E}_{p_d}\left[\left(T_d-\frac{1}{2}\right)^2\right]\\&> \Delta_\mathrm{SLD}^{\mathcal{N}_\epsilon}(\eta,\xi)-\frac{CC'}{d^2}\geq 0,
\end{align*}
For some positive constant $C'$. Setting $C''=\sqrt{CC'}>0$ gives the result after rearranging.
\end{proof}

It is not necessary that a quantum channel near the anti-degradable boundary has positive $Q_{ss}$. But we offer two families of full Kraus rank quantum channels which do have positive $Q_{ss}$ outside the anti-degradable region. They both yield $d=\mathcal{O}(\epsilon^{-1/2})$ behaviour near the anti-degradable boundary. 

\textbf{Example 1 (Generalised Amplitude Damping Channels).}\\
For the first family, we consider the generalised amplitude damping channels (GADCs) $\mathcal{A}_{\mu,\nu}$, which are a family of qubit-to-qubit channels parametrised by $\mu,\nu\in[0,1]$ with Kraus operators:
\begin{align*}
    K_1 = \sqrt{1-\nu}\begin{pmatrix} 1 & 0\\
    0 & \sqrt{1-\mu}
    \end{pmatrix},\;K_2 = \begin{pmatrix}
        0 & \sqrt{\mu(1-
    \nu)}\\ 0 & 0
    \end{pmatrix},\;K_3 = \sqrt{\nu}\begin{pmatrix}
        \sqrt{1-\mu} & 0\\
        0 & 1
    \end{pmatrix},\;K_4 = \begin{pmatrix}
        0 & 0\\
        \sqrt{\mu\nu} & 0
    \end{pmatrix}.
\end{align*}
\cite{khatri2020information} serves as a useful reference. If $\nu=0$, this reduces to the ordinary amplitude damping channel with up to two independent Kraus operators; if $\nu=1$, it reduces to an amplification process, again with up to two independent Kraus operators. We are interested in fixing a value $\nu\in(0,1)$ and taking $\mu>0$, which ensures that $\mathcal{A}_{\mu,\nu}$ is full Kraus rank. A GADC is anti-degradable iff $\mu\geq\frac{1}{2}$. 

Call the input system $A=\mathbb{C}^2$, and define an auxiliary qubit system $F_0=\mathbb{C}^2$. Also, let $\widetilde{\mathcal{N}}_{\mu,\nu}:=1_{F_0}\otimes \mathcal{A}_{\mu,\nu}, \widetilde{\mathcal{N}}:=1_{F_0}\otimes \mathcal{A}_{1/2,\nu}$ and $\widetilde{\mathcal{N}}_{\mu,\nu}':=1_{F_0}\otimes \mathcal{A}_{\mu,\nu}^c$.  We fix the following state-tangent pair:
\begin{equation*}
    \eta_{AF_0}=\frac{I_{AF_0}}{4},\quad\xi_{AF_0}=\ket{00}\bra{11}+\ket{11}\bra{00}.
\end{equation*}
This gives the following SLD Fisher informations for the channel and environment outputs:
\begin{equation*}
    I_\mathrm{SLD}(\widetilde{\mathcal{N}}_{\mu,\nu}(\xi)|\widetilde{\mathcal{N}}_{\mu,\nu}(\eta))=8(1-\mu),\quad I_\mathrm{SLD}(\widetilde{\mathcal{N}}_{\mu,\nu}'(\xi)|\widetilde{\mathcal{N}}_{\mu,\nu}'(\eta))=8\mu.
\end{equation*}
This means that all GADCs with $\mu<\frac{1}{2}$ have positive $Q_{ss}$ since $\Delta_\mathrm{SLD}^{\mathcal{N}_{\mu,\nu}}(\eta,\xi)>0$. Further, 
\[\Delta_\mathrm{SLD}^{\mathcal{N}_{1/2,\nu}}(\eta,\xi)=0,\quad\Delta_\mathrm{SLD}^{\mathcal{N}_{1/2-\epsilon,\nu}}(\eta,\xi)=16\epsilon>0.\]
Theorem~\ref{thm: boundarydfromSLD} tells us that there exists a constant $C''>0$ such that:
\begin{equation*}
        d=2\left\lceil\frac{C''}{8\sqrt{\epsilon}}\right\rceil=\mathcal{O}(\epsilon^{-1/2})\implies\Delta_D^{\widetilde{\mathcal{N}}_{1/2-\epsilon,\nu}}(\rho,\sigma)>0.
    \end{equation*}
\textbf{Example 2 (Depolarising Channels).}\\
Our second family of channels are the depolarising channels, for $\mathcal{H}_A=\mathcal{H}_B=\mathbb{C}^m,m\geq 2$. They are defined by:
\begin{align*}
    \mathcal{D}_p:\mathcal{B}(\mathcal{H}_A)&\to\mathcal{B}(\mathcal{H}_B)\\\rho&\mapsto(1-q)\rho+q(\Tr\rho)\frac{I_m}{m}.
\end{align*}
The depolarising channel on the anti-degradable boundary corresponds to the value $q_m:=\frac{m}{2(m+1)}$. Take an auxiliary system $F_0=\mathbb{C}^m$. The following state-tangent pair turns out satisfy desirable properties for $\widetilde{\mathcal{N}}:=1_{F_0}\otimes\mathcal{D}_{q_m},\widetilde{\mathcal{N}}':=1_{F_0}\otimes\mathcal{D}_{q_m}^c$, where we take $\ket{\Phi}:=\sum_{i=0}^{m-1}\ket{ii},\ket{\Phi'}:=\sum_{i=1}^{m-1}\ket{ii}$:
\begin{align*}
    \eta_{AF_0}&=\frac{1}{4m^2}(2I_{AF}+(m-2)I_A\otimes\ket{0}\bra{0}+(m+2)(\ket{00}\bra{00}+\ket{\Phi'}\bra{\Phi'}))\\
    \xi_{AF_0}&=\ket{00}\bra{\Phi'}+\ket{\Phi'}\bra{00}.
\end{align*}
We define $\widetilde{\mathcal{N}}_q:=1_{F_0}\otimes \mathcal{D}_q,\widetilde{\mathcal{N}}_q':=1_{F_0}\otimes \mathcal{D}_q^c$. We can calculate the depolarising channel output to have the following output SLD Fisher informations:
\begin{align*}
    I_\mathrm{SLD}(\widetilde{\mathcal{N}}_q(\xi)|\widetilde{\mathcal{N}}_q(\eta))&=\frac{16(1-q)^2m^3(m^2-1)}{(m+1)(m+2)(m(m+1)-q(m^2-2))}\\
    I_\mathrm{SLD}(\widetilde{\mathcal{N}}_q'(\xi)|\widetilde{\mathcal{N}}_q'(\eta))&=\frac{16m^2(m-1)}{(m+1)(m+2)}-I_\mathrm{SLD}(\widetilde{\mathcal{N}}_q(\xi)|\widetilde{\mathcal{N}}_q(\eta))
\end{align*}
On the anti-degradable boundary, we obtain the following results:
\begin{align*}
    I_\mathrm{SLD}(\widetilde{\mathcal{N}}(\xi)|\widetilde{\mathcal{N}}(\eta))&=I_\mathrm{SLD}(\widetilde{\mathcal{N}}'(\xi)|\widetilde{\mathcal{N}}'(\eta))=\frac{8m^2(m-1)}{(m+1)(m+2)}\\
    c:=\left.\frac{\partial}{\partial \epsilon}\right|_{\epsilon=0}\Delta_\mathrm{SLD}^{\widetilde{\mathcal{N}}_{q_m-\epsilon}}(\eta,\xi)&=2\left.\frac{\partial}{\partial \epsilon}\right|_{\epsilon=0}I_\mathrm{SLD}(\widetilde{\mathcal{N}}_{q_m-\epsilon}(\xi)|\widetilde{\mathcal{N}}_{q_m-\epsilon}(\eta))=\frac{32m(m-1)(m^2+4m+2)}{(m+2)^3}>0.
\end{align*}
In fact, $\frac{\partial}{\partial q}I_\mathrm{SLD}(\widetilde{\mathcal{N}}_q(\xi)|\widetilde{\mathcal{N}}_q(\eta))<0$ for $q\in[0,1)$. This implies that $\mathcal{D}_q$ has positive $Q_{ss}$ for $q<q_m$, since $\Delta_\mathrm{SLD}^{\widetilde{\mathcal{N}}_q}(\eta,\xi)>0$. Since $\Delta_\mathrm{SLD}^{\widetilde{\mathcal{N}}}(\eta,\xi)=0,c<0$, for sufficiently small $\epsilon>0$:
\[\Delta_\mathrm{SLD}^{\widetilde{\mathcal{N}}_{q_m-\epsilon}}(\eta,\xi)\geq \frac{c}{2}\epsilon>0.\]
By Theorem~\ref{thm: boundarydfromSLD}, we can determine the behaviour of $d$ required to use our construction for a positive relative entropy advantage from this state-tangent pair, i.e. there exists a constant $C''$ such that for sufficiently small $\epsilon>0$:
\[\Delta_\mathrm{SLD}^{\widetilde{\mathcal{N}}_{q_m-\epsilon}}(\eta,\xi)>0\text{ and }d=2\left\lceil\frac{C''}{2\sqrt{\Delta_\mathrm{SLD}^{\widetilde{\mathcal{N}}_{q_m-\epsilon}}(\eta,\xi)}}\right\rceil=\mathcal{O}(\epsilon^{-1/2})\implies\Delta_D^{\widetilde{\mathcal{N}}_{q_m-\epsilon}}(\rho,\sigma)>0.\]
We found two families of full Kraus rank quantum channels which not only have a positive $Q_{ss}$ outside the anti-degradable region of quantum channels, but we also determined the behaviour of $d$ required for the construction to yield a positive relative entropy advantage. The overall auxiliary system required is $F'FF_0$, with dimension $d_{F'}=dd_{F_0}$ (in these examples, $d_{F_0}=d_A$). By Lemma~\ref{lem:rel-ent-to-qss}, the resulting state in the optimisation problem \ref{eq: singleletter1coh} has rank at most $2dd_Ad_{F_0}$. Further, by Lemma~\ref{lem: puresymm}, the upper bound on the the dimension of the auxiliary system required for \eqref{eq: singleletter2} to yield a positive value is at most $(2d_A+1)d_{F_0}d$. In our examples, the latter dimension is still $\mathcal{O}(\epsilon^{-1/2})$ as the anti-degradable boundary is approached.


\subsection{Qubits: The Qss and Anti-Degradability}\label{sec: qubits}
In Section~\ref{sec: filter}, we saw that the generalised amplitude damping channels and the depolarising channels yield a positive $Q_{ss}$ if they are not anti-degradable. Here, you will find a proof that, for qubit-to-qubit channels, the $Q_{ss}$ is zero iff the quantum channel is anti-degradable. This conclusion cannot be generalised because of the following counterexample, which is a qutrit-to-qutrit quantum channel that is not anti-degradable but $Q_{ss}(\Psi)=0$ \cite[Corollary S25]{zhu2026quantum2}:
\begin{equation*}
    \Psi:\rho\mapsto \frac{1}{2}\rho+\frac{1}{4}((\Tr\rho)I_3-\rho^T).
\end{equation*}
In the qubit setting, the following theorem from \cite[Theorem 1]{chen2014symmetric} is the basis for the workings:
\begin{theorem}
    A two-qubit state $\rho_{AB}$ admits a symmetric extension iff 
    \begin{equation*}
        e(\rho_{AB}):=\operatorname{Tr}{\rho_B^2}-\operatorname{Tr}{\rho_{AB}^2}+4\sqrt{\det \rho_{AB}}\geq 0
    \end{equation*}
\end{theorem}
This (non-linear) functional $e$ can be extended to unnormalised positive operators, $e(c\rho_{AB}):=c^2e(\rho_{AB})$, $c>0$. Indeed, \cite[Lemma 5]{myhr2009spectrum} showed that a quantum channel $\mathcal{N}:\mathcal{B}(\mathcal{H}_A)\to\mathcal{B}(\mathcal{H}_B)$ is anti-degradable iff the (unnormalised) Choi state $\J_\mathcal{N}= 1_{A'}\otimes\mathcal{N}(\Phi_{A'A})$ admits a symmetric extension. In the qubit setting, we can study the anti-degradability of a quantum channel through the functional $e$:
\begin{equation*}
    \mathcal{N}:\mathcal{B}(\mathbb{C}^2)\to\mathcal{B}(\mathbb{C}^2)\text{ is anti-degradable iff }e(\J_\mathcal{N})\geq 0
\end{equation*}

The most involved result towards our goal is the following lemma, which constructs an input state-tangent pair $(\eta,X)$. The channel in this lemma will actually be a depolarising-degraded quantum channel, which is full Kraus rank and lies precisely on the anti-degradable boundary -- the original quantum channel only has to be non-anti-degradable for this to work. For this degraded channel, we find a state-tangent pair with a zero SLD gap, despite each output ($B$ and $E$) having a non-trivial SLD. This pair is repurposed into a certificate for a positive $Q_{ss}$ for the original channel. 
\begin{lemma}[Equal Sharing of SLD]\label{lem: equalsharing}
    Fix a qubit-to-qubit channel, $\mathcal{N}:\mathcal{B}(\mathcal{H}_A)\to\mathcal{B}(\mathcal{H}_B),\mathcal{H}_A=\mathcal{H}_B=\mathbb{C}^2$, with full Kraus rank and on the anti-degradable boundary, i.e.:
    \begin{equation*}
        \J_\mathcal{N}>0,\quad e(\J_\mathcal{N})=0.
    \end{equation*}
    By adding an additional qubit system $\mathcal{H}_{F_0}=\mathbb{C}^2$, there exists a state $\eta_{AF_0}\in\mathcal{D}(\mathcal{H}_{AF_0})$ and a traceless Hermitian operator $X_{AF_0}\in\mathcal{B}_\mathrm{sa,tr=0}(\mathcal{H}_{AF_0})$ that satisfy:
    \begin{equation*}
        \operatorname{Tr}_A{X}=0,\quad I_\mathrm{SLD}(X_{BF_0}|\eta_{BF_0})=I_\mathrm{SLD}(X_{EF_0}|\eta_{EF_0})>0
    \end{equation*}
\end{lemma}
\begin{proof}$ $\\
\emph{Step 1 (Decompose $\mathcal{N}$ and find a Boundary Relation)}.\\
Define the conjugation superoperator $\Gamma_W(Y):=WYW$. For every full Kraus rank qubit-to-qubit channel $\mathcal{N}$, we can make changes of basis for the input and output Hilbert spaces, to decompose it via a Pauli channel $\mathcal{P}(\rho)=\sum_{i=0}^3 w_i \sigma_i \rho \sigma_i$, $0<w_i\leq w_0$, $\sum_{i=0}^3 w_i=1$, and an operator $G\in\mathcal{B}_+(\mathbb{C}^2)$, $G^2\equiv I+\mathbf{s}\cdot \sigma$, $\mathbf{s}\equiv s\mathbf{n}\in\mathbb{R}^3,|\mathbf{n}|=1,s\in[0,1)$ \cite[Section IV]{verstraete2002quantum}:
\begin{equation*}
    \mathcal{N}(\rho)= \Gamma_G\mathcal{P}(\Gamma_{S^{-1/2}}(\rho)),\quad S:=\mathcal{P}(G^2).
\end{equation*}
$\mathcal{P}$ causes a scaling along three axes on the Bloch sphere, whereas the action of $G$ and $S$ affects the orientation of these three axes through rotation, translation and contraction. Conjugation by $G$ and $S^{-1}$, though each completely positive, do not usually preserve trace separately.

By considering the transpose trick, removing $S$ from the channel does not affect whether the Choi operator w.r.t. the output system $B$ admits a symmetric extension, so we ignore it and consider the remaining Choi operator of $\mathcal{M}:=\Gamma_G\circ\mathcal{P}$:
\begin{equation*}
    \rho_{A'B}:= \J_\mathcal{M} = (1_{A'}\otimes G)\J_\mathcal{P}(1_{A'}\otimes G)
\end{equation*}
In fact, $e(\mathcal{J})=e(\rho_{A'B})/\det S$. Observe that $e(\mathcal{J}_\mathcal{P})\equiv 2[8\sqrt{\prod_i w_i}+1-2\sum_i w_i^2]$, and define $\lambda_i:=w_0+w_i-w_j-w_k$, $i\neq j\neq k\in\{1,2,3\}$, which are the the factors that $\mathcal{P}$ scales $\sigma_i$ by (i.e. $\mathcal{P}(\sigma_i)=\lambda_i\sigma_i$). 

Since we are on the anti-degradable boundary by assumption, and noting that $\mathbf{w}\in\{\mathbf{u}\in[0,1]^4:\sum_i u_i=1\},s\in[0,1]$, it must obey the following \textit{boundary relation}:
\begin{align*}
    e(\rho_{A'B})&\equiv 2s^2\sum_i n_i^2(1-\lambda_i^2)+e(\mathcal{J}_\mathcal{P})(1-s^2)\\&=s^2(2-e(\mathcal{J}_\mathcal{P}))+\sum_i n_i^2(e(\mathcal{J}_\mathcal{P})-2s^2\lambda_i^2) =0
\end{align*}
The boundary relation is used algebraically as a core element for our construction. 

Note that this implies we must have $e(\mathcal{J}_\mathcal{P})\leq 0$, so necessarily $w_0\geq\sum_i w_i^2>\frac{1}{2}$, and thus:
\[\lambda_i=2(w_0+w_i)-1>0.\]
The fact that $\lambda_i>0$ for every $i$ makes $\mathcal{P}$ an invertible linear map. This is important to find a solution.

\emph{Step 2 (The Conditions).}\\
When the state and traceless operator take a block form, we get a simple expression for the Fisher information, so we set:
\begin{equation}\label{eq: etaXblocks}
    \eta_{AF_0} = \begin{pmatrix}
        \eta_+ & 0\\
        0 & \eta_-
    \end{pmatrix}_{F_0|A},\quad X_{AF_0}=\begin{pmatrix}
        0 & K\\ K^* & 0
    \end{pmatrix}_{F_0|A}
\end{equation}
Where $\eta_{\pm}\in\mathcal{B}_+(\mathcal{H}_A),K\in\mathcal{B}(\mathcal{H}_A)$. This off-diagonal form for $X$ ensures that it is Hermitian and  $\operatorname{Tr}_{F_0}X=0$. Moreover, the requirement $\operatorname{Tr}_AX=0$ is then equivalent to $\operatorname{Tr} K=0$. Thus, we can write $K\equiv \mathcal{P}(\mathbf{z}\cdot \sigma)\in \mathcal{B}_\mathrm{tr=0}(\mathcal{H}_A)$ for some $\mathbf{z}\in\mathbb{C}^3$; acting by $\mathcal{P}$ helps to obtain the $\lambda_i^2$ terms in $e(\rho_{A'B})$.

Let us define $Y_B,Y_E$, which are the solutions to the following Sylvester equations:
\[\mathcal{N}(\eta_+)Y_B+Y_B\mathcal{N}(\eta_-)=2\mathcal{N}(K),\quad \mathcal{N}^c(\eta_+)Y_E+Y_E\mathcal{N}^c(\eta_-)=2\mathcal{N}^c(K)\]

Then we can rewrite the output Fisher informations:
\begin{align}
    I(X_{BF_0}|\eta_{BF_0})&=2\operatorname{Re}\left\langle\mathcal{N}(K),\frac{2}{L_{\mathcal{N}(\eta_+)}+R_{\mathcal{N}(\eta_-)}}(\mathcal{N}(K))\right\rangle_\mathrm{HS}\equiv2\operatorname{Re}\langle K,\mathcal{N}^*(Y_B)\rangle_\mathrm{HS}\label{eq: shareB}\\
    I(X_{EF_0}|\eta_{EF_0})&=2\operatorname{Re}\left\langle\mathcal{N}^c(K),\frac{2}{L_{\mathcal{N}^c(\eta_+)}+R_{\mathcal{N}^c(\eta_-)}}(\mathcal{N}^c(K))\right\rangle_\mathrm{HS}\equiv2\operatorname{Re}\langle K,(\mathcal{N}^c)^*(Y_E)\rangle_\mathrm{HS}\label{eq: shareE}.
\end{align}
It remains to find $\eta_{AF_0},X_{AF_0}$ such that:
\[I_\mathrm{SLD}(X_{BF_0}|\eta_{BF_0})=I_\mathrm{SLD}(X_{EF_0}|\eta_{EF_0})>0.\]
We will accomplish this by making a choice that gives $\mathcal{N}^*(Y_B)=(\mathcal{N}^c)^*(Y_E)$. However, we will first pursue the case that $\mathcal{N}=\mathcal{P}$ (i.e. it is a Pauli channel) before addressing the non-unital case, i.e. $s>0$.

\emph{Step 3 (The Pauli Case, $\mathcal{N}=\mathcal{P}$: Proposing Ansatzes)}.\\
On the anti-degradable boundary, $e(\mathcal{J}_\mathcal{P})=0$, and this implies that (noting the positivity of $\lambda_i$):
\begin{equation*}
\lambda_i=2(\sqrt{w_0w_i}+\sqrt{w_jw_k})=:2d_i^{(+)},\quad i\neq j\neq k\in \{1,2,3\}
\end{equation*}
Define also:
\begin{equation*}
    d_i^{(-)}:=\sqrt{w_0w_i}-\sqrt{w_jw_k},\quad i\neq j\neq k\in \{1,2,3\}
\end{equation*}
There is no translation involved, as $s=0$, so we consider the following ansatz, centred around $\frac{1}{4}I$:
\begin{equation}
    \eta_\pm=\frac{1}{4}\left[I\pm\sum_i t_in_i\sigma_i\right],\quad\mathbf{t},\mathbf{n}\in \mathbb{R}^3,\;|\mathbf{n}|=1.
\end{equation}
This $\mathbf{n}$ is newly defined, it is not related to $G$, but it will be chosen as the same in the non-unital case. 

Recalling that $(\mathbf{x}\cdot\sigma)(\mathbf{y}\cdot\sigma)=(\mathbf{x}\cdot\mathbf{y})I+i(\mathbf{x}\times\mathbf{y})\cdot\sigma$, we define $\mathbf{z}:=\mathbf{u}+i\mathbf{v}$ where $(\mathbf{u},\mathbf{v},\mathbf{n})$ is a right-handed orthonormal set, to simplify calculations with the following identities:
\begin{equation*}
    \mathbf{n}\cdot\mathbf{z}=0,\quad \mathbf{n}\times\mathbf{z}=-i\mathbf{z},\quad \mathbf{z}\cdot\mathbf{z}=0.
\end{equation*}
The complementary channel of the Pauli channel is:
\begin{equation*}
    \mathcal{P}^c(\rho)_{ij}=\sqrt{w_iw_j}\operatorname{Tr}(\sigma_i\rho\sigma_j)
\end{equation*}
When working with the environment system, we will for simplicity identify the Hilbert space with a matrix algebra, i.e. $\mathcal{H}_E=\mathbb{C}^4\cong \mathcal{B}(\mathbb{C}^2)$, and the action of the matrix is understood as a mapping on the Bloch vector of an input $x\in \mathcal{B}(\mathbb{C}^2)$; $\ket{i}\leftrightarrow\frac{\sigma_i}{\sqrt{2}}$. This reduces matrices like $\mathcal{P}^c(\rho)$ to superoperators:
\begin{equation*}
    \mathcal{P}^c(I)=\frac{1}{2}\left(I+\sum_{i=1}^3\lambda_iL_{\sigma_i}R_{\sigma_i}\right)\equiv2\mathrm{diag}(w_0,w_1,w_2,w_3)=: 2W,\quad \mathcal{P}^c(\sigma_i)=d_i^{(+)}L_{\sigma_i}+d_i^{(-)}R_{\sigma_i}
\end{equation*}
Finally, even though $Y_E$ is entirely dependent on $\eta,X$, it helps to consider the following ansatz, for a general left-acting Pauli-covariant superoperator (it's simpler to not choose a mixture of left and right operators):
\begin{equation*}
    Y_E=8L_{(\mathbf{a}\odot\mathbf{z})\cdot \sigma},\quad \mathbf{a}\in\mathbb{R}^3
\end{equation*}

\emph{Step 4(The Pauli Case, $\mathcal{N}=\mathcal{P}$: Solving the Ansatz)}.\\
We can solve for $\mathbf{t},\mathbf{a}$ by substituting into the defining identity for $Y_E$:
\begin{equation}\label{eqn:envscoreidentity}
    4\left(2\{W,L_{(\mathbf{a}\odot\mathbf{z})\cdot\sigma}\}+\left[\sum_i t_i n_i (d_i^{(+)}L_{\sigma_i}+d_i^{(-)}R_{\sigma_i}),L_{(\mathbf{a}\odot\mathbf{z})\cdot\sigma}\right]\right)=4\sum_i \lambda_iz_i(d_i^{(+)}L_{\sigma_i}+d_i^{(-)}R_{\sigma_i})
\end{equation}
Observe that the two terms in the LHS can be simplified:
\begin{align}
    \{W,L_{(\mathbf{a}\odot\mathbf{z})\cdot\sigma}\}_{ij} = (w_i+w_j)(L_{(\mathbf{a}\odot\mathbf{z})\cdot\sigma})_{ij}&\implies \{W,L_{(\mathbf{a}\odot\mathbf{z})\cdot\sigma}\}=\frac{1}{2}(L_{(\mathbf{a}\odot\mathbf{z})\cdot\sigma}+R_{(\mathbf{a}\odot\mathbf{z}\odot\lambda)\cdot\sigma})\label{commtermlhs}\\
    \left[\sum_i t_i n_i (d_i^{(+)}L_{\sigma_i}+d_i^{(-)}R_{\sigma_i}),L_{(\mathbf{a}\odot\mathbf{z})\cdot\sigma}\right]&=2iL_{(\mathbf{t}\odot\mathbf{n}\odot\mathbf{d^{(+)}}\times(\mathbf{a}\odot\mathbf{z}))\cdot\sigma}
\end{align}
The left multiplication operators on both sides must cancel, and for this it is necessary the cross product takes the following form (to keep $\mathbf{n}$ variable):
\begin{equation*}
    i(\mathbf{t}\odot\mathbf{n}\odot\mathbf{d^{(+)}}\times(\mathbf{a}\odot\mathbf{z}))=\mathbf{q}\odot\mathbf{z}, \quad \mathbf{q}\in\mathbb{R}^3
\end{equation*}
Written another way, using $\mathbf{n}\times\mathbf{z}=-i\mathbf{z}$, for any (positive sign) cycle (i, j, k):
\begin{equation*}
    t_jn_jd_j^{(+)}\cdot a_kz_k-t_kn_kd_k^{(+)}\cdot a_jz_j=q_i(n_jz_k-n_kz_j)
\end{equation*}
A solution to these equations is:
\begin{equation*}
    q_i = t_jd_j^{(+)}a_k=t_kd_k^{(+)}a_j \quad \forall i \iff t_jd_j^{(+)}=const.\cdot a_j\quad \forall j
\end{equation*}

Further, by comparing components in \eqref{eqn:envscoreidentity}, we can solve for $\mathbf{t},\mathbf{a}$:
\begin{align*}
    LHS_{j,k}&=z_i\cdot[(w_j+w_k)a_i+a_ja_k\cdot const.]\\
    &=RHS_{j,k}=z_i\cdot\lambda_i\sqrt{w_jw_k}
\end{align*}
We find that the following is a solution to these simultaneous equations (using the definition of $d^{(\pm)}$):
\begin{equation*}
    a_i=d_i^{(-)},\quad \mr{const.}=1\implies a_i=d_i^{(-)},t_i=\frac{d_i^{(-)}}{d_i^{(+)}}\quad\forall i
\end{equation*}
Similarly, we expand the defining identity for $Y_B$:
\begin{equation*}
    \frac{1}{4}\left(2Y_B+2\left[\sum_id_i^{(-)}n_i\sigma_i,Y_B\right]\right)=2\sum_i\lambda_i^2z_i\sigma_i
\end{equation*}
A solution to this is:
\[Y_B=8(d^{(-)}\odot\mathbf{z})\cdot \sigma.\] 

Finally, observe the action of $(\mathcal{P}^c)^*$:
\begin{equation*}
    (\mathcal{P}^c)^*(L_{\sigma_i})=\lambda_i\sigma_i.
\end{equation*}
Therefore, the following conditions are satisfied:
\begin{align*}
    (\mathcal{P}^c)^*(Y_E)&=8(\mathbf{d^{(-)}}\odot\mathbf{z}\odot\lambda)\cdot\sigma=\mathcal{P}(Y_B)\equiv\mathcal{P}^*(Y_B)\\
    t_i&\in [0,1)\;\forall i\implies \eta=\begin{pmatrix}
        \eta_+ & 0\\
        0 & \eta_-
    \end{pmatrix}>0\\
    \mathcal{P}(K)&=\sum_i\lambda_i^2z_i\sigma_i\neq0\implies\mathcal{P}(X)\neq 0.
\end{align*}
The first condition ensures both Fisher informations are equal, since the right hand-side arguments of the inner products \eqref{eq: shareB}\eqref{eq: shareE} match. And the Fisher information for the output of $\mathcal{P}$, for full rank input states $\eta$, is zero iff $X=0$, so the latter condition shows positivity. This proves the Pauli case.

\emph{Step 5 (Full Kraus Rank Qubit Channels: A Solution to the Sylvester Equation for $Y_E$)}.\\
To obtain a similar solution to the Pauli case, we will work with a transformed state-tangent pair, which we connect back to the original $\eta_\pm, K$ in Step 7 (roughly speaking, $\eta_\pm\sim \Gamma_{S^{1/2}}(\widetilde{\eta}_\pm),K\sim\Gamma_{S^{1/2}}(\widetilde{K})$):
\[\widetilde{\eta}_\pm\geq 0,\quad \widetilde{K}:=\mathcal{P}(\mathbf{z}\cdot\sigma), \quad \Tr \widetilde{\eta}_++\Tr \widetilde{\eta}_-=1.\]
We have re-defined $\mathbf{z}$. We will continue to use $d_i^{(\pm)}:=\sqrt{w_0w_i}\pm\sqrt{w_jw_k}$, $i\neq j\neq k\in\{1,2,3\}$, and $t_i:=d_i^{(-)}/d_i^{(+)}$ for all $i$. We make a linear deformation in the ansatz, with respect to $s$, for $\widetilde{\eta}_\pm$:
\begin{equation*}
    \widetilde{\eta}_\pm(s)=\frac{1}{4}[(1\mp s\theta)I+((\pm\mathbf{t}-s\mathbf{r})\odot\mathbf{n})\cdot\sigma],\quad \mathbf{r}\in\mathbb{R}^3,\theta\in\mathbb{R}
\end{equation*}
Recall, $\mathbf{n}$ is such that $G^2=I+s\mathbf{n}\cdot\sigma$. Again, we take $\mathbf{z}:=\mathbf{u}+i\mathbf{v}$ where $(\mathbf{u},\mathbf{v},\mathbf{n})$ is a right-handed orthonormal set.

The complementary operator of $\mathcal{M}$ has the form:
\begin{equation*}
    \mathcal{M}^c(\rho)_{ij}=\sqrt{w_iw_j}\operatorname{Tr}(\sigma_i\rho\sigma_jG^2)\equiv\sqrt{w_iw_j}\operatorname{Tr}(\sigma_i\rho\sigma_j(I+s\mathbf{n}\cdot\sigma))
\end{equation*}

We will study the solutions $\widetilde{Y}_B,\widetilde{Y}_E$ of the following Sylvester equations, which will be connected back to $Y_B,Y_E$:
\[\mathcal{M}(\widetilde{\eta}_+)\widetilde{Y}_B+\widetilde{Y}_B\mathcal{M}(\widetilde{\eta}_-)=2\mathcal{M}(\widetilde{K}),\quad \mathcal{M}^c(\widetilde{\eta}_+)\widetilde{Y}_E+\widetilde{Y}_E\mathcal{M}^c(\widetilde{\eta}_-)=2\mathcal{M}^c(\widetilde{K}).\]

First, we will use the Sylvester equation for $\widetilde{Y}_E$. We write $\widetilde{Y}_E$ as an expansion in $s\in[0,1)$, to inspire an ansatz:
\[\widetilde{Y}_E(s)=Y_0+sY_1+\mathcal{O}(s^2),\quad Y_0=8L_{(\mathbf{d}^{(-)}\odot\mathbf{z})\cdot \sigma}.\]
Then, differentiating both sides of the Sylvester equation for $\widetilde{Y}_E$ w.r.t. $s$ at $s=0$, and rearranging:
\begin{equation}\label{eq: sylvfirstorder}
    W_+Y_1+Y_1W_-=2C(\widetilde{K})-M_+Y_0-Y_0M_-
\end{equation}
where 
\[W_\pm:=\mathcal{P}^c(\widetilde{\eta}_\pm(0))>0,\quad M_\pm=\left.\frac{d}{ds}\right|_{s=0}\mathcal{M}^c(\widetilde{\eta}_\pm(s)),\quad[C(\rho)]_{ij}=\sqrt{w_iw_j}\Tr(\sigma_i\rho\sigma_j(\mathbf{n}\cdot\sigma)).\]

Recall, we identify $\mathcal{H}_E=\mathbb{C}^4\cong\mathcal{B}(\mathbb{C}^2)$ and $\ket{i}\leftrightarrow\frac{\sigma_i}{\sqrt{2}}$, to think of $\mathcal{B}(\mathcal{H}_E)$ as superoperators. Also, recall $\mathcal{P}^c(I)=2W=2\operatorname{diag}(w_0,w_1,w_2,w_3)=\frac{1}{2}\left(I+\sum_{i=1}^3\lambda_iL_{\sigma_i}R_{\sigma_i}\right)$. Define the following subspace of superoperators:
\[\mathcal{V}:=\operatorname{span}\{I_E,L_{\sigma_i}R_{\sigma_j}\text{ for all }i,j\in\{1,2,3\}\}.\]
We can decompose $M_\pm$, noting that $M_++M_-=\left.\frac{d}{ds}\right|_{s=0}\mathcal{M}^c\left(\frac{I}{2}-s(\mathbf{r}\odot\mathbf{n})\cdot\sigma\right)\in\operatorname{span}\{L_{\sigma_i},R_{\sigma_j}\}_{ij}$:
\[M_\pm=Z_1\pm Z_2,\quad Z_1\in\operatorname{span}\{L_{\sigma_i},R_{\sigma_j}\}_{ij}, Z_2\in\mathcal{V}.\]
Using the fact that $Y_0$ is a pure left-multiplication operator and that the anti-commutators of the non-identity Paulis are zero, the RHS of \eqref{eq: sylvfirstorder} must lie in $\mathcal{V}$:
\begin{align*}
    M_+Y_0+Y_0M_-&=\{Z_1,Y_0\}+[Z_2,Y_0]\in\mathcal{V}.
\end{align*}
Now, defining $Z':=\sum_i t_i n_i \left(d_i^{(+)}L_{\sigma_i}+d_i^{(-)}R_{\sigma_i}\right)$, then also $(L_{W_+}+R_{W_-})(\mathcal{V})\subseteq\mathcal{V}$:
\[(L_{W_+}+R_{W_-})(Y)=\frac{1}{2}\{W,Y\}+\frac{1}{4}[Z',Y]\in\mathcal{V}\quad \forall Y\in\mathcal{V}.\]
$L_{W_+}+R_{W_-}$ is invertible (and so is its restriction to $\mathcal{V}$), because it's a positive definite superoperator:
\[\langle Y,(L_{W_+}+R_{W_-})(Y)\rangle_\mathrm{HS}=\|W_+^{1/2}Y\|_2^2+\|YW_-^{1/2}\|_2^2>0\quad \forall Y\neq 0.\]
Therefore, $Y_1\in\mathcal{V}$. We choose the following ansatz, where again we set $\mathbf{z}:=\mathbf{u}+i\mathbf{v}$, $(\mathbf{u},\mathbf{v},\mathbf{n})$ a right-handed orthonormal set:
\[Y_1=8\left[\left(\sum_i h_in_iz_i\right)I-\sum_{jk}\frac{g_jn_jz_k}{d_k^{(+)}}L_{\sigma_j}R_{\sigma_k}\right],\quad h_i,g_i\in\mathbb{C}.\]
Using our ansatz, and comparing the $L_{\sigma_i}R_{\sigma_j}$ components of \eqref{eq: sylvfirstorder}, this fixes $\mathbf{g}$ and the relations are simplified by the following convenient choices of $\mathbf{r},\theta$:
\[g_i=d_j^{(-)}d_k^{(-)},\quad r_i=\frac{d_j^{(-)}d_k^{(-)}}{d_j^{(+)}d_k^{(+)}}=t_jt_k,\quad \theta=t_1t_2t_3\quad(i\neq j\neq k).\]
\eqref{eq: sylvfirstorder} reduces to 
\[\left(\sum_i h_in_iz_i-c'\sum_i r_i^2n_iz_i\right)W=0,\quad c':=\frac{d_1^{(+)}d_2^{(+)}d_3^{(+)}}{4\sqrt{w_0w_1w_2w_3}}\]
This means that we can take $h_i=c'r_i^2$. However, substituting back into the original Sylvester equation for $\widetilde{Y}_E$, $\widetilde{Y}_E':=Y_0+sY_1$ gives (recalling the Pauli case, for the zeroth order term, and that $\widetilde{\eta}_\pm=\widetilde{\eta}_\pm(s)$):
\begin{align*}
\mathcal{M}^c(\widetilde{\eta}_+)\widetilde{Y}_E'+\widetilde{Y}_E'\mathcal{M}^c(\widetilde{\eta}_-)&=2\mathcal{P}^c(\widetilde{K})+2sC-2\sum_i r_i^2n_i^2s^2(\mathcal{P}^c(\widetilde{K})+sC)\\
&=2\left(1-\sum_i r_i^2n_i^2s^2\right)\mathcal{M}^c(\widetilde{K})
\end{align*}
Therefore, our solution to the Sylvester equation for $\widetilde{Y}_E$ is:
\begin{align*}\widetilde{Y}_E&=\frac{8\left[L_{(\mathbf{d}^{(-)}\odot\mathbf{z})\cdot\sigma}+s\left((\sum_ir_i^2n_iz_i)c'I-\sum_{jk}\frac{d_j^{(-)}d_k^{(-)}n_jz_k}{d_k^{(+)}}L_{\sigma_j}R_{\sigma_k}\right)\right]}{1-s^2\sum_ir_i^2n_i^2}\\&=\frac{Y_0+sY_1}{1-s^2\sum_i r_i^2n_i^2}=Y_0+sY_1+\mathcal{O}(s^2)
\end{align*}
As a reminder, during the process, we also fixed $\widetilde{\eta}_\pm$:
\begin{equation}\label{eq: nonunitaletaansatz}
    \widetilde{\eta}_\pm(s)=\frac{1}{4}[(1\mp s\theta)I+((\pm\mathbf{t}-s\mathbf{r})\odot\mathbf{n})\cdot\sigma],\quad r_i=\frac{d_j^{(-)}d_k^{(-)}}{d_j^{(+)}d_k^{(+)}}=t_jt_k,\quad \theta=t_1t_2t_3\quad(i\neq j\neq k).
\end{equation}
\textit{Step 6 (Full Kraus Rank Qubit Channels: The Sylvester Equation for $Y_B$).}\\
Let \[\widetilde{\eta}_{AF_0} := \begin{pmatrix}
        \widetilde{\eta}_+ & 0\\
        0 & \widetilde{\eta}_-
    \end{pmatrix}_{F_0|A},\quad \widetilde{X}_{AF_0}=\begin{pmatrix}
        0 & \widetilde{K}\\ \widetilde{K}^* & 0
    \end{pmatrix}_{F_0|A}\]
We would like the channel and environment output SLD Fisher informations to be equal:
\begin{align*}
    I_\mathrm{SLD}(1_{F_0}\otimes \mathcal{M}(\widetilde{X})|1_{F_0}\otimes \mathcal{M}(\widetilde{\eta}))&=2\operatorname{Re}\langle \widetilde{K}, \mathcal{M}^*(\widetilde{Y}_B)\rangle_\mathrm{HS},\\ I_\mathrm{SLD}(1_{F_0}\otimes \mathcal{M}^c(\widetilde{X})|1_{F_0}\otimes \mathcal{M}^c(\widetilde{\eta}))&=2\operatorname{Re}\langle \widetilde{K}, (\mathcal{M}^c)^*(\widetilde{Y}_E)\rangle_\mathrm{HS}.
\end{align*}
A sufficient condition for the output SLD Fisher informations to be equal is $\mathcal{M}^*(\widetilde{Y}_B)=(\mathcal{M}^c)^*(\widetilde{Y}_E)$, and this can be rewritten as:
\[\widetilde{Y}_B=(\mathcal{M}^*)^{-1}((\mathcal{M}^c)^*(\widetilde{Y}_E)))\equiv \Gamma_{G^{-1}}\circ\mathcal{P}^{-1}((\mathcal{M}^c)^*(\widetilde{Y}_E)),\]
so we make this choice for $\widetilde{Y}_B$. It remains to check that it satisfies its Sylvester equation. 

Define two real constants and an operator $D$, for convenience:
\[\alpha:=1-s^2\sum_ir_i^2n_i^2>0,\quad \beta:=\sum_i \lambda_i^2n_iz_i,\quad D:=\sum_i \lambda_it_iz_i\sigma_i.\]
Then, we can evaluate $\widetilde{Y}_B$ to be:
\[\widetilde{Y}_B=\frac{4}{\alpha}[(1-s^2)G^{-1}DG^{-1}+s(1+\theta)\beta I]\]

By substitution into the Sylvester equation for $\widetilde{Y}_B$, we obtain:
\[\mathcal{M}(\widetilde{\eta}_+)\widetilde{Y}_B+\widetilde{Y}_B\mathcal{M}(\widetilde{\eta}_-)=\frac{4}{\alpha}GHG,\]
where 
\[H:=\mathcal{P}(\widetilde{\eta}_+)D(I-s\mathbf{n}\cdot\sigma)+(I-s\mathbf{n}\cdot\sigma)D\mathcal{P}(\widetilde{\eta}_-)+s(1+\theta)\beta (\mathcal{P}(\widetilde{\eta}_+)+\mathcal{P}(\widetilde{\eta}_-)).\]
By expanding $H$, we find that it can actually be written:
\[H=\frac{\alpha}{2}\mathcal{P}(\widetilde{K})-\frac{\theta e(\rho_{A'B})}{4}\mathbf{z}\cdot\sigma\]
By the boundary relation, $e(\rho_{A'B})=0$, our choice of $\widetilde{Y}_B$ indeed solves the Sylvester equation:
\[\mathcal{M}(\widetilde{\eta}_+)\widetilde{Y}_B+\widetilde{Y}_B\mathcal{M}(\widetilde{\eta}_-)=\frac{4}{\alpha}GHG=2G\mathcal{P}(\widetilde{K})G\equiv 2\mathcal{M}(\widetilde{K}).\]

\textit{Step 7 (Full Kraus Rank Qubit Channels: Translation into the State-Tangent Pair).}\\
We will now use the pair $(\widetilde{\eta},\widetilde{X})$ to construct a valid state-tangent pair $(\eta,X)$ with non-trivial, equal output SLD Fisher informations. We make the following choices:
\[\eta_\pm:=\frac{1}{c}\Gamma_{S^{1/2}}(\widetilde{\eta}_\pm),\quad K:=\frac{1}{c}[\Gamma_{S^{1/2}}(\widetilde{K})-\Tr S\widetilde{K}\cdot (\eta_++\eta_-)],\quad c:=\Tr(\widetilde{\eta}_++\widetilde{\eta}_-)S.\]
The Sylvester equations that define $Y_B,Y_E$ are satisfied by setting $Y_B(\eta_+,\eta_-)=\widetilde{Y}_B(\widetilde{\eta}_+,\widetilde{\eta}_-)+\Tr S\widetilde{K}\cdot I_B$, $Y_E(\eta_+,\eta_-)=\widetilde{Y}_E(\widetilde{\eta}_+,\widetilde{\eta}_-)+\Tr S\widetilde{K}\cdot I_E$:
\begin{align*}
    \mathcal{N}(\eta_+)Y_B+Y_B\mathcal{N}(\eta_-)&=\frac{1}{c}[\mathcal{M}(\widetilde{\eta}_+)Y_B+Y_B\mathcal{M}(\widetilde{\eta}_-)]=\frac{2}{c}\mathcal{M}(\Gamma_{S^{1/2}}(\widetilde{K}))=2\mathcal{N}(K),\\ \mathcal{N}^c(\eta_+)Y_E+Y_E\mathcal{N}^c(\eta_-)&=\mathcal{M}^c(\widetilde{\eta}_+)Y_E+Y_E\mathcal{M}^c(\widetilde{\eta}_-)=\frac{2}{c}\mathcal{M}^c(\Gamma_{S^{1/2}}(\widetilde{K}))=2\mathcal{N}^c(K).
\end{align*}
Further, the output SLD Fisher informations are equal:
\begin{align*}
    I_\mathrm{SLD}(X_{BF_0}|\eta_{BF_0})&=\langle K,\mathcal{N}^*(Y_B)\rangle_\mathrm{HS}=\langle \widetilde{K},\mathcal{M}^*(Y_B)\rangle_\mathrm{HS}-(\Tr S\widetilde{K})\langle K,\mathcal{N}^*(I_B)\rangle_\mathrm{HS}\\
    &=\langle \widetilde{K},(\mathcal{M}^c)^*(Y_E)\rangle_\mathrm{HS}-(\Tr S\widetilde{K})\langle K,(\mathcal{N}^c)^*(I_E)\rangle_\mathrm{HS}\\
    &=I_\mathrm{SLD}(X_{EF_0}|\eta_{EF_0})
\end{align*}
In the first and last equalities, we used the expression for $K$ in terms of $\widetilde{K}$. In the third equality, we applied the facts that $\mathcal{M}^*(Y_B)=(\mathcal{M}^c)^*(Y_E)$ and $\mathcal{N}^*(I_B)=(\mathcal{N}^c)^*(I_E)=I_A$.

It remains to check that $\eta_{AF_0}\in\mathcal{D}_+(\mathcal{H}_{AF_0})$ and that $\Tr_A X_{AF_0}=0$. Regarding the positivity of $\eta_\pm$, observe that by \eqref{eq: nonunitaletaansatz}:
\begin{align*}
    \Tr\widetilde{\eta}_\pm=\frac{1\mp s\theta}{2}>0; \quad \det \widetilde{\eta}_\pm=\frac{1}{16}[(1\mp s\theta)^2-\sum_i(\pm t_i-sr_i)^2n_i^2]=\frac{1}{16}\sum_i n_i^2(1-t_i^2)(1-s^2r_i^2)>0.
\end{align*}
This implies $\widetilde{\eta}_\pm>0$. As $S=\mathcal{P}(G^2)$ is positive definite and $c=\Tr((\eta_++\eta_-)S)=\Tr(\widetilde{\eta}_++\widetilde{\eta}_-)>0$:
\[\widetilde{\eta}_\pm>0\implies\eta_\pm>0\implies \eta_{AF_0} = \begin{pmatrix}
        \eta_+ & 0\\
        0 & \eta_-
    \end{pmatrix}_{F_0|A}>0. \]
$\Tr\eta_{AF_0}=\Tr(\eta_++\eta_-)=1$ by the definition of $c$, so we do have $\eta_{AF_0}\in\mathcal{D}_+(\mathcal{H}_{AF_0})$. 

And indeed, $X_{AF_0}$ is traceless and Hermitian by its block form (recall \eqref{eq: etaXblocks}), and by our choice, $\Tr K=0$ so $\Tr_A X_{AF_0}=0$. It is impossible for $K=0$, because $\widetilde{K}=\mathcal{P}(\mathbf{z}\cdot\sigma)\neq 0$ and $\widetilde{K}$ is traceless so we cannot have $\widetilde{K}\propto \widetilde{\eta}_++\widetilde{\eta}_-$. $X_{AF_0}\neq 0$ is hence non-trivial, and by the invertibility of $\mathcal{N}$ as a linear map, also $X_{BF_0}\neq 0$.  This makes $(\eta_{AF_0},X_{AF_0})$ a valid state-tangent pair with:
\[I_\mathrm{SLD}(X_{BF_0}|\eta_{BF_0})=I_\mathrm{SLD}(X_{EF_0}|\eta_{EF_0})>0.\]
\end{proof}

\textbf{Remark.} The proof produces the explicit pair
\begin{equation*}
    (\eta,X)=\left(\begin{pmatrix}\eta_+ & 0\\ 0 & \eta_-\end{pmatrix}_{F_0|A},\;
    \begin{pmatrix}0 & K\\ K^* & 0\end{pmatrix}_{F_0|A}\right),
\end{equation*}
where, using the decomposition of the full Kraus rank qubit channel $\mathcal{N}$, the blocks can be written as
\begin{align}
    \eta_\pm&=\frac{1}{8}\Big\{I\pm(\mathbf{t}\odot \mathbf{n})\cdot\sigma,\; I-s(\mathbf{r}\odot\mathbf{n})\cdot\sigma \Big\},
    \qquad t_i=\frac{d_i^{(-)}}{d_i^{(+)}},\quad r_i=t_jt_k,\label{ex: qubitstatetangent1}\\
    K&=\mathcal{P}(\mathbf{z}\cdot\sigma)=(\boldsymbol{\lambda}\odot\mathbf{z})\cdot\sigma,
    \qquad \mathbf{z}=\mathbf{u}+i\mathbf{v},\label{ex: qubitstatetangent2}
\end{align}
$(\mathbf{u},\mathbf{v},\mathbf{n})$ is a right-handed orthonormal triple in $\mathbb{R}^3$. The unit vector $\mathbf{n}$ is the direction singled out by $G^2=I+s\,\mathbf{n}\cdot\sigma$. For a Pauli channel ($s=0$), $\mathbf{n}$ may be chosen arbitrarily, and the pair is then determined by this choice alone.

We are ready to connect the $Q_{ss}$ with anti-degradability.
\begin{theorem}[The Qubit $Q_{ss}$ and Anti-degradability]
    For a qubit quantum channel $\mathcal{N}:\mathcal{B}(\mathcal{H}_A)\to\mathcal{B}(\mathcal{H}_B), \mathcal{H}_A\cong\mathcal{H}_B\cong \mathbb{C}^2$:
    \begin{equation*}
        Q_{ss}(\mathcal{N})>0\iff\mathcal{N}\text{ is not anti-degradable}.
    \end{equation*}
\end{theorem}
\begin{proof}$ $\\
    ($\implies$) Consider the contrapositive:
    \begin{equation*}
        \mathcal{N}\text{ is anti-degradable}\implies Q_{ss}(\mathcal{N})=0.
    \end{equation*}
    This is clearly true, since for any symmetric channel $\mathcal{S}$, $\mathcal{N}\otimes\mathcal{S}$ is anti-degradable, and thus has zero quantum capacity.\\
    ($\impliedby$) The Choi state does not have a symmetric extension because $\mathcal{N}$ is not anti-degradable:
    \begin{equation*}
        e(J(\mathcal{N}))<0.
    \end{equation*}
    However, $e(I_4/4)=1/2>0$, so by continuity and the intermediate value theorem:
    \begin{equation*}
        e(J(\mathcal{D}_q\circ\mathcal{N}))=0,\text{ for some }q\in(0,1),\text{ i.e. }p:=\frac{3}{4}q\in \left(0,\frac{3}{4}\right)
    \end{equation*}
    Where $\mathcal{D}_q$ is the qubit depolarising channel:
    \begin{equation*}
        \mathcal{D}_q:\rho\mapsto(1-q)\rho+q\frac{I}{2}\equiv (1-p)\rho+\frac{p}{3}(\sigma_1\rho\sigma_1+\sigma_2\rho\sigma_2+\sigma_3\rho\sigma_3),
    \end{equation*}
    defined for for $q:=\frac{4p}{3}\in\left[0,\frac{4}{3}\right]$. By applying the Lemma~\ref{lem: equalsharing}, we can find a pair $(\eta,X)$ on $\mathcal{B}(\mathcal{H}_{AF_0}),\mathcal{H}_{F_0}\cong \mathbb{C}^2$ such that for this new channel  $\mathcal{N}_q:=\mathcal{D}_p\circ\mathcal{N}$:
    \begin{equation*}
        \operatorname{Tr}_A(X)=0,\quad c:=I_\mathrm{SLD}(1_{F_0}\otimes\mathcal{N}_q(X)|1_{F_0}\otimes\mathcal{N}_q(\eta))= I_\mathrm{SLD}(1_{F_0}\otimes\mathcal{N}_q^c(X)|1_{F_0}\otimes\mathcal{N}_q^c(\eta))>0.
    \end{equation*}
    By the axiomatic construction of Riemannian metrics, $I_\mathrm{SLD}$ satisfies the data-processing inequality and (equivalently) joint convexity. Now, since $\operatorname{Tr}_B\mathcal{N}(X)=\operatorname{Tr}_A X=0$ (consider the block structure w.r.t. A), we obtain:
    \begin{equation*}
        1_{F_0}\otimes\mathcal{N}_q(X_{AF_0}) = (1-q)X_{BF_0}+q \operatorname{Tr}_B(X_{BF_0})\otimes \frac{I_B}{2}=(1-q)X_{BF_0}+q\cdot 0.
    \end{equation*}
    so by joint convexity,
    \begin{equation*}
        I_\mathrm{SLD}(1_{F_0}\otimes\mathcal{N}_q(X)|1_{F_0}\otimes\mathcal{N}_q(\eta))\leq (1-q)I_\mathrm{SLD}(X_{BF_0}|\eta_{BF_0}).
    \end{equation*}
    Consider that the Stinespring isometry of $D_r$ can to be chosen to not act on the environment $E$ of $\mathcal{N}$, so the total environment of $\mathcal{N}_r$ can be traced out to give $E$. Therefore, by the data-processing inequality:
    \begin{equation*}
        I_\mathrm{SLD}(X_{EF_0}|\eta_{EF_0})\leq I_\mathrm{SLD}(1_{F_0}\otimes\mathcal{N}_q^c(X)|1_{F_0}\otimes\mathcal{N}_q^c(\eta)).
    \end{equation*}
    Combining the two bounds, the SLD gap of $\mathcal{N}$ at the pair $(\eta,X)$ satisfies
    \begin{align*}
        \Delta_\mathrm{SLD}(X|\eta):&=I_\mathrm{SLD}\big(X_{BF_0}\,\big|\,\eta_{BF_0}\big)-I_\mathrm{SLD}\big(X_{EF_0}\,\big|\,\eta_{EF_0}\big)
        \\&\geq\frac{c}{1-q}-c=\frac{cq}{1-q}>0,
    \end{align*}
    and then, since $I_{\min}=I_\mathrm{SLD}$, Theorem~\ref{thm:sld-to-qss} implies that $Q_{ss}(\mathcal{N})>0$.
\end{proof}

The connection between the positive $Q_{ss}$ and anti-degradability is nicely illustrated by the qubit depolarising channel $\mathcal{D}_q$. For simplicity, we choose $\mathbf{n}=\mathbf{e}_3$, and on the anti-degradable boundary $q=\frac{1}{3}$ (recall $q\in[0,\frac{4}{3}]$), $t_i=\frac{1}{2}\:\forall i$. By \eqref{ex: qubitstatetangent1}, \eqref{ex: qubitstatetangent2}, this gives:
\begin{equation*}
    \eta_\pm = \frac{1}{4}\left(I\pm \frac{1}{2}\sigma_3\right),\quad K=\sigma_1+i\sigma_2
\end{equation*}
In other words,
\begin{equation}
    \eta = \frac{1}{4}\left(I+\frac{1}{2}\sigma_3\otimes\sigma_3\right),\quad X =\frac{1}{2}\left(\sigma_1\otimes\sigma_1-\sigma_2\otimes\sigma_2\right)
\end{equation}
The following exact SLD gap can be calculated for each $q=\frac{4p}{3}$:
\begin{equation*}
    \Delta_\mathrm{SLD}^{(q)}(X|\eta)=\frac{16(1-3q)(3-2q)}{3(3-q)}\equiv\frac{16(1-4p)(9-8p)}{3(9-4p)},
\end{equation*}
which is strictly positive iff $q\in \left[0,\frac{1}{3}\right)$, i.e. $p\in \left[0,\frac{1}{4}\right)$ -- this is the non-anti-degradable region of the depolarising channel. This is expected because this fixed state-tangent pair is constructed at the anti-degradable boundary, independent of $q$ as long as $\mathcal{D}_q$ is not anti-degradable.  \\

\textbf{Remark.} While the state-tangent pairs generally don't have to, $\eta$ and $X$ commute. $\mathcal{D}_q$ preserves the commutativity of this state-tangent pair (as $\operatorname{Tr}_A\eta=\frac{I}{2},\operatorname{Tr}_A X=0$), so its output SLD is the same across all Fisher informations. On the other hand, $\mathcal{D}_q^c$ does not usually preserve commutativity; but the SLD is the smallest of all Fisher informations, so in fact it gives the largest Fisher information gap.

\section{Using Symmetric Channels Near an Anti-Degradable Boundary}\label{sec: antidegboundarydivergence}
The optimisation problem for the unassisted quantum capacity may require multiple copies of the quantum channel $\mathcal{N}$, to yield a positive coherent information, $I_c(\mathcal{N}^{\otimes n})>0$. \cite{cubitt2015unbounded} constructed a family of quantum channels $\{\mathcal{N}_n\}_n$ from PPT entanglement-binding channels and an erasure channel, such that for any $n$, $I_c(\mathcal{N}_n^{\otimes n})=0$ despite $Q(\mathcal{N}_n)>0$. Therefore, an arbitrarily large number of channel copies is sometimes necessary to yield a positive coherent information.

Unlike the unassisted quantum capacity, the optimisation problem \eqref{eq: singleletter1} for the $Q_{ss}$ does not allow multiple uses of the quantum channel. Instead, one considers a single use of the quantum channel and the variable output Hilbert space dimension $d=d_F$ of a symmetric side channel, $\mathcal{A}_d$. In this section, we present a solution to the analagous question: is a large $d$ sometimes necessary to yield positive $\mathcal{Q}_d:=I_c(\mathcal{N\otimes\mathcal{A}}_d)$? The answer is yes. We find examples on the anti-degradable boundary of quantum channels. We deal with all of the extremal Fisher informations to solve this problem, using reductions that become possible by considering full Kraus rank quantum channels.

\subsection{The Divergent Behaviour for all Boundary Full Kraus Rank Channels}\label{sec: FKRboundarydivergence}
For a quantum channel $\mathcal{N}$ in the convex subset of anti-degradable channels, $Q_\mathrm{ss}(\mathcal{N})=0$, so no symmetric-side channel will allow for quantum communication. This is also true for channels on the boundary, since this subset is closed. However, there may be quantum channels $\mathcal{M}$ near the boundary whose assisted capacity is positive, $Q_\mathrm{ss}(\mathcal{M})>0$. In the qubit setting, we just saw in Section~\ref{sec: qubits} that this will happen. Immediately, we encounter a subtlety: the qubit dephasing channel, \[\mathcal{Z}_p:\rho\mapsto(1-p)\rho+p\sigma_3\rho\sigma_3,\quad p\in[0,1],\] is degradable for $p\in[0,1/2)\cup (1/2,1]$ but anti-degradable for $p=1/2$. For $p\neq1/2$, a positive coherent information is attained without any symmetric side channel, $Q_\mathrm{ss}(\mathcal{Z}_p)=I_c(\mathcal{Z}_p)=1-h_2(p)>0$. 

We avert this by looking at full Kraus rank quantum channels on the anti-degradable boundary, like some depolarising channels.
Our goal in this subsection is to prove the following qualitative result:
\begin{theorem}\label{thm: divergentdim}
    Fix an anti-degradable, full Kraus rank quantum channel $\mathcal{N}:\mathcal{B}(\mathcal{H}_A)\to\mathcal{B}(\mathcal{H}_B)$. For every $d$, there exists an $r_d>0$ such that
    \begin{equation*}
        \|\mathcal{M}-\mathcal{N}\|_\diamond\leq r_d\implies \Qd(\mathcal{M})=0
    \end{equation*}
    Consequently, any sequence of quantum channels $\mathcal{N}_n\to \mathcal{N}$ with $Q^{(d_n)}_{ss}(\mathcal{N}_n)>0$ requires $d_n\to\infty$.
\end{theorem}
\textbf{Remark.} Indeed, suppose there existed a sequence of quantum channels $\mathcal{N}_n\to\mathcal{N},\mathcal{Q}^{(d_n)}_{ss}(\mathcal{N}_n)>0$ but $d_n<D$ for some constant $D\in\mathbb{N}$. For $r_D>0$ as above, there is a sufficiently large $n$ such that $\|\mathcal{N}_n-\mathcal{N}\|_\diamond\leq r_D$. This implies $\mathcal{Q}^{(d_n)}_{ss}(\mathcal{N}_n)\leq\mathcal{Q}^{(D)}_{ss}(\mathcal{N}_n)=0$, resulting in a contradiction. 

We henceforth fix an anti-degradable, full Kraus rank quantum channel $\mathcal{N}:\mathcal{B}(\mathcal{H}_A)\to\mathcal{B}(\mathcal{H}_B)$, and we study the $Q_{ss}$ of a variable quantum channel $\mathcal{M}:\mathcal{B}(\mathcal{H}_A)\to\mathcal{B}(\mathcal{H}_B)$ in its neighbourhood, $\mathcal{M}\neq\mathcal{N}$. This subsection will guide the reader through two key reductions that lead to this solution.
\begin{enumerate}
    \item An inequality about the gaps in the BKM Fisher information suffices to give $Q_{ss}(\mathcal{M})=0$. Further, the following identity:
    \begin{equation}
        I_\mathrm{BKM}(X|\rho)=\int_0^1 I_t(X|\rho)\:dt.
    \end{equation}
    reduces this to a sufficient condition in terms of the gaps in the extremal Fisher information, $I_t$.
    \item Dealing with all of the extremal Fisher informations is difficult. To show the aforementioned sufficient condition, we use the fact $\mathcal{N}$ is full Kraus rank to reduce the problem further to a family of \textit{modified Fisher informations} that are closely related to the RLD Fisher information.
\end{enumerate}

\subsubsection{Reduction to the Extremal Fisher Informations}
We will consider states $\rho_{AFG}$ that are symmetric in $F,G$, with a pure-state ensemble $\{p_x,\ket{\phi_x}\bra{\phi_x}\}$ that is also symmetric in $F,G$. We take $d=\dim\mathcal{H}_F=\dim\mathcal{H}_G$. Let $\varphi_x:=\mathcal{M}(\ket{\phi_x}\bra{\phi_x})$, and from these we define the input and output Holevo quantities respectively:
\[\chi_{AF}:=\chi(\{p_x,(\phi_x)_{AF}\}), \quad \chi_{F}:=\chi(\{p_x,(\phi_x)_{F}\})\]
\[\chi_{BF}^\mathcal{M}:=\chi(\{p_x,(\varphi_x)_{BF}\}), \quad \chi_{EF}^\mathcal{M}:=\chi(\{p_x,(\varphi_x)_{EF}\})\]
In fact, the difference $(\chi_{BF}^\mathcal{M}-\chi_{EF}^\mathcal{M})(\rho)=S(BF)_\rho-S(EF)_\rho$ is independent of the choice of ensemble since by purity and symmetry, $S(BF)_{\phi_x}=S(EF)_{\phi_x}$. 

The relevant forms of the $Q_{ss}$ are \eqref{eq: singleletter2} and \eqref{eq: QssHolevo}:
\begin{equation*}
    Q_{ss}(\mathcal{M})=\sup_{\substack{\{p_x,\ket{\phi_x}\bra{\phi_x}\}_x\\ F\leftrightarrow G}}[\chi_{BF}^\mathcal{M}-\chi_{EF}^\mathcal{M}]=\sup_{\rho_{AFG}, \:F\leftrightarrow G}[S(BF)_\rho-S(EF)_\rho].
\end{equation*}
By the data-processing inequality (w.r.t. partial trace) for the Holevo quantity, $(\chi_{AF}-\chi_F)(\rho)\equiv S(A|F)_\rho\geq 0$. This offers a convenient quantity to compare with $\chi_{BF}^\mathcal{M}-\chi_{EF}^\mathcal{M}$. In fact, for an arbitrary quantum channel $\mathcal{M}$, further applications of the data-processing inequality give 
\begin{equation}\label{eq: weakHolevo}
    \chi_{BF}^\mathcal{M}\leq\chi_{AF}\text{ and }\chi_{EF}^\mathcal{M}\geq\chi_F\implies (\chi_{BF}^\mathcal{M}-\chi_{EF}^\mathcal{M})(\rho)\leq (\chi_{AF}-\chi_F)(\rho).
\end{equation}

We are looking for a sufficient condition for a channel $\mathcal{M}$ in the neighbourhood of  $\mathcal{N}$ to have $Q^{(d)}_\mathrm{ss}(\mathcal{M})=0$, and to achieve this we strengthen \eqref{eq: weakHolevo} to an inequality with a non-positive upper bound. Ultimately, we want to find a value $c_d(\mathcal{N})>0$ such that for all such $\rho_{AFG}$, 
\begin{equation}\label{eq: strongHolevo}
    \chi_{BF}^\mathcal{N}-\chi_{EF}^\mathcal{N}\leq -c_d(\mathcal{N})(\chi_{AF}-\chi_F)\leq 0.
\end{equation}
The following theorem turns $c_d(\mathcal{N})>0$ and $\lambda(\mathcal{N}):=\lambda_\mathrm{min}(\J_{\mathcal{N}})>0$ into a positive value for $r_d$.
\begin{lemma}\label{lem: divergentdimHolevo}
    For an anti-degradable, full Kraus rank quantum channel $\mathcal{N}:\mathcal{B}(\mathcal{H}_A)\to\mathcal{B}(\mathcal{H}_B), \, \lambda(\mathcal{N})>0$, and a quantum channel $\mathcal{M}:\mathcal{B}(\mathcal{H}_A)\to\mathcal{B}(\mathcal{H}_B)$$,\mathcal{M}\neq\mathcal{N}$, with $c_d(\mathcal{N})$ satisfying \eqref{eq: strongHolevo}, we can set the following to conclude Theorem~\ref{thm: divergentdim}:
    \begin{equation*}
        r_d=\frac{\lambda(\mathcal{N}) c_d(\mathcal{N})}{d_A(1+c_d(\mathcal{N}))}>0.
    \end{equation*}
\end{lemma}
\begin{proof}
    Fix a state $\rho_{AFG}$ symmetric in $F,G,\dim \mathcal{H}_F=\dim \mathcal{H}_G=d$, and define $r_d':=\|\mathcal{M}-\mathcal{N}\|_\diamond$. 
    
    For $u\in\mathbb{R}\setminus\{0\}$, let $\J_\mathcal{K}:=\frac{\J_\mathcal{M}-(1-u)\J_\mathcal{N}}{u}\in\mathcal{B}(\mathcal{H}_{AB})$. Since $\Tr_B \J_\mathcal{K}=I_A$, by the Choi-Jamiołkowski isomorphism, this corresponds to some trace-preserving map $\mathcal{K}\in \mathcal{B}(\mathcal{H}_A,\mathcal{H}_B)$. Then,
    \begin{equation*}
        \J_\mathcal{K}= \J_\mathcal{N}-\frac{\J_\mathcal{N}-\J_\mathcal{M}}{u}\geq \left(\lambda(\mathcal{N})-\frac{r_d'\cdot d_A}{u}\right)I.
    \end{equation*}
    The $d_A$ factor comes from taking an unnormalised Choi state. Setting $u=\frac{r_d'\cdot d_A}{\lambda(\mathcal{N})}$ gives a positive $\J_\mathcal{K}$, and
    \begin{equation*}
        \J_\mathcal{K}\geq 0\implies \mathcal{K}\text{ is CPTP}.
    \end{equation*}
    For a reference (purifying) system $R$ of $\rho_{AFG}$, $\chi_{BF}^\mathcal{M}-\chi_{EF}^\mathcal{M}=S(BF)_\psi-S(EF)_\psi=-S(R|BF)_\psi$ is convex in $\mathcal{M}$. Therefore, $\mathcal{M}=(1-u)\mathcal{N}+u\mathcal{K}$ yields
    \begin{align*}
        (\chi_{BF}^\mathcal{M}-\chi_{EF}^\mathcal{M})&\leq (1-u)(\chi_{BF}^\mathcal{N}-\chi_{EF}^\mathcal{N})+u(\chi_{BF}^\mathcal{K}-\chi_{EF}^\mathcal{K})\\
        &\leq -(1-u) c_d(\mathcal{N})(\chi_{AF}-\chi_F)+u (\chi_{AF}-\chi_F)\\&=(-c_d(\mathcal{N})+u(1+c_d(\mathcal{N})))(\chi_{AF}-\chi_F).
    \end{align*}
    Therefore, setting $u=\frac{r_d'\cdot d_A}{\lambda(\mathcal{N})}\leq \frac{c_d}{1+c_d}<1$ ensures $(\chi_{BF}^\mathcal{M}-\chi_{EF}^\mathcal{M})\leq 0$. Rearranging, the following is a sufficient condition for $\mathcal{M}$ to have a non-positive rate:
    \begin{equation*}
        r_d':=\|\mathcal{M}-\mathcal{N}\|_\diamond\leq \frac{\lambda(\mathcal{N})\cdot c_d(\mathcal{N})}{d_A(1+c_d(\mathcal{N}))}\implies Q^{(d)}_{ss}(\mathcal{M})=0.
    \end{equation*}
\end{proof}

As we make our reduction to the extremal Fisher informations, it will be convenient to work with the following gaps for $\rho_{AF}\in\mathcal{D}_+(\mathcal{H}_{AF})$, $X_{AF}\in\mathcal{B}_\mathrm{sa,tr=0}(\mathcal{H}_{AF})$, which correspond to the channel $\mathcal{N}$:
\begin{align}
    \Delta(\rho_{AF}):&=S(BF)_\rho-S(EF)_\rho+c_d(\mathcal{N})(S(AF)_\rho-S(F)_\rho)\\
    \Delta_t(\rho_{AF},X_{AF}):&=I_t(X_{BF}|\rho_{BF})-I_t(X_{EF}|\rho_{EF})\label{eq: outputFishergap}\\
    \Delta_t^\mathrm{in}(\rho_{AF},X_{AF}):&=I_t(X_{AF}|\rho_{AF})-I_t(X_F|\rho_F)\label{eq: inputFishergap}
\end{align}
In the above equations, $t=0,1$ correspond to the RLD Fisher information. Again by the data processing inequality, $\Delta_t^\mathrm{in}\geq 0$ for all $t$. We now find a sufficient condition in terms of the extremal Fisher informations that gives $Q^{(d)}_\mathrm{ss}(\mathcal{M})=0$.
\begin{lemma}\label{lem: unbdd}
    For a full Kraus rank quantum channel $\mathcal{N}:\mathcal{B}(\mathcal{H}_A)\to\mathcal{B}(\mathcal{H}_B), \, \lambda(\mathcal{N})>0$ and a quantum channel $\mathcal{M}:\mathcal{B}(\mathcal{H}_A)\to\mathcal{B}(\mathcal{H}_B)$, $\mathcal{M}\neq\mathcal{N}$, if there exists a $c_d(\mathcal{N})>0$ that depends only on $\mathcal{N}$ and $d$, such that for all $\rho\in\mathcal{D}_+(\mathcal{H}_{AF}), \, X\in\mathcal{B}_{\rm{sa,tr=0}}(\mathcal{H}_{AF})$:
    \begin{equation}\label{eq: divergentdimconditionFisher}
        \int_0^1\Delta_t(\rho,X)\:dt\leq-c_d(\mathcal{N})\int_0^1 \Delta_t^\mathrm{in}(\rho,X)\: dt,
    \end{equation}
    then for all $\rho\in\mathcal{D}(\mathcal{H}_{AFG})$ that is FG-symmetric:
    \begin{equation*}
        \Delta(\rho_{AF})\leq0,\quad \text{i.e. }(\chi_{BF}^\mathcal{N}-\chi_{EF}^\mathcal{N})(\rho_{AF})\leq -c_d(\mathcal{N})(\chi_{AF}-\chi_F)(\rho_{AF}).
    \end{equation*}
    Consequently, by Lemma~\ref{lem: divergentdimHolevo}, $r_d=\frac{\lambda(\mathcal{N})\cdot c_d(\mathcal{N})}{d_A(1+c_d(\mathcal{N}))}$ gives:
    \begin{equation*}
        \|\mathcal{M}-\mathcal{N}\|_\diamond\leq r_d\implies Q^{(d)}_{ss}(\mathcal{M})=0.
    \end{equation*}
\end{lemma}
\begin{proof}$ $\\
    Let $\rho_{AF}\in\mathcal{D}_+(\mathcal{H}_{AF}),X_{AF}\in\mathcal{B}_{\mathrm{sa},tr=0}(\mathcal{H}_{AF})$. For sufficiently small $\gamma$, we can take the perturbed state:
    \begin{equation*}
        \sigma_\gamma:=\rho_{AF}+\gamma X_{AF}\in\mathcal{D}_+(\mathcal{H}_{AF}).
    \end{equation*}
    Recall \eqref{eq: entropytaylor} and \eqref{eq: BKMintegral}, then by \eqref{eq: divergentdimconditionFisher},
    \begin{align*}
        \left.\frac{d^2}{d\gamma^2}\right|_{\gamma=0}\frac{\Delta(\rho_\gamma)}{\log e}&=-\kappa_\mathrm{BKM}(X_{BF}|\rho_{BF})+\kappa_\mathrm{BKM}(X_{EF}|\rho_{EF})-c_d(\kappa_\mathrm{BKM}(X_{AF}|\rho_{AF})-\kappa_\mathrm{BKM}(X_F|\rho_F))\\
        &=-\int_0^1 \Delta_t(\rho_{AF},X_{AF})\:dt-c_d\int_0^1 \Delta_t^\mathrm{in}(\rho_{AF},X_{AF})\:dt \geq 0.
    \end{align*}
    Therefore, $\Delta$ is convex at every point in the interior, $\rho_{AF}\in\mathcal{D}_+(\mathcal{H}_{AF})$, and by continuity, $\Delta$ is convex on the whole of $\mathcal{D}(\mathcal{H}_{AF})$ (perturb all of the states in the convex combination by $\delta I$ for positive-definiteness and take $\delta\to 0^+$, normalisation is unnecessary). 
    
    Consider now an ensemble of pure, $FG$-symmetric states, $\{p_x,\ket{\phi_x}\bra{\phi_x}\},\ket{\phi_x}\in\mathcal{H}_{AFG}$ and the mixed state $\rho=\sum_x p_x\ket{\phi_x}\bra{\phi_x}$. The pure $FG$-symmetric states have $\Delta(\ket{\phi_x}\bra{\phi_x})=0$ because:
    \begin{equation*}
        S(BF)_{\phi_x}=S(EG)_{\phi_x}=S(EF)_{\phi_x},\quad S(AF)_{\phi_x}=S(G)_{\phi_x}=S(F)_{\phi_x}.
    \end{equation*}
    This means that $\Delta(\rho_{AF})$ can be expressed in terms of the Holevo quantity, and by convexity of $\Delta$:
    \begin{equation*}
        \Delta(\rho)=\Delta(\rho)-\sum_x p_x\Delta(\ket{\phi_x}\bra{\phi_x})\equiv (\chi_{BF}^\mathcal{N}-\chi_{EF}^\mathcal{N})(\rho_{AF})+c_d(\chi_{AF}-\chi_F)(\rho_{AF})\leq 0
    \end{equation*}
\end{proof}
\textbf{Remark.} 
Although the capacity optimisation \eqref{eq: singleletter2} is restricted to the $AF$-marginals of the $FG$-symmetric states $\rho_{AFG}$, it suffices to establish the Fisher information inequality \eqref{eq: divergentdimconditionFisher} for all full rank states \(\rho_{AF}\) and all traceless Hermitian perturbations \(X_{AF}\). We henceforth prove this stronger sufficient condition without requiring these pairs to admit symmetric extensions.

\subsubsection{Reduction to the RLD Fisher Information}
We now make a reduction based on an observation that, for $c(\mathcal{N}):=d_B\lambda(\mathcal{N})$, the RLD Fisher information gap satisfies (recall the notation in \eqref{eq: outputFishergap}, \eqref{eq: inputFishergap}):
\begin{equation}\label{eq: RLDgapcondition}
    \Delta_0(\rho,X)\leq-\frac{c(\mathcal{N})^2}{2}\Delta_0^\mathrm{in}(\rho,X).
\end{equation}
See Lemma~\ref{lem: modifiedgapcondition} for a proof in a more general setting. $\frac{c(\mathcal{N})^2}{2}>0$ is independent of $d$. The point is that another extremal Fisher information satisfies this inequality too, provided it behaves sufficiently similar to the RLD (in a sense that will be later explained). The intervals in $t$, which don't give an extremal Fisher information sufficiently similar to the RLD, collectively give a lower bound in terms of a $d$-dependent constant, by taking the integral w.r.t. $t$ (see Lemma~\ref{lem: collectivelowerbound}). This results in \eqref{eq: divergentdimconditionFisher}.

It helps to reinterpret the extremal Fisher informations. For a matrix $T\in\mathcal{B}(\H_F)$ with entries $T_{ij}\in [0,1]$ in the eigenbasis of $\rho_F$, we define the associated Schur product superoperators $\widetilde{T}(W):=(T_{ij})_{ij}\odot W$, $\widetilde{T}'(W):=(1_F-\widetilde{T})(W)=(1-T_{ij})_{ij}\odot W$, noting $1_F\equiv (1)_{ij}\odot $.
We will use a superoperator, based on $\eta\in\mathcal{B}_{++}(\mathcal{H}_{AF})$, that resembles $\Gamma_{t,\eta}^\mathrm{arith}:=(1-t)L_\eta+tR_\eta$:
\begin{equation*}
    K_T(\eta)=(1_A\otimes \widetilde{T}'^{1/2})L_\eta (1_A\otimes \widetilde{T}'^{1/2})+(1_A\otimes \widetilde{T}^{1/2})R_{\eta}(1_A\otimes \widetilde{T}^{1/2}).
\end{equation*}
We will use an abuse of notation $\widetilde{T}^{1/2}\equiv1_A\otimes \widetilde{T}^{1/2}$, etc. 

The \emph{modified Fisher information} is the following:
\begin{align}
    I_T(Z|\eta)&=\langle Z,K_T^{-1}(\eta)(Z)\rangle_\mathrm{HS} \nonumber \\
    &=\sup_{C\in\mathcal{B}(\mathcal{H}_{AF})} 2\operatorname{Re}\langle Z,C\rangle_\mathrm{HS}-\langle C,K_T(\eta)(C)\rangle_\mathrm{HS}\label{eq: modifiedFishervariationalform}
\end{align}
One observation is that, like the ordinary Fisher information, it satisfies the following:
\begin{proposition}\label{prop: propertiesmodFisher}
    Fix any $T\in\mathcal{B}(\mathcal{H}_F)$ with entries $T_{ij}\in[0,1]$ w.r.t. some basis. For any completely positive, trace-non-increasing map $\mathcal{N}:\mathcal{B}(\mathcal{H}_A)\to\mathcal{B}(\mathcal{H}_B)$, $\eta\in\mathcal{B}_{++}(\mathcal{H}_{AF})$, $Z\in\mathcal{B}(\mathcal{H}_{AF})$ and constant $c\in\mathbb{R}^+$:
    \begin{align}
        I_T((1_F\otimes\mathcal{N})(Z)|(1_F\otimes\mathcal{N})(\eta))&\leq I_T(Z|\eta)\label{eq: modifiedmonotonicity}\\
        I_T(cZ|c\eta)&=cI_T(Z|\eta).\label{eq: modifiedscaling}
    \end{align}
\end{proposition}
\begin{proof}
    \eqref{eq: modifiedscaling} is clear by substitution. For the \eqref{eq: modifiedmonotonicity}, we use the variational form \eqref{eq: modifiedFishervariationalform} of $I_T$.
    
    Since $\mathcal{N}^*$ is a Schwarz map, \[(1_F\otimes\mathcal{N}^*)(C)(1_F\otimes\mathcal{N}^*)(C)^*\leq(1_F\otimes\mathcal{N}^*)(CC^*).\] By cyclicity of trace, the definition of the channel's adjoint and the positivity of $\eta$:
    \begin{align*}
        \langle C,K_T((1_F\otimes\mathcal{N})(\eta))(C)\rangle_\mathrm{HS}&=\Tr \eta[(1_F\otimes\mathcal{N}^*)(\widetilde{T}'^{\frac{1}{2}}C(\widetilde{T}'^{\frac{1}{2}}C)^*)+(1_F\otimes\mathcal{N}^*)((\widetilde{T}^{\frac{1}{2}}C)^*\widetilde{T}^{\frac{1}{2}}C)]\\
        &\geq\Tr \eta[(1_F\otimes\mathcal{N}^*)(\widetilde{T}'^{\frac{1}{2}}C)\cdot(1_F\otimes\mathcal{N}^*)(\widetilde{T}'^{\frac{1}{2}}C)^*\\
        &\qquad\qquad\qquad\qquad+(1_F\otimes\mathcal{N}^*)(\widetilde{T}^{\frac{1}{2}}C)^*\cdot(1_F\otimes\mathcal{N}^*)(\widetilde{T}^{\frac{1}{2}}C)]\\&= \langle (1_F\otimes\mathcal{N}^*)(C),K_T(\eta)((1_F\otimes\mathcal{N}^*)(C))\rangle_\mathrm{HS}.
    \end{align*}
    In the variational form of $I_T((1_F\otimes\mathcal{N})(Z)|(1_F\otimes\mathcal{N})(\eta))$, move the channel to its adjoint in the linear term and apply the preceding inequality to the quadratic term. This yields
    \begin{align*}
        I_T((1_F\otimes\mathcal{N})(Z)|(1_F\otimes\mathcal{N})(\eta))&=\sup_{C'\in\mathcal{B}(\mathcal{H}_{BF})} 2\operatorname{Re}\langle Z,(1_F\otimes\mathcal{N}^*)(C')\rangle_\mathrm{HS}-\langle C',K_T((1_F\otimes\mathcal{N})(\eta))(C')\rangle_\mathrm{HS}\\
        &\leq \sup_{C'\in\mathcal{B}(\mathcal{H}_{BF})} 2\operatorname{Re}\langle Z,(1_F\otimes\mathcal{N}^*)(C')\rangle_\mathrm{HS}\\&\qquad\qquad\qquad\qquad\qquad-\langle (1_F\otimes\mathcal{N}^*)(C'),K_T(\eta)((1_F\otimes\mathcal{N}^*)(C'))\rangle_\mathrm{HS}\\
        &\leq \sup_{C\in\mathcal{B}(\mathcal{H}_{AF})} 2\operatorname{Re}\langle Z,C\rangle_\mathrm{HS}-\langle C,K_T(\eta)(C)\rangle_\mathrm{HS} \\&= I_T(Z|\eta)
    \end{align*}
\end{proof}
\textbf{Remark.} We required $T$ to have positive entries to ensure it defines a positive superoperator $K_T$. This is why we kept $T_{ij}\in[0,1]$.

Recall, there are different notions of mean superoperators, which we will use, for $\sigma\in\mathcal{B}_{++}(\mathcal{H}),t\in[0,1]$:
\begin{align*}
    \Gamma^\mathrm{arith}(t,\sigma)&=(1-t)L_\sigma+tR_\sigma\\
    \Gamma^\mathrm{harm}(t,\sigma)&=[tL_\sigma^{-1}+(1-t)R_\sigma^{-1}]^{-1}\\
    \Gamma^\mathrm{geom}(\sigma)&=L_\sigma^{1/2}R_\sigma^{1/2}\\
    \Gamma'(t,\sigma)&=(\Gamma^\mathrm{harm})(t,\sigma)^{1/2}\circ\Gamma^\mathrm{geom}(\sigma)^{-1}
\end{align*}

We use subscripts to imply which systems these superoperators act on; implicitly, they act as the identity everywhere else. The following results re-interpret the extremal Fisher informations and their input gaps as modified Fisher informations, bringing us back to the context of our problem. 

\begin{lemma}[Rewriting Fisher Informations]\label{lem: rewriteFisher}
    For any $t\in[0,1], \, \rho\in\mathcal{D}_+(\mathcal{H}_{AF}), \, X\in\mathcal{B}(\mathcal{H}_{AF})$, let $\rho_F = \sum_i d_i \ketbra{i}{i}$, and define $Y_t=\Gamma'(t,\rho_F)(X)\in\mathcal{B}(\mathcal{H}_{AF})$ and $\eta=\Gamma^\mathrm{geom}(\rho_F)^{-1}\rho_{AF}\in\mathcal{B}_{++}(\mathcal{H}_{AF})$. Then, with $T$ taken in the eigenbasis $\{ \ket{i} \}_i$ of $\rho_F$,
    \begin{equation*}
        I_t(X|\rho)=I_T(Y_t|\eta),\quad T_{ij}(t)=\frac{td_j}{(1-t)d_i+td_j}.
    \end{equation*}
\end{lemma}
\begin{proof}
    Making the change of variables,
    \begin{align*}
        I_t(X|\rho)&=\left\langle X,\Gamma^\mathrm{arith}(t,\rho)^{-1}(X)\right\rangle_\mathrm{HS}\\&=\left\langle Y_t,\Gamma'(t,\rho_F)^{-1}\cdot\Gamma^\mathrm{arith}(t,\Gamma^\mathrm{geom}(\rho_F)(\eta))^{-1}\cdot \Gamma'(t,\rho_F)^{-1}(Y_t)\right\rangle_\mathrm{HS}
    \end{align*}
    Consider that left and right multiplication by $\rho_F$ correspond to entrywise products in the eigenbasis by $d_i$ and $d_j$ respectively to the $(i,j)$ component of a matrix. In other words,
    \begin{align*}
        \Gamma'(t,\rho_F)&=\left(\sqrt{\frac{d_id_j}{(1-t)d_i+td_j}}\right)_{ij}\odot\left(\frac{1}{\sqrt{d_id_j}}\right)_{ij}\odot=\left(\frac{1}{\sqrt{(1-t)d_i+td_j}}\right)_{ij}\odot\\
        \Gamma^\mathrm{arith}(t,\Gamma^\mathrm{geom}(\rho_F)\cdot\eta)&=(\sqrt{(1-t)d_i})_{ij}\odot L_\eta\circ(\sqrt{(1-t)d_i})_{ij}\odot+(\sqrt{td_j})_{ij}\odot R_\eta\circ(\sqrt{td_j})_{ij}\odot
    \end{align*}
    
    Therefore, we can conclude that for $(T_{ij})_{ij}=\left(\frac{td_j}{(1-t)d_i+td_j}\right)_{ij}$:
    \begin{align*}
        I_t(X|\rho)=\left\langle Y_t,K_T(\eta)^{-1}(Y_t)\right\rangle_\mathrm{HS}=I_T(Y_t|\eta)
    \end{align*}
\end{proof}
\textbf{Remark.} $\rho$ was rescaled into $\eta$, which has $\eta_F=I_F$, so $\eta\leq d_A I$. $X$ was rescaled to $Y_t$ to ensure the entries $(T_{ij})_{ij}$ lie in $[0,1]$. 

We can thus write the Fisher information gaps in terms of these modified Fisher informations.
\begin{corollary}[Completing the Square]\label{cor: completethesquare}
    For a state $\rho\in\mathcal{D}_+(\mathcal{H}_{AF}), \, X\in\mathcal{B}_\mathrm{sa,tr=0}(\mathcal{H}_{AF})$, define $\omega_t=\Gamma^\mathrm{arith}(t,\rho_F)^{-1}(X_F)$ and $X_t=X-\Gamma^\mathrm{arith}(t,\rho)(I_A\otimes \omega_t)$. Then:
    \begin{equation*}
        \Delta_t^\mathrm{in}(\rho,X)=I_t(X_t|\rho),\quad \Delta_t(\rho,X)=\Delta_t(\rho,X_t) 
    \end{equation*}
    Further, we set $Y_t=\Gamma'(t,\rho_F)(X_t)$ and $\eta=\Gamma^\mathrm{geom}(I_A\otimes\rho_F)^{-1}(\rho)$. Then for $[T_{ij}(t)]_{ij}=\left[\frac{td_j}{(1-t)d_i+td_j}\right]_{ij}$,
    \begin{equation*}
        \Delta_t^\mathrm{in}(\rho,X)=I_T(Y_t|\eta),\quad \Delta_t(\rho,X)=I_T(1_F\otimes\mathcal{N}(Y_t)|1_F\otimes\mathcal{N}(\eta))-I_T(1_F\otimes\mathcal{N}^c(Y_t)|1_F\otimes\mathcal{N}^c(\eta)). 
    \end{equation*}
\end{corollary}
\begin{proof}
    We essentially complete the square; in other words,
    \begin{align*}
        I_t(X_t|\rho)&=\left\langle X_t,\Gamma^\mathrm{arith}(t,\rho)^{-1}(X_t)\right\rangle_\mathrm{HS}\\
        &=\left\langle X, \Gamma^\mathrm{arith}(t,\rho)^{-1}(X)\right\rangle_\mathrm{HS}-2\operatorname{Re}\:\langle I_A\otimes \omega_t,X\rangle_\mathrm{HS}+\langle I_A\otimes\omega_t,\Gamma^\mathrm{arith}(t,\rho)(I_A\otimes\omega_t)\rangle_\mathrm{HS}\\
        &=\left\langle X, \Gamma^\mathrm{arith}(t,\rho)^{-1}(X)\right\rangle_\mathrm{HS}-\left\langle X_F,\Gamma^\mathrm{arith}(t,\rho_F)^{-1}(X_F)\right\rangle_\mathrm{HS}\\
        &=I_t(X|\rho)-I_t(X_F|\rho_F)=\Delta_t^\mathrm{in}(\rho,X).
    \end{align*}
    By the same idea, and using the fact that $\Gamma'(t,\rho_F)$ commutes with $\mathcal{N},\mathcal{N}^c$:
    \begin{align*}
        \Delta_t(\rho,X)&=\Delta_t^\mathrm{in}(1_F\otimes\mathcal{N}(\rho),1_F\otimes\mathcal{N}(X))-\Delta_t^\mathrm{in}(1_F\otimes\mathcal{N}^c(\rho),1_F\otimes\mathcal{N}^c(X))\\
        &=\Delta_t^\mathrm{in}(1_F\otimes\mathcal{N}(\rho),1_F\otimes\mathcal{N}(X_t))-\Delta_t^\mathrm{in}(1_F\otimes\mathcal{N}^c(\rho),1_F\otimes\mathcal{N}^c(X_t))\\
        &=I_T(1_F\otimes\mathcal{N}(Y_t)|1_F\otimes\mathcal{N}(\eta))-I_T(1_F\otimes\mathcal{N}^c(Y_t)|\mathcal{N}^c(\eta))
    \end{align*}
\end{proof}
\textbf{Remark.} Observe that we take $(Y_t)_F= (X_t)_F=0$; some properties that we want to prove about the modified Fisher informations will require this.

So far, we have reinterpreted extremal Fisher informations as these modified Fisher informations. Our next couple of results develop the connection to the RLD Fisher information, at least for $T_{ij}\approx0,1$. Such cases of the modified Fisher information inherit the properties and the gap condition \eqref{eq: RLDgapcondition} of the RLD. 

We will begin to work with the complementary channel $\mathcal{N}^c$. It is important to recognise that the complementary channel is injective if $\mathcal{N}$ has full Kraus rank and it can be expressed in terms of an invertible operator $M$. Since $\mathcal{N}$ is full Kraus rank, we write the minimal Kraus representation:
\begin{equation*}
    \mathcal{N}(\rho)=\sum_{i=1}^{d_Ad_B} K_i\sigma K_i^*,\qquad K_i\in\mathcal{B}(\mathcal{H}_A,\mathcal{H}_B),\forall\sigma\in\mathcal{D}_+(\mathcal{H}_A).
\end{equation*}
We define the matrix $M:\mathcal{H}_{AB}\to\mathcal{H}_E,M_{i,(a,b)}=(K_i)_{ba}$ w.r.t. bases $\{\ket{a}\}_a$ of $\mathcal{H}_A$ and $\{\ket{b}\}_b$ of $\mathcal{H}_B$:
\begin{align}
    \mathcal{N}^c(\sigma)&=\sum_{i,j}\operatorname{Tr}(K_i\sigma K_j^*)\ket{i}\bra{j}=\sum_{ij}\sum_{klm}(K_i)_{kl}\sigma_{lm}{(\overline{K_j})}_{km}\ket{i}\bra{j}\nonumber\\
    &=\sum_{ij}\sum_{klm} M_{i,(l,k)}\sigma_{lm}\overline{M}_{j,(m,k)}\ket{i}\bra{j}=M(\sigma\otimes I_B)M^*\label{eq: complementaryformula}
\end{align}
$M$ is invertible, because $\{\operatorname{vec}K_i\}_i$ form a basis for $\mathcal{H}_{AB}$ by the minimality of the Kraus representation. 
\begin{lemma}\label{lem: modifiedFishercomplementary}
    For any full Kraus rank quantum channel $\mathcal{N}:\mathcal{B}(\mathcal{H}_A)\to\mathcal{B}(\mathcal{H}_B)$, the RLD Fisher information is preserved by the complementary channel $\mathcal{N}^c$:
    \begin{equation*}
        I_\mathrm{RLD}(1_F\otimes\mathcal{N}^c(X)|1_F\otimes\mathcal{N}^c(\rho))=I_\mathrm{RLD}(X|\rho)\quad \forall \rho\in\mathcal{D}_+(\mathcal{H}_{AF}), \, X\in\mathcal{B}_\mathrm{sa,tr=0}(\mathcal{H}_{AF}).
    \end{equation*}
    For some $\rho_F\in\mathcal{D}_+(\mathcal{H}_{F})$, let $T\in\mathcal{B}(\mathcal{H}_F)$ s.t. its entries are binary in the eigenbasis, $T_{ij}\in\{0,1\}$. In this case, $I_T$ is a sum of RLD Fisher informations, so:
    \begin{equation*}
        I_T(1_F\otimes\mathcal{N}^c(Z)|1_F\otimes\mathcal{N}^c(\eta))=I_T(Z|\eta)\quad \forall Z\in\mathcal{B}(\mathcal{H}_{AF}), \, \eta\in\mathcal{B}_{++}(\mathcal{H}_{AF}).
    \end{equation*}
\end{lemma}
\begin{proof}
    For the first part, we can use \eqref{eq: complementaryformula} to calculate the environment RLD ($I_\mathrm{RLD}(Z|\rho):=\operatorname{Tr} Z^*\rho^{-1}Z$):
    \begin{align*}
        \mathcal{N}^c(Z)^*\mathcal{N}^c(\rho)^{-1}\mathcal{N}^c(Z)&=M(Z^*\otimes I_B)M^*(M^*)^{-1}(\rho^{-1}\otimes I_B) M^{-1}M(Z\otimes I_B)M^*\\&=M(Z^*\rho^{-1}Z\otimes I_B)M^*=\mathcal{N}^c(Z^*\rho^{-1}Z).
    \end{align*}
    Since $\mathcal{N}^c$ is trace-preserving, it is immediate that $I_\mathrm{RLD}(\mathcal{N}^c(Z)|\mathcal{N}^c(\rho))=I_\mathrm{RLD}(Z|\rho)$.
    
    To generalise to the modified Fisher informations, the variational form is again useful:
    \begin{equation*}
        I_T(Z|\eta)=\sup_{C\in\mathcal{B}(\mathcal{H}_{AF})} 2\operatorname{Re}\langle Z,C\rangle_\mathrm{HS}-\langle C,K_T(\eta)(C)\rangle_\mathrm{HS}
    \end{equation*}
    By the definition of $K_T$, we know that $\langle C,K_T(\eta)(C)\rangle_\mathrm{HS}$ decomposes into two parts:
    \begin{align}
        \langle C,K_T(\eta)(C)\rangle_\mathrm{HS}&=\left\langle\widetilde{T}'^{1/2}C,\eta \widetilde{T}'^{1/2}C\right\rangle_\mathrm{HS}+\left\langle( \widetilde{T}^{1/2}C)^*,\eta (\widetilde{T}^{1/2}C)^*\right\rangle_\mathrm{HS}\label{eq: decompK_T} 
    \end{align}
    Write $\eta = \sum_{ij} \eta_{ij}\otimes \ket{i}\bra{j}_F, \, C=\sum_{ij}C_{ij}\otimes \ket{i}\bra{j}_F$. We will decompose \eqref{eq: decompK_T} into the different blocks, giving terms which are optimised independently of each other. $T$ has binary entries that make this possible.
    
    Define $J_i=\{j:T_{ij}=1\}$, and the submatrices $C_{iJ_i}$, and $\eta_{J_i}\equiv\eta_{J_iJ_i}$. The only contributing terms in the second part of $\langle C,K_T(\eta)(C)\rangle_\mathrm{HS}$ are:
    \begin{equation*}
        \Tr C_{iJ_i}\eta_{J_i}\bar{C}_{iJ_i}
    \end{equation*}
    Similarly, we can define $I_j=\{i:T_{ij}=0\}$ and the submatrices $C_{I_j j}$ and $\eta_{I_j}\equiv \eta_{I_jI_j}$. The only contributing terms in the first part of $\langle C,K_T(\eta)(C)\rangle_\mathrm{HS}$ are:
    \begin{equation*}
        \Tr \bar{C}_{I_j j}\eta_{I_j}C_{I_j j}.
    \end{equation*}
    The optimisation over each $C_{iJ_i},C_{jI_j}$ is independent; none of the components intersect, and all of the blocks of $C$ are involved in either the first or second parts, because of how $I_j,J_i$ were defined. The supremum decomposes into terms which we recognise as the RLD Fisher information (i.e. $I_\mathrm{RLD}(X|\rho)=\sup_C 2\operatorname{Re}\langle X,C\rangle_\mathrm{HS}-\langle C,K_T(\rho)(C)\rangle_\mathrm{HS}$):
    \begin{align*}
        I_T(Z|\eta)&=\sum_i \langle Z_{iJ_i}^*,\eta_{J_i}^{-1}Z_{iJ_i}^*\rangle_\mathrm{HS}+\sum_j \langle Z_{I_j j}, \eta_{I_j}^{-1}Z_{I_j j}\rangle_\mathrm{HS}\\&\equiv \sum_i I_\mathrm{RLD}(Z_{iJ_i}^*|\eta_{J_i})+\sum_j I_\mathrm{RLD}(Z_{I_jj}|\eta_{I_j})\\
        &=\sum_i I_\mathrm{RLD}((\sum_{j\in J_i} Z_{ij}\otimes \ket{i}\bra{j}_F)^*|\eta_{J_i})+\sum_j I_\mathrm{RLD}(\sum_{i\in I_j}Z_{ij}\otimes \ket{i}\bra{j}_F|\eta_{I_j}).
    \end{align*}
    Since $I_\mathrm{RLD}$ is preserved by the action of a complementary channel, so is $I_T$. 
\end{proof}

\begin{lemma}\label{lem: propertiesfullrankModFisher}
    Fix a full rank quantum channel $\mathcal{N}:\mathcal{B}(\mathcal{H}_A)\to\mathcal{B}(\mathcal{H}_B)$, with $\lambda:=\lambda_\mathrm{min}(J_\mathcal{N})$. Define the $d_F$-independent constant $c:=d_B\lambda(\mathcal{N})$. For an arbitrary $T\in\mathcal{B}(\mathcal{H}_F)$:
    \begin{equation}\label{eq: modifiedcomplementarylower}
        I_T(1_F\otimes\mathcal{N}^c(Z)|1_F\otimes\mathcal{N}^c(\eta))\geq c I_T(Z|\eta)\quad\forall\eta\in\mathcal{B}_{++}(\mathcal{H}_{AF}),Z\in\mathcal{B}(\mathcal{H}_{AF})
    \end{equation}
    If $T_{ij}\in\{0,1\}$ for all $i,j$, w.r.t. some basis. Then for all $\eta\in\mathcal{B}_{++}(\mathcal{H}_{AF}),Z\in\mathcal{B}(\mathcal{H}_{AF})$ such that $Z_F=\Tr_A Z=0$:
    \begin{equation}\label{eq: modifiedchannelupper}
        I_T(1_F\otimes\mathcal{N}(Z)|1_F\otimes\mathcal{N}(\eta))\leq (1-c)I_T(Z|\eta).
    \end{equation}
\end{lemma}
\begin{proof}
    Recall the form \eqref{eq: complementaryformula} for the complementary channel:
    \begin{equation*}
        \mathcal{N}^c(\rho)=M(\rho\otimes I_B)M^*.
    \end{equation*}
    $M$ is invertible. Also, $M^*M=J_\mathcal{N}^T$ implies that $\lambda_\mathrm{min}(MM^*)=\lambda(\mathcal{N})=:k$. Therefore $k(MM^\dagger)^{-1}\leq I$, so we can define a partial recovery channel:
    \begin{equation*}
        \Lambda(\sigma)=k\Tr_B(M^{-1}\sigma (M^{-1})^*).
    \end{equation*}
    This is a completely positive trace non-increasing map.  By substitution, it is clear that:
    \begin{equation*}
        \Lambda (\mathcal{N}^c(\rho))=c \rho.
    \end{equation*}
    By Proposition~\ref{prop: propertiesmodFisher}, the data-processing inequality and scaling properties give:
    \begin{align*}
        I_T(\mathcal{N}^c(Z)|\mathcal{N}^c(\eta))&\geq I_T(\Lambda\circ\mathcal{N}^c(Z)|\Lambda\circ\mathcal{N}^c(\eta))\\
        &=I_T(cZ|c\eta)=cI_T(Z|\eta),
    \end{align*}
    which is the first result.

    For the second result, observe that $c\leq 1$ ($I_A=\Tr_B J_\mathcal{N}\geq d_B\lambda(\mathcal{N})I_A$) with equality iff $\mathcal{N}(\rho)=\mathcal{R}_{I_B/d_B}(\rho):=\frac{I_B}{d_B}$ for all $\rho\in\mathcal{D}(\mathcal{H}_A)$, in which case \eqref{eq: modifiedchannelupper} holds trivially. Therefore, it remains to consider the case $c<1$. Observe that there exists a quantum channel $\mathcal{N}'$, $J_{\mathcal{N}'}=\frac{J_\mathcal{N}-cI_{A'B}/d_B}{1-c}\geq 0$ s.t.
    \begin{equation*}
        \mathcal{N}=(1-c)\mathcal{N}'+c\mathcal{R}_{I_B/d_B}.
    \end{equation*}
    Observe that $1_F\otimes \mathcal{R}_{I_B/d_B}(Z)=0$ since $Z_F=0$. By the joint convexity and data-processing inequality of the RLD Fisher information, these properties are also satisfied by the modified Fisher information for any binary-entry $T$ by the proof of Lemma~\ref{lem: modifiedFishercomplementary} (or alternatively, use the variational formula \eqref{eq: modifiedFishervariationalform} and Proposition~\ref{prop: propertiesmodFisher}):
    \begin{equation*}
        I_T(\mathcal{N}(Z)|\mathcal{N}(\mathcal{\eta}))\leq (1-c)I_T(\mathcal{N}'(Z)|\mathcal{N}'(\mathcal{\eta}))\leq (1-c)I_T(Z|\eta).
    \end{equation*}
\end{proof}

\begin{lemma}\label{lem: modifiedgapcondition}
    Fix an anti-degradable, full Kraus rank quantum channel $\mathcal{N}:\mathcal{B}(\mathcal{H}_A)\to\mathcal{B}(\mathcal{H}_B)$, with $\lambda(\mathcal{N})=\lambda_\mathrm{min}(J_\mathcal{N})>0$ and $c:=d_B\lambda(\mathcal{N})$. Take an arbitrary $T\in\mathcal{B}(\mathcal{H}_F)$ with $T_{ij}\in[0,1]\:\forall i,j$ in some basis. For each finite $d=d_F$, there is a uniform bound $\delta_d>0$ such that for any $\eta\in\mathcal{B}_{++}(\mathcal{H}_{AF}),\eta_F=I_F$ and $Z\in\mathcal{B}(\mathcal{H}_{AF}),Z_F=0$ and $\min\{|T_{ij}|,|1-T_{ij}|\}\leq \delta_d$:
    \begin{equation*}
        I_T(1_F\otimes\mathcal{N}^c(Z)|1_F\otimes\mathcal{N}^c(\eta))-I_T(1_F\otimes\mathcal{N}(Z)|1_F\otimes\mathcal{N}(\eta))\geq \frac{c^2}{2}I_T(Z|\eta).
    \end{equation*}
\end{lemma}
\begin{proof}$ $\\
    If $I_T(Z|\eta)=0$, then by anti-degradability (using Lemma~\ref{eq: modifiedmonotonicity}), the statement holds. 
    
    Suppose now this is not the case. We can rescale $Z$ so that WLOG, $I_T(Z|\eta)=1$.
    
    Observe that $0\leq\eta\leq d_A I$, and consequently by the operator monotonicity of $K_T$:
    \begin{equation*}
        1=I_T(Z|\eta)\geq d_A^{-1}\|Z\|_2^2\implies \|Z\|_2^2\leq d_A.
    \end{equation*}
    Now, $\eta,Z,T$ all belong to compact subsets ($\eta\in\mathcal{B}_+(\mathcal{H}_{AF})$). Assume for contradiction that no uniform $\delta_d$ works, then for all $n\in\mathcal{N}$, set $\delta_{d,n}=\frac{1}{n}$. There exists a sequence $(\eta_n,Z_n,T_n)_n$ s.t. $I_{T_n}(Z_n|\eta_n)=1$ and:
    \begin{equation}\label{eq: modifiedFishercontradiction}
        I_{T_n}(1_F\otimes \mathcal{N}^c(Z_n)|1_F\otimes \mathcal{N}^c(\eta_n))-I_{T_n}(1_F\otimes \mathcal{N}(Z_n)|1_F\otimes \mathcal{N}(\eta_n))< \frac{c^2}{2}, \quad\min\{|T_{ij}|,|1-T_{ij}|\}\leq \frac{1}{n}\:\forall i,j.
    \end{equation}
    By compactness, there exists a convergent subsequence $(\eta_{n_m},Z_{n_m},T_{n_m})_m\to(\eta_*,Z_*,T_*)$. Let $r=I_{T_*}(Z_*|\eta_*)\leq 1$. With the lower semi-continuity of $I_T$ in mind (because of \eqref{eq: modifiedFishervariationalform}), and using \eqref{eq: modifiedcomplementarylower}, the complementary channel output gives:
    \begin{align*}
        \liminf_{m\to\infty}& I_{T_{n_m}}(1_F\otimes \mathcal{N}^c(Z_{n_m})|1_F\otimes \mathcal{N}^c(\eta_{n_m}))\equiv\liminf_{m\to\infty} I_{T_{n_m}}(Z_{n_m}|\eta_{n_m})\geq I_{T_*}(Z_*|\eta_*)=r\\
        \liminf_{m\to\infty}& I_{T_{n_m}}(1_F\otimes \mathcal{N}^c(Z_{n_m})|1_F\otimes \mathcal{N}^c(\eta_{n_m}))\geq \liminf_{n\to\infty} c=c
    \end{align*}
    Observe $1_F\otimes \mathcal{N}(\eta_{n})
    \geq\lambda(\mathcal{N})I>0$. This makes $I_{T_{n_m}}$ continuous on the channel output. By \eqref{eq: modifiedchannelupper}:
    \begin{equation*}
        \lim_{m\to\infty} I_{T_{n_m}}(1_F\otimes \mathcal{N}(Z_{n_m})|1_F\otimes \mathcal{N}(\eta_{n_m}))= I_{T_*}(1_F\otimes \mathcal{N}(Z_*)|1_F\otimes \mathcal{N}(\eta_*))\leq (1-c)r
    \end{equation*}
    Therefore, 
    \begin{equation*}
        \liminf_{m\to\infty} I_{T_{n_m}}(1_F\otimes \mathcal{N}^c(Z_{n_m})|1_F\otimes \mathcal{N}^c(\eta_{n_m}))-I_{T_{n_m}}(1_F\otimes \mathcal{N}(Z_{n_m})|1_F\otimes \mathcal{N}(\eta_{n_m}))\geq \max\{r,c\}-(1-c)r\geq c^2.
    \end{equation*}
    The inequality follows by considering the cases $c\leq r$ and $r\leq c$ separately. However, this contradicts \eqref{eq: modifiedFishercontradiction}. There must exist a uniform bound $\delta_d$, depending only on $d$ and $\mathcal{N}$.
\end{proof}
\textbf{Remark.} Combining Corollary~\ref{cor: completethesquare} and Lemma~\ref{lem: propertiesfullrankModFisher} with Lemma~\ref{lem: modifiedgapcondition}, if $T_{ij}(t)=\frac{td_j}{(1-t)d_i+td_j}$ satisfies $\min\{|T_{ij}(t)|,|1-T_{ij}|\}\leq\delta_d$, then for all $\rho_{AF}\in\mathcal{D}_+(\mathcal{H}_{AF}),X_{AF}\in\mathcal{B}_\mathrm{sa,tr=0}(\mathcal{H}_{AF})$:
\begin{equation*}
    \Delta_t(\rho,X)\leq -\frac{c^2}{2}\Delta_t^\mathrm{in}(\rho,X),\quad c(\mathcal{N})=d_B\lambda(\mathcal{N}).
\end{equation*}
However, we also have to deal with the $t\in[0,1]$ that don't satisfy this condition.

We can reinterpret the extremal Fisher informations (or any Fisher information) in terms of rational polynomials, where $\rho=\sum_i \lambda_i \ket{i}\bra{i}$:
\begin{align*}
    I_t(X|\rho)=\sum_{ij}  \frac{|X_{ij}|^2}{(1-t)\lambda_i+t\lambda_j}= \frac{\sum_{ij}|X_{ij}|^2\prod_{(i',j')\neq(i,j)}[(1-t)\lambda_{i'}+t\lambda_{j'}]}{\prod_{ij}[(1-t)\lambda_i+t\lambda_j]}\geq 0.
\end{align*}
So, if $\rho,X$ act on an $m$-dimensional Hilbert space, then the numerator is degree $m^2-1$ and the denominator is degree $m^2$. 

\begin{lemma}\label{lem: collectivelowerbound}
    For $m\in\mathbb{N}$ and numbers $(u_i)_{i=1}^m,(v_i)_{i=1}^m\subseteq\mathbb{R}^+$, consider a rational polynomial $r(t),t\in[0,1]$ of the form:
    \begin{equation*}
        r(t)=\frac{p(t)}{q(t)}\geq 0,\quad \deg p(t)\leq m-1,\quad q(x)=\prod_{i=1}^m[(1-t)u_i+tv_i]
    \end{equation*}
    Let $x(t)=\frac{t}{1-t}$. For any union of $m'\in\mathbb{N}$ intervals $\{[t_i=\frac{x_i}{1+x_i},t_i'=\frac{x_i'}{1+x_i'}]\}_{i=0}^{m'-1}\subseteq (0,1)$, $\mathcal{B}:=\bigcup_i[t_i,t_{i+1}]$, with $\frac{x_i'}{x_i}\leq R,R>0$:
    \begin{equation*}
        \int_{(0,1)\setminus\mathcal{B}} r(t)\; dt\geq \frac{1}{1+K}\int_0^1r(t)\; dt,
    \end{equation*}
    where $K:=m^2(8C)^m>0, C:=(2R)^{m'}$.
\end{lemma}
\begin{proof}
    We can rewrite $r(t)$:
    \begin{equation*}
        r(t)=\frac{(1+x)^mp\left(\frac{x}{1+x}\right)}{\prod_i[u_i+xv_i]}
    \end{equation*}
    Define $P(x)=(1+x)^{m-1}p\left(\frac{x}{1+x}\right)\geq 0$, which has degree $\deg P(x)\leq m-1$, and $Q(x)=(1+x)\prod_i[u_i+xv_i]$, which is an increasing function, so that:
    \begin{equation*}
        r(t)\:dt = \frac{P(x)}{Q(x)}\: dx.
    \end{equation*}
    Consider the intervals $[x_i,x_i'],i=0,...,m'-1$, which we order so that the $x_0\leq x_1\leq ...\leq x_{m'-1}$. If $\frac{x_{i+1}}{x_i'}\leq 2$ for any $i$, then we merge $[x_i,x_i']$ and $[x_{i+1},x_{i+1}']$. Repeating this process will produce disjoint intervals $\{[y_j,y_j']\}_j$ s.t. $[y_j/2,y_j)$ doesn't intersect with any of these intervals and $\frac{y_j'}{y_j}\leq 2^{m'-1}R^{m'}\leq (2R)^{m'}=:C$.

    For any $y\in(0,\infty)$, let $x\in[y,Cy]$ and $z\in[1,C]$. Consider the Legendre polynomials $P_j(4z-3),P_j(1)=1$, which are the orthogonal polynomials w.r.t. the unweighted inner product $\langle f,g\rangle:=\int f(x)g(x)\:dx$. Write $P(x)$ is this basis: 
    \begin{equation*}
        P(x)=P(yz)=\sum_{j=0}^{m-1} a_j P_j(4z-3),\quad a_j=2(2j+1)\int_{1/2}^1 P(yz)P_j(4z-3)\:dz.
    \end{equation*}
    In fact, for $z\in[1/2,1]$, $|P_j(4z-3)|\leq 1$, and for $z\in[1,C]$, $|P_j(4z-3)|\leq (8C)^j$. Using $\sum_{j=0}^{m-1}(2j+1)=m^2$, and bearing in mind that $P(x)\geq 0$:
    \begin{align*}
        \int_{y}^{Cy} P(x)\:dx&=y\int_1^C P(yz)\:dz\leq m^2(8C)^my\int_{1/2}^1 P(yz)\:dz\\
        &=m^2(8C)^m\int_{y/2}^y P(x)\: dx=K\int_{y/2}^y P(x)\: dx.
    \end{align*}
    We can connect this back into the rational polynomial integral:
    \begin{align*}
        \int_y^{Cy} \frac{P(x)}{Q(x)}\:dx &\leq \frac{1}{Q(y)}\int_y^{Cy}P(x)\:dx\leq\frac{K}{Q(y)}\int_{y/2}^y P(x)\:dx\leq K\int_{y/2}^y \frac{P(x)}{Q(x)}\:dx.
    \end{align*}
    Define the intervals $I:=\cup_i[x_i,x_i'],I^c:=(0,\infty)\setminus \cup_i[x_i,x_i']$ This implies that:
    \begin{align*}
        \int_0^\infty \frac{P(x)}{Q(x)}\:dx&=\int_I \frac{P(x)}{Q(x)}\:dx+\int_{I^c} \frac{P(x)}{Q(x)}\:dx\leq\sum_j\int_{y_j}^{y_j'} \frac{P(x)}{Q(x)}\:dx +\int_{I^c} \frac{P(x)}{Q(x)}\:dx\\&\leq \sum_j\int_{y_j}^{Cy_j} \frac{P(x)}{Q(x)}\:dx+\int_{I^c} \frac{P(x)}{Q(x)}\:dx\leq K\sum_j\int_{y_j/2}^{y_j} \frac{P(x)}{Q(x)}\:dx+\int_{I^c} \frac{P(x)}{Q(x)}\:dx\\&\leq (1+K)\int_{I^c} \frac{P(x)}{Q(x)}\:dx
    \end{align*}
    Or, in other words,
    \[\int_0^1r(t)\:dt\leq (1+K)\int_{(0,1)\setminus\cup_i[t_i,t_i']}r(t)\:dt.\]
\end{proof}

\subsubsection{The Divergent Behaviour of the Side Dimension and the Unassisted Capacity}
We have all of the tools necessary to prove the main result of this section.
\begin{proof}[Proof of Theorem~\ref{thm: divergentdim}] $ $\\
Let $t\in[0,1],\rho_{AF}\in\mathcal{D}_+(\mathcal{H}_{AF}),X_{AF}\in\mathcal{B}(\mathcal{H}_{AF})$. By Lemma~\ref{cor: completethesquare}, we can find $\eta,Y_t$ s.t. $\eta\in\mathcal{B}_{++}(\mathcal{H}_{AF})$, $\eta_F=I_F$, $\Tr_A Y_t=0$, and:
    \begin{equation*}
        \Delta_t^\mathrm{in}(\rho,X)=I_t(Y_t|\eta),\quad \Delta_t(\rho,X)=I_t(1_F\otimes\mathcal{N}(Y_t)|1_F\otimes\mathcal{N}(\eta))-I_t(1_F\otimes\mathcal{N}^c(Y_t)|1_F\otimes\mathcal{N}^c(\eta))
    \end{equation*}
    Writing $\rho_F=\operatorname{diag}((d_i)_i)$, for each $t$ we can rewrite the extremal Fisher informations as:
    \begin{equation*}
        I_t(Y_t'|\rho)=I_T(Y_t|\eta),\quad T_{ij}=\frac{td_j}{(1-t)d_i+td_j}=\frac{xd_j}{d_i+xd_j},\quad x=\frac{t}{1-t}.
    \end{equation*}
    Recall that $c:=d_B\lambda(\mathcal{N}), d:=d_F$. As the conditions for Lemma~\ref{lem: modifiedgapcondition} are satisfied, for $\min\{|T_{ij}|,|1-T_{ij}|\}\leq \delta_d,\delta_d>0$, we know that:
    \begin{equation*}
        \Delta_t(\rho,X)\leq -\frac{c^2}{2}\Delta_t^\mathrm{in}(\rho,X).
    \end{equation*}
    The failure of this condition is equivalent to:
    \begin{equation*}
        x_{ij}:=\frac{\delta_d}{1-\delta_d}\cdot\frac{d_i}{d_j}<x< x_{ij}':=\frac{1-\delta_d}{\delta_d}\cdot\frac{d_i}{d_j}.
    \end{equation*}
    There are at most $m'=d^2$ such conditions, each interval with a multiplicative width of $R_d=\left(\frac{1-\delta_d}{\delta_d}\right)^2$.
    \[\Delta_t^\mathrm{in}(\rho,X)=I_t(X_{AF}|\rho_{AF})-I_t(X_F|\rho_F)\]
    is a rational polynomial with denominator of degree $\leq m= (d_Ad)^2+d^2$, and numerator of degree $\leq m-1$. By the data-processing inequality, $\Delta_t^\mathrm{in}(\rho,X)\geq 0$. The conditions for Lemma~\ref{lem: collectivelowerbound} are also satisfied, so for $\kappa_d^{-1}:=1+K=1+m^2\cdot 2^{2m+m'}\cdot R_d^{mm'}$ and $t_{ij}:=\frac{x_{ij}}{1+x_{ij}},t_{ij}':=\frac{x_{ij}'}{1+x_{ij}'}$:
    \[\int_{(0,1)\setminus\cup_{ij}[t_{ij},t_{ij}']}\Delta_t^\mathrm{in}(\rho,X)\:dt\geq\kappa_d\int_0^1 \Delta_t^\mathrm{in}(\rho,X)\;dt.\]
    $\Delta_t\leq 0$ for all $t\in[0,1]$ by the anti-degradability of $\mathcal{N}$, so we can establish a bound of the form \eqref{eq: divergentdimconditionFisher}:
    \begin{align*}
        \int_0^1 \Delta_t(\rho,X)\; dt&\leq\int_{(0,1)\setminus\cup_{ij}[x_{ij},x_{ij}']}\Delta_t(\rho,X)\:dt\\&\leq-\frac{c^2}{2}\int_{(0,1)\setminus\cup_{ij}[x_{ij},x_{ij}']}\Delta_t^\mathrm{in}(\rho,X)\:dt\\&\leq- \frac{c^2\kappa_d}{2}\int_0^1 \Delta_t^\mathrm{in}(\rho,X)\;dt.
    \end{align*}
    Therefore, we can set $c_d=\frac{c^2\kappa_d}{2}>0$. Indeed, $m,m'$ only depend on $d$, $c$ only depends on $\mathcal{N}$, and $\delta_d$ only depends on $d$ and $\mathcal{N}$, so $c_d\equiv c_d(\mathcal{N})$ does not depend on anything else. 

    By Lemma~\ref{lem: unbdd}, by choosing $r_d(\mathcal{N})=\frac{\lambda(\mathcal{N})\cdot c_d(\mathcal{N})}{d_A(1+c_d(\mathcal{N}))}>0$, for any quantum channel $\mathcal{M}:\mathcal{B}(\mathcal{H}_A)\to \mathcal{B}(\mathcal{H}_B)$:
    \begin{equation*}
        \|\mathcal{M}-\mathcal{N}\|_\diamond\leq r_d\implies Q^{(d)}_{ss}(\mathcal{M})=0.
    \end{equation*}
\end{proof}
\textbf{Remark.} This $r_d(\mathcal{N})$ decays super-exponentially in $d$. A larger $r_d(\mathcal{N})$ could work in some cases. In Section~\ref{thm: divergentdim}, we find that for the depolarising channels, it can be improved to $r_d(\mathcal{N})=\Omega(d^{-2})$.

We will now try to connect this result with the unassisted quantum capacity. Consider a quantum channel $\mathcal{M}:\mathcal{B}(\mathcal{H}_A)\to\mathcal{B}(\mathcal{H}_B)$ with a Stinespring isometry $V:\mathcal{H}_A\to\mathcal{H}_{BE}$, i.e. $\mathcal{M}(\rho)=\Tr_E V\rho V^*$. Recall that the quantum capacity of $\mathcal{M}$ is given by:
\[Q(\mathcal{M}):=\lim_{n\to\infty}\frac{1}{n}I_c(\mathcal{M}^{\otimes n}),\quad I_c(\mathcal{M}^{\otimes n})=\sup_{\ket{\psi}_{RA^n},R}S(B^n)_\psi-S(E^n)_\psi.\]
Any $n-1$ copies of $\mathcal{M}$ can be symmetrised with a flag, to give a symmetric quantum channel. Of course, the symmetric quantum channel cannot transmit any quantum information on its own. Write $\widetilde{V}:=\mathrm{SWAP}_{BE}V$, include auxiliary systems $\mathcal{H}_{F_1}=\mathcal{H}_{G_1}=\mathbb{C}^2$ for the flag (which is represented as a direct sum). Label the inputs of $\mathcal{M}^{\otimes n}$ by $A_1,...,A_n$ and similarly the receiver and environment outputs are respectively $B_1,...,B_n$ and $E_1,...,E_n$. Let $\mathcal{H}_{F_k'}:=\mathcal{H}_{B_1...B_{k-1}E_{k+1}...E_n},\mathcal{H}_{G_k'}:=\mathcal{H}_{E_1...E_{k-1}B_{k+1}...B_n}$ and $\mathcal{H}_{F_k''}:=\mathcal{H}_{G_k''}:=\mathcal{H}_{F_k'}\oplus\mathcal{H}_{G_k'}$. We can define symmetrised quantum channels through the following symmetric isometries $W_k:\mathcal{H}_{A_1...A_{k-1}A_{k+1}...A_n}\to \mathcal{H}_{F_k''G_k''}$:
\[W_k:=\frac{1}{\sqrt{2}}\left(\ket{01}_{F_1G_1}\otimes \left(\bigotimes_{i=1}^{k-1} V_{A_i}\otimes \bigotimes_{i=k+1}^{n} \widetilde{V}_{A_i}\right)+\ket{10}_{F_1G_1}\otimes\left(\bigotimes_{i=1}^{k-1} \widetilde{V}_{A_i}\otimes \bigotimes_{i=k+1}^{n} V_{A_i}\right)\right).\]
That is, the symmetric channels are $\mathcal{M}_{n,k}^\mathrm{sym}(\rho_{A_1...A_{k-1}A_{k+1}...A_n})=\Tr_{G_k}W_k\rho_{A_1...A_{k-1}A_{k+1}...A_n}W_k^*$. These symmetrised channels are used to relate the positivity of $I_c(\mathcal{M}^{\otimes n})$ with that of of $\mathcal{Q}_d(\mathcal{M})$. 

\begin{theorem}\label{thm: flaggedsymmetrisation}
    Fix a quantum channel $\mathcal{M}:\mathcal{B}(\mathcal{H}_A)\to\mathcal{B}(\mathcal{H}_B)$, with Stinespring isometry $V:\mathcal{H}_A\to\mathcal{H}_{BE}$, then for all $n\in\mathbb{N}$:
    \begin{equation*}
        I_c(\mathcal{M}^{\otimes n})>0\implies \mathcal{Q}_{d_B^{n-1}+d_E^{n-1}}(\mathcal{M})=I_c\left(\mathcal{M}\otimes\mathcal{A}_{d_B^{n-1}+d_E^{n-1}}\right)>0.
    \end{equation*}
    Or, consider the contrapositive, $\mathcal{Q}_d(\mathcal{M})=0\implies I_c(\mathcal{M}^{\otimes n})=0$ whenever $d_B^{n-1}+d_E^{n-1}\leq d$. As a consequence, by Theorem~\ref{thm: divergentdim}, for any sequence of quantum channels $\mathcal{N}_n:\mathcal{B}(\mathcal{H}_A)\to\mathcal{B}(\mathcal{H}_B)$, $\mathcal{N}_n\to\mathcal{N}, \mathcal{N}$ full Kraus rank and on the anti-degradable boundary: $I_c(\mathcal{N}_n^{\otimes m_n})>0$ requires $m_n\to\infty$.
\end{theorem}
\begin{proof}$ $\\
Suppose $I_c(\mathcal{M}^{\otimes n})>0$. We can fix a pure state $\ket{\psi}\in\mathcal{H}_{RA^n}$, for some reference system $R$, with $I_c(\psi_{A^n},\mathcal{M})>0$. Define the following pure states (considering the action of $\mathcal{M}_{A_k}\otimes \mathcal{M}_{n,k}^\mathrm{sym}$):
\[\ket{\Psi_k}=(I_R\otimes V_{A_k}\otimes W_k)\ket{\psi}.\]
Because of how the coherent information decomposes under direct sums of states, and $(\Psi_k)_{RB_kF_k''}=\frac{1}{2}\psi_{RB_kF_k'}\oplus \frac{1}{2}\psi_{RB_kG_k'}$:
\begin{align*}
I(R\rangle B_kF_k'')_{\Psi_k}&=\frac{1}{2}I(R\rangle B_kF_k')_\psi+\frac{1}{2}I(R\rangle B_kG_k)=\frac{1}{2}I(R\rangle B_kF_k')_\psi-\frac{1}{2}I(R\rangle E_kF_k)_\psi
\end{align*}

The coherent information, $I_c(\psi,\mathcal{M}^{\otimes n})=S(B^n)_\psi-S(E^n)_\psi$ can be expressed as a telescoping sum:
    \begin{align}
        0&<S(B^n)_\psi-S(E^n)_\psi=\frac{1}{2}[I(R\rangle B^n)_\psi-I(R\rangle E^n)_\psi]=\frac{1}{2}\sum_{k=1}^n[I(R\rangle B_kF_k')_\psi-I(R\rangle E_kF_k')_\psi]
        \\&\equiv \sum_{k=1}^n I(R\rangle B_kF_k'')_{\Psi_k}=\sum_{k=1}^n I_c(\psi_{A^n},\mathcal{M}\otimes\mathcal{M}_{n,k}^\mathrm{sym}).
    \end{align}
    Since $\dim F_k''=d_B^{k-1}d_E^{n-k}+d_B^{n-k}d_E^{k-1}\leq d_B^{n-1}+d_E^{n-1}=:d'$ for all $k$, $\mathcal{M}\otimes\mathcal{M}_{n,k}^\mathrm{sym}$ is simulated by $\mathcal{A}_{d'}$. Optimise over $\ket{\psi}$, so by using the definition of $I_c(\mathcal{M}^{\otimes n})$ and $\mathcal{Q}_{d'}(\mathcal{M})$:
    \[0<I_c(\mathcal{M}^{\otimes n})\leq n\mathcal{Q}_{d'}(\mathcal{M})\]
\end{proof}
This would cause an extension of \cite{cubitt2015unbounded}. However, it is not currently known whether an arbitrary open neighbourhood of a full Kraus rank quantum channel on the anti-degradable boundary will contain a channel with positive quantum capacity. It is only because the we know in the qubit setting that non-anti-degradable quantum channels have positive $Q_{ss}$ that a result of this type is meaningful.

Further, symmetric channels were used to demonstrate the \textit{superactivation} of quantum capacities \cite{smith2008superactivation}:
\begin{equation}\label{eq: superactivation}
    \exists\text{PPT }\mathcal{N},\text{ symmetric channel }\mathcal{M}: \quad Q_{ss}(\mathcal{N})\geq Q(\mathcal{N\otimes\mathcal{M}})>Q(\mathcal{N})=Q(\mathcal{M})=0.
\end{equation} 
This superactivation also holds for full Kraus rank quantum channels (by perturbing the PPT channel by a full Kraus rank replacer channel). This presents the issue that there is no converse to Theorem~\ref{thm: flaggedsymmetrisation}, preventing us from fully connecting the positivity of $I_c(\mathcal{N}^{\otimes n})$ to that of $\mathcal{Q}_d(\mathcal{N})$. 

\subsection{Depolarising Channels Near the Anti-Degradable Boundary}
Theorem~\ref{thm: divergentdim} tells us that for any anti-degradable, full Kraus rank quantum channel $\mathcal{N}$, and for every $d=d_F\in\mathbb{N}$, there is a radius around $\mathcal{N}$ that ensures $\mathcal{Q}_d=0$ for every channel in the neighbourhood. Looking at its proof, because of Lemma~\ref{lem: collectivelowerbound}, our choice of the radius $r_d$ decays exponentially in $d$. It turns out that for depolarising channels on the anti-degradable boundary, we can improve this to an inverse-square decay, and this is the current objective. 

Fix a Hilbert space $\mathcal{H}=\mathbb{C}^m,m\geq 2$. Recall the depolarising channel for a parameter $q\in\left[0,\frac{m^2}{m^2-1}\right]$:
\begin{align*}
    \mathcal{D}_q:\mathcal{B}(\mathcal{H})&\to\mathcal{B}(\mathcal{H})\\
    \sigma&\mapsto(1-q)\sigma+\frac{q}{m}(\Tr \sigma) I.
\end{align*}
It crosses the anti-degradable boundary at $q_*=\frac{m}{2(m+1)}$. At the boundary, consider an input system $A$ and output/environment systems $B,B',K$, $\mathcal{H}_A=\mathcal{H}_B=\mathcal{H}_{B'}=\mathcal{H}_K=\mathbb{C}^m$. The boundary depolarising channel is specified by the following Stinespring isometry, for output system $B$ and environment system $E=B'K$:
\begin{align*}
    V:\mathcal{H}_A&\to \mathcal{H}_{BB'K} \\
    \ket{i}&\mapsto\frac{1}{\sqrt{2(m+1)}}\sum_{j=0}^{m-1}(\ket{i,j}+\ket{j,i})_{BB'}\ket{j}_K.
\end{align*}
This can be interpreted as a universal cloner; $B,B'$ are ``clones'', with equal fidelity, and $K$ is the ``anti-clone''. $\Tr_K V\sigma V^*$ yields an optimal $1\mapsto 2$ universal cloner \cite{werner1998optimal}. Importantly, this Stinespring isometry tells us that the boundary depolarising channel is anti-degradable in a specific way: \[\mathcal{D}_{q_*}=\Tr_K\circ\mathcal{D}_{q_*}^c.\]

\subsubsection{A Reduction of the Gap Condition}
We're studying the choice $\mathcal{N}=\mathcal{D}_{q_*}$, which is an anti-degradable, full Kraus rank quantum channel. The fact that $\mathcal{N}=\Tr_K\circ\mathcal{N}^c$ is important because Corollary~\ref{cor: completethesquare} can be used to simplify the gap condition \eqref{eq: divergentdimconditionFisher} for neighbouring channels to have $\mathcal{Q}_d=0$. 

We make the following definitions, based on the transformations in Corollary~\ref{cor: completethesquare} of $X\in\mathcal{B}_\mathrm{sa,tr=0}(\mathcal{H}_{AF})$:
\begin{align*}
    (\bar{X}_t)_{EF}:&=X_{B'FK}-\Gamma^\mathrm{arith}(t,\rho_{B'FK})(\bar{\omega}_t\otimes I_K),\quad \bar{\omega}_t=\Gamma^\mathrm{arith}(t,\rho_{B'F})^{-1}(X_{B'F})\\
    (X_t)_{AF}:&=X_{AF}-\Gamma^\mathrm{arith}(t,\rho_{AF})(I_A\otimes\omega_t),\quad \omega_t=\Gamma^\mathrm{arith}(t,\rho_{F})^{-1}(X_{F}). \\
    (x_t)_{BF}:&=\Gamma^\mathrm{arith}(t,\rho_{BF})^{-1}(X_{BF})-\frac{I_B}{d_B}\otimes (\bar{\omega}_t)_F
\end{align*}
\textbf{Remark.} Because $(\bar{X}_t)_{F}=(X_t)_{F}=(x_t)_{F}=0$, these choices allow us to omit terms in our calculations.

By the corollary (taking $A\mapsto K, F\mapsto BF$):
\begin{align}
    \Delta_t(\rho_{AF},X_{AF})&=I_t(X_{BF}|\rho_{BF})-I_t(X_{EF}|\rho_{EF})=I_t(X_{BF}|\rho_{BF})-I_t(X_{K(B'F)}|\rho_{K(B'F)})\nonumber\\
    &=-\Delta_t^\mathrm{in}(\rho_{K(B'F)},X_{K(B'F)})=-I_t((\bar{X}_t)_{EF}|\rho_{EF})\label{eq: outputFishergapcompletedsquare}
\end{align}
On the other hand, it helps to reinterpret $I_t((X_t)_{BF}|\rho_{BF})$ by completing the square. We can define a state-parametrised semi-norm by $\|Z\|_{\mathrm{arith},t,\rho}^2:=\langle Z,\Gamma^\mathrm{arith}(t,\rho)(Z)\rangle_\mathrm{HS}$, $Z\in\mathcal{B}(\mathcal{H}),\rho\in\mathcal{D}(\mathcal{H})$. Consider an arbitrary $Z\in\mathcal{B}(\mathcal{H}_F)$, then:
\begin{align*}
    I_t((X_t)_{BF}|\rho_{BF})&=\langle (X_t)_{BF},\Gamma^\mathrm{arith}(t,\rho_{BF})^{-1}(X_t)_{BF}\rangle_\mathrm{HS}\\
    &=\| \Gamma^\mathrm{arith}(t,\rho_{BF})^{-1}(X_{BF})-I_B\otimes\omega_t\|_{\mathrm{arith},t,\rho_{BF}}^2\\
    &=\| \Gamma^\mathrm{arith}(t,\rho_{BF})^{-1}(X_{BF})-I_B\otimes(Z+\omega_t-Z)\|_{\mathrm{arith},t,\rho_{BF}}^2\\
    &=\| \Gamma^\mathrm{arith}(t,\rho_{BF})^{-1}(X_{BF})-I_B\otimes Z\|_{\mathrm{arith},t,\rho_{BF}}^2 -\| \omega_t-Z\|_{\mathrm{arith},t,\rho_{F}}^2
\end{align*}
In other words, 
\begin{equation}\label{eq: outputextremalFishervariational}
    I_t((X_t)_{BF}|\rho_{BF})=\min_{Z\in\mathcal{B}(\mathcal{H}_F)}\| \Gamma^\mathrm{arith}(t,\rho_{BF})^{-1}(X_{BF})-I_B\otimes Z\|_{\mathrm{arith},t,\rho_{BF}}^2
\end{equation}
We use \eqref{eq: outputextremalFishervariational} to give a useful upper bound:
\begin{equation}\label{eq: inputFishercompletethesquare}
    I_t((X_t)_{BF}|\rho_{BF})\leq\| x_t\|_{\mathrm{arith},t,\rho_{BF}}^2
\end{equation}
Finally, we combine \eqref{eq: outputFishergapcompletedsquare} and \eqref{eq: inputFishercompletethesquare} to yield a sufficient condition for \eqref{eq: divergentdimconditionFisher}, which will be the focus in what follows:
\begin{lemma}\label{lem: depoldivergentreduction}
    Fix $\mathcal{N}\equiv\mathcal{D}_{q_*}:\mathcal{B}(\mathcal{H}_A)\to\mathcal{B}(\mathcal{H}_B),\mathcal{H}_A=\mathcal{H}_B=\mathbb{C}^m,m\geq2$, $c=m\lambda(\mathcal{\mathcal{D}}_{q_*})=\frac{m}{2(m+1)}$. \\For $\rho_{AF}\in\mathcal{D}_+(\mathcal{H}_{AF}),X_{AF}\in\mathcal{B}_{sa, tr=0}(\mathcal{H}_{AF})$, if the following condition is met by some $C_{d,m}>0,d\in\mathbb{N}$:
    \begin{equation}\label{eq: depoldivergentreduction}
        \int_0^1 \|x_t\|_{\mathrm{arith},t,\rho_{BF}}^2\:dt\leq C_{d,m}\int_0^1 I_t((\bar{X}_t)_{EF}|\rho_{EF})\:dt,
    \end{equation}
    then we can set $c_{d,m}=\frac{c}{1+C_{d,m}}>0$ to give \eqref{eq: divergentdimconditionFisher}:
    \begin{equation*}
        \int_0^1\Delta_t(\rho,X)\:dt\leq-c_{d,m}\int_0^1 \Delta_t^\mathrm{in}(\rho,X)\: dt.
    \end{equation*}
\end{lemma}
\begin{proof}
    By the \eqref{eq: modifiedcomplementarylower} of Lemma~\ref{lem: propertiesfullrankModFisher}, $I_T((Y_t)_{EF}|\eta_{EF})\geq cI_T((Y_t)_{AF}|\eta_{AF})$, so we observe that for the extremal Fisher informations:
    \begin{align*}
        c\Delta_t^\mathrm{in}(\rho_{AF},X_{AF})&\leq \Delta_t^\mathrm{in}(\rho_{EF},X_{EF})=-\Delta_t(\rho_{AF},X_{AF})+\Delta_t^\mathrm{in}(\rho_{BF},X_{BF})\\
        &=-\Delta_t(\rho_{AF},X_{AF})+\Delta_t^\mathrm{in}(\rho_{BF},X_{BF})\\
        &=I_t((\bar{X}_t)_{EF}|\rho_{EF})+I_t((X_t)_{BF}|\rho_{BF})
    \end{align*}
    Therefore, by integrating:
    \begin{align*}
        c\int_0^1\Delta_t^\mathrm{in}(\rho_{AF},X_{AF})\: dt&\leq \int_0^1I_t((\bar{X}_t)_{EF}|\rho_{EF})+I_t((X_t)_{BF}|\rho_{BF})\: dt\\
        &\leq \int_0^1I_t((\bar{X}_t)_{EF}|\rho_{EF})\:dt+\int_0^1\|x_t\|_{\mathrm{arith},t,\rho_{BF}}^2\: dt\\
        &\leq (1+C_d)\int_0^1I_t((\bar{X}_t)_{EF}|\rho_{EF})\:dt\\
        &=-(1+C_d)\int_0^1 \Delta_t(\rho_{AF},X_{AF})\:dt
    \end{align*}
    Rearranging gives the result.
\end{proof}

\subsubsection{The Inverse Square Decay of the Radius}

We will prove that \eqref{eq: depoldivergentreduction} holds for the depolarising channels on the anti-degradable boundary, with $C_d=\mathcal{O}(d^2)$. We will follow three steps to show this:
\begin{enumerate}
    \item We will determine the linear maps that connect $(\bar{X}_t)_{EF}$ and $(x_t)_{BF}$.
    \item We sandwich the integrals involving these linear maps by integrals which don't involve them.
    \item We will use the pinching inequality to finally establish the result.
\end{enumerate}
To connect $(\bar{X}_t)_{EF}$ with $(x_t)_{BF}$, we will have to deal with the complementary channel of $\mathcal{N}=\mathcal{D}_{q_*}$. Fortunately, the minimal complementary channel has a convenient form, for $\sigma\in\mathcal{B}(\mathcal{H}_A)$:
\begin{align*}
    \mathcal{N}^c(\sigma)&=\mathcal{D}_{q_*}^c(\sigma)=M(\sigma\otimes I_K)M^*,\quad M=\frac{I_{BK}+\Phi_{BK}}{\sqrt{2(m+1)}},\:\ket{\Phi}_{BK}=\sum_i \ket{i,i}_{BK}.
\end{align*} 

The $\Phi=\ket{\Phi}\bra{\Phi}$ term is useful because it allows us to use the transpose trick.

On the other hand, to deal with the output system $B$, we can choose an orthonormal Hermitian basis of $\mathcal{B}(\mathcal{H}_{B})$ (w.r.t. the Hilbert-Schmidt inner product) \( \{ \Pi_0 = \frac{I_B}{\sqrt{m}}, \Pi_1 \dots, \Pi_{m^2 -1} \} \), $\Tr\Pi_i\Pi_j=\delta_{ij}$. Observe that:
\begin{equation}\label{eq: basisproperty1}
    \sum_i(\Pi_i\otimes I_F) Z(\Pi_i\otimes I_F)=I_B\otimes Z_F,\quad (\Pi_0\otimes I_F)Z(\Pi_0\otimes I_F)=\frac{Z}{m}.
\end{equation}
Also, observe:
\begin{equation}\label{eq: basisproperty2}
    \sum_{i=1}^{m^2-1}\Pi_i^2=\frac{m^2-1}{m}I_B.
\end{equation}
The following superoperator on $\mathcal{B}(\mathcal{H}_{BF})$ projects onto linear maps whose marginal on $F$ is zero:
\begin{equation*}
    \Pi(Z_{BF}) = Z_{BF} - \frac{I_B}{m}\otimes Z_F,\quad (\Pi(Z_{BF}))_F=0
\end{equation*}
Its relevance to our problem will be because it can expressed in terms of the $\Pi_i$'s:
\begin{align*}
    \Pi(Z_{BF})&=m(\Pi_0\otimes I_F)Z(\Pi_0\otimes I_F)-\frac{1}{m}\sum_i(\Pi_i\otimes I_F) Z(\Pi_i\otimes I_F)\\
    &=\frac{m^2-1}{m}(\Pi_0\otimes I_F)Z(\Pi_0\otimes I_F)-\frac{1}{m}\sum_{i=1}^{m^2-1}(\Pi_i\otimes I_F) Z(\Pi_i\otimes I_F)
\end{align*}
First, we will use the properties of $M$ and $\{\Pi_i\}_i$ to connect $\bar{X}_t$ with $x_t$. 

\begin{lemma}\label{lem: depolconnectinggaps1}
    Fix $\rho_{AF}\in\mathcal{D}_+(\mathcal{H}_{AF}),X_{AF}\in\mathcal{B}(\mathcal{H}_{AF})$. There exists a linear superoperator $\mathcal{T}$, and two positive, self-adjoint superoperators $A,B$ depending on $\rho$ such that  \[\mathcal{T}\bar{X}_t=((1-t)A-tB)x_t\]
\end{lemma}
\begin{proof}$ $\\
    Recall that $x_t=(\bar{\omega}_t)_{BF}-\frac{I_B}{d_B}\otimes (\bar{\omega}_t)_F,\bar{X}_t=X_{BFK}-\Gamma^\mathrm{arith}(t,\rho_{BFK})(\bar{\omega}_t)_{BF}\otimes I_K)$.
    
    We apply the inverse of the $M$ to $\rho_{EF},(\bar{X}_t)_{EF}$, which can be represented with more focus on operators on the system $BF$ since $\mathcal{H}_A=\mathcal{H}_B$, defining $\rho_{BF}'=\rho_{AF},X_{BF}'=X_{AF}$:
    \begin{align*}
        (\widetilde{X}_t)_{BFK}:=M^{-1}(\bar{X}_t)_{EF}M^{-1}&=X_{BF}'\otimes I_K-M^{-1}\Gamma^\mathrm{arith}(t,\rho_{BFK})(\bar{\omega}_t\otimes I_K)M^{-1},\\M^{-1}\rho_{BFK}M^{-1}&=\rho_{BF}'\otimes I_K.
    \end{align*}
    Write:
    \begin{equation*}
        \widetilde{X}_t=\sum_i (\Pi_i^T)_K\otimes (X_{t,i})_{BF},\quad X_{t,i}:=\Tr_K[((\Pi_i^T)_K\otimes I_{BF})\widetilde{X}_t].
    \end{equation*}
    Then, for $i>0$, $X_{t,i}=-(M^{-1}\Gamma^\mathrm{arith}(t,\rho_{BFK})(\bar{\omega}_t\otimes I_K)M^{-1})_{t,i}$.
    
    Observe that we can simplify the $X_{t,i}$:
    \begin{align*}
        M^{-1}\Gamma^\mathrm{arith}(t,\rho_{FBK})(\bar{\omega}_t\otimes I_K)M^{-1}&=(1-t)M^{-1}\rho_{BFK}(\bar{\omega}_t\otimes I_K)M^{-1}+tM^{-1}(\bar{\omega}_t\otimes I_K)\rho_{BFK}M^{-1}\\
        &=(1-t)(\rho_{BF}'\otimes I_K)M(\bar{\omega}_t\otimes I_K)M^{-1}\\&\qquad\qquad\qquad+tM^{-1}(\bar{\omega}_t\otimes I_K)M(\rho_{BF}'\otimes I_K)
    \end{align*}
    The inverse of $M$ has a convenient form too:
    \begin{equation*}
        M^{-1}=\sqrt{2(m+1)}\left(I-\frac{\Phi_{BK}}{m+1}\right)
    \end{equation*}
    We therefore expand $M,M^{-1}$ w.r.t. $I,\Phi$. 
    
    For $i>0$, we consider the transpose trick. There is also the fact $\Phi_{BK}(x_t)_{BF}\Phi_{BK}=(x_t)_F=0$, which means that $\Phi\widetilde{X}_t\Phi$ gives no contribution. But also, as $\Tr \Pi_i=0$ (by orthogonality), $\Tr_{AF}[((\Pi_i^T)_K\otimes I_{AF})(I_{AK}\otimes (\bar{\omega}_t)_F)]=0$, so $\bar{\omega}_t$ and $x_t=(\bar{\omega}_t)_{BF}-\frac{I_B}{d_B}\otimes (\bar{\omega}_t)_F$ give the same components. Consequently:
    \begin{equation}\label{eq: firstconnectionXtxt}
        X_{t,i}=-(1-t)\rho_{BF}'\left((\Pi_i)_Bx_t-\frac{1}{m+1}x_t(\Pi_i)_B\right)-t\left(x_t(\Pi_i)_B-\frac{1}{m+1}(\Pi_i)_Bx_t\right)\rho_{BF}'
    \end{equation}
    For $Z\in\mathcal{B}(\mathcal{H}_{BFK})$, write $M^{-1}ZM^{-1}=\sum_i (\Pi_i^T)_K\otimes (Z_{i})_{BF}$, we can define a linear superoperator on $\mathcal{T}:\mathcal{B}(\mathcal{H}_{BFK})\to\mathcal{B}(\mathcal{H}_{BF})$:
    \begin{equation*}
        \mathcal{T}Z:=-2\Tr_K[\Phi_{BK}\otimes I_F,Z]\equiv-\sum_{i=0}^{m^2-1}[(\Pi_i)_B\otimes I_{F},Z_{i}],\quad Z_i:=\Tr_K[((\Pi_i^T)_K\otimes I_{BF})Z].
    \end{equation*}
    $i=0$ gives no net contribution. 
    
    Finally, we can evaluate the superoperator on $\bar{X}_t$. We use \eqref{eq: firstconnectionXtxt}, and the identities \eqref{eq: basisproperty1},\eqref{eq: basisproperty2} to form the connection:
    \begin{align*}
        \mathcal{T}\bar{X}_t&=\sum_{i=0}^{m^2-1} (1-t)(\Pi_i)_B\rho_{BF}'\left((\Pi_i)_Bx_t-\frac{1}{m+1}x_t(\Pi_i)_B\right)+t(\Pi_i)_B\left(x_t(\Pi_i)_B-\frac{1}{m+1}(\Pi_i)_Bx_t\right)\rho_{BF}'\\
        &\qquad\quad-(1-t)\rho_{BF}'\left((\Pi_i)_Bx_t-\frac{1}{m+1}x_t(\Pi_i)_B\right)(\Pi_i)_B-t\left(x_t(\Pi_i)_B-\frac{1}{m+1}(\Pi_i)_Bx_t\right)\rho_{BF}'(\Pi_i)_B\\
        &=(1-t)[(I_B\otimes\rho_F)x_t-\frac{1}{m+1}(I_B\otimes(\rho x_t)_F)]+t[(I_B\otimes(x_t)_F)\rho_{BF}'-\frac{m}{m+1}x_t\rho_{BF}']\\
        &\qquad\quad -(1-t)[\rho_{BF}'(I_B\otimes(x_t)_F-\frac{m}{m+1}\rho_{BF}'x_t]-t[x_t(I_B\otimes\rho_F)-\frac{1}{m+1}I_B\otimes(x_t\rho')_F]\\
        &=(1-t)[(I_B\otimes \rho_F)x_t+\frac{m}{m+1}\Pi(\rho_{BF}'x_t)]-t[x_t(I_B\otimes \rho_F)+\frac{m}{m+1}\Pi(x_t\rho_{BF}')]
    \end{align*}
    By defining $A=L_{I_B\otimes \rho_F}+\frac{m}{m+1}\Pi\circ L_{\rho_{BF}'},B=R_{I_B\otimes \rho_F}+\frac{m}{m+1}\Pi\circ R_{\rho_{BF}'}$, we obtain the result.
\end{proof}
We now only require another two results, to connect $\|x_t\|_{\mathrm{arith},t,\rho}^2$ and $I_t((\bar{X}_t)_{EF}|\rho_{EF})$:
\begin{lemma}\label{lem: triangleineq}
    Provided positive, self-adjoint superoperators $A,B$ on $\mathcal{B}(\mathcal{H}_{BF})$, consider $A_t=tA+(1-t)B,B_t=tA-(1-t)B,t\in[0,1]$. Also, define $y(t)=\ln\frac{t}{1-t}$, so that $\partial_y:=t(1-t)\partial_t$. Suppose $x_t\in C^1([0,1],\mathcal{H}_{BF})$, and let $r_t=B_t(x_t)$. Then, defining $\|\cdot\|_{M}^2=\langle\cdot,M(\cdot)\rangle_\mathrm{HS}$:
    \begin{equation}\label{eq: removeA}
        \int_0^1 \|x_t\|_{A_t}^2\:dt\leq 33\int_0^1 \|r_t\|_{A_t^{-1}}^2\:dt+32\int_0^1\|Dr_t\|_{A_t^{-1}}^2\:dt.
    \end{equation}
\end{lemma}
\begin{proof}$ $\\
    First, we select a convenient basis of operators. Consider $C:=A+B,C':=C^{-1/2}BC^{-1/2}$, and we will work in the eigenbasis $\mathcal{C}=\{e_1,...,e_{(d_Bd_F)^2}\}$ of $C'$, $C'(e_i)=c_i e_i$ for some $c_i\in\mathbb{R}$. Then, defining $a_i(t):=t(1-c_i)+(1-t)c_i,b_i(t):=t-c_i$:
    \begin{align*}
        C^{-1/2}A_tC^{-1/2}&=t(I-C')+(1-t)C'=\operatorname{diag}((a_i(t))_i).\\
        C^{-1/2}B_tC^{-1/2}&=tI-C'=\operatorname{diag}((b_i(t))_i)
    \end{align*}
    Further, let:
    \begin{equation*}
        u_i(t):=\langle e_i, C^{1/2}(x_t)\rangle_\mathrm{HS},\quad v_i(t):=\langle e_i,C^{-1/2}(r_t)\rangle_\mathrm{HS}=(t-c_i)u_i(t).
    \end{equation*}
    This simplifies the quantities in this lemma:
    \begin{equation*}
        \|x_t\|_{A_t}^2=\sum_i a_i(t)|u_i(t)|^2,\quad \|r_t\|_{A_t^{-1}}^2=\sum_i \frac{|v_i(t)|^2}{a_i(t)},\quad \|\partial_yr_t\|_{A_t^{-1}}^2=\sum_i \frac{|\partial_yv_i|^2}{a_i(t)}
    \end{equation*}
    We only need to show the inequality holds for each $i$.

    Consider $y=\ln\frac{t}{1-t},c_i':=\ln\frac{c_i}{1-c_i}$. Define also:
    \begin{equation*}
        f_i(y(t)):=\sqrt{t(1-t)a_i(t)}u_i(t),\quad g_i(y(t)):=\sqrt{\frac{t(1-t)}{a_i(t)}}v_i(t)=\tanh\left(\frac{y-c_i'}{2}\right)f_i(t).
    \end{equation*}
    Note that $\partial_yg=\sqrt{\frac{t(1-t)}{a_i(t)}}\partial_yv_i+\frac{1}{2}\partial_y\left(\ln\frac{t(1-t)}{a_i(t)}\right)g$ and $\left|\frac{1}{2}\partial_y\ln\frac{t(1-t)}{a_i(t)}\right|\leq 1$.
    
    This allows us to simplify the integrals:
    \begin{align}
        \int_0^1 \|x_t\|_{A_t}^2\:dt&=\sum_i\int_{-\infty}^\infty |f_i|^2\:dy\label{eq: identification1}\\
        \int_0^1 \|r_t\|_{A_t^{-1}}^2\:dt&=\sum_i\int_{-\infty}^\infty |g_i|^2\:dy\label{eq: identification2}\\
        \int_{-\infty}^\infty|g_i'|^2\:dy&\leq2\int_{-\infty}^\infty t(1-t)\frac{|\partial_y v_i|^2}{a_i(t)}\:dy+2\int_{-\infty}^\infty|g_i|^2\:dy.\label{eq: identification3}
    \end{align}
    Observe that we can bound $\coth^2\left(\frac{y-c_i}{2}\right)\leq 1+\frac{4}{(y-c_i)^2},y\neq c_i$. Since $g_i(c_i)=0$, and $g_i$ is $C^1$ (so, locally absolutely continuous), we can apply Hardy's inequality \cite{frank2022improved}:
    \begin{equation*}
        \int_{c_i}^\infty \frac{|g_i|^2}{(y-c_i)^2}\:dy\leq 4\int_{c_i}^\infty |g_i'|^2\:dy,\quad \int_{-\infty}^{c_i} \frac{|g_i|^2}{(y-c_i)^2}\:dy\leq 4\int_{-\infty}^{c_i} |-g_i'|^2\:dy.
    \end{equation*}
    These inequalities now yield:
    \begin{align*}
        \int_{-\infty}^\infty |f_i|^2\: dy&\leq \int_{-\infty}^\infty |g_i|^2\: dy+4\int_{-\infty}^\infty\frac{|g_i|^2}{(y-c_i)^2}\:dy\\
        &\leq\int_{-\infty}^\infty |g_i|^2\: dy+16\int_{-\infty}^\infty|g_i'|^2\:dy\\
        &\leq 33\int_{-\infty}^\infty |g_i|^2\: dy+32\int_{-\infty}^\infty t(1-t)\cdot\frac{|\partial_yv_i|^2}{a_i(t)}\:dy\\
        &=33\int_{-\infty}^\infty |g_i|^2\: dy+32\int_{-\infty}^\infty\frac{|\partial_yv_i|^2}{a_i(t)}\:dt
    \end{align*}
    This proves the result, by summing over all $i$ and using \eqref{eq: identification1},\eqref{eq: identification2},\eqref{eq: identification3}.
\end{proof}
\begin{lemma}\label{lem: derivbound}
    Fix a rational polynomial $r(t)$ with numerator and denominator of degree at most $n$, bounded on $t\in[0,1]$ and with real poles outside the interval. There is a constant $C$ such that for every $a,b>0$, and using $y=\ln\frac{t}{1-t}$:
    \begin{equation*}
        \int_0^1\frac{|\partial_yr|^2}{(1-t)a+tb}dt\leq Cn^2\int_0^1 \frac{|r|^2}{(1-t)a+tb}dt.
    \end{equation*}
    In particular, we can set $C=\frac{2560}{9}$.
\end{lemma}
\begin{proof}
    See Appendix~\ref{app: proofofderivbound}.
\end{proof}
Combining Lemmas~\ref{lem: triangleineq} and \ref{lem: derivbound}, we are able to remove $B_t=(tA-(1-t)B)$ from $r_t:=B_t(x_t)$ in the integral by bounding, which is important because we want to address \eqref{eq: depoldivergentreduction}. We will also have to remove $\mathcal{T}$ from $r_t=\mathcal{T}(\bar{X}_t)$, and this is the point of the following lemma.
\begin{lemma}
    Recall:
    \begin{align*}
        \mathcal{T}:\mathcal{B}(\mathcal{H}_{BFK})&\to\mathcal{B}(\mathcal{H}_{BF})\\
        Z_{BFK}&\mapsto -2\Tr_K[\Phi_{BK}\otimes I_F,Z].
    \end{align*}
    Write $\mathcal{T}=(\mathcal{T}_0)_{BK}\otimes 1_F$. Let $t\in[0,1]$ and $\rho_{BF}\in\mathcal{B}(\mathcal{H}_{BF})$. For any operator $Z_{BFK}\in\mathcal{B}(\mathcal{H}_{BFK})$, writing $m:=\dim \mathcal{H}_B,d:=\dim\mathcal{H}_F$, there is a constant $C>0$ such that:
    \begin{equation}\label{eq: removeT}
        I_t(\mathcal{T}(Z)|I_B\otimes\rho_{F})\leq C I_t(Z|I_{BK}\otimes\rho_F)
    \end{equation}
    In particular, we can set $C=\|\mathcal{T}_0\|_{2\to2}^2$.
\end{lemma}
\begin{proof}
    We will work in the eigenbasis $\{\ket{i}\}_i$ of $\rho_F$; $\rho_F=\sum_i \lambda_i\ket{i}\bra{i}$. Express $Z$ and $\mathcal{T}(Z)$ in terms of their $F$-blocks:
    \begin{equation*}
        Z=\sum_{ij} (Z_{ij})_{BK}\otimes\ket{i}\bra{j}_F,\quad \mathcal{T}Z=\sum_{ij}\mathcal{T}_0(Z_{ij})\otimes \ket{i}\bra{j}_F.
    \end{equation*}
    Therefore,
    \begin{align*}
        I_t(\mathcal{T}(Z)|I_B\otimes\rho_F)&=\sum_{ij}\frac{\|\mathcal{T}_0(Z_{ij})\|_2^2}{(1-t)\lambda_i+t\lambda_j}\leq \|\mathcal{T}_0\|_{2\to2}^2\cdot \sum_{ij}\frac{\|Z_{ij}\|^2}{(1-t)\lambda_i+t\lambda_j}=\|\mathcal{T}_0\|_{2\to2}^2 \cdot I_t(Z|I_{BK}\otimes\rho_F)
    \end{align*}
\end{proof}

The first two steps are complete, so we can now to prove \eqref{eq: depoldivergentreduction} and the inverse square decay of $r_d$.
\begin{theorem}\label{thm: depolinversesquare}
    Set $\mathcal{N}=\mathcal{D}_{q_*}:\mathcal{B}(\mathcal{H}_A)\to\mathcal{B}(\mathcal{H}_B),\mathcal{H}_A=\mathcal{H}_B=\mathbb{C}^m,m\geq 2$. If $\mathcal{M}:\mathcal{B}(\mathcal{H}_A)\to\mathcal{B}(\mathcal{H}_B)$ is another quantum channel with $\|\mathcal{N}-\mathcal{M}\|_\diamond=:r_d'$, then we can set:
    \begin{equation*}
        r_d= c_m(\mathcal{N})d^{-2}\text{ for some $d$-independent value }c_m(\mathcal{N})>0\text{ in Theorem~\ref{thm: divergentdim}}
    \end{equation*}
    In other words, if $r_d'\leq\epsilon, \epsilon>0$:
    \begin{equation*}
        \mathcal{Q}_d(\mathcal{M})>0\implies d\geq c_m'(\mathcal{N})\epsilon^{-1/2}\text{ for some $d$-independent value }c_m'(\mathcal{N})>0.
    \end{equation*}
    That is, $d=\Omega(\epsilon^{-1/2})$ is required to give positive $\mathcal{Q}_d$, near the depolarising channel $\mathcal{D}_{q_*}$.
\end{theorem}
\begin{proof}$ $\\
    \textit{Step 1 (Preliminary Results).}
    By the pinching inequality (see e.g. \cite[Lemma 4]{ogawa2004error}):
    \begin{equation}\label{eq: pinching}
        \rho_{AF}\leq mI_A\otimes \rho_F,\quad \rho_{EF}=\rho_{BFK}\leq m\rho_{BF}\otimes I_K .
    \end{equation}
    The operator $A_t$ from Lemma~\ref{lem: depolconnectinggaps1} can be bounded (identifying $\mathcal{H}_A=\mathcal{H}_B$):
    \begin{align*}
        A_t &= tA+(1-t)B=I_A\otimes (tL_{\rho_F}+(1-t)R_{\rho_F})+\frac{m}{m+1}\Pi\circ(tL_{\rho_{BF}'}+(1-t)R_{\rho_{BF}'})\\
        &\geq I_A\otimes (tL_{\rho_F}+(1-t)R_{\rho_F}).
    \end{align*}
    This allows us to connect the problem back to the Fisher informations, using \eqref{eq: removeT} and \eqref{eq: pinching}. To understand this, note that (again, identifying $\mathcal{H}_A=\mathcal{H}_B$): \[\rho_{BF}=\frac{m+2}{2(m+1)}\rho_{AF}+\frac{1}{2(m+1)}I_A\otimes \rho_F\leq \frac{m+1}{2}I_A\otimes\rho_F.\] Therefore:
    \begin{align*}
        I_t((X_t)_{BF}|\rho_{BF})&\leq \|x_t\|_{\mathrm{arith},t,\rho_{BF}}^2\leq\frac{m+1}{2}\|x_t\|_{\mathrm{arith},t,I_B\otimes \rho_{F}}^2\leq\frac{m+1}{2}\|x_t\|_{A_t}^2
    \end{align*}
    Further, for arbitrary $Z_{BKF}\in\mathcal{B}(\mathcal{H}_{BKF})$, bearing in mind that $0<\rho\leq \lambda\sigma\implies I_t(\cdot|\sigma)\leq \lambda I_t(\cdot|\rho)$:
    \begin{equation*}
        \|\mathcal{T}(Z_{BKF})\|_{A_t^{-1}}^2\leq I_t(\mathcal{T}(Z)|I_{B}\otimes\rho_F)=\|\mathcal{T}_0\|_{2\to2}^2\cdot I_t(Z|I_{BK}\otimes\rho_F)\leq \frac{m+1}{2}\|\mathcal{T}_0\|_{2\to2}^2\cdot I_t(Z|I_{K}\otimes\rho_{BF}).
    \end{equation*}
    Define $C_1:=\frac{m+1}{2},C_2:=\frac{m+1}{2}\|\mathcal{T}_0\|_{2\to 2}^2$; these depend on $m$, but not $d=d_F$.\\
    
    \textit{Step 2 (Combining the results).}
    Write $(\bar{X}_t)_{BFK}$ as follows: \[(\bar{X}_t)_{BFK}=\sum_{ii',jj'}X_{ii',jj'}(t)\ket{i}\bra{j}_{BF}\otimes \ket{i'}\bra{j'}_K,\] each $X_{ij,i'j'}(t)$ has numerator and denominator degree at most $2d_B d_F\equiv2md$:
    \begin{equation*}
        X_{ij,i'j'}(t)=(X_{BFK})_{ii',jj'}-(1-t)\sum_k\frac{(X_{BF})_{ik}(\rho_{BFK})_{ki',jj'}}{t\lambda_i+(1-t)\lambda_k}-t\sum_k\frac{(\rho_{BFK})_{ii',kj'}(X_{BF})_{kj}}{t\lambda_k+(1-t)\lambda_j}.
    \end{equation*}
    By Lemma~\ref{lem: derivbound}, setting $n=2md$ and using $C:=\frac{2560}{9}$:
    \begin{align*}
        \int_0^1I_t(\partial_y(\bar{X}_t)_{BFK}|\rho_{BF}\otimes I_K)\:dt&=\sum_{ii',jj'} \int_0^1\frac{|\partial_yX_{ii,jj'}(t)|^2}{t\lambda_i+(1-t)\lambda_j}\:dt\\
        &\leq C(2md)^2\sum_{ii',jj'} \int_0^1\frac{|X_{ii,jj'}(t)|^2}{t\lambda_i+(1-t)\lambda_j}\:dt\\
        &=C(2md)^2\int_0^1 I_t((\bar{X}_t)_{BFK}|\rho_{BF}\otimes I_K)
    \end{align*}
    Recall $\mathcal{T}(\bar{X}_t)_{BFK}=B_t(x_t)=:r_t$. By Lemma~\ref{lem: triangleineq}, and setting $Z_{BKF}=(\bar{X}_t)_{BKF},(\partial_y\bar{X}_t)_{BKF}$, we can finally connect the integrals of $\|x_t\|_{\mathrm{arith},t,\rho_{BF}}^2$ and $I_t((\bar{X}_t)_{EF}|\rho_{EF})$:
    \begin{align*}
        \int_0^1 \|x_t\|_{\mathrm{arith},t,\rho_{BF}}^2\:dt&\leq C_1\int_0^1\|x_t\|_{A_t}^2\:dt\leq C_1\left(33\int_0^1 \|r_t\|_{A_t^{-1}}^2\:dt+32\int_0^1\|\partial_yr_t\|_{A_t^{-1}}^2\:dt\right)\\
        &\leq C_1C_2\left(33\int_0^1 I_t(\bar{X}_t|I_K\otimes\rho_{BF})\:dt+32\int_0^1 I_t(\partial_y\bar{X}_t|I_K\otimes\rho_{BF})\:dt\right)\\
        &\leq C_1C_2(33+32C(2md)^2)\int_0^1 I_t(\bar{X}_t|I_K\otimes\rho_{BF})\:dt\\\
        &\leq mC_1C_2(33+32C(2md)^2)\int_0^1 I_t(\bar{X}_t|\rho_{BKF})\:dt
    \end{align*}
    Define $C_m':=mC_1C_2(33+128m^2C)$. By Lemma~\ref{lem: depoldivergentreduction}, we can take $k_{m,d}(\mathcal{N})$ satisfying:
    \begin{equation*}
        k_{m,d}(\mathcal{N})=\frac{c(\mathcal{N})}{1+C_m'd^2}
    \end{equation*}
    Which implies we can take $r_d$ satisfying:
    \begin{equation*}
        r_d=\frac{\lambda(\mathcal{N})c_{m,d}(\mathcal{N})}{m(1+c_{m,d})}=\frac{\lambda(\mathcal{N})c(\mathcal{N})}{m(1+c(\mathcal{N})+C_m'd^2)}\geq \frac{\lambda(\mathcal{N})c(\mathcal{N})}{m(1+c(\mathcal{N})+C_m')}d^{-2}.
    \end{equation*}
    So that:
    \begin{equation*}
        \|\mathcal{N}-\mathcal{M}\|_\diamond\leq \frac{\lambda(\mathcal{N}) c(\mathcal{N})}{m(c(\mathcal{N})+C')}d^{-2}= r_d\implies \mathcal{Q}_d(\mathcal{M})=0.
    \end{equation*}
    Indeed, $c_m(\mathcal{N}):=\frac{\lambda(\mathcal{N}) c(\mathcal{N})}{m(c(\mathcal{N})+C')}$ depends only on $\mathcal{N}=\mathcal{D}_{q_*}$.
\end{proof}
\textbf{Remark.} This offers a partial converse to Theorem~\ref{thm: boundarydfromSLD}, which constructed a relative entropy advantage with $d\sim 1/\sqrt{\Delta_\mathrm{SLD}^{\mathcal{N}_\epsilon}}$ for positive $Q_{ss}$ quantum channels approaching the anti-degradable boundary $\mathcal{N}_\epsilon\to\mathcal{N}$. For the depolarising channels, we found that $d=\mathcal{O}(\epsilon^{-1/2})$ suffices for $\Delta^{\mathcal{D}_{q_m-\epsilon}}$. Indeed, we know that $Q_{ss}(\mathcal{D}_q)>0$ for $q<q_m$. However, Theorem~\ref{thm: depolinversesquare} establishes that positive $\mathcal{Q}_d(\mathcal{D}_{q_m-\epsilon})$ occurs at around $d=\Theta(\epsilon^{-1/2})$, as $\epsilon\to 0^+$.

\section{The Non-Attainment of the Qss}\label{sec: non-attainment}
The $Q_{ss}$ is convex, additive and single letter -- but for a fixed quantum channel $\mathcal{N}$, is the single letter formula \eqref{eq: singleletter2} feasible? \cite{smith2008quantum} proposed that perhaps the output Hilbert space dimension $d=d_F$ of the symmetric-side channel can be bounded, which would have made it tractable. Surprisingly, in this section, we find that for all full Kraus rank quantum channels with positive $Q_{ss}$, it is necessary to take the limit $d\to\infty$ in order to calculate the $Q_{ss}$. 

We take a similar approach to \cite{ahmed2026}, as we show that at sufficiently large $d$, we can make a strict improvement to $\mathcal{Q}_d$ by taking $d\mapsto 3d$. In practice, our perturbative method is closely related to \cite{wu2026small}, studying the first and second order behaviours of the rate $h$. The RLD Fisher information is used to handle the second order behaviour, instead of the BKM Fisher information directly. There is a price we pay for using this reduction to detect an improvement, which is that we only deal with full Kraus rank quantum channels and we cannot address the error $|Q_{ss}(\mathcal{N})-\mathcal{Q}_d(\mathcal{N})|$ more accurately.  In return, this method allows us to prove a fairly general result, which is the focus of our section:
\begin{theorem}[Non-attainability]\label{thm: non-attainment}
    If the quantum channel $\mathcal{N}:\mathcal{B}(\mathcal{H}_A)\to\mathcal{B}(\mathcal{H}_B)$ has full Kraus rank and $Q_{ss}(\mathcal{N})>0$, then:
    \begin{equation*}
        \mathcal{Q}_d(\mathcal{N})<Q_{ss}(\mathcal{N})\quad \forall d\in\mathbb{N}.
    \end{equation*}
\end{theorem}

This section is split into four subsections. Section~\ref{sec: nonattainfoundations} lays the foundations for the perturbative method. Section~\ref{sec: improvementstoopt} demonstrates how perturbations are used to yield conditional improvements in our $Q_{ss}$ estimate. Section~\ref{sec: MarkovState} concludes the proof of Theorem~\ref{thm: non-attainment}; if none of the conditions required of these improvements are satisfied, the quantum Markov state is an optimiser for every $d$, and thus $Q_{ss}(\mathcal{N})=0$. Finally, Section~\ref{sec: comparingcapacities} frames this result in the context of quantum capacities more generally. 

\subsection{Foundations for Studying Improvements}\label{sec: nonattainfoundations}

Throughout this section, we fix a full Kraus rank quantum channel $\mathcal{N}:\mathcal{B}(\mathcal{H}_A)\to\mathcal{B}(\mathcal{H}_B)$. The reason for this is Proposition~\ref{prop: 2ndordertest}. This excludes the degradable channels for $\dim\mathcal{H}_A>1$ \cite[Theorem 3]{cubitt2008structure}. We must exclude the degradable and anti-degradable channels $\mathcal{M}$ because their assisted capacities are given by $Q_{ss}(\mathcal{M})=Q(\mathcal{M})=I_c(\mathcal{M})\equiv\mathcal{Q}_1(\mathcal{M})$. $Q_{ss}(\mathcal{M})$ is attained via a trivial symmetric-side channel, but we are searching for cases where a finite $d$ is insufficient for the optimisation \eqref{eq: singleletter2}. 

Based on the quantum channel $\mathcal{N}$, we define $h(\rho_{AC}):=S(BC)_\rho-S(EC)_\rho$, and $f(\rho):=\frac{1}{2}(h(\rho_{AF})-h(\rho_{RAF}))\equiv\frac{1}{2}[I(R\rangle BF)_\rho-I(R\rangle EF)_\rho]$ for $\rho\in\mathcal{D}(\mathcal{H}_{RAFG})$. In the calculation of $f$, $R$ is the ``reference system'' and $F$ is the ``spectator'' system. For convenience, recall that the optimisation \eqref{eq: singleletter2} is given by
\begin{equation*}
    Q_{ss}(\mathcal{N})=\sup_d \mathcal{Q}_d\equiv\sup_{\substack{R,F\cong G\\\ket\psi\in \mathcal{H}_{RAFG},F\leftrightarrow G}} h(\psi_{AF})=\sup_{\substack{R,F,G\\\rho\in\mathcal{D}(\mathcal{H}_{RAFG})}} f(\rho).
\end{equation*}

The last expression does not rely on an $FG$-symmetric state, and its equivalence derives from the following \emph{symmetrisation lemma}, which states that there always exists a pure, symmetric state $\psi$ that achieves a higher rate $h(\psi_{AF})\equiv f(\psi)$ in a higher dimensional space. Implicitly, $\mathcal{Q}_d\equiv\mathcal{Q}_d(\mathcal{N})$.

\begin{lemma}{(Symmetrisation Lemma)}\label{lem: puresymm}
    Provided a state $\alpha\in\mathcal{D}(\mathcal{H}_{RAJ})$, with $\operatorname{rk}\alpha=r, \operatorname{dim}\mathcal{H}_J=m$, there exists a state in a larger Hilbert space, $\ket{\Psi}\in \mathcal{H}_{RA}\otimes \operatorname{Sym}^2(\mathbb{C}^{r+m})\leq \mathcal{H}_{RA\tilde{F}\tilde{G}}$, such that:
    \begin{equation*}
        h(\Psi_{A\tilde{F}})=f(\alpha):=\frac{1}{2}(h(\alpha_{AJ})-h(\alpha))
    \end{equation*}
\end{lemma}
\begin{proof}
See Appendix~\ref{app: symmetrisation}
\end{proof}
\textbf{Remark.} This lemma will be the main reason that we take $d\to 3d$ for a strict improvement.

We require two ingredients to deal with the behaviour of $h$ under perturbations: a first derivative test, and a second order test based on the RLD Fisher information. 

The first derivative test offers a necessary condition for the global maxima, very much in the spirit of the KKT conditions used to solve non-linear optimisation problems (see e.g. \cite{samworth2026modern}). 

\begin{proposition}[First Derivative Test]\label{prop: 1stderivtest}
    Fix a quantum channel $\mathcal{N}:\mathcal{B}(\mathcal{H}_A)\to\mathcal{B}(\mathcal{H}_B)$. Consider systems $F\cong G$, $\dim \mathcal{H}_F=:d$, and a reference system $R$. Let $\ket{\psi}\in\mathcal{H}_{RA}\otimes\operatorname{Sym}^2(\mathbb{C}^d)\leq\mathcal{H}_{RAFG}$ maximise $h(\psi_{AF})$, then it satisfies a matrix equation:
    \begin{equation}\label{eq: 1stderivtest}
        K\ket\psi=0.
    \end{equation}
    Specifically, for the operator $H_{AF}=\mathcal{N}_E^*(\log\psi_{EF})-\mathcal{N}_B^*(\log\psi_{BF})$ (define $H_{AG}$ similarly), and using the abuse of notation 
    $H_{AF}\equiv H_{AF}\otimes I_{RG}, H_{AG}\equiv H_{AG}\otimes I_{RF}$, we can take: \begin{equation}\label{eq: defofK}
    K=H_{AF}+H_{AG}-2\mathcal{Q}_d(\mathcal{N})I_{RAFG}.
    \end{equation}
    
\end{proposition}
\begin{proof}$ $\\
    This result is based on the simple fact: if $\ket\psi$ is a global optimiser of $h$, then any small perturbation in the state should not increase $h(\psi_{AF})$. 

    Consider a variable (unnormalised) pure, symmetric state $\ket{\varphi}$, and from the following (normalised) perturbation of $\ket{\psi}$, for small $\epsilon>0$:
    \begin{equation*}
        \ket{\psi(\epsilon)} = \frac{\ket{\psi}+\epsilon\ket{\varphi}}{\|\ket{\psi}+\epsilon\ket{\varphi}\|_2}.
    \end{equation*}
    Considering the Stinespring isometry $V:\mathcal{H}_A\to\mathcal{H}_{BE}$, let:
    \[\ket{\Psi(\epsilon)}:=I_{RFG}\otimes V\ket{\psi(\epsilon)}.\]
    We are interested in how this changes $h(\psi_{AF})$. Define the orthogonal projector onto the support of $\psi_{BF}$, $\Pi_{BF}:=\psi_{BF}^0$, and $\Pi_{BF}^\perp:=I-\Pi_{BF}$. Let also $\Pi_{EF}:=\psi_{EF}^0$ and $\Pi_{EF}^\perp=I-\Pi_{EF}$. We will use the abuse of notation $\Pi_{BF}\equiv I_{REG}\otimes \Pi_{BF}$, etc. A reduced positive definite operator is positive definite, so:\[\Pi_{BF}^\perp\ket{\Psi(0)}=\Pi_{EF}^\perp\ket{\Psi(0)}=0.\]
    Therefore, applying these orthogonal projectors to $\ket{\Psi(\epsilon)}=\ket{\Psi(0)}+\mathcal{O}(\epsilon)$, 
    \begin{align*}
    \Pi_{BF}^\perp\ket{\Psi(\epsilon)}&=\mathcal{O}(\epsilon),\quad \Pi_{EF}^\perp\ket{\Psi(\epsilon)}=\mathcal{O}(\epsilon)\\
    \implies&\|\Pi_{BF}^\perp\ket{\Psi(\epsilon)}\|_2^2=\Tr \Pi_{BF}^\perp\psi_{BF}(\epsilon)=\mathcal{O}(\epsilon^2),\|\Pi_{EF}^\perp\ket{\Psi(\epsilon)}\|_2^2=\Tr \Pi_{EF}^\perp\psi_{EF}(\epsilon)=\mathcal{O}(\epsilon^2)
    \end{align*}
    For small $\epsilon>0$, the smallest $\dim\Pi_{BF}^\perp$ eigenvalues of $\psi_{BF}(\epsilon)$ and the smallest $\dim\Pi_{EF}^\perp$ eigenvalues of $\psi_{EF}(\epsilon)$ are order $\mathcal{O}(\epsilon^2)$. Since $\epsilon^2\log\epsilon^2=o(\epsilon)$, they do not contribute to the derivative of the output entropies. This means that only the eigenvalues and eigenvectors contained within the support of $\psi_{BF},\psi_{EF}$ are relevant to the first derivative of $h(\psi_{AF}(\epsilon))$. 
    
    Define the tangent, \[X_{AF}:=\left.\frac{d}{d\epsilon}\right|_{\epsilon=0} \psi_{AF}(\epsilon)=\operatorname{Tr}_{RG}\left[\ket{\varphi}\bra{\psi}+\ket{\psi}\bra{\varphi}-2\mathrm{Re }\braket{\psi|\varphi}\ket{\psi}\bra{\psi}\right]\]
    Note: $\Pi_{BF}^\perp X_{BF}\Pi_{BF}^\perp=0$ and $\Pi_{EF}^\perp X_{EF}\Pi_{EF}^\perp=0$.

    $S(\rho)=-D(\rho\|\rho^0)$ for positive semi-definite operators $\rho$, where $\rho^0$ is the projector onto its support. Using \eqref{eq: entropytaylor}, the derivatives of the output entropies are:
    \begin{align*}
    \left.\frac{d}{d\epsilon}\right|_{\epsilon=0}S(\psi_{BF}(\epsilon))&=-\langle X_{BF},\log\psi_{BF}+(\log e)\Pi_{BF}\rangle_\mathrm{HS}=-\langle X_{BF},\log\psi_{BF}+(\log e)I_{BF}\rangle_\mathrm{HS}\\
    \left.\frac{d}{d\epsilon}\right|_{\epsilon=0}S(\psi_{EF}(\epsilon))&=-\langle X_{EF},\log\psi_{EF}+(\log e)\Pi_{EF}\rangle_\mathrm{HS}=-\langle X_{EF},\log\psi_{EF}+(\log e)I_{EF}\rangle_\mathrm{HS}
    \end{align*}
    
    We can evaluate the derivative of the rate $h(\psi_{AF}(\epsilon)):=S(\psi_{BF}(\epsilon))-S(\psi_{EF}(\epsilon))$, which must be zero:
    \begin{align*}
        \left.\frac{d}{d\epsilon}\right|_{\epsilon=0}h(\psi_{AF}(\epsilon))&=-\langle X_{BF},\log\psi_{BF}+(\log e) I_{BF}\rangle_\mathrm{HS}+\langle X_{EF},\log\psi_{EF}+(\log e) I_{EF}\rangle_\mathrm{HS}\\
        &=\langle X_{AF},-\mathcal{N}_B^*\log\mathcal{N}_B(\psi_{AF})+\mathcal{N}_E^*(\log\mathcal{N}_E(\psi_{AF}))\rangle_\mathrm{HS}\\&
        =\langle X_{AF},H_{AF}\rangle_\mathrm{HS}
        \\&=
        \operatorname{Re}\bra{\psi}(H_{AF}+H_{AG})\ket{\varphi}
        -
        \operatorname{Re}\braket{\psi|\varphi}
        \bra{\psi}(H_{AF}+H_{AG})\ket{\psi}\\
        &=: \operatorname{Re}\bra{\psi}H_{AF}+H_{AG}-\lambda 1\ket{\varphi}=0.
    \end{align*}
    In the second equality, we used the unitality $1_F\otimes\mathcal{N}_B^*(1_{BF})=1_F\otimes\mathcal{N}^*_E(1_{EF})=1_{AF}$; in the fourth equality we used the $FG$-symmetry of $\ket\psi,\ket{\varphi}$, and finally we defined $\lambda := \bra{\psi}H_{AF}+H_{AG}\ket{\psi}$. 
    
    Because $\ket{\varphi}=(H_{AF}+H_{AG}-\lambda I)\ket{\psi}$ is a valid choice of (unnormalised) pure, symmetric state:
    \begin{equation*}
        (H_{AF}+H_{AG}-\lambda I)\ket{\psi}=0.
    \end{equation*}
    Finally, to determine $\lambda$, we use the definition of $H$, and the fact $\ket{\psi}$ is $FG$-symmetric and optimal:
    \begin{equation*}
        \lambda = 2\operatorname{Tr} \psi_{AF}H_{AF}=2(S(\psi_{BF})-S(\psi_{EF}))=2\mathcal{Q}_d(\mathcal{N}).
    \end{equation*}
    This concludes the proof.
    
\end{proof}

The next ingredient addresses the second order behaviour of $h$, since one component of this is the BKM Fisher information gap between the channel output and the environment output. It uses the relatively simple RLD gap as a certificate for a negative BKM gap. 

\begin{proposition}[RLD Second Order Test]\label{prop: 2ndordertest} 
Fix a quantum channel $\mathcal{N}:\mathcal{B}(\mathcal{H}_A)\to \mathcal{B}(\mathcal{H}_B)$ with full Kraus rank and a state $\psi_{AF}\in\mathcal{D}(\mathcal{H}_{AF})$. Define the projector onto its support, $\Pi_{AF}:=\psi_{AF}^0$.  For any complex operator $Z_{AF}\in\mathcal{B}(\mathcal{H}_{AF})$ with $\Pi_{AF} Z_{AF}=Z_{AF}$ (i.e. $\operatorname{Im}Z_{AF}\leq \operatorname{supp}\psi_{AF}$):
\begin{equation}\label{eq: negativeRLDgap}
\Delta_\mathrm{RLD}^\mathcal{N}(Z_{AF}|\psi_{AF})\leq 0.
\end{equation}
Equality holds iff
$Z_{AF}\in\psi_{AF}(I_A\otimes\mathcal{B}(\mathcal{H}_F))$.
Further, if $Z_{AF}\Pi_{AF}=Z_{AF}$ and $\Delta_\mathrm{RLD}(Z_{AF}|\psi_{AF})<0$, then there exists some $a,b>0, a+b=1$:
\begin{equation}\label{eq: negativeBKMgap}
\Delta_\mathrm{BKM}
\left(
\left.
\begin{pmatrix}
0 & iZ_{AF}\\
-iZ_{AF}^* & 0
\end{pmatrix}\right|\begin{pmatrix}
a\psi_{AF} & 0\\
0 & b\psi_{AF}
\end{pmatrix}\right)<0,
\end{equation}

\end{proposition}
\begin{proof}$ $\\
    Write the minimal Kraus representation of $\mathcal{N}$:
    \[\mathcal{N}(\rho)=\sum_{i=1}^{d_A d_B} K_i\rho K_i^*,\quad K_i\in\mathcal{B(\mathcal{H}_A,\mathcal{H}_B)}.\]
    We start with an observation that the following matrix is positive semi-definite. Using the abuse of notation $K_i\equiv I_F\otimes K_i$, we define the blocks $L_i=\psi_{AF}^{1/2}K_i^*,C_j=\psi_{AF}^{-1/2}ZK_j^*\in\mathcal{B}(\mathcal{H}_{BF},\mathcal{H}_{AF})$ for $i,j=1,...,d_Ad_B$, then:
    \begin{align*}
        \begin{pmatrix}
            \psi_{BF} & Z_{BF}\\
            Z_{BF}^* &1_F\otimes \mathcal{N}(Z_{AF}^*\psi_{AF}^{-1}Z_{AF})
        \end{pmatrix}&=\begin{pmatrix}
            \left.[(L_i]_{i=1}^{d_Ad_B}\right|[C_j]_{j=1}^{d_Ad_B}
        \end{pmatrix}^*\begin{pmatrix}
            \left.[(L_i]_{i=1}^{d_Ad_B}\right|[C_j]_{j=1}^{d_Ad_B}
        \end{pmatrix}\geq 0
    \end{align*}
    Since $\psi_{BF}>0$ (as full Kraus rank), this matrix is positive iff the Schur complement is positive. This implies that its trace is also positive:
    \begin{align*}
        \operatorname{Tr}[\mathcal{N}_B(Z_{AF}^*\psi_{AF}^{-1}Z_{AF})-Z_{BF}^*\psi_{BF}^{-1}Z_{BF}]&=I_\mathrm{RLD}(Z_{AF}|\psi_{AF})-I_\mathrm{RLD}(Z_{BF}|\psi_{BF})\\&=-\Delta_\mathrm{RLD}^\mathcal{N}(Z_{AF}|\psi_{AF})\geq 0
    \end{align*}
    The second equality derives from the fact that the RLD is invariant under the action of the complementary channel of a full Kraus rank quantum channel (Lemma~\ref{lem: modifiedFishercomplementary}).
    This RLD Fisher information difference is like a variance; defining $W_{BF}:=\psi_{BF}^{-1}Z_{BF}$ and recalling that $\sum_i K_i^*K_i=I$:
    \begin{equation*}
        -\Delta_\mathrm{RLD}(Z|\psi_{AF})=\sum_k\|\psi_{AF}^{-1/2}ZK_k^*-\psi_{AF}^{1/2}K_k^*W\|_\mathrm{HS}^2,
    \end{equation*}
    Indeed, $\Delta_\mathrm{RLD}=0$ iff \begin{equation}\label{eq: RLDgapequalitycondition1}\psi_{AF}^{-1/2}Z_{AF}K_k^*=\psi_{AF}^{1/2}K_k^*W, \quad\forall k.\end{equation} To obtain the equality condition in the proposition, we note that the Kraus operators form a basis, $\operatorname{span}\{K_k^*\}_k=I_F\otimes \mathcal{B}(\mathcal{H}_B,\mathcal{H}_A)$. 
    We work the following block decompositions of the $\psi_{AF},Z_{AF}$ and $W_{BF}$:
    \[\psi_{AF}=\sum_{a'a}\ket{a'}\bra{a}_A\otimes (\psi_{a'a})_F,\quad Z_{AF}=\sum_{a'a}\ket{a'}\bra{a}_A\otimes (Z_{a'a})_F,\quad W=\sum_{bb'}\ket{b}\bra{b'}_B\otimes (W_{bb'})_F.\]
    Since, for all $a,b$, $\ket{b}\bra{a}\in\operatorname{span}\{K_k^*\}_k$, \eqref{eq: RLDgapequalitycondition1} implies that
    \begin{equation*}
        Z_{a'a}\delta_{bb'}=\psi_{a'a}W_{bb'}\quad \forall a,a',b,b'\implies W_{bb'}=\psi_F^{-1}Z_A\delta_{bb'}\implies W_{BF}=I_B\otimes W_F.
    \end{equation*}
    Then, setting $b=b'$ implies that
    \begin{equation*}
        Z_{AF}=\psi_{AF}(I_A\otimes W_F)\in\psi_{AF}(I_A\otimes \mathcal{B}(\mathcal{H}_F)).
    \end{equation*}
    That is, overall, $\Delta_\mathrm{RLD}^\mathcal{N}(Z_{AF}|\psi_{AF})=0$ implies $Z_{AF}\in\psi_{AF}(I_A\otimes \mathcal{B}(\mathcal{H}_F))$. Conversely, $Z_{AF}\in\psi_{AF}(I_A\otimes W_F),W_F\in\mathcal{B}(\mathcal{H}_F)$, means that $Z_{BF}=\psi_{BF}(I_B\otimes W_F)$ and it is immediate that:
    \[-\Delta_\mathrm{RLD}^\mathcal{N}(Z_{AF}|\psi_{AF})=I_\mathrm{RLD}(Z_{AF}|\psi_{AF})-I_\mathrm{RLD}(Z_{BF}|\psi_{BF})=0.\]
    
    It remains to show that $\Delta_\mathrm{RLD}^\mathcal{N}(Z_{AF}|\psi_{AF})<0,Z=\Pi_{AF} Z_{AF}\Pi_{AF}$ implies that we can construct a negative BKM gap. The condition $Z=\Pi Z\Pi$ (or $\operatorname{supp}Z\leq\operatorname{supp}\psi_{AF}$) just keeps the RLDs and BKMs from diverging. Define some operators as follows:\\
    \begin{equation*}
        \rho_{a,b}=\begin{pmatrix}
        a\theta & 0\\0 & b\theta
    \end{pmatrix},\quad X=\begin{pmatrix}
        0 & Y\\ Y^* & 0
    \end{pmatrix},
    \end{equation*}
    And consider the eigendecomposition $\theta_{a,b}=\sum_i \lambda_i\ket{i}\bra{i}$, for an eigenbasis $\{\ket{i}\}_i$. Using L'Hôpital's rule and the fact $a+b=1$:
    \begin{equation*}
        \frac{I_\mathrm{BKM}(X|\rho_{a,b})}{\ln(a/b)}=2\sum_{i,j} |Y_{ij}|^2\frac{\ln(a\lambda_i)-\ln(b\lambda_j)}{(a\lambda_i-b\lambda_j)(\ln a-\ln b)}\overset{a/b\to\infty}{\to}2\sum_{i,j} \frac{|Y_{ij}|^2}{\lambda_i}=2I_\mathrm{RLD}(Y|\theta)
    \end{equation*}
    Therefore, considering the choices $(\theta,Y)=(\psi_{BF},iZ_{BF}),(\psi_{EF},iZ_{EF})$, the BKM gap converges to the negative RLD gap:
    \begin{equation*}
        \frac{\Delta_\mathrm{BKM}(X|\rho_{a,b})}{\ln(a/b)}\overset{a/b\to\infty}{\to}2\Delta_\mathrm{RLD}(Z|\psi_{AF})<0
    \end{equation*}
    There must exist some (non-zero) $a,b,a+b=1$ that give the negative $\Delta_\mathrm{BKM}$.
\end{proof}
\newpage
\textbf{Remarks.}
\begin{enumerate}
    \item The proof of Proposition~\ref{prop: 2ndordertest} has utilised two reasons why the RLD Fisher information gives a useful reduction: given a full Kraus rank quantum channel, it is invariant under the action of the complementary channel; and an RLD gap can be re-interpreted as the trace of a Schur complement. 
    \item The equality condition, $Z_{AF}\in\psi_{AF}(I_A\otimes \mathcal{B}(\mathcal{H}_F))$, plays a key role in showing that if improvements to $\mathcal{Q}_d$ are not possible, then a quantum Markov state must be a global optimiser for $\mathcal{Q}_d$.
\end{enumerate}

\subsection{Increasing the Side Dimension Yields Improvements}\label{sec: improvementstoopt}

We will now meet a couple conditions that allow for improvements to $\mathcal{Q}_d$, by using the beyond-first order behaviour of $h$ under perturbations. The non-attainment of the $Q_{ss}$ in finite dimensions derives from three methods of constructing an improvement in the coherent information of an $FG$-symmetric pure state $\ket{\psi}$, by upgrading the symmetric side channel, $d\mapsto 2d\text{ or }3d$. Each method follows a program: 
\begin{enumerate}
    \item Take an $FG$-symmetric pure state, usually a global maximiser. Say, $d=\dim F=\dim G$.
    \item Add to the ``reference'' and ``spectator'' systems for the calculation of the rate $f$. Evolve the resulting state over a small parameter.
    \item Taylor expand the channel-output and environment-output entropies of the perturbed state, to find an improved transmission rate. Deal with the singularities that may arise in the environment-output entropy.
    \item Using Lemma~\ref{lem: puresymm} or similar, find a pure, symmetric quantum state encoding a larger symmetric side channel, which obtains this improved rate.
\end{enumerate}
When none of the conditions for these methods are met, we are forced to conclude the optimiser for $d$ dimensions is a quantum Markov state, so $\mathcal{Q}_d=0$. The latter is not possible when the full Kraus rank quantum channel has a positive $Q_{ss}$, as there must exist a sufficiently large $d$ such that the rate $\mathcal{Q}_d$ is positive (by definition). 

For these results, we must introduce some notation. Usually, we begin with a pure, $FG$-symmetric state $\ket{\psi}\in\mathcal{H}_{RA}\otimes\operatorname{Sym}^2(\mathbb{C}^d)\leq\mathcal{H}_{RAFG}$. We denote the projector onto $\psi_{AF}$ by $\Pi_{AF}:=\psi_{AF}^0$ and the projector into its kernel by $\Pi_{AF}^\perp:=I_{AF}-\Pi_{AF}$ (as we've already used in Section~\ref{sec: nonattainfoundations}), and we sometimes use the abuse of notation $\Pi_{AF}\equiv I_{RG}\otimes\Pi_{AF}$, etc., but it should be clear from context. Similarly, define $\Pi_{AG},\Pi_{AG}^\perp$. Recall the meaning of the support, $\operatorname{supp}\psi_{AF}:=\operatorname{Im}\Pi_{AF}$, etc. We define $\Pi_\mathrm{sym}\in\mathcal{B}(\mathcal{H}_{RAFG})$ to be the projector onto the subspace $\operatorname{Im}\Pi_{AF}\cap\operatorname{Im}\Pi_{AG}$, and $\Pi_\mathrm{sym}^\perp:=I-\Pi_\mathrm{sym}$. For the operator $K\in\mathcal{B}(\mathcal{H}_{RAFG})$ defined in \eqref{eq: defofK}, we let $K_\mathrm{sym}:=(\Pi_\mathrm{sym}K\Pi_\mathrm{sym})_{\operatorname{supp}\Pi_\mathrm{sym}}$.

The first conditional improvement is based on the RLD test, Proposition~\ref{prop: 2ndordertest}. 

\begin{proposition}[Inducing BKM Behaviour for Improvement]\label{prop: bkmimprove}
    Fix a full Kraus rank quantum channel $\mathcal{N}:\mathcal{B}(\mathcal{H}_A)\to \mathcal{B}(\mathcal{H}_B)$, and an $FG$-symmetric pure state $\ket\psi\in\mathcal{D}(\mathcal{H}_{RAFG}),\dim\mathcal{H}_F=\dim\mathcal{H}_G=d$, with rate $h(\psi_{AF})=\mathcal{Q}_d$. Any complex vector $\ket{\chi}\in \operatorname{ker}K_{\operatorname{sym}}$ that gives rise to a strictly negative RLD gap $\Delta_\mathrm{RLD}^\mathcal{N}(Z_\chi|\psi_{AF})<0$ through the choice $Z_\chi :=\operatorname{Tr}_{RG} \ket\chi\bra\psi$, i.e.
    \begin{equation*}
        Z_\chi :=\operatorname{Tr}_{RG} \ket\chi\bra\psi\notin\psi_{AF}(I_A\otimes\mathcal{B}(\mathcal{H}_F)),
    \end{equation*}
    offers an enlargement in side dimension $3d$, i.e. $\mathcal{Q}_{3d}>\mathcal{Q}_d$.
\end{proposition}
\begin{proof}$ $\\
    As it will soon become clear, there are two reasons for choosing $\ket\chi\in\operatorname{ker}K_{\operatorname{sym}}$: implicitly, $\ket{\chi}\in \operatorname{supp}\Pi_{\operatorname{sym}}$, which means that $\Pi_{AF}Z_\chi=Z_\chi$ (required for Proposition~\ref{prop: 2ndordertest}), and it also gives rise to a natural quantum evolution generator for the perturbation; secondly, we've chosen from $\operatorname{ker}K_{\operatorname{sym}}$ to make sure only the BKM metric governs the second order behaviour of the perturbation. 

    \textit{Step 1 (Picking an evolution generator).}\\
    Observe that the first point implies that $\ket{\chi}\in \operatorname{supp}\Pi_{AG}$ and $\ket{\psi}$ have a ``joint'' Schmidt decomposition:
    \begin{equation*}
        \ket{\psi}=\sum_i \sqrt{\lambda_i}\ket{u_i}_{RF}\ket{v_i}_{AG},\quad \ket{\chi}=\sum_i \ket{x_i}_{RF}\ket{v_i}_{AG}
    \end{equation*}
    We keep $\ket{x_i}$ unnormalised; they could be $0$. 
    
    We can define a linear operator $M_{RF}:\ket{u_i}\mapsto \frac{1}{\sqrt{\lambda_i}}\ket{x_i}$, so that
    \begin{equation*}
        M_{RF}\ket{\psi}=\ket{\chi}.
    \end{equation*}
    
    We pick a generator and an auxiliary state for the evolution of $\psi_{RAF}$, for some $a,b\in(0,1),a+b=1$:
    \begin{equation*}
        T=I_A\otimes \frac{1}{b}(M_{RF}\otimes \ket{1}\bra{1}_C\otimes\ket{0}\bra{1}_{C'}+\text{h.c.}),\quad \ket{v}_{CC'}=\sqrt{a}\ket{00}+\sqrt{b}\ket{11}.
    \end{equation*}

    \textit{Step 2 (The Perturbed Rate).}\\
    The $C$ system will be considered another ``reference system'' in the calculation of $f$. Define the evolved state on $RAFCC'$, from the initial state $\alpha_0:=\psi_{RAF}\otimes \ket{v}\bra{v}_{CC'}$, as $\epsilon\to 0$:
    \begin{equation*}
        \alpha_\epsilon:=e^{\ii\epsilon T}(\psi_{RAF}\otimes\ket{v}\bra{v}_{CC'})e^{-i\epsilon T}=\alpha_0+i\epsilon[T,\alpha_0]-\frac{\epsilon^2}{2}[T,[T,\alpha_0]]+\mathcal{O}(\epsilon^3).
    \end{equation*}
    The reduced state on the non-reference systems $AFC'$ can be written in the form:
    \begin{equation*}
        \beta_\epsilon=\operatorname{Tr}_{RC}\alpha_\epsilon= \begin{pmatrix}
            a\psi_{AF} & 0\\ 0 & b\psi_{AF}
        \end{pmatrix}_{C'|AF}+\epsilon X +\frac{\epsilon^2}{2}\cdot\frac{2}{b}Y+\mathcal{O}(\epsilon^3),
    \end{equation*}
    where, using the abuse of notation $M_{RF}\equiv I_A\otimes M_{RF}$:
    \begin{equation*}
        X=\begin{pmatrix}
            0 & iZ_\chi\\
            -iZ_\chi^* & 0
        \end{pmatrix}_{C'|AF},\quad Y=\begin{pmatrix}
            \operatorname{Tr}_{R}M_{RF}\psi_{RAF}M_{RF}^* & 0\\
            0 & -\frac{1}{2}\operatorname{Tr}_R\{M_{RF}^*M_{RF},\psi_{RAF}\}
        \end{pmatrix}_{C'|AF}.
    \end{equation*}
    
    $T$ does not act on the system $A$, so the unitary invariance of entropies gives,
    \begin{equation*}
        h(\alpha_\epsilon)=h(\psi_{RAF})=-h(\psi_{AF})=-\mathcal{Q}_d,
    \end{equation*}
    And this reduces calculating $f(\alpha_\epsilon)$ (to find an improvement to $\mathcal{Q}_d$) to working with $h(\beta_\epsilon)$:
    \begin{equation*}
        f(\alpha_\epsilon)\equiv \frac{1}{2}(h(\beta_\epsilon)-h(\alpha_\epsilon))=\frac{1}{2}(h(\beta_\epsilon)+\mathcal{Q}_d).
    \end{equation*}
    As in the proof of Proposition~\ref{prop: 1stderivtest}, we differentiate $h$, but at $\beta_0=\begin{pmatrix}
            a\psi_{AF} & 0\\ 0 & b\psi_{AF}
        \end{pmatrix}_{C'|AF}$. 
        
        Define $H':=I_{C'}\otimes H_{AF}$, then the second order expansion of $h(\beta_\epsilon)$ is:
    \begin{equation}\label{eq: improvement1_2ndorderpert}
        h(\beta_\epsilon)=h(\psi_{AF})+\epsilon\operatorname{Tr} [H'X]+\frac{\epsilon^2}{2}\left(\frac{2}{b}\cdot\operatorname{Tr}(H'Y)-(\log e) \Delta_\mathrm{BKM}(X|\beta_0)\right)+\mathcal{O}(\epsilon^3).
    \end{equation}
    $H'=I_{C'}\otimes H_{AF}$ comes from the following argument. Defining $\mathcal{N}_B:=1_F\otimes\mathcal{N}$, $\mathcal{N}_E:=1_F\otimes\mathcal{N}^c$: \[G_S:=1_{C'}\otimes\mathcal{N}_S^*(\log (\operatorname{diag}(a,b)_{C'}\otimes \psi_{SF}))=\log(\operatorname{diag}(a,b)_{C'})\otimes\mathcal{N}_S^*(\Pi_{SF})+I_{C'}\otimes \mathcal{N}_S^*(\log\psi_{SF})\] for either system $S=B,E$. Since $\Tr\psi_{SF}(I-\Pi_{SF})=\Tr\psi_{AF}\mathcal{N}_S^*(I-\Pi_{SF})=0$, so by the positive semi-definiteness of the terms, we conclude:
    \[\mathcal{N}_S^*(\Pi_{SF})\Pi_{AF}=\Pi_{AF}\implies (\mathcal{N}_B^*(\Pi_{SF})-\mathcal{N}_E^*(\Pi_{SF}))\Pi_{AF}=0.\]

    Recall, $(I-\Pi_{AF})\ket{\chi}=(I-\Pi_{AF})\ket{\psi}=0$. As $Y$ can be written:
    \[Y=\begin{pmatrix}
            \operatorname{Tr}_{RG}\ket{\chi}\bra{\chi} & 0\\
            0 & -\frac{1}{2}\operatorname{Tr}_{RG}[(M_{RF}^*M_{RF}\ket{\psi})\bra{\psi}+\ket{\psi}(\bra{\psi}M_{RF}^*M_{RF})]
        \end{pmatrix}_{C'|AF},\]
    and therefore $(I-\Pi_{AF})Y(I-\Pi_{AF})=0$, but also $\Pi_{AF}X\Pi_{AF}=0$. From this, we deduce:
    \begin{align*}
        \Tr [(G_E-G_B)X]&=\Tr [I_{C'}\otimes(\mathcal{N}_B^*(\log\psi_{BF})-\mathcal{N}_E^*(\log\psi_{EF}))X]=\Tr[(I_{C'}\otimes H_{AF})X].\\
        \Tr [(G_E-G_B)Y]&=\Tr [I_{C'}\otimes(\mathcal{N}_B^*(\log\psi_{BF})-\mathcal{N}_E^*(\log\psi_{EF}))Y]=\Tr[(I_{C'}\otimes H_{AF})Y].
    \end{align*}
    
    \textit{Step 3 (Simplifying the Perturbed Rate).}\\
    Our choices allow us to remove some of the terms in the expansion of $h(\beta_\epsilon)$:
    \begin{align*}
        \operatorname{Tr} H'X&=0\quad\because H' \text{ is block diagonal and }X\text{ is off diagonal, w.r.t. }C'\\
        \operatorname{Tr} H'Y&=\operatorname{Tr} H_{AF}(Y_{11})_{AF}+\operatorname{Tr} H_{AF}(Y_{22})_{AF}= \bra{\chi}H_{AF}\ket{\chi}-\operatorname{Re}\bra{\psi}H_{AF}M_{RF}^*\ket{\chi}\\
        &=\bra{\chi}H_{AF}\ket{\chi}-\operatorname{Re}\bra{\psi}(2\mathcal{Q}_d-H_{AG})M_{RF}^*\ket{\chi}\\
        &=\bra{\chi}H_{AF}+H_{AG}-2\mathcal{Q}_d\ket{\chi}\equiv\bra{\chi}K_{\operatorname{sym}}\ket{\chi}=0
    \end{align*}
    In the last step, we considered the definition of $K$, and then used that $\ket{\chi}=M_{RF}\ket\psi\in\operatorname{supp}\Pi_{\operatorname{sym}}$ and $\ket\chi\in\operatorname{ker}K_{\operatorname{sym}}$.
    
    This leaves us with only:
    \begin{align*}
        h(\beta_\epsilon)&=h(\psi_{AF})-\frac{\epsilon^2}{2}\cdot\log e \cdot\Delta_\mathrm{BKM}(X|\beta_0)+\mathcal{O}(\epsilon^3)\\&\equiv \mathcal{Q}_d-\frac{\epsilon^2}{2}\cdot\log e\cdot \Delta_\mathrm{BKM}\left(\left.\begin{pmatrix}
            0 & iZ_\chi\\
            -iZ_\chi^* & 0
        \end{pmatrix}_{C'|AF}\right|\begin{pmatrix}
            a\psi_{AF} & 0\\
            0 & b\psi_{AF}
        \end{pmatrix}_{C'|AF}\right)+\mathcal{O}(\epsilon^3)
    \end{align*}
    An explanation for the suggested generator (at least the $\ket{0}\bra{1}$ part) and auxiliary state is now clear: they are used to bring the same form of BKM gap from the RLD second order test into the picture. 
    
    \textit{Step 4 (The Improvement in the Rate).}\\
    The RLD second order test (Proposition~\ref{prop: 2ndordertest}) tell us that there is a negative RLD gap, $\Delta_\mathrm{RLD}^\mathcal{N}(Z_\chi|\psi_{AF})<0$. Since also $\Pi_{AF}Z_\chi\Pi_{AF}=Z_\chi$, we can pick $a,b>0,a+b=1$ s.t. $\Delta_\mathrm{BKM}(X|\beta_0)<0$. Therefore, for sufficiently small $\epsilon$:
    \begin{equation*}
        f(\alpha_\epsilon)=\frac{1}{2}(h(\beta_\epsilon)+\mathcal{Q}_d)=\mathcal{Q}_d-\frac{\epsilon^2}{4}\cdot\log e \cdot \Delta_\mathrm{BKM}(X|\beta_0)+\mathcal{O}(\epsilon^3)>\mathcal{Q}_d
    \end{equation*}
    $\alpha_\epsilon$ has rank $\operatorname{rk}\alpha_\epsilon=\operatorname{rk}\psi_{RAF}\leq \operatorname{dim} G\leq d$ and it uses a ``spectator system'' (i.e. excluding the reference $RC$ and system $A$) of dimension $\operatorname{dim}\mathcal{H}_{FC'}=2d$, so by the Lemma~\ref{lem: puresymm}:
    \begin{equation*}
        \exists\ket{\Psi_\epsilon}\in \mathcal{H}_{RCA}\otimes\operatorname{Sym}^2(\mathbb{C}^{3d})\leq\mathcal{H}_{RCA\tilde{F}\tilde{G}}:\quad h(\Psi_\epsilon)=f(\alpha_\epsilon)>\mathcal{Q}_d.
    \end{equation*}
    We can conclude that $\mathcal{Q}_{3d}>\mathcal{Q}_d$ because of this. 

    \textit{Step 5 (The Singularity).}\\
    It was implicit in \eqref{eq: improvement1_2ndorderpert} that a perturbation term outside the support of $\beta_0$ could contribute, because the complementary channel is not full Kraus rank. This could have caused a singularity in the entropy, through a $\log \epsilon$ term, but this does not happen. 
    
    Consider the purification of $\alpha_\epsilon$:
    \begin{align*}
        \ket{\Phi_\epsilon}=\sqrt{a}\ket{00}_{CC'}\ket{\psi}_{RAFG}&+\sqrt{b}\ket{11}_{CC'}\left(\ket{\psi}_{RAFG}-\frac{\epsilon^2}{2b^2}M_{RF}^*M_{RF}\ket{\psi}_{RAFG}\right)\\&+\frac{i\epsilon}{\sqrt{b}}\ket{10}_{CC'}\ket{\chi}_{RAFG}+\mathcal{O}(\epsilon^3)
    \end{align*}
    By our assumption that $\ket\chi\in \operatorname{supp}\Pi_{\operatorname{sym}}$, the zeroth and first order terms of the above contribute terms to $\beta_\epsilon$ that are contained in $\beta_0$'s support; and this makes their effect on the Taylor expansion of the entropy no different to the non-singular case. However, the second order term could lie outside of the support (i.e. through $\ket{\zeta^\perp}=\Pi_{AF}^\perp M_{RF}^*M_{RF}\ket\psi$), contributing an extra term to $\beta_\epsilon$ at second order, which is not removed by previous arguments.

    Define $\Pi_{EF}:=(1_F\otimes\mathcal{N}^c(\psi_{AF}))^0,\Pi_{EF}^\perp:=I-\Pi_{EF}$. As in the proof of Proposition~\ref{prop: 1stderivtest}, there could be a non-trivial submatrix in $1_F\otimes\mathcal{N}^c(\beta_\epsilon)$ on the space $\operatorname{supp}\Pi_{EF}^\perp$:
    \begin{equation*}
        \frac{\epsilon^4}{4b^3}\ket{1}\bra{1}_{C'}\otimes (\Pi_{EF}^\perp(1_{F}\otimes\mathcal{N}^c)(\operatorname{Tr}_{RG}\ket{\zeta^\perp}\bra{\zeta^\perp})\Pi_{EF}^\perp)+\mathcal{O}(\epsilon^5)
    \end{equation*}
    This causes newly positive eigenvalues (consider the smallest eigenvalues) of $1_F\otimes\mathcal{N}^c(\beta_\epsilon)$ to emerge of order $\mathcal{O}(\epsilon^4)$, which make a contribution $\mathcal{O}(\epsilon^4\log|\epsilon|)$ to the environment entropy, $S(1_F\otimes\mathcal{N}^c(\beta_\epsilon))$. This is, of course, $\mathcal{O}(\epsilon^3)$, which doesn't affect this result. Only the terms within the support of $\Pi_{EF}$ contribute up to the second order of $h(\beta_\epsilon)$.
\end{proof}

The next conditional improvement arises from a deeper study into the first derivative test. 
\begin{proposition}\label{prop: 2ndconditionalimprovement}
    Fix a full Kraus rank quantum channel $\mathcal{N}:\mathcal{B}(\mathcal{H}_A)\to \mathcal{B}(\mathcal{H}_B)$, and an $FG$-symmetric pure state $\ket\psi\in\mathcal{D}(\mathcal{H}_{RAFG}),\dim\mathcal{H}_F=\dim\mathcal{H}_G=d$, with rate $h(\psi_{AF})=\mathcal{Q}_d$. Suppose that a vector $\ket{\varphi}\in \operatorname{supp}\Pi_{\operatorname{sym}}$ satisfies either:
    \begin{enumerate}
        \item $K_{\operatorname{sym}}\ket{\varphi}=\lambda\ket{\varphi},\lambda>0$.
        \item $\ket{\varphi}\in\operatorname{ker}K_{\operatorname{sym}}\backslash\operatorname{ker}K$.
    \end{enumerate}
    Then, it can be used to show $\mathcal{Q}_{2d}>\mathcal{Q}_d$. 
\end{proposition}
\begin{proof}$ $\\
    \textit{Step 1 (The Perturbed State and its Rate).}\\
    Define $H$ and $K$ as before, for the choice $\psi$. Since $K_{\operatorname{sym}}$ and $\operatorname{SWAP}$ commute, we can project $\ket{\varphi}$ into an eigenspace of $\operatorname{SWAP}$ to obtain a simultaneous eigenstate. WLOG, we will assume $\ket{\varphi}$ is already such a simultaneous eigenstate, and we will assume it is normalised. 
    
    However, we will later modify $\ket{\varphi}$ further. The state that we construct to improve the rate $f$ is:
    \begin{equation*}
        \beta_t=(1-t)\psi_{AF}+t\varphi_{AF}
    \end{equation*}
    We introduce a new qubit reference system $R'$, and two ``spectator'' qubit systems $C\cong C'$ to append to our symmetric space, for the calculation of $f$. We pick the Bell pair $\ket{\phi^+}_{CC'}$ and, depending on the $\operatorname{SWAP}$ eigenvalue $\operatorname{SWAP}_{FG}\ket{\varphi}=\pm\ket{\varphi}$, another standard Bell pair $\ket{\psi^\pm}_{CC'}$. The state $\beta_t\otimes I_C/2$ is purified by the following:
    \begin{equation*}
        \ket{\alpha_t}=\sqrt{1-t}\ket{0}_{R'}\ket{\psi}_{RAFG}\ket{\phi^+}_{CC'}+\sqrt{t}\ket{1}_{R'}\ket{\varphi}_{RAFG}\ket{\psi^\pm}_{CC'}
    \end{equation*}
    Indeed, $\operatorname{SWAP}_{(FC)(GC')}\ket{\alpha_t}=\ket{\alpha_t}$, so $\ket{\alpha_t}\in\mathcal{H}_{RR'A}\otimes\operatorname{Sym}^2(\mathbb{C}^{2d})\leq \mathcal{H}_{RR'A(FC)(GC')}$. It is an $(FC)(GC')$-symmetric pure state with:
    \begin{equation*}
        f(\alpha_t)=h((\alpha_t)_{AFC})\equiv h(\beta_t\otimes I_C/2)=h(\beta_t).
    \end{equation*}
    Since $\operatorname{supp}\varphi
    _{AF}\leq\operatorname{supp}\psi
    _{AF}$ by assumption, we can take the following first order expansion (recall $H_{AF},K$ from Proposition~\ref{prop: 1stderivtest}):
    \begin{align*}
        h(\beta_t)&=h(\psi_{AF})+t\langle \varphi_{AF}-\psi_{AF},H_{AF}\rangle_\mathrm{HS}+\mathcal{O}(t^2)\\
        &=h(\psi_{AF})+t(\operatorname{Tr} H_{AF}\varphi_{AF}-h(\psi_{AF}))+\mathcal{O}(t^2)\\
        &=h(\psi_{AF})+\frac{t}{2}\bra{\varphi}K\ket{\varphi}+\mathcal{O}(t^2)\\
        &=h(\psi_{AF})+\frac{t}{2}\bra{\varphi}K_{\operatorname{sym}}\ket{\varphi}+\mathcal{O}(t^2).
    \end{align*}
    In the second equality, we use the form of $H_{AF}$, and shift the adjoint channels to the other argument. In the third equality, we simplify it further by using the definition of $K$, and in the last, we are just saying that $\ket{\varphi}\in \operatorname{supp}\Pi_\mathrm{sym}$.

    \textit{Step 2 (In the case of condition 1).}\\
    When the first condition of the proposition is satisfied, choosing $t$ sufficiently small ensures that $\ket{\alpha_t}$ is a better strategy, and thus $\mathcal{Q}_{2d}>\mathcal{Q}_d$:
    \begin{equation*}
        f(\alpha_t)=h(\psi_{AF})+\frac{\lambda t}{2}+\mathcal{O}(t^2)>\mathcal{Q}_d.
    \end{equation*}
    \textit{Step 3 (In the case of condition 2).}\\
    When $\ket{\varphi}\in\operatorname{ker}K_\mathrm{sym}\backslash\operatorname{ker}K$, $\bra{\varphi}K_\mathrm{sym}\ket{\varphi}=0$, so there is no improvement at the first order in $t$. We make a further perturbation, to $\ket{\varphi}$, using an extra parameter $\delta$. 
    
    But first, recall $\Pi_{EF}:=\psi_{EF}^0,\Pi_{EF}^\perp:=I-\Pi_{EF}$. We apply a pinching map w.r.t. $\{\Pi_{EF},\Pi_{EF}^\perp\}$ on the complementary channel output to give a lower bound on $h$ that separates the effect of the non-full Kraus rank $\mathcal{N}^c$; unital quantum channels like pinching increase the entropy. 
    \begin{equation*}
        h(\beta_t)\geq S((1_F\otimes\mathcal{N})(\beta_t))-S(\Pi_{EF}(1_F\otimes \mathcal{N}^c)(\beta_t)\Pi_{EF})-S(\Pi_{EF}^\perp(1_F\otimes \mathcal{N}^c)(\beta_t)\Pi_{EF}^\perp)
    \end{equation*}
    Using the second assumption, the normalised state, $\ket{\varphi^\perp}:=\frac{K\ket{\varphi}}{\|K\ket{\varphi}\|_2}$ is orthogonal to $\ket{\varphi}$ (since $\bra{\varphi}K\ket{\varphi}=\bra{\varphi}K_\mathrm{sym}\ket{\varphi}=0$). The perturbation we make to $\ket{\varphi}$ is the following, for small $\delta$:
    \begin{equation*}
        \ket{\varphi}\mapsto\ket{\varphi_\delta}=\frac{\ket{\varphi}+\delta\ket{\varphi^\perp}}{\sqrt{1+\delta^2}}
    \end{equation*}
    Restricting the environment output to $\operatorname{supp}\Pi_{EF}$ warrants a modification to $H,K$:
    \begin{align*}
        H_{AF}'&=\mathcal{N}_E^*(\Pi_{EF}(\log \psi_{EF}+(\log e)I_{EF})\Pi_{EF})-\mathcal{N}_B^*(\log\psi_{BF}+(\log e)I_{BF})\\&=H_{AF}-(\log e)\mathcal{N}_E^*(\Pi_{EF}^\perp)\\
        K'&=H_{AF}'+H_{AG}'-2h(\psi_{AF})I=K-(\log e)(\mathcal{N}_E^*(\Pi_{EF}^\perp)+\mathcal{N}_E^*(\Pi_{EG}^\perp))
     \end{align*}
    
    Then, defining $(\beta_{t,\delta})_{AF}:=(1-t)\psi_{AF}+t(\varphi_\delta)_{AF}$, its rate on the restricted environment is:
    \begin{align*}
        S((\beta_{t,\delta})_{BF})-S(\Pi_{EF}(\beta_{t,\delta})_{EF}\Pi_{EF})&=h(\psi_{AF})+t\langle (\varphi_{\delta})_{AF}-\psi_{AF},H_{AF}'\rangle_\mathrm{HS}+\mathcal{O}(t^2)\\
        &=h(\psi_{AF})+t(\operatorname{Tr} (\varphi_\delta)_{AF} H_{AF}'-h(\psi_{AF}))+\mathcal{O}(t^2)\\
        &=h(\psi_{AF})+\frac{t}{2}\bra{\varphi_\delta}K'\ket{\varphi_\delta}+\mathcal{O}(t^2)\\
        &=h(\psi_{AF})+\frac{t}{2}\cdot\frac{2\delta \operatorname{Re}\braket{\varphi|K|\varphi^\perp}+\delta^2\bra{\varphi^\perp}K'\ket{\varphi^\perp}}{1+\delta^2}+\mathcal{O}(t^2)\\
        &=h(\psi_{AF})+t\delta\operatorname{Re}\bra{\varphi}K\ket{\varphi^\perp}+\mathcal{O}(t^2)+\mathcal{O}(t\delta^2)\\&=h(\psi_{AF})+t\delta\|K\ket{\varphi}\|_2+\mathcal{O}(t^2)+\mathcal{O}(t\delta^2)
    \end{align*}
    For the first equality, we differentiated as normal. In the fourth equality, we replaced $K'$ by $K$ at order $\delta$ because:
    \begin{align*}
        &\operatorname{Tr} (1_F\otimes\mathcal{N}^c)^*(\Pi_{EF}^\perp)\psi_{AF}=\operatorname{Tr} \Pi_{EF}^\perp \psi_{EF}=0
        \\&\implies (1_F\otimes\mathcal{N}^c)^*(\Pi_{EF}^\perp)\psi_{AF}=0
        \\&\implies (1_F\otimes\mathcal{N}^c)^*(\Pi_{EF}^\perp)\varphi_{AF}= (1_F\otimes\mathcal{N}^c)^*(\Pi_{EF}^\perp)\Pi_{AF}\varphi_{AF}=0.
    \end{align*}
    We now deal with the environment output on $\operatorname{supp}\Pi_{EF}^\perp$. Consider the Stinespring isometry $V:\mathcal{H}_A\to\mathcal{H}_{BE}$ of $\mathcal{N}$. Since the partial trace of positive definite operator is positive definite, 
    \[\Pi_{EF}^\perp(1_F\otimes V)\ket{\varphi_\delta}=\frac{\delta}{\sqrt{1+\delta^2}}\Pi_{EF}^\perp(1_F\otimes V)\ket{\varphi^\perp}.\]
    We can bound the entropy term on $\operatorname{supp}\Pi_{EF}^\perp$, using the fact that for $p\in(0,1],\rho\in\mathcal{B}_+(\mathcal{H}),\operatorname{Tr}\rho\leq 1$, $S(p\rho)\leq pS(\rho)-p\log p$. That is, setting $p=\frac{t\delta^2}{1+\delta^2}$:
    \begin{equation*}
        S(\Pi_{EF}^\perp(1_F\otimes\mathcal{N}^c)(\beta_{t,\delta})\Pi_{EF}^\perp)=S(p\Pi_{EF}^\perp\varphi^\perp_{EF}\Pi_{EF}^\perp)\leq pS(\Pi_{EF}^\perp\varphi^\perp_{EF}\Pi_{EF}^\perp)-p\log p=\mathcal{O}(p\log p).
    \end{equation*}
    Choosing $n=-\log t,\delta=\frac{\|K\ket{\varphi}\|}{2n}$, then as $n\to\infty$, the lower bound becomes:
    \begin{equation*}
        h(\beta_{t,\delta})\geq \mathcal{Q}_d+\left(\frac{\|K\ket{\varphi}\|_2^2}{4}+o(1)\right)\frac{t}{n}>\mathcal{Q}_d\quad \text{for sufficiently large }n
    \end{equation*}
    Since the purification $\ket{\alpha_{t,\delta}}\in \mathcal{H}_{RR'A}\otimes\operatorname{Sym}^2(\mathbb{C}^{2d})$ has $f(\alpha_{t,\delta})=h(\beta_{t,\delta})>\mathcal{Q}_d$, we have $\mathcal{Q}_{2d}>\mathcal{Q}_d$.
\end{proof}

The next theorem lays the foundations for Section~\ref{sec: MarkovState}. It provides the necessary conditions for no improvement. Note that WLOG, we can assume that $\psi_F>0$.

\begin{theorem}\label{thm: 3rdconditionalimprovement}
    Fix a full Kraus rank quantum channel $\mathcal{N}:\mathcal{B}(\mathcal{H}_A)\to \mathcal{B}(\mathcal{H}_B)$, and an $FG$-symmetric pure state $\ket\psi\in\mathcal{D}(\mathcal{H}_{RAFG}),\dim\mathcal{H}_F=\dim\mathcal{H}_G=d$, with rate $h(\psi_{AF})=\mathcal{Q}_d$. Then,
    \begin{equation*}
        \psi_{RAF}\neq \psi_{AF}\psi_F^{-1}\psi_{RF}\implies\mathcal{Q}_{3d}>\mathcal{Q}_d.
    \end{equation*}
    Conversely, suppose that no improvement in side dimension $3d$ is possible, then:
    \begin{enumerate}
        \item $\psi_{RAF}= \psi_{AF}\psi_F^{-1}\psi_{RF}$
        \item $\operatorname{ker}K_\mathrm{sym}\leq\operatorname{ker}K$.
        \item $\operatorname{Tr}_{RG}\ket{\chi}\bra{\psi}\in\psi_{AF}(I_A\otimes\mathcal{B}(\mathcal{H_F}))\quad \forall\ket{\chi}\in\operatorname{ker}K_\mathrm{sym}$
    \end{enumerate}
    \begin{proof}$ $\\
    \textit{Step 1 (The Quantum Evolution).}\\
        We will work with the following block decompositions of $\psi_{RAF},\psi_{RF}$:
        \begin{equation*}
            \psi_{RAF}=\sum_{ij}\ket{i}\bra{j}_R\otimes (\theta_{ij})_{AF}, \quad \psi_{RF}=\sum_{ij}\ket{i}\bra{j}_R\otimes (\Omega_{ij})_F.
        \end{equation*}
        It is necessary that $\psi_{RAF}=(I_R\otimes \Pi_{AF})\psi_{RAF}(I_R\otimes \Pi_{AF})$ (the partial trace of a positive definite operator is positive definite, so $\Pi_{AF}^\perp\ket{\psi}=0$), and thus $\theta_{ij}=\Pi_{AF}\theta_{ij}\Pi_{AF}$. We will deal with each block separately, so fix $i,j$.

        Take $t\in(0,1)$ small,  $E_{ij}:=\ket{i}\bra{j}_R$ and introduce a new qubit system $C$. We take the following isometry for the evolution of the state:
        \begin{equation*}
            V_t=\sqrt{I_R-t E_{jj}}\otimes \ket{0}_C+\sqrt{t}E_{ij}\otimes \ket{1}_C
        \end{equation*}
        The evolved states are:
        \begin{equation*}
            \alpha_t = V_t\psi_{RAF}V_t^*,\quad \beta_t = \operatorname{Tr}_R\alpha_t = \begin{pmatrix}
                \psi_{AF}-t\theta_{jj} & \sqrt{t(1-t\delta_{ij})}\theta_{ij}\\
                \sqrt{t(1-t\delta_{ij})}\theta_{ij}^* & t\theta_{jj}
            \end{pmatrix}_{C|AF}.
        \end{equation*}
        We take the ``spectator system'' to be $J=FC,\operatorname{dim}J=2d$, for the calculation of $f$. Also, observe that $\operatorname{rk}\alpha_t=\operatorname{rk}\psi_{RAF}=\operatorname{rk}\psi_G\leq d$. By Lemma~\ref{lem: puresymm}, there is a pure state $\ket{\Psi_t}\in\mathcal{H}_{RA}\otimes\operatorname{Sym}^2(\mathbb{C}^{3d})\leq \mathcal{H}_{RA\tilde{F}\tilde{G}}$ for systems $F\cong G,\dim\mathcal{H}_F=\dim\mathcal{H}_G=d$, with rate $h((\Psi_t)_{A\tilde{F}})=f(\alpha_t)$.
        
    \textit{Step 2 (Schur Complements).}\\
        Since $V_t$ does not act on $A$, the isometry invariance of entropies means that $h(\alpha_t)=h(\psi_{RAF})$ and thus \[f(\alpha_t)=\frac{h(\beta_t)+h(\psi_{AF})}{2}.\] 
        This reduces the problem to considering the expansion of $h(\beta_t)$. We will deal with the channel and environment outputs, i.e. the systems $Y=B,E$, separately. Writing $\mathcal{N}_B:=1_F\otimes\mathcal{N},\mathcal{N}_E:=1_F\otimes\mathcal{N}^c$:
        \begin{equation*}
            \theta_{ij},\theta_{jj}\in \operatorname{supp}\psi_{AF}\implies \mathcal{N}_Y(\theta_{ij}),\mathcal{N}_Y(\theta_{jj})\in \operatorname{supp}\psi_{YF}
        \end{equation*}
        WLOG, we can restrict to $\operatorname{supp}\psi_{YF}$, making the top left diagonal block of $1_C\otimes \mathcal{N}(\beta_t)$ invertible for small $t$, so that the Schur complement is positive iff the output of $\beta_t$ is positive:
        \begin{equation*}
            1_C\otimes \mathcal{N}_Y(\beta_t)\geq 0\iff \gamma_{t,Y}:= t[\mathcal{N}_Y(\theta_{jj})-(1-t\delta_{ij})\mathcal{N}_Y(\theta_{ij})^*(\psi_{YF}-t\mathcal{N}_Y(\theta_{jj}))^{-1}\mathcal{N}_Y(\theta_{ij})]\geq 0.
        \end{equation*}
        
        We can define a new operator whose trace is an RLD (up to a constant):
        \begin{align*}
            \Gamma_Y:&=\lim_{t\to 0}\frac{\gamma_{t,Y}}{t}=\mathcal{N}_Y(\theta_{jj})-\mathcal{N}_Y(\theta_{ij})^*\psi_{YF}^{-1}\mathcal{N}_Y(\theta_{ij})\geq 0,\\
            \operatorname{Tr}\Gamma_Y&=\operatorname{Tr}\theta_{jj}-I_\mathrm{RLD}(\mathcal{N}_Y(\theta_{ij})|\psi_{YF})
        \end{align*}
        To expand the output entropies, we will use to the characteristic function of $1_C\otimes\mathcal{N}_Y(\beta_t)$. Hence, we also define the Schur complement of  $1_C\otimes\mathcal{N}_Y(\beta_t)-\lambda I$:
        \[\gamma_{t,Y}(\lambda):= t[\mathcal{N}_Y(\theta_{jj})-(1-t\delta_{ij})\mathcal{N}_Y(\theta_{ij})^*(\psi_{YF}-t\mathcal{N}_Y(\theta_{jj})-\lambda I)^{-1}\mathcal{N}_Y(\theta_{ij})]-\lambda I\]

        \textit{Step 3 (The Perturbed Positive Eigenvalues).}$ $\\
        Consider the positive eigenvalues $a_k$ of $\mathcal{N}_Y(\psi_{AF})$, which are the positive eigenvalues of $1_C\otimes\mathcal{N}_Y(\beta_0)$. Suppose we have an eigenvector $x+y\equiv\begin{pmatrix}
            x\\y
        \end{pmatrix},x\in \operatorname{supp}(\ket{0}\bra{0}_C\otimes\Pi_{YF}),y\in\operatorname{supp}(\ket{0}\bra{0}_C\otimes\Pi_{YF})^\perp$
        of $1_C\otimes\mathcal{N}_Y(\beta_t)$ with eigenvalue $\lambda\approx a_k$, then:
        \begin{equation*}
            (1_F\otimes\mathcal{N}(\beta_t)-\lambda I)\begin{pmatrix}
            x\\y
        \end{pmatrix}=0\implies \|y\|_2=\mathcal{O}(\sqrt{t})\|x\|_2\implies \lambda=a_k+\mathcal{O}(t)
        \end{equation*}
        where the final implication comes from expanding \[\begin{pmatrix}
            x^* & y^*
        \end{pmatrix}(1_F\otimes\mathcal{N}(\beta_t)-\lambda I)\begin{pmatrix}
            x\\y
        \end{pmatrix}=0.\]

        This means that the contribution of these positive eigenvalues to the output (system $YF$) entropy is:
        \[-\sum_{\substack{\lambda_k(t)\in\operatorname{spec}(1_C\otimes\mathcal{N}_Y(\beta_t)):\\ \lambda_k(t)=a_k+o(1),a_k>0}}\lambda_k(t)\log\lambda_k(t)=S(\psi_{YF})+\mathcal{O}(t).\]

        \textit{Step 4 (The Perturbed Zero Eigenvalues)}\\
        The zero eigenvectors of $1_C\otimes\mathcal{N}_Y(\beta_0)$ are precisely those of the form $\begin{pmatrix}
            0\\y
        \end{pmatrix},y\in\operatorname{supp}(\ket{0}\bra{0}_C\otimes\Pi_{YF})^\perp$. Then,
        \[\begin{pmatrix}
            0 & y^*
        \end{pmatrix}\beta_t\begin{pmatrix}
            0\\y
        \end{pmatrix}=ty^*\theta_{jj}y\leq t\|\theta_{jj}\|_\infty.\]
        This implies that the remaining perturbed eigenvalues are $\lambda_k=\mathcal{O}(t)$. However, we require a more precise treatment, and we consider:
        \begin{align*}
            \det(1_C\otimes\mathcal{N}_Y(\beta_t)-\lambda_k I)&=\det (\psi_{AF}-t\theta_{jj}-\lambda_k I)\det\gamma_t(\lambda_k)\\&=\det (\psi_{AF}-t\theta_{jj}-\lambda_k I)\det(t\Gamma_Y-\lambda_k I+\mathcal{O}(t^2))
        \end{align*}
        For small $t$, it is the second component of the product that contains the small eigenvalues, since $\psi_{AF}-t\theta_{jj}>0$. Specifically, these perturbed eigenvalues are either $t\mu_k+\mathcal{O}(t^2)$ if $\mu_k\neq 0$ (contributing $-\mu_kt\log t+\mathcal{O}(t)$ to the entropy) or they are $\mathcal{O}(t^2)$ if $\mu_k=0$ (contributing a negligible $\mathcal{O}(t^2\log t)=\mathcal{O}(t)$ to the entropy). Therefore, the perturbed entropy is:
        \begin{equation*}
            S(\mathcal{N}_Y(\beta_t))=S(\psi_{YF})-t\log t\cdot \operatorname{Tr} \Gamma_Y +\mathcal{O}(t)
        \end{equation*}
        We conclude the entropy difference $h(\beta_t)$ is:
        \begin{equation*}
            h(\beta_t)=h(\psi_{AF})+t\log t\cdot \Delta_\mathrm{RLD}(\theta_{ij}|\psi_{AF})+\mathcal{O}(t).
        \end{equation*}
    \textit{Step 5 (The Improvement in the Rate).}\\
        If $\Delta_\mathrm{RLD}(\theta_{ij}|\psi_{AF})<0$, for some $i,j$, then for sufficiently small $t>0$:
        \[h(\beta_t)>\mathcal{Q}_d\implies f(\alpha_t)>\mathcal{Q}_d.\]
        We can apply Lemma~\ref{lem: puresymm} to obtain an $\tilde F\tilde G$-symmetric pure state, in side dimension $3d=\dim \tilde{F}=\dim \tilde{G}$, with the improved rate $f(\alpha_t)$. 
        
        Observe that $\Tr_A\theta_{ij}=\Omega_{ij}$. By the RLD second order test, since we could have taken any $i,j$, this is equivalent to:
        \begin{equation*}
            \exists i,j: \theta_{ij}\neq \psi_{AF}(I_A\otimes (\psi_F^{-1}\Omega_{ij}))\iff \psi_{RAF}\neq \psi_{AF}\psi_F^{-1}\psi_{RF}.
        \end{equation*}
        This completes the first part. 
        
        For the converse, suppose that there is no improvement within $3d$, then by the above it is necessary that $\psi_{RAF}=\psi_{AF}\psi_F^{-1}\psi_{RF}$. This also means that the conditions for Propositions~\ref{prop: bkmimprove}, \ref{prop: 2ndconditionalimprovement} cannot be satisfied either. This leads to the three necessary conditions stated in the theorem.
    \end{proof}
\end{theorem}
\textbf{Remarks.} 
\begin{enumerate}
    \item The RLD Fisher information played a key role in the conditions 1. and 3. of this theorem.
    \item These conditions turn out to imply that $\mathcal{Q}_d=0$ (see Section~\ref{sec: MarkovState}), which is the reason for our three conditional improvements.
\end{enumerate}
    
\subsection{The Qss is Zero if Attained by a Full Kraus Rank Channel}\label{sec: MarkovState}
In this subsection, the dependence on the fixed, full Kraus rank quantum channel $\mathcal{N}:\mathcal{B}(\mathcal{H}_A)\to\mathcal{B}(\mathcal{H}_B)$ will be through $K$, which we recall from Proposition~\ref{prop: 1stderivtest} to be:
\[K=H_{AF}+H_{AG}-2\mathcal{Q}_dI,\]
which implicitly depends on the optimiser $\ket{\psi}$. Indeed, we fix an optimal $FG$-symmetric pure state $\ket\psi\in\mathcal{H}_{RA}\otimes\operatorname{Sym}^2(\mathbb{C}^d)\leq\mathcal{H}_{RAFG},\dim\mathcal{H}_F=\dim\mathcal{H}_G=d$, with rate $h(\psi_{AF})=\mathcal{Q}_d\equiv\mathcal{Q}_d(\mathcal{N})$. This satisfies $K\ket{\psi}=0$. It will be convenient to write it as a Schmidt decomposition $\ket{\psi}=\sum_r \ket{r}_R\ket{\psi_r}_{AFG}$. 

As usual, we take $\Pi_{AF}:=\psi_{AF}^0,\Pi_{AF}^\perp:=I-\Pi_{AF}$, similarly defined for $AG$ and $RG$. We will often use the abuse of notation, for a system $C$, that $\Pi_{AF}\equiv I_C\otimes \Pi_{AF}$, and similarly e.g. $\psi_F\equiv I_C\otimes\psi_F$, but it should be clear from context. 

Recall also $\Pi_\mathrm{sym}$, which is the orthogonal projector onto $\operatorname{supp}\psi_{AF}\cap\operatorname{supp}\psi_{AG}$, and we define the submatrix $K_\mathrm{sym}:=(\Pi_\mathrm{sym}K\Pi_\mathrm{sym})_{\operatorname{supp}\Pi_\mathrm{sym}}$. It will be important to consider the orthogonal projector $\Pi_\mathrm{sym}'$ that projects onto $\operatorname{supp}\Pi_\mathrm{sym}\cap \operatorname{ker}K$, and the following vector subspace of $\mathcal{B}(\mathcal{H}_F)$:
\[\mathcal{V}:=\{M_F'\in\mathcal{B}(\mathcal{H}_F):(I-\Pi_{AF})M_F'\Pi_{AF}=0,[H_{AF},M_{F}']\Pi_{AF}=0\}.\]

We will assume that $\psi$ satisfies all three necessary conditions of no improvement, stated in Theorem~\ref{thm: 3rdconditionalimprovement}. The following lemmas are used to establish $\mathcal{V}$ as a $C^*$-algebra and to relate and convert these new definitions into a tangible form. This extra structure is used to prove that $\psi_{RAF}$ is a Markov state. 

\begin{lemma}{(Reducing $\Pi_\mathrm{sym}'$ to $\mathcal{V}$)}\label{lem: backwardsfour}
    Fix a full Kraus rank quantum channel $\mathcal{N}:\mathcal{B}(\mathcal{H}_A)\to \mathcal{B}(\mathcal{H}_B)$, and an $FG$-symmetric pure state $\ket\psi\in\mathcal{D}(\mathcal{H}_{RAFG}),\dim\mathcal{H}_F=\dim\mathcal{H}_G=d$, with rate $h(\psi_{AF})=\mathcal{Q}_d$. Suppose that $\ket\psi$ satisfies the conditions 1. and 2. in Theorem~\ref{thm: 3rdconditionalimprovement}.
    For $\ket{x}_{AFG}\in \operatorname{supp}\Pi_\mathrm{sym}'$, define $Z_{xr}:=\operatorname{Tr}_{G}\ket{x}\bra{\psi_r}$ and $z_{xr}:=\operatorname{Tr}_A Z_{xr},t_{xr}:=z_{xr}\psi_F^{-1}$. Then, 
    \begin{equation*}
        Z_{xr}=t_{xr}\psi_{AF},\quad t_{xr}\in\mathcal{V}.
    \end{equation*}
    \begin{proof}$ $ \\
    \textit{Step 1 ($Z_{xr}=t_{xr}\psi_{AF}$).}\\
    As in the proof of the Proposition~\ref{prop: bkmimprove}, we consider the Schmidt decompositions of $\ket\psi,\ket{r}\ket{x}$ across $RF:AG$, using the fact $\ket{r}\ket{x}\in \operatorname{supp}\Pi_\mathrm{sym}'$, which implies there is a map $M_{RF}$ s.t. $\ket{r}_R\ket{x}_{AFG}=M_{RF}\ket{\psi}$. The claimed form for $Z_{xr},t_{xr}$ is immediate through the following:
    \begin{align}
        Z_{xr}&=\operatorname{Tr}_{RG}\ket{r}_R\ket{x}_{AFG}\bra{\psi}=\operatorname{Tr}_{RG} M_{RF}\ket\psi\bra\psi=\operatorname{Tr}_{R} M_{RF}\psi_{RF}\psi_F^{-1}\psi_{AF}\nonumber\\&\equiv(\operatorname{Tr}_A Z_{xr}\cdot\psi_F^{-1})\psi_{AF}\equiv t_{xr}\psi_{AF}\label{eq: Ztrelation}
    \end{align}
    For the fourth equality, we observed that $\operatorname{Tr}_A Z_{xr}=\operatorname{Tr}_{RAG} M_{RF}\ket\psi\bra\psi=(\operatorname{Tr}_{RG}M_{RF}\psi_{RF}\psi_F^{-1})\psi_F$. This is the reason why we needed condition 1. It remains to show $t_{xr}\in\mathcal{V}$.

    \textit{Step 2 ($(I-\Pi_{AF})t_{xr}\Pi_{AF}=0$).}\\
    By definition, $t_{xr}\in\mathcal{B}(\mathcal{H}_F)$. This is achieved directly by using the fact $\ket{x}\in \operatorname{supp}\Pi_\mathrm{sym}'=\operatorname{supp}\Pi_\mathrm{sym}\cap\ker K$ and proving each of conditions for an element of $\mathcal{V}$. Firstly, using $\ket{x}\in \Pi_{AF}$ and \eqref{eq: Ztrelation}:
    \begin{equation*}
        \Pi_{AF}t_{xr}\psi_{AF}=\Pi_{AF}\operatorname{Tr}_G\ket{x}\bra{\psi_r}=\operatorname{Tr}_G\Pi_{AF}\ket{x}\bra{\psi_r}=\operatorname{Tr}_G\ket{x}\bra{\psi_r}=t_{xr}\psi_{AF}
    \end{equation*}
    Right-multiply both sides the generalised inverse $\psi_{AF}^{-1}$ to obtain:
    \begin{equation*}
        \Pi_{AF}t_{xr}\Pi_{AF}=t_{xr}\Pi_{AF}
    \end{equation*}
    This implies that $(I-\Pi_{AF})t_{xr}\Pi_{AF}=0$ because $\Pi_{AF}(I-\Pi_{AF})=0$. 
    
    \textit{Step 3 ($[H_{AF},t_{xr}]\Pi_{AF}=0$).}\\
    We now have to study the support-preserving nature of $t_{xr}$. Define the image spaces $W_X:=\{M_X'\ket{\psi}:M_X'\in\mathcal{B}(\mathcal{H}_X)\},X\subseteq\{R,A,F,G\}$. By the usual argument using Schmidt decompositions, we know that $W_X\equiv \mathcal{H}_X\otimes \operatorname{supp}\psi_{X^c}$. Then, the orthogonal projection onto $W_X$ is $\Pi_{X^c}$, e.g. $\Pi_{RG}$ projects onto $W_{AF}$. For arbitrary $L\in\mathcal{B}(\mathcal{H}_{AF})$:
    \begin{align*} 
    (L_{AF}\ket{\psi})^*(M_{RF}\ket{\psi})&=\bra{\psi}L_{AF}^*M_{RF}\ket{\psi}=\operatorname{Tr} L_{AF}^* M_{RF}\psi_{RAF}\\
    &=\operatorname{Tr} L_{AF}^*M_{RF}\psi_{RF}\psi_F^{-1}\psi_{AF}=\operatorname{Tr}_{AF}L_{AF}^*(\operatorname{Tr}_{R} M_{RF}\psi_{RF}\psi_F^{-1}\psi_{AF})\\
    &=\operatorname{Tr}_{AF} L_{AF}^*t_{xr}\psi_{AF}=(L_{AF}\ket{\psi})^*(t_{xr}\ket{\psi}).
    \end{align*}
    $t_{xr}\ket{\psi}\in W_F$, so it is invariant under the projection $\Pi_{RG}$. We deduce that \[\Pi_{RG}M_{RF}\ket{\psi}\equiv \Pi_{RG}\ket{r}_R\ket{x}_{AFG}=t_{xr}\ket{\psi}.\] We have only used that $\ket{x}\in\operatorname{supp}\Pi_\mathrm{sym}$, so in fact for arbitary $\ket{y}_{RAFG}\in \operatorname{supp}\Pi_\mathrm{sym}$: \[\Pi_{RG}\ket{y}=s_F\ket{\psi}\text{ for some }s_F\in\mathcal{B}(\mathcal{H}_F).\] Also, notice that because $K\ket{\psi}=0$ and $H_{AG},I$ commute with $s_F$:
    \begin{equation*}
        Ks_F\ket{\psi}=[K,s_F]\ket{\psi}=[H_{AF}+H_{AG}-2\mathcal{Q}_d I,s_F]\ket{\psi}=[H_{AF},s_F]\ket{\psi}\in W_{AF}.
    \end{equation*}
    We combine our observations in this step to show $K_\mathrm{sym}t_{xr}\ket{\psi}=0$:
    \begin{align*}
        \bra{y} Kt_{xr}\ket{\psi}&=\bra{y} \Pi_{RG}Kt_{xr}\ket{\psi}=\bra{\psi}s_F^* Kt_{xr}\ket{\psi}\\
        &=\bra{\psi}s_F^* K \Pi_{RG}\ket{r}_R\ket{x}_{AFG}\\
        &=\bra{\psi}s_F^* K \ket{r}_R\ket{x}_{AFG}\quad \because Ks_F\ket{\psi}\in W_{AF}\\
        &= 0 \qquad\qquad\qquad\qquad\quad \because \ket{x}\in \operatorname{ker}K
    \end{align*}
    Since this holds for every $\ket{y}\in \operatorname{supp}\Pi_\mathrm{sym}$, $K_\mathrm{sym}t_{xr}\ket{\psi}=0$. 
    
    Finally, by condition 2., $\operatorname{ker}K_\mathrm{sym}\leq\operatorname{ker}K$, giving:
    \begin{equation*}
        Kt_{xr}\ket{\psi}=[H_{AF},t_F]\ket{\psi}=0\implies [H_{AF},t_F]\Pi_{AF}=(\operatorname{Tr}_{RG} [H_{AF},t_F]\ket\psi\bra\psi)\psi_{AF}^{-1}=0
    \end{equation*}
    This concludes the proof that $t_{xr}\in\mathcal{V}$.
    \end{proof}
\end{lemma}
\begin{lemma}
    Fix a full Kraus rank quantum channel $\mathcal{N}:\mathcal{B}(\mathcal{H}_A)\to \mathcal{B}(\mathcal{H}_B)$, and an $FG$-symmetric pure state $\ket\psi\in\mathcal{D}(\mathcal{H}_{RAFG}),\dim\mathcal{H}_F=\dim\mathcal{H}_G=d$, with rate $h(\psi_{AF})=\mathcal{Q}_d$. Suppose that $\ket\psi$ satisfies the conditions 1., 2. and 3. Then,
    \[\text{$\mathcal{V}$ is a unital $C^*$-algebra. }\]
\end{lemma}
\begin{proof}$ $\\
    \textit{Step 0 ($\mathcal{V}$ is a unital algebra).}\\
    $\mathcal{B}(\mathcal{H}_F)$ is a unital $C^*$ algebra because: it is a $\mathbb{C}$-vector space; multiplying operators $X,Y\in\mathcal{B}(\mathcal{H}_F)$ gives another operator $XY\in\mathcal{B}(\mathcal{H}_F)$; the operator norm is submultiplicative, $\|XY\|\leq \|X\|\cdot\|Y\|$; it is closed under the Hermitian adjoint of an operator, which is a valid choice of involution with the desired properties; and $I_F\in\mathcal{B}(\mathcal{H}_F)$. 
    
    To show that $\mathcal{V}\leq\mathcal{B}(\mathcal{H}_F)$ is a unital $C^*$-algebra, we only have to confirm that $I_F\in\mathcal{V}$ (which we immediately see is true), it is closed under multiplication, and it is closed under the Hermitian adjoint. 

    Indeed, let $X,Y\in\mathcal{V}$, then:
    \begin{align*}
        (I-\Pi_{AF})XY\Pi_{AF}&=(I-\Pi_{AF})X(I-\Pi_{AF})Y\Pi_{AF}=0\\
        [H_{AF},XY]\Pi_{AF}&=X[H_{AF},Y]\Pi_{AF}+[H_{AF},X]Y\Pi_{AF}=[H_{AF},X]\Pi_{AF}Y\Pi_{AF}=0,
    \end{align*}
    where we have repeatedly used decomposed $I_{AF}=\Pi_{AF}+(I-\Pi_{AF})$ to use the properties of $\mathcal{V}$. This shows that $XY\in\mathcal{V}$. We now have that $\mathcal{V}$ is a unital subalgebra of $\mathcal{B}(\mathcal{H}_F)$, and it remains to show that it is closed under the Hermitian adjoint.
    
    \textit{Step 1 (Setup).}\\
    Let $n=\operatorname{rk}\psi_{AF}$ and consider an isometry onto $\operatorname{supp}\psi_{AF}$:
    \[V:\mathbb{C}^n\to \mathcal{H}_{AF},\quad \operatorname{Im}V=\operatorname{supp}\psi_{AF}\]
    It will be convenient to write $V$ in the form:
    \[V=\sum_a \ket{a}_A\otimes V_a,\quad V_a:=(\bra{a}_A\otimes I_F)V\in\mathcal{B}(\mathbb{C}^n,\mathcal{H}_F)\]
    Take an arbitrary $t_F\in\mathcal{V}$. Since $(I-\Pi_{AF})t_F\Pi_{AF}=0$, that is $t_F\Pi_{AF}\in\operatorname{supp}\psi_{AF}$, there exists an operator $U\in\mathcal{B}(\mathbb{C}^n)$ such that:
    \[t_FV=VU\iff TV_a=V_aU\;\forall a.\]
    To show $\mathcal{V}$ is $*$-closed, our first objective will be to find an operator $U'\in\mathcal{B}(\mathbb{C}^n)$ such that:
    \[t_F^*V=VU'\iff t_F^*V_a=V_aU'\;\forall a.\]

    Write $\psi=\sum_r \ket{r}_R\ket{\psi_r}_{AFG}$, and note that $\ket{\psi_r}\in\operatorname{supp}\Pi_\mathrm{sym}$. Fix a basis $\{\ket{i}_G\}_i$ for $\mathcal{H}_G$ and consider the operators:
    \[\operatorname{vec}_G^{-1}(\ket{\psi_r}):=\sum_i (I_{RAF}\otimes\braket{i|_G)|\psi_r}\bra{i}_G.\]
    Since $\ket{\psi_r}\in\operatorname{supp}\Pi_{AF}$, there exist operators $D_r\in\mathcal{B}(\mathcal{H}_G,\mathbb{C}^n)$ such that:
    \[\operatorname{vec}_G^{-1}(\ket{\psi_r})=VD_r\]
    Picking the same basis as $G$ for $F$, and considering $\mathcal{H}_F=\mathcal{H}_G$, $\{\ket{i}_F\}_i$, the $FG$-symmetry of $\ket{\psi_r}$ implies that for the transpose w.r.t. $F,G$:
    \begin{equation}\label{eq: VDr}
    V_aD_r=D_r^TV_a^T.\end{equation}
    Observe that, defining $W:=\sum_r D_r D_r^*$, 
    \begin{align}
    \psi_{AF}&=\Tr_{RG}\ket{\psi}\bra{\psi}=\sum_{r}(\operatorname{vec}_G^{-1}(\ket{\psi_r}))(\operatorname{vec}_G^{-1}(\ket{\psi_r}))^*=VWV^*,\label{eq: psiAFvec}\\
    \psi_F&=\Tr_A\psi_{AF}=\sum_a V_aWV_a^*=\sum_{ar}D_r^TV_a^T\bar{V}_a\bar{D}_r=\sum_rD_r^T\bar{D}_r\label{eq: psiFvec}.
    \end{align}

    \textit{Step 2 ($t_F^*V_a=V_aU^*\;\forall a$).}\\
    Considering the blocks of $\psi_{RAF}=\psi_{RAF}^*=\psi_{RF}\psi_F^{-1}\psi_{AF}$, w.r.t. $R$, then using \eqref{eq: VDr}, we find that:
    \begin{align*}(\psi_{RAF})_{rs}:&=(\bra{r}_R\otimes I_{AF})\psi_{RAF}(\ket{s}_R\otimes I_{AF})=VD_rD_s^*V^*\\
    &=VWV^*(I_A\otimes(\psi_F^{-1}\Tr_A(\psi_{RAF})_{rs}))\\
    &=VWV^*\left(I_A\otimes\left(\psi_F^{-1}\sum_aD_r^TV_a^T\bar{V}_a\bar{D}_s\right)\right)\\
    &=VWV^*(I_A\otimes(\psi_F^{-1}D_r^T\bar D_s))
    \end{align*}
    Left multiply $VD_rD_s^*V^*=VWV^*(I_A\otimes(\psi_F^{-1}D_r^T\bar D_s))$ by $V^*$, then by the column-decomposition of $V$ and again using \eqref{eq: VDr},
    \begin{align}
        &D_rD_s^*V_a^*=D_r\bar V_a\bar D_s=WV_a^*\psi_F^{-1}D_r^T\bar D_s \;\forall r,s\nonumber\\
        &\implies \sum_s D_r \bar V_a \bar D_sD_s^T=D_r \bar V_a\bar W=\sum_s WV_a^*\psi_F^{-1}D_r^T\bar D_sD_s^T=WV_a^*\psi_F^{-1}D_r^T\bar W\nonumber\\
        &\implies  W^{-1}D_r\bar V_a=V_a^*\psi_F^{-1}D_r^T\;\forall r\label{eq: psiFtoW}
    \end{align}

    Take $t_G$ to be the same as $t_F$, but acting on $G$ instead. Consider the following choice of $\ket{\chi}\in\mathcal{H}_{RAFG}$, for some $r$:
    \[\ket{\chi}=\ket{r}_R \otimes t_G\ket{\psi_s}_{AFG}.\]
    Since $\Pi_{AF}\ket{\psi_s}_{AFG}=\Pi_{AG}\ket{\psi_s}_{AFG}=\ket{\psi_s}_{AFG}$ and $t_F\in\mathcal{V}$ preserves $\operatorname{supp}\Pi_{AF}$ and $\operatorname{supp}\Pi_{AG}$,
    \[\ket{\chi}\in\operatorname{supp}\Pi_\mathrm{sym}.\]
    Further, $K\ket{\psi_s}=0$ for all $s$, $\Pi_{AG}\ket{\psi_s}=\ket{\psi_s}$, so using the definition of $t_F\in\mathcal{V}$
    \begin{align*}
        K\ket{\chi}&=t_GK\ket{\psi_s}+[K,t_G]\ket{\psi_s}\\
        &=[H_{AG},t_G]\ket{\psi_s}\\&=[H_{AG},t_G]\Pi_{AG}\ket{\psi_s}=0.
    \end{align*}
    This means that $\ket{\chi}\in\ker K_\mathrm{sym}$, and this allows us to use condition 3.

    By condition 3., \[Z_{AF}:=\Tr_{RG}\ket{\chi}\bra{\psi}=VD_st_G^TD_r^*V^*\in\psi_{AF}(I_A\otimes\mathcal{B}(\mathcal{H}_F)).\]
    
    We know that $TV_a=V_aU$, so by commuting $V$ through the terms of the product in $Z_F:=\Tr_A Z_{AF}$:
    \begin{align}\Tr_A Z_{AF}=D_s^T U^T \bar D_r.
    \end{align}
    The equation $Z_{AF}=\psi_{AF}\psi_F^{-1}Z_F$, from condition 3., and equations \eqref{eq: psiAFvec},\eqref{eq: psiFvec},\eqref{eq: psiFtoW}, imply that:
    \begin{align*}
        W^{-1}V^*Z_{AF}(\ket{a}_A\otimes I_F)&=W^{-1}D_st_G^TD_r^*V_a^*=W^{-1}D_st_G^T\bar V_a \bar D_r\\
        &=W^{-1}V^*\psi_{AF}\psi_F^{-1}Z_F(\ket{a}_A\otimes I_F)\\
        &=V_a^*\psi_F^{-1}D_s^TU^T\bar D_r\\
        &=W^{-1}D_s\bar V_a U^T \bar D_r.
    \end{align*}
    Therefore \[D_s t_G^T \bar V_a \bar D_r=D_s\bar V_a U^T \bar D_r.\]
    We can use this to deduce $t_F^*V_a=V_aU^*$. Let $X:= t_G^T \bar V_a -\bar V_a U^T \in\mathcal{B}(\mathbb{C}^n,\mathcal{H}_F)$:
    \begin{align*}
        0=\sum_{rs}\|D_s t_G^T \bar V_a \bar D_r-D_s\bar V_a U^T \bar D_r\|_2^2=\Tr\sum_{rs}D_s^*D_sX\bar D_r  D_r^TX^*=\|(\psi_F^T)^{1/2}X(W^T)^{1/2}\|_2^2.
    \end{align*}
    $\psi_F$ and $W$ are invertible; we restrict to the support of $\psi_F$ and $W$ is invertible since $\psi_{AF}=VWV^*$. We finally obtain, by taking the complex conjugate:
    \[\bar X=t_F^*V_a-V_aU^*=0.\]
    Indeed, this means that $(I-\Pi_{AF})t_F^*\Pi_{AF}=0$.

    \textit{Step 3 ($[H_{AF},t_F^*]\Pi_{AF}=0$).}\\
    Taking the adjoint of $[H_{AF},t_F]\Pi_{AF}=0$,
    \[\Pi_{AF}[H_{AF},t_F^*]=0.\]
    Now that we have $(I-\Pi_{AF})t_F^*\Pi_{AF}=0$, we deduce that $t_F^*\ket\psi\in\operatorname{supp}\Pi_\mathrm{sym}$. Further, $K\ket{\psi}=0$, so:
    \[\Pi_{AF}Kt_F^*\ket{\psi}=\Pi_{AF}[H_{AG},t_F^*]\ket{\psi}=0\implies t_F^*\ket{\psi}\in\ker K_\mathrm{sym}.\]

    This implies that $Kt_F^*\ket{\psi}=0$ by condition 2. As in the end of the proof of Lemma~\ref{lem: backwardsfour},
    \begin{align*}
        Kt_F^*\ket{\psi}=[H_{AF},t_F^*]\ket{\psi}=0\implies [H_{AF},t_F^*]\Pi_{AF}=0.
    \end{align*}
    Thus, $t_F^*\in\mathcal{V}$ for any $t_F\in\mathcal{V}$. In other words, $\mathcal{V}$ is $*$-closed and a unital $C^*$-algebra.
\end{proof}

We are now ready for the final result. The unital $C^*$-algebra structure of $\mathcal{V}$ allows us to decompose $\mathcal{V}$. Combined with the properties of $\ket{\chi}\in\operatorname{ker}K_\mathrm{sym}$, we derive various commutation relations, which ultimately force the optimiser $\ket\psi$ to have rate $h(\psi_{AF})=\mathcal{Q}_d=0$.
\begin{theorem}[Markovianity from no Improvement]\label{thm: markov}
    Fix a full Kraus rank quantum channel $\mathcal{N}:\mathcal{B}(\mathcal{H}_A)\to \mathcal{B}(\mathcal{H}_B)$, and an $FG$-symmetric pure state $\ket\psi\in\mathcal{D}(\mathcal{H}_{RAFG}),\dim\mathcal{H}_F=\dim\mathcal{H}_G=d$, with rate $h(\psi_{AF})=\mathcal{Q}_d$. If no improvement in side dimension $3d$ is possible, i.e. the optimiser $\ket\psi$ satisfies:
    \begin{enumerate}
        \item $\psi_{RAF}= \psi_{AF}\psi_F^{-1}\psi_{RF}$
        \item $\operatorname{ker}K_\mathrm{sym}\leq\operatorname{ker}K$.
        \item $\operatorname{Tr}_{RG}\ket{\chi}\bra{\psi}\in\psi_{AF}(I_A\otimes\mathcal{B}(\mathcal{H_F}))\quad \forall\ket{\chi}\in\operatorname{ker}K_\mathrm{sym}$
    \end{enumerate}
    And write the finite-algebra decomposition of $\mathcal{V}$ as:
    \begin{equation}\label{eq: Vdecomp}
        \mathcal{H}_F=\bigoplus_i \mathcal{H}_{L_i}\otimes \mathcal{H}_{M_i},\quad \mathcal{V}=\bigoplus_i\mathcal{B}(\mathcal{H}_{L_i})\otimes I_{M_i},
    \end{equation}
    Then, $\psi_{RAF}$ must be a Markov state, R-F-A, giving $\mathcal{Q}_d=0$:
    \begin{equation*}
        \psi_{RAF} = \bigoplus_i \Omega_{RL_i}\otimes \theta_{AM_i}.
    \end{equation*}
\end{theorem}
\begin{proof}$ $\\
    \textit{Step 1 (Connecting $\Pi_\mathrm{sym}'$ and $\mathcal{V}$).}\\
    We are going to first develop the connection between $\Pi_\mathrm{sym}'$ and $\mathcal{V}$, to arrive at new properties for $\mathcal{V}$.

    Writing $\ket{\psi}=\sum_r \ket{r}_R\ket{\psi_r}_{AFG}$, we have $\ket\psi_r\in \operatorname{supp}\Pi_\mathrm{sym}'$. One can also observe that $W_F':=\{t_F\ket{\psi_r}:t_F\in\mathcal{V},r\}\leq \operatorname{supp}\Pi_\mathrm{sym}'$ (originally, $\Pi_\mathrm{sym}'$ is contained within the $AFG$ systems). Both of these spaces are in fact exactly equal. Indeed, suppose $\ket x\in \operatorname{supp}\Pi_\mathrm{sym}'\cap (W_F')^\perp$. Using the Lemma~\ref{lem: backwardsfour}, consider $Z_{xr}=\operatorname{Tr}_G\ket{x}\bra{\psi_r}=t_{xr}\psi_{AF}, t_{xr}\in\mathcal{V}$:
    \begin{align*}
        0&=\bra{\psi_r}(t_{xr}^*)_F\ket{x}=\operatorname{Tr} (t_{xr}^*)_F z_{xr}=\operatorname{Tr}t_{xr}^*t_{xr}\psi_F\implies t_{xr}=0,\text{ as }\psi_F>0\\
        Z_{xr}&=(\operatorname{vec}_G^{-1}\ket{x})(\operatorname{vec}_G^{-1}\ket{\psi_r})^*=0\implies \sum_r Z_{xr} (\operatorname{vec}_G^{-1}\ket{\psi_r})=(\operatorname{vec}_G^{-1}\ket{x})(\psi_G)^T=0
    \end{align*}
    Since $\psi_G>0$, it is necessary that $\ket{x}=0$, i.e. $\operatorname{supp}\Pi_\mathrm{sym}'\cap (W_F')^\perp=\{0\}$. So $\operatorname{supp}\Pi_\mathrm{sym}'=W_F'$. Because $\psi$ is $FG$-symmetric (and so are $\ket{\psi_r}$), we also have $\operatorname{supp}\Pi_\mathrm{sym}'=W_G':=\{t_G\ket{\psi_r}:t_G\in\mathcal{V},r\}$. 
    
    \textit{Step 2 (Commutation Relations for $\mathcal{V}$ and $\psi$).}\\
    Define the space $\mathcal{L}:=\operatorname{span}\{\operatorname{Tr}_{AG}\ket{x}\bra{y}:\ket{x},\ket{y}\in \operatorname{supp}\Pi_\mathrm{sym}'\}$. Clearly, $\mathcal{L}^*=\mathcal{L}$. For any $t_F\in\mathcal{V}$:
    \begin{equation*}
        t_F\psi_F=\sum_r \operatorname{Tr}_{AG} t_F\ket{\psi_r}\bra{\psi_r}\in\mathcal{L}\text{ since }t_F\ket{\psi_r}\in W_F'=\operatorname{supp}\Pi_\mathrm{sym}',
    \end{equation*}
    i.e. $\mathcal{V}\psi_F\leq \mathcal{L}$. Conversely, consider an arbitrary $\ket{y}=\sum_r y_r t_G^r\ket{\psi_r},\ket{x}\in \operatorname{supp}\Pi_\mathrm{sym}'$, $y_r^*\in\mathbb{C}$, so:
    \begin{align*}
        \operatorname{Tr}_{AG}\ket{x}\bra{y}&=\sum_r y_r^* \operatorname{Tr}_{AG}\ket{x}\bra{\psi_r}(t_G^r)^*=\sum_r y_r^* \operatorname{Tr}_{AG}(t_G^r)^*\ket{x}\bra{\psi_r}\\
        &=\sum_r y_r^* z_{xr}=\sum_r y_r^* t_{xr}\psi_F\quad\text{ for some $z_{xr}=t_{xr}\psi_F\in\mathcal{V}\psi_F$, as }(t_G^r)^*\ket{x}\in \operatorname{supp}\Pi_\mathrm{sym}'\\
        &\in \mathcal{V}\psi_F
    \end{align*}

    Thus, $\mathcal{L}=\mathcal{V}\psi_F=\mathcal{L}^*=\psi_F\mathcal{V}$, as $\mathcal{V}^*=\mathcal{V}$. In other words:
    \begin{equation}\label{eq: markovconjugation}
        \psi_F\mathcal{V}\psi_F^{-1}=\mathcal{V}.
    \end{equation}
    On the other hand, one can see that the Lemma~\ref{lem: backwardsfour} obtains ``the opposite'' of our third condition. For any $t_F\in\mathcal{V}$, $\ket\chi=t_F\ket{\psi}=\sum_r\ket{r}\otimes t_F\ket{\psi_r}\in \operatorname{supp}\Pi_\mathrm{sym}'$. Condition 3. and Lemma~\ref{lem: backwardsfour} imply:
    \begin{align*}
        Z:&=\operatorname{Tr}_{RG}\ket{\chi}\bra{\psi}=t_F\psi_{AF}\\
        &=\psi_{AF}\psi_F^{-1}\operatorname{Tr}_A Z= \psi_{AF}\psi_F^{-1}t_F\psi_F
    \end{align*}
    This can be rearranged as $t_F\psi_{AF}\psi_F^{-1}=\psi_{AF}\psi_F^{-1}t_F$. We can write this as
    \begin{equation}\label{eq: markovcommute}
        [\mathcal{V},\psi_{AF}\psi_F^{-1}]=0.
    \end{equation} 

    \textit{Step 3 (Decomposing the marginals of $\psi$).}\\
    We will use our relations to decompose each marginal $\psi_{AF},\psi_{RF},\psi_F$ into blocks, so that by the product decomposition $\psi=\psi_{RF}\psi_F^{-1}\psi_{AF}$, we obtain a block decomposition that yields a quantum Markov state.
    
    Observe:
    \begin{equation*}
        \psi_{RF}=\sum_{rs}\ket{r}\bra{s}_R\otimes \operatorname{Tr}_{AG}\ket{\psi_r}\bra{\psi_s}=\sum_{rs}\ket{r}\bra{s}_R\otimes (t_{rs}\psi_{F}),\quad t_{rs}\in\mathcal{V}.
    \end{equation*}
    In the last step, we applied Lemma~\ref{lem: backwardsfour} to $\ket{x}:=\ket{\psi_r}\in \operatorname{supp}\Pi_\mathrm{sym}'$. In other words:
    \begin{equation}\label{eq: markovblock}
        \psi_{RF}\psi_F^{-1}\in\mathcal{B}(\mathcal{H}_R)\otimes\mathcal{V}.
    \end{equation}

    Consider the orthogonal projectors $E_i$ onto $\mathcal{H}_{L_i}\otimes \mathcal{H}_{M_i}$. By \eqref{eq: markovconjugation}, they are permuted under $\Gamma_{\psi_F}(\cdot):=\psi_F(\cdot)\psi_F^{-1}$, say $E_j\mapsto^{\Gamma_{\psi_F}}E_{\pi(j)}$. However, as $\psi_F$ is positive definite, 
    \begin{equation*}
        0< E_j\psi_F E_j=E_jE_{\pi(j)}\psi_F=\delta_{j\pi(j)}\psi_F.
    \end{equation*}
    To ensure $\pi(j)=j$, it is necessary that $\psi_F$ is block-diagonal:
    \begin{equation*}
        \psi_F=\bigoplus_i \omega_i\in\bigoplus_i \mathcal{B}(\mathcal{H}_{L_i})\otimes \mathcal{B}(\mathcal{H}_{M_i}).
    \end{equation*}
    Further, for all $X\in\mathcal{B}(\mathcal{H}_{L_i})$, $\Gamma_{\omega_i}(X_i\otimes I_{M_i})=\Lambda(X_i)_{L_i}\otimes I_{M_i}$ for a linear map $\Lambda$. By tracing $M_i$ from both sides of the $i^\mathrm{th}$ block, we know that $\omega_i>0$ satisfies $\omega_{L_i} X_i=\Lambda(X_i)\omega_{L_i}$. Using this information:
    \begin{equation*}
        (\omega_{L_i}^{-1}\otimes I_{M_i})\omega_i(X_i\otimes I_{M_i})=(\omega_{L_i}^{-1}\Lambda(X_i)_{L_i}\otimes I_{M_i})\omega_i=(X_i\otimes I_{M_i})(\omega_{L_i}^{-1}\otimes I_{M_i})\omega_i.
    \end{equation*}
    This says that $[(\omega_{L_i}^{-1}\otimes I_{M_i})\omega_i,X_i\otimes I_{M_i}]=0\:\forall X_i,i$. Necessarily, its action on each $\mathcal{H}_{L_i}$ is the identity:
    \begin{align}
        (\omega_{L_i}^{-1}\otimes I_{M_i})\omega_i&=I_{L_i}\otimes\omega_{M_i}\implies \omega_i=\omega_{L_i}\otimes\omega_{M_i}\:\forall i\nonumber\\
        &\text{i.e. }\psi_F=\bigoplus_i \omega_{L_i}\otimes\omega_{M_i},\text{ for some }\omega_{L_i},\omega_{M_i}>0.\label{eq: psiFdecomp}
    \end{align}
    Similarly, as each block of $\psi_{AF}\psi_F^{-1}$ commutes with every element of $\mathcal{B}(\mathcal{H}_{L_i})\otimes I_{AM_i}$ by \eqref{eq: markovcommute} and \eqref{eq: Vdecomp}:
    \begin{equation}\label{eq: psiAFFdecomp}
        \psi_{AF}\psi_F^{-1}=\bigoplus_i I_{L_i}\otimes \tau_{AM_i},\quad \text{for some }\tau_{AM_i}\in\mathcal{B}(\mathcal{H}_{AM_i}).
    \end{equation}
    And, since by \eqref{eq: markovblock}, $\psi_{RF}\psi_F^{-1}\in\mathcal{B}(\mathcal{H}_R)\otimes\mathcal{V}= \mathcal{B}(\mathcal{H}_R)\otimes\bigoplus_i(\mathcal{B}(\mathcal{H}_{L_i})\otimes I_{M_i})$:
    \begin{equation}\label{eq: psiRFFdecomp}
        \psi_{RF}\psi_F^{-1}=\bigoplus_i \nu_{RL_i}\otimes I_{M_i}, \quad \text{ for some }\nu_{RL_i}\in\mathcal{B}(\mathcal{H}_{RL_i}).
    \end{equation}
    The decomposition of $\psi_{RAF}$ arises from the forms we derived, i.e. \eqref{eq: psiFdecomp}, \eqref{eq: psiAFFdecomp} and \eqref{eq: psiRFFdecomp}. That is, writing $\psi_{RAF}=\psi_{AF}\psi_F^{-1}\psi_{RF}\equiv(\psi_{AF}\psi_F^{-1})(\psi_{RF}\psi_F^{-1})\psi_F$, there must exist $\Omega_{RL_i}\in\mathcal{D}(\mathcal{H}_{RL_i}),\theta_{AM_i}\in\mathcal{D}(\mathcal{H}_{AM_i})$ such that $\psi_{RAF}$ takes the following form:
    \begin{equation*}
        \psi_{RAF}=\bigoplus_i (\nu_{RL_i}\omega_{L_i})\otimes (\tau_{AM_i}\omega_{M_i})\equiv \bigoplus_ip_i\Omega_{RL_i}\otimes \theta_{AM_i},\quad p_i=\Tr [\nu_{RL_i}\omega_{L_i}\otimes \tau_{AM_i}\omega_{M_i}]\geq 0.
    \end{equation*}
    This form defines a tripartite quantum Markov state, which was studied in \cite{hayden2004structure,ibinson2008robustness}.
    
    According to \cite{hayden2004structure}, a state $\psi_{RAF}$ has this form iff $I(R; A|F)_\psi=0$. By the data-processing inequality, we obtain $I(R;B|F) = I(R;E|F) = 0$ so that $f(\psi)=\frac{1}{2}[I(R; BF)_\rho-I(R; EF)_\rho] = 0$.
\end{proof}

\begin{proof}[Proof of Theorem~\ref{thm: non-attainment}]$ $\\
For a quantum channel $\mathcal{N}:\mathcal{B}(\mathcal{H}_A)\to\mathcal{B}(\mathcal{H}_B)$ with $Q_{ss}(\mathcal{N})>0$, it is necessary by \eqref{eq: singleletter2} that $\mathcal{Q}_d(\mathcal{N})>0$ for some $d\in\mathbb{N}$. Now, take any such sufficiently large $d$. Theorem~\ref{thm: markov} tells us that one of the conditions, 1., 2. or 3., must fail. However, this means that the conditions for one of the improvements in Proposition~\ref{prop: bkmimprove}, Proposition~\ref{prop: 2ndconditionalimprovement}, or Theorem~\ref{thm: 3rdconditionalimprovement} are satisfied. This ensures that $\mathcal{Q}_{3d}>\mathcal{Q}_d$. Therefore,
\[\mathcal{Q}_d(\mathcal{N})<\mathcal{Q}_{3d}(\mathcal{N})\leq Q_{ss}(\mathcal{N})\quad\text{for all sufficiently large }d.\]
\end{proof}
\subsection{A Discussion about the Attainment of Quantum Capacities}\label{sec: comparingcapacities}
There are many resources that Alice and Bob could have used to augment the quantum channel $\mathcal{N}:\mathcal{B}(\mathcal{H}_A)\to\mathcal{B}(\mathcal{H}_B)$. A quantum resource is only interesting if it cannot be used to communicate quantum information on its own, and a symmetric quantum channel is indeed an example of this. There are other choices of quantum resource that have been considered in prior works. 

For example, the entanglement-assisted quantum capacity allows Alice and Bob access to unlimited shared entanglement (but no classical communication)\cite{bennett2002entanglement}. It is analogous to Shannon's classical channel capacity \cite{shannon1948mathematical} because it is given by the mutual information $I(R;B)_{\rho_{RB}}:=S(\rho_R)+S(\rho_B)-S(\rho_{RB})$ between the (pure) input reference and the channel output. It admits a single-letter formula:
\[Q_E(\mathcal{N})=\frac{1}{2}\max_{\ket\psi_{RA}} I(R;B)_\psi\]
The entanglement-assisted quantum capacity is convex and additive, which means that it satisfies two important properties that the $Q_{ss}$ also satisfies. However, in its optimisation problem, we can WLOG take $\dim\mathcal{H}_R\leq\dim\mathcal{H}_A$. For a finite-dimensional quantum channel, $Q_E$ can be computed efficiently. 

There is also the environment-assisted quantum capacity, $Q_\mathrm{env}$, which allows a helper ``Charlie'' is able to share a complete measurement of the quantum channel output to share with Bob, giving an even greater improvement than entanglement assistance \cite{smolin2005entanglement}. It too admits a single-letter formula, despite being non-additive:
\[Q_\mathrm{env}(\mathcal{N})=\max_{\ket\psi_{RA}} \min\{S(\psi_R),S(\psi_B).\}\]
It is evident from this formula that $Q_\mathrm{env}(\mathcal{N})\geq Q_E(\mathcal{N})$. Similarly, we can restrict to $\dim\mathcal{H}_R\leq\dim\mathcal{H}_A$, so this optimisation problem is also tractable.

This makes Theorem~\ref{thm: non-attainment} surprising. The $Q_{ss}$ is single-letter, convex and additive, and yet its single-letter formulae cannot be efficiently evaluated in general, because a positive $Q_{ss}$ is sometimes unattainable by any finite $d:=\dim \mathcal{H}_F$. Just like in Section~\ref{sec: antidegboundarydivergence}, we are interested in connecting this to the unassisted quantum capacity $Q$. 

It is currently unknown whether there is a fixed finite-dimensional quantum channel $\mathcal{N}$ whose quantum capacity cannot be attained by the coherent information of a finite number of copies, i.e. whether it is possible that
\[
\frac{1}{n}I_c(\mathcal{N}^{\otimes n})<Q(\mathcal{N})\quad\text{for all }n.
\]

There is good evidence that such a channel exists, e.g. \cite[Theorem 1]{elkouss2015superadditivity} shows that for any $n\in\mathbb
N$, there exists a finite-dimensional quantum channel $\mathcal{N}$ such that $\frac{1}{k}I_c(\mathcal{N}^{\otimes k})$ is strictly increasing for all $k=1,...,n$. Theorem~\ref{thm: non-attainment} can also be adapted into a construction of a countably-infinite-dimension quantum channel for which the quantum capacity is not attained:
\begin{proposition}\label{prop: unnattainedunassisted}
    Fix a full Kraus rank quantum channel $\mathcal{M}:\mathcal{B}(\mathcal{H}_A)\to\mathcal{B}(\mathcal{H}_B)$ with $Q_{ss}(\mathcal{M})>0$, and recall that a symmetric quantum channel with output dimension $d$ is a quantum channel $\mathcal{A}_d(\rho)=\Tr_G W_d\rho W_d^*$ with the following Stinespring isometry:
    \begin{align*}
        W_d: \mathcal{H}_{\tilde{A}_d}=\mathbb{C}^{d(d+1)/2}&\to \operatorname{Sym}^2(\mathbb{C}^d)\leq \mathcal{H}_{F_d}\otimes \mathcal{H}_{G_d}, \: \mathcal{H}_F\cong \mathcal{H}_G\cong \mathbb{C}^d\\\ket{i,j}&\mapsto\frac{1}{\sqrt{2}}(\ket{i}_{F_d}\ket{j}_{G_d}+\ket{j}_{F_d}\ket{i}_{G_d})\text{ if $i\neq j$ else }\ket{i,i}.
    \end{align*}
    Then the quantum channel defined by:
    \begin{equation}
        \mathcal{N}=\mathcal{M}\oplus\bigoplus_{d=2}^\infty \mathcal{A}_d,
    \end{equation}\label{eq: infinitesymmasst}
    has a quantum capacity that is not attained via the coherent information of a finite number of copies:
    \begin{equation*}
        \frac{1}{n}I_c(\mathcal{N}^{\otimes n})=\max\left\{\frac{1}{n}I_c(\mathcal{M}^{\otimes n}),\frac{n-1}{n}Q_{ss}(\mathcal{M})\right\}<Q(\mathcal{N})\quad\text{for all }n
    \end{equation*}
\end{proposition}
\begin{proof}
    See Appendix~\ref{app: proofunnattainedunassisted}
\end{proof}
This result may hint at a connection between a finite-dimensional full Kraus rank quantum channel and the non-attainment of the quantum capacity, but this is speculative. We hope that a perturbative method, like Section~\ref{sec: improvementstoopt}, could be used to show the non-attainment of the quantum capacity for a specific family of finite-dimensional channels. 

\section{Discussion}
We have met a series of unexpected results in this work about the symmetric-side channel-assisted quantum capacity, i.e. the $Q_{ss}$. In this process, the perturbative method was adapted with an emphasis on the properties of the quantum Fisher informations; the connection between the entropy/relative entropy and the SLD and RLD Fisher informations turned out to be vital. These applications apparently stray from the axiomatic view of the quantum Fisher information \cite{petz1986quasi}, and this is because we had access to unbounded auxiliary systems $R,F$. $R$ is the reference system and $F$ corresponds to one of the symmetric output systems of the symmetric-side channel. It became apparent in our discoveries that we cannot reasonably bound the dimension $d$ of $F$ in the optimisation problem for arbitrary quantum channels. We have addressed many qualitative features of the $Q_{ss}$. Namely, we have learned a lot about its positivity and attainment, and this has left us with many questions and observations.

We found that qubit-to-qubit quantum channels and depolarising channels on arbitrary finite dimensions have zero $Q_{ss}$ iff they are anti-degradable. This is despite the counterexample of \cite[Corollary S25]{zhu2026quantum2}, which is a non-anti-degradable qutrit-to-qutrit channel with zero $Q_{ss}$. It may be interesting to explore the correspondence between anti-degradability and the $Q_{ss}$ further. An SLD Fisher information advantage, of the channel output vs the environment output, offered a convenient certificate for a positive $Q_{ss}$, which made these results possible. On the other hand, it is sometimes difficult for the unassisted quantum capacity, to determine whether the capacity of fixed qubit-to-qubit quantum channel is positive. Unfortunately, there is no connection between the positivity of the assisted and unassisted quantum capacities of a fixed quantum channel, besides the fact $Q\leq Q_{ss}$, because of the superactivation demonstrated by \cite{smith2008superactivation}. 

Regarding the single-letter formulae for the $Q_{ss}$, a large $d=\dim \mathcal{H}_F$ turns out to be necessary to obtain a positive value as we approach an anti-degradable, full Kraus rank quantum channel. Because we are aware of quantum channels arbitrarily close to the anti-degradable boundary with positive $Q_{ss}$, this leads to an analogue to \cite{cubitt2015unbounded}, which dealt with the unassisted quantum capacity. In contrast to the specific, non-full Kraus rank, construction of \cite{cubitt2015unbounded} using erasure channels and PPT entanglement binding channels,  the examples we can find for the $Q_{ss}$ are ubiquitous, e.g. consider the generalised qubit amplitude damping channels and the depolarising channels. Even though we found that a similar result holds for the unassisted quantum capacity, it is not as meaningful because we do not know whether a positive $Q$ is possible arbitrarily near an anti-degradable, full Kraus rank quantum channel. Nevertheless, this reveals an intricate relationship between how the positivity of the assisted and unassisted capacities behave. Considering that it is difficult to determine whether a depolarising channel near the anti-degradable boundary has positive unassisted capacity, it is quite remarkable that we are able to determine the behaviour of $d$ that gives a positive value in the single-letter formulae. 

We also resolved the conjecture of \cite{smith2008quantum}, by showing that a positive $Q_{ss}$ of a full Kraus rank quantum channel cannot be attained by any finite $d$ in the single-letter formulae. This is significant because, after all, the full Kraus rank quantum channels are dense in the set of quantum channels. This highlights a difference between the $Q_{ss}$ and the entanglement-assisted and environment-assisted counterparts, which can both be calculated efficiently for a finite-dimensional quantum channel \cite{bennett2002entanglement,smolin2005entanglement}. We wonder whether there are classes of non-full Kraus rank quantum channels where a perturbative approach can be used to show non-attainment of the $Q_{ss}$. We made a trade-off that involved addressing the full Kraus rank quantum channels in generality using the RLD Fisher information, while disregarding the accuracy of the approximations. By restricting to particular classes of quantum channels, it may be possible to bound the error at a value of $d$, i.e. $|Q_{ss}(\mathcal{N})-\mathcal{Q}_d(\mathcal{N})|$. 

On the other hand, the non-attainment of the unassisted quantum capacity of a finite-dimensional quantum channel remains open. There is good evidence that such a channel exists, e.g. \cite[Theorem 1]{elkouss2015superadditivity}. We were able to derive channels on countably many dimensions that had unattainable quantum capacity. However, we did not find a finite dimensional quantum channel with the same property. 

To summarise, we have largely addressed the qualitative features of the $Q_{ss}$, using the RLD and SLD Fisher informations. It remains to study these same features for non-full Kraus rank quantum channels in further detail. We also encourage future quantitative work on the $Q_{ss}$, as it can give useful upper bounds on the unassisted quantum capacity \cite{smith2008quantum}. It would be interesting to see further progress for the qualitative features of the unassisted quantum capacity $Q$.

\textbf{Acknowledgements.} We all acknowledge support from the Institute for Quantum Computing, University of Waterloo. This work is
supported under NSERC-NSF alliance grant ALLRP-586858-2023 and NSERC Discovery grant
RGPIN-2025-02094. R.G.A. acknowledges support from the Mike and Ophelia Lazaridis Graduate Fellowship.

\textbf{Use of Artificial Intelligence.} 
This document was entirely typed by hand. LLMs assisted with exploring and checking proof strategies. Many of the main, albeit unrefined, results were known to us on the 4th of September, except for the non-attainment result which came on the 2nd of October. This paper is a consequence of several iterations of verifying, interpreting, simplifying and re-evaluating, until the results reached this point. The current explanations of the steps and core concepts are those of the authors, which we offer to make this theory accessible and useful to the quantum information theory community, so that we can all continue this work.



\bibliographystyle{style_files/bib_style_file}
\bibliography{references}

\appendix
\section{Proof of Lemma~\ref{lem: derivbound}}\label{app: proofofderivbound}
\textit{Step 0 (A Result of Baranov-Zarouf).} \\
\cite[Theorem 2.3]{baranov2014model} states that for a rational polynomial $f(z)$ with a rational degree at most $N$, defined on the complex plane, if has no poles for $c\leq |z|\leq \frac{1}{c}$, some $0<c<1$, then for any $1\leq p\leq q< \infty$:
\begin{equation}\label{eq: baranovzarouf}
    \frac{1}{2\pi}\int_0^{2\pi} |f'(e^{i\theta})|^p\:d\theta\leq\left(\frac{1+c}{1-c}\right)^{p\left(1+\frac{1}{q}- \frac{1}{p}\right)}N^p\left(\frac{1}{2\pi}\int_0^{2\pi} |f(e^{i\theta})|^q\:d\theta\right)^\frac{p}{q}.
\end{equation}
We establish the lemma through an appropriate choice for $f$.

\textit{Step 1 (Changing Variables and Choosing $f$)}.\\
Let $x=\frac{t}{1-t}$, so that $x=e^y$. Note that $\partial_y=t(1-t)\partial_t$. Making the change of variables $t\mapsto x$:
\[h(x):=r\left(t\right),\quad H(x):=\partial_yr(t)=xh'(x),\quad \frac{dt}{(1-t)a+tb}=w(x)dx,\;w(x):=\frac{1}{(1+x)(a+bx)}.\]
Since $r(t)$ has only has poles in $(-\infty,0)\cup (1,\infty)$, $h(x)$ can only have poles $p<0$. For $s>0,\theta\in[0,2\pi]$, write $x$ as follows:
\[x=sv(\theta),\;v(\theta):=\frac{5+3\cos\theta}{2}=u(e^{i\theta}),\; u(\zeta):=\frac{1}{4\zeta}(\zeta+3)(3\zeta+1).\]
The reason for this choice is that the poles $\zeta$ of $h(su(\zeta))$ satisfy:
\[(\zeta+3)(3\zeta+1)=\frac{4p}{s}\zeta\implies\zeta\in (-\infty,-3)\cup\left(-\frac{1}{3},0\right). \]
For any $s>0$, we set:
\[f_s(\zeta):=h(su(\zeta)).\]
By \eqref{eq: baranovzarouf}, setting $p=q=2,c=\frac{1}{3}$ and recognising $f_s(\zeta)$ as a rational polynomial of degree at most $2n$:
\begin{equation}\label{eq: fsinequality}
    \int_0^{2\pi} |f_s'(e^{i\theta})|^2\:d\theta\leq 16n^2\int_0^{2\pi} |f_s(e^{i\theta})|^2\:d\theta.
\end{equation}
Bringing us back to $h,H$, \eqref{eq: fsinequality} equivalent to:
\begin{equation}\label{eq: hinequality}
    \int_0^{2\pi} \frac{v'(\theta)^2}{v(\theta)^2}\cdot |H(sv(\theta))|^2\:d\theta\leq 16n^2 \int_0^{2\pi} |h(sv(\theta))|^2\:d\theta.
\end{equation}

\textit{Step 2 (Evaluating the $x$-integral).}\\
We would like to obtain an integral w.r.t. $w(x)dx\equiv\frac{dt}{(1-t)a+tb}$. First, observe that, for all $x\in (0,\infty)$:
\begin{equation}\frac{w(s)}{w(x)}=\frac{(1+x)(a+bx)}{(1+x/v(\theta))(a+bx/v(\theta))}\in[1,v(\theta)^2].\end{equation}
This comes from the fact that, for any fixed $\theta$, this ratio is monotone in $x$. 

Therefore, integrating \eqref{eq: hinequality} w.r.t. $w(s)ds$ and changing the variables to $x=sv(\theta)$ yields:
\begin{align*}
    \int_0^{2\pi} \frac{v'(\theta)^2}{v(\theta)^3}\:d\theta\cdot \int_0^\infty |H(x)|^2w(x)\:dx&=\int_0^{2\pi} d\theta\int_0^\infty ds\cdot\frac{v'(\theta)^2}{v(\theta)^2}\cdot |H(sv(\theta))|^2\:w(sv(\theta))\\&\leq\int_0^{2\pi} d\theta\int_0^\infty ds\cdot \frac{v'(\theta)^2}{v(\theta)^2}\cdot |H(sv(\theta))|^2\:w(s)\\
    &\leq 16n^2 \int_0^{2\pi}d\theta\int_0^\infty ds\cdot |h(sv(\theta))|^2 w(s)
    \\&\leq 16n^2 \int_0^{2\pi} d\theta\int_0^\infty ds\cdot v(\theta)^2|h(sv(\theta))|^2w(sv(\theta))\\&=16n^2\int_0^{2\pi}v(\theta)\:d\theta\cdot\int_0^\infty |h(x)|^2w(x)\: dx.
\end{align*}
Since $\int_0^{2\pi} \frac{v'(\theta)^2}{v(\theta)^3}\:d\theta=\frac{9}{32}\pi,\int_0^{2\pi} v(\theta)\:d\theta=5\pi$, changing the variables back $x\mapsto t$ yields the result.
\section{Proof of Lemma~\ref{lem: puresymm}}\label{app: symmetrisation}
The canonical purification of $\alpha$ is the state $\ket{\phi}\in\mathcal{H}_{RAJP},\operatorname{dim}P=r$. Extend the spaces $\mathcal{H}_J,\mathcal{H}_P$ to $\mathcal{H}_{\tilde{F}}\cong\mathcal{H}_{\tilde{F}'}\cong\mathcal{H}_J\oplus\mathcal{H}_P$, i.e. $\ket\phi\in\mathcal{H}_{RA\tilde{F}\tilde{F}'}$. Then, define the (normalised) state:
\begin{equation*}
    \ket\Psi=\frac{\ket\phi+\operatorname{SWAP}_{\tilde{F}\tilde{F}'}\ket{\phi}}{\sqrt{2}}
\end{equation*}
$\ket{\Psi}$ is a symmetric strategy on $\mathcal{H}_{RA\tilde{F}\tilde{F}'}$. Considering the block structure, it is then clear that:
\begin{equation*}
    \Psi_{A\tilde{F}}=\frac{1}{2}(\alpha_{AJ}\oplus\phi_{AP}).
\end{equation*}
To conclude,
\begin{align*}
    h(\Psi_{A\tilde{F}})&\equiv S(\mathcal{N}_B(\Psi_{A\tilde{F}}))-S(\mathcal{N}_E(\Psi_{A\tilde{F}}))\\
    &=\left[1+\frac{1}{2}(S(\mathcal{N}_B(\alpha_{AJ}))+S(\mathcal{N}_B(\phi_{AP})))\right]-\left[1+\frac{1}{2}(S(\mathcal{N}_E(\alpha_{AJ}))+S(\mathcal{N}_E(\phi_{AP})))\right]\\
    &=\frac{1}{2}(h(\alpha_{AJ})+h(\phi_{AP}))=\frac{1}{2}(h(\alpha_{AJ})-h(\alpha_{RAJ}))\equiv f(\alpha)
\end{align*}
The penultimate step uses the purification duality, i.e. for a Stinespring isometry $V:A\to BE$ applied to the purification $\ket{\phi}$, giving $\ket{\xi}=V\ket{\phi}$:
\begin{equation*}
    h(\phi_{AP})=S(BP)_\xi-S(EP)_\xi=S(ERJ)_\xi-S(BRJ)_\xi=-h(\alpha_{RAJ}).
\end{equation*}
\newpage
\section{Proof of Theorem~\ref{prop: unnattainedunassisted}}\label{app: proofunnattainedunassisted}

Because we are dealing with the quantum capacity of a channel on a separable, infinite-dimensional Hilbert space, we will briefly introduce some background before moving onto the proof.

\subsection{The Coherent Information for Channels on a Separable Hilbert Space}
\cite{holevo2010mutual} defined the mutual information and the coherent information on separable complex Hilbert spaces $\mathcal{H}$. A separable Hilbert space is one with a countable orthonormal basis. A quantum channel can still be understood through a Stinespring isometry, and therefore there is a well-defined complementary channel in the usual way. They started with a definition of the entropy and the relative entropy. 

Consider a positive trace-class operator $\rho\in\mathcal{T}_+(\mathcal{H})$. A trace-class operator is an operator such that for for orthonormal basis $\mathcal{C}=\{\ket{e_i}\}$ of $\mathcal{H}$:
\[\sum_{i}\bra{e_i}\sqrt{\rho^*\rho}\ket{e_i}<\infty.\]
If $\dim\mathcal{H}<+\infty$, then $\mathcal{T}(\mathcal{H})\equiv\mathcal{B}(\mathcal{H})$. Since $\rho\in\mathcal{T}_+(\mathcal{H})$, we can write its spectral decomposition:
\[\rho=\sum_i\lambda_i\ket{i}\bra{i},\quad \lambda_i\geq 0.\]
The entropy of $\rho$ is defined in the usual way:
\[S(\rho)=-\Tr\rho\log\rho+\Tr\rho\log\Tr\rho,\]
and the relative entropy with another positive trace-class operator $\sigma$ is defined as follows:
\begin{equation}
  D(\rho\|\sigma) :=
    \begin{cases}
      \sum_i \bra{i}(\rho\log\rho-\rho\log\sigma+\sigma-\rho)\ket{i} & \text{if }\operatorname{supp}\rho\leq\operatorname{supp}\sigma\\
      
      +\infty & \text{otherwise}
    \end{cases}       
\end{equation}
Suppose we are provided a quantum channel $\mathcal{N}:\mathcal{T(\mathcal{H}_A)}\to\mathcal{T}(\mathcal{H}_B)$, which is defined as a trace-preserving linear map with a completely positive dual map $\mathcal{N}^*:\mathcal{B}(\mathcal{H}_B)\to\mathcal{B}(\mathcal{H}_A)$. Also, let us denote the set of density operators (i.e. positive, unit-trace trace-class operators) by $\mathcal{D}(\mathcal{H})$ as usual. 
The mutual information of the channel $\mathcal{N}$ at the state $\rho$ with purification $\ket{\psi}_{RA}=\sum_i\sqrt{\lambda_i}\ket{i}_R\otimes\ket{i}_A\in\mathcal{H}_{RA},\mathcal{H}_R\cong\mathcal{H}_A$ is defined via the relative entropy:
\[I(\rho,\mathcal{N})=D((1_R\otimes\mathcal{N})(\psi)\|\rho\otimes\mathcal{N}(\rho)).\]
The coherent information $I_c(\rho,\mathcal{N})$ is then defined from the mutual information, assuming $S(\rho)<+\infty$:
\[I_c(\rho,\mathcal{N})=I(\rho,\mathcal{N})-S(\rho).\]
and note that:
\[-S(\rho)<I_c(\rho,\mathcal{N})<S(\rho)\]
Consider a direct sum of finite-dimensional Hilbert spaces $\mathcal{H}=\bigoplus_i\mathcal{H}_i$, with projectors $\Pi_i$ onto $\mathcal{H}_i$, and quantum channels $\mathcal{N}_i:\mathcal{T}(\mathcal{H}_i)\to\mathcal{T}(\mathcal{H}_i')$ with Stinespring isometries $V_i:\mathcal{H}_i\to\mathcal{H}_i'\otimes\mathcal{H}_i''$. For density operators $\rho,\sigma\in\mathcal{D(\mathcal{H})}$, we observe that since the environment systems are orthogonal:
\[\mathcal{N}(\rho)=\Tr_{\mathcal{H}_E}V\rho V^*=\bigoplus_i \mathcal{N}_i(\Pi_i\rho\Pi_i),\quad \mathcal{H}_E:=\bigoplus_i\mathcal{H}_i'',\;V=\bigoplus_iV_i\]
For $p_i:=\Tr\Pi_i\rho\Pi_i>0$, so $\rho_i:=\frac{1}{p_i}\Pi_i\rho\Pi_i,\psi_i:=\frac{1}{p_i}(I_R\otimes\Pi_i)\psi(I_R\otimes\Pi_i)$. Define $\sigma_i:=(1_R\otimes \mathcal{N}_i)(\psi_i),\omega_i:=\Tr_{\mathcal{H}_i}\psi_i$. As usual, take $S(\rho)<+\infty$. The relative entropy decomposes under direct sums, and thus so does the coherent information:
\begin{align*}
    I_c(\rho,\mathcal{N})&=D((1_R\otimes\mathcal{N})(\psi)\|\psi_R\otimes\mathcal{N}(\rho))-S(\rho)\\&=\sum_i p_iD((1_R\otimes\mathcal{N}_i)(\psi_i)\|\psi_R\otimes\mathcal{N}_i(\rho_i))-S(\rho)\\
    &=\sum_i p_i[D((1_R\otimes\mathcal{N}_i)(\psi_i)\|\omega_i\otimes\mathcal{N}_i(\rho_i))+D(\omega_i\|\psi_R)]-S(\rho)\\
    &=\sum_i p_i[D((1_R\otimes\mathcal{N}_i)(\psi_i)\|\omega_i\otimes\mathcal{N}_i(\rho_i))-S(\rho_i)]\\
    &=\sum_i p_iI_c(\rho_i,\mathcal{N}_i)
\end{align*}
where in the fourth line we used that $\sum_i p_i D(\omega_i\|\psi_R)=S(\psi_R)-\sum_ip_iS(\omega_i)=S(\rho)-\sum_ip_iS(\rho_i)$.

Indeed, if $S(\rho)<+\infty$, \[I_c(\rho,\mathcal{N})\leq \sum_ip_i |I_c(\rho_i,\mathcal{N}_i)|\leq\sum_i p_iS(\rho_i)\leq S(\rho)<\infty.\]

The coherent information of a channel is obtained via an optimisation over the finite-entropy inputs:
\begin{equation*}
    I_c(\mathcal{N}^{\otimes n}):=\sup_{\sigma\in\mathcal{D}(\mathcal{H}_A^{\otimes n}):\:S(\sigma)<\infty} I_c(\sigma,\mathcal{N}^{\otimes n})
\end{equation*}
\subsection{The Energy-Constrained Quantum Capacity}
We adopt the definition of quantum capacity from \cite{wilde2018energy}, which enforces energy constraints to yield a practical notion. We are interested in studying the non-attainment of the quantum capacity by the coherent information, so we should ultimately not enforce the energy constraint. That being said, we will briefly review their insights. 

An \textit{energy observable} $G\in\mathcal{P}(\mathcal{H}_A)$ is a positive definite operator on $\mathcal{H}_A$, i.e. there exists a countable basis of eigenvectors $\ket{f_j}$ sequence $\{\mu_j\}_j\subseteq[c,\infty)$, for some $c\geq0$:
\[G\ket{\psi}=\sum_{i=j}^\infty \mu_j\ket{f_j}\braket{f_j|\psi},\quad\forall\ket{\psi}\in\mathcal{H}_A \text{ s.t. }\sum_j \mu_j^2|\braket{e_j|\psi}|^2<\infty.\]

and the $n^\mathrm{th}$ extension, $n\in\mathbb{N}$, of $G$ is:
\[\bar G_n:=\frac{1}{n}[G\otimes I\otimes...\otimes I+I\otimes G\otimes...\otimes I+...+I\otimes I\otimes...\otimes G].\]

An $(n,m,G,P,\epsilon)$-code for quantum communication using the channel $\mathcal{N}:\mathcal{T(\mathcal{H}_A)}\to\mathcal{T}(\mathcal{H}_B)$, with a uniform energy constraint $P\in[0,\infty)$ for the energy observable $G$, consists of an encoding channel $\widetilde{\mathcal{E}}:\mathcal{T}(\mathbb{C}^m)\to\mathcal{T}(\mathcal{H}_{A}^{\otimes n})$ and a decoding channel $\widetilde{\mathcal{D}}:\mathcal{T}(\mathcal{H}_{B}^{\otimes n})\to\mathcal{T}(\mathbb{C}^m)$ such that:
\[\Tr[\bar G_n \widetilde{\mathcal{E}}(\sigma)]\leq P\quad \forall\sigma\in\mathcal{D}(\mathbb{C}^m),\]
and for all pure states $\ket{\phi}\in\mathbb{C}^m\otimes\mathbb{C}^m$ the following fidelity is achieved:
\begin{equation}\label{eq: allpurefidelity}
    \bra{\phi}1_{\mathbb{C}^m}\otimes(\mathcal{D}\circ\mathcal{N}^{\otimes n}\circ\mathcal{E})(\ket{\phi}\bra{\phi})\ket{\phi}\geq 1-\epsilon.
\end{equation}
A rate $R$ is achievable if there is a sequence of $(n,m_n,G,P,\epsilon_n)$ codes such that:
\[\liminf_{n\to\infty}\frac{\log m_n}{n}\geq R,\quad \epsilon_n\to 0^+.\]
The \textit{quantum capacity} is the supremum over the rates:
\[Q(\mathcal{N},G,P):=\sup\{R\geq 0:R\text{ is achievable with }\mathcal{N},P,G\}.\]
Instead of requiring \eqref{eq: allpurefidelity} for arbitrary pure states, we can require it for only the maximally entangled state:
\[\ket{\Phi}=\frac{1}{\sqrt{m}}\sum_{j=0}^{m-1}\ket{j}\otimes\ket{j},\]
Then this defines an \textit{entanglement transmission code}, and the corresponding capacity is now the \textit{entanglement transmission capacity} $E(\mathcal{N},G,P)$. \cite[Theorem]{wilde2018energy} tells us that, in fact:
\[Q(\mathcal{N},G,P)=E(\mathcal{N},G,P).\]
We are not interested in the energy constraint in our setting, so we set $G=0$ and $P=0$, and we will still obtain a finite quantum capacity for the channel \eqref{eq: infinitesymmasst}:
\[Q(\mathcal{N}):=Q(\mathcal{N},0,0).\]


\subsection{The Proof}
We are now ready for the proof.
\begin{proof}[Proof of Theorem~\ref{prop: unnattainedunassisted}]$ $\\
\textit{Step 1 (Setup).}\\
Recall that we are provided a finite-dimensional full Kraus rank quantum channel $\mathcal{M}:\mathcal{B}(\mathcal{H}_A)\to\mathcal{B}(\mathcal{H}_B)$ and we also have the symmetric quantum channels $\mathcal{A}_d:\mathcal{B}(\mathcal{H}_{A_d'})\to\mathcal{B}(\mathcal{H}_{F_d}),\dim \mathcal{H}_{F_d}=d,d\geq 2$. We want to study the attainability of the quantum capacity of the following quantum channel:
\[\mathcal{N}=\mathcal{M}\oplus\bigoplus_{d\geq 2}\mathcal{A}_d.\]
Let $\mathcal{H}_{A'}:=\mathcal{H}_A\oplus\bigoplus_d\mathcal{H}_{A_d'}$, and let $\Pi_1$ project onto $\mathcal{H}_A$ and $\Pi_d$ project onto $\mathcal{H}_{A_d'},d\geq 2$. For arbitrary $n\in\mathbb{N}$, we take an input state $\rho\in\mathcal{D}(\mathcal{H}_{A'}^{\otimes n})$ with spectral decomposition $\rho=\sum_i\lambda_i\ket{i}\bra{i}$, and purification: \[\ket{\psi}_{RA'}=\sum_i\sqrt{\lambda_i}\ket{i}_R\otimes\ket{i}_{A'^{\otimes n}},\quad \mathcal{H}_R\cong\mathcal{H}_{A'}^{\otimes n}.\]
For any $w\in\mathbb{N}^n$, we define the projectors $\Pi_w:=\Pi_{w_1}\otimes ...\otimes \Pi_{w_n}$ and:
\[p_w=\Tr\Pi_w\rho,\quad \rho_w=\frac{1}{p_w}\Pi_w\rho\Pi_w,\quad \ket{\psi_w}=\frac{1}{\sqrt{p_w}}I_R\otimes \Pi_w\ket{\psi}.\]
Similarly, let $\mathcal{N}_1:=\mathcal{M},\mathcal{N}_d:=\mathcal{A}_d,d\geq 2$ and:
\[\mathcal{N}_w:=\bigotimes_i \mathcal{N}_{w_i}.\]

\textit{Step 2 (Converse Bound).}\\
First, observe that for $\mathcal{N}_{1^n}=\mathcal{M}^{\otimes n}$:
\[I_c(\rho_{0^n},\mathcal{M}^{\otimes n})\leq I_c(\mathcal{M}^{\otimes n}).\]
Otherwise, consider any $w\in\mathbb{N}^n\setminus \{1^n\}$ with $k:=|\{w_i:w_i=1\}|\leq n-1$ ones. Then $\mathcal{A}:=\bigotimes_{i:w_i\neq 1} \mathcal{N}_{w_i}$ combines into a single symmetric-side channel, and therefore:
\[I_c(\rho_w,\mathcal{N}_w)\leq Q_{ss}(\mathcal{M}^{\otimes k})=kQ_{ss}(\mathcal{M})\leq (n-1)Q_{ss}(\mathcal{M}).\]
Overall, for any input state $\rho\in\mathcal{D}(\mathcal{H}_{A'}^{\otimes n})$:
\[I_c(\mathcal{N}^{\otimes n})=\sum_{w\in\mathbb{N}^n}p_wI_c(\rho_w,\mathcal{N}_w)\leq \max\{I_c(\mathcal{M}^{\otimes n}),(n-1)Q_{ss}(\mathcal{M})\}.\]
This is one step closer to establishing an exact expression for $I_c(\mathcal{N}^{\otimes n})$. 

We also want to compute the quantum capacity of $\mathcal{N}$, which we haven't proven in the infinite-dimensional setting to coincide with the regularised coherent information, and we will begin establishing this connection now. Notice that the coherent information per channel copy is less than $Q_{ss}(\mathcal{M})$:  \[I_c(\mathcal{M}^{\otimes n})\leq nQ(\mathcal{M})\leq nQ_{ss}(\mathcal{M})\implies \frac{1}{n}I_c(\mathcal{M}^{\otimes n})\leq Q_{ss}(\mathcal{M}).\]

Consider a sequence $(\widetilde{\mathcal{E}}_n,\widetilde{\mathcal{D}}_n)$ of $(n,m_n,0,0,\epsilon_n)$-codes for entanglement transmission, and let $\ket{\Phi}:=\frac{1}{\sqrt{m_n}}\sum_i\ket{i}_R\otimes\ket{i}_{A'}$, $\mathcal{H}_R\cong\mathcal{H}_{A'}\cong\mathbb{C}^{m_n}$. Also, call the output Hilbert space of the decoder $\mathcal{H}_{B'}\cong\mathbb{C}^{m_n}$. We will study the coherent information of the output after decoding:
\[\rho_{RB'}:=1_R\otimes (\widetilde{\mathcal{D}}\circ\mathcal{N}^{\otimes n}\circ\widetilde{\mathcal{E}})(\ket{\Phi}\bra{\Phi}).\]
By Fuchs-van der Graaf:
\[\delta_n:=\frac{1}{2}\|\rho_{RB'}-\ket{\Phi}\bra{\Phi}\|_1\leq \sqrt{\epsilon_n}.\]
The continuity of entropy states that:
\[|S(\rho)-S(\sigma)|\leq t\log(d-1)+h_2(t),\quad t:=\frac{1}{2}\|\rho-\sigma\|_1,\quad h_2(t):=-t\log t-(1-t)\log(1-t).\]
We use this to address each term of the coherent information:
\begin{align*}
    S(B')_\rho-S(B')_{\Phi_{RB'}}&=S(B')_\rho-\log m_n\geq -\delta_n\log(m_n-1)-h_2(\delta_n)\\
    S(RB')_\rho-S(RB')_{\Phi_{RB'}}&=S(RB')_\rho\leq \delta_n\log(m_n^2-1)+h_2(\delta_n),
\end{align*}
which overall gives us:
\begin{equation}\label{eq: coherentrate}
    I_c(R\rangle B')_\rho:=S(B')_\rho-S(RB')_\rho\geq (1-3\delta_n)\log m_n-2h_2(\delta_n).
\end{equation}
Write the state immediately after encoding as:
\[\sigma_{RA^n}=(1_R\otimes \widetilde{\mathcal{E}})(\ket{\Phi}\bra{\Phi}),\]
we can write this via an ensemble of $\dim\mathcal{H}_R=m_n$ pure states, $\{p_i,\ket{\phi_i}\bra{\phi_i}_{RA^n}\}_i$.

We will use the fact that the$\sigma_i:=\Tr_R\ket{\phi_i}\bra{\phi_i}$ have $S(\sigma_i)\leq\operatorname{rk}\sigma_i\leq \dim \mathcal{H}_R=m_n$, to lower bound the quantum capacity by the coherent information. By the convexity of the coherent information in finite dimensions, and the data-processing inequality of the coherent information over countably infinite dimensions \cite{kuznetsova2011conditional}:
\begin{align*}
    I_c(R\rangle B')_\rho&\leq \sum_i p_iI_c(R\rangle B')_{1_R\otimes(\widetilde{\mathcal{D}}\circ\mathcal{N}^{\otimes n})(\phi_i)}\\
    &\leq \sum_i p_iI_c(R\rangle B')_{1_R\otimes\mathcal{N}^{\otimes n}(\phi_i)}\\
    &= \sum_i p_iI_c(\sigma_i,\mathcal{N}^{\otimes n})\\
    &\leq \sup_{\sigma'\in\mathcal{D}(\mathcal{H}_A^{\otimes n})}I_c(\sigma',\mathcal{N}^{\otimes n})=:I_c(\mathcal{N}^{\otimes n}).
\end{align*}
Thus, for any achievable rate $R$, and a sequence of codes that achieves it with $\epsilon_n\to 0^+$ (which implies $\delta_n\to 0^+$):
\begin{align*}
    \frac{\log m_n}{n}&\leq\frac{I_c(R\rangle B')_\rho+2h_2(\delta_2)}{n(1-3\delta_n)}\sim \frac{1}{n}I_c(R\rangle B')_\rho\leq \frac{1}{n}I_c(\mathcal{N}^{\otimes n})\leq Q_{ss}(\mathcal{M})\\
    \implies& R\leq\liminf_{n\to\infty}\frac{\log m_n}{n}\leq Q_{ss}(\mathcal{M}).
\end{align*}
By taking the supremum over all achievable rates, 
\[Q(\mathcal{N})\leq Q_{ss}(\mathcal{M}).\]

\textit{Step 3 (Direct Bound).}\\
For any $n$, we can make a choice of $w\in\mathbb{N}^n$, which corresponds to the channels out of $\{\mathcal{M},\mathcal{A}_2,\mathcal{A}_3,...\}$ that we select for each copy of $\mathcal{N}$. If we choose to transmit over $w=1^n$, and optimise over all $\rho':=\rho_{1^n}\in\mathcal{D}(\mathcal{H}_A^{\otimes n})$, which have $S(\rho')\leq d_A^n<\infty$, then by definition we obtain, \[I_c(\mathcal{M}^{\otimes n})=\sup_{\rho'\in\mathcal{D}(\mathcal{H}_A^{\otimes n})} I_c(\rho',\mathcal{M}^{\otimes n}).\]
On the other hand, if we choose to transmit over $w=1...1d=1^{n-1}d$, we can optimise over all $\rho':=\rho_{1^{n-1}d}\in\mathcal{D}(\mathcal{H}_{A^{n-1}}\otimes \mathcal{H}_{A_d'}),S(\rho')\leq  d_A^{n-1}\cdot \frac{d(d+1)}{2}<\infty$ and over all $d$. By definition of the $Q_{ss}$, 
\[\sup_{\rho',d}I_c(\rho',\mathcal{M}^{\otimes(n-1)}\otimes\mathcal{A}_d)= Q_{ss}(\mathcal{M}^{\otimes(n-1)})=(n-1)Q_{ss}(\mathcal{M}).\]
Combining these gives a lower bound on the coherent information of $n$ copies of the channel,
\begin{align*}I_c(\mathcal{N}^{\otimes n})&\geq \max\{\sup_{\rho'}I_c(\rho',\mathcal{M}^{\otimes n}),\sup_{\rho',d}I_c(\rho',\mathcal{M}^{\otimes(n-1)}\otimes\mathcal{A}_d)\}\\& =\max\{I_c(\mathcal{M}^{\otimes n}),(n-1)Q_{ss}(\mathcal{M})\}.\end{align*}
The lower and upper bounds on the coherent information match, so we now have an exact expression for every $n\in\mathbb{N}$, and we can compute the quantum capacity:
\begin{align*}
    \frac{1}{n}I_c(\mathcal{N}^{\otimes n})&=\max\left\{\frac{1}{n}I_c(\mathcal{M}^{\otimes n}),\frac{n-1}{n}Q_{ss}(\mathcal{M})\right\}
\end{align*}

Because $\mathcal{M}^{\otimes n}$ and $\mathcal{M}^{\otimes (n-1)}\otimes\mathcal{A}_d$ are finite-dimensional channels, their coherent informations are achievable rates for entanglement transmission \cite{hayden2008decoupling}. That is, for all $n$,
\[Q(\mathcal{N})\geq \max\left\{\frac{1}{n}I_c(\mathcal{M}^{\otimes n}),\frac{n-1}{n}Q_{ss}(\mathcal{M})\right\}=\frac{1}{n}I_c(\mathcal{N}^{\otimes n})\]
In fact, $\lim_{n\to\infty}\frac{1}{n}I_c(\mathcal{N}^{\otimes n})=\max\{Q(\mathcal{M}),Q_{ss}(\mathcal{M})\}=Q_{ss}(\mathcal{M})$, so we also have an exact expression for the quantum capacity:
\[Q(\mathcal{N})=Q_{ss}(\mathcal{M})\]

By assumption, $Q_{ss}(\mathcal{M})>0$ and $\mathcal{M}$ is full Kraus rank. Since a tensor product of full Kraus rank channels is a full Kraus rank channel (the tensor products of the Kraus operators also span the entire space), $\mathcal{M}^{\otimes n}$ is full Kraus rank and $Q_{ss}(\mathcal{M}^{\otimes n})=nQ_{ss}(\mathcal{M})>0$. By applying Theorem~\ref{thm: non-attainment} to $\mathcal{M}^{\otimes n}$:
\[nQ_{ss}(\mathcal{M})=Q_{ss}(\mathcal{M}^{\otimes n})>I_c(\mathcal{M}^{\otimes n}).\]
Since $\frac{n-1}{n}<1$ for all $n$, we finally conclude that for all $n\in\mathbb{N}$:
\begin{align*}
    \frac{1}{n}I_c(\mathcal{N}^{\otimes n})&=\max\left\{\frac{1}{n}I_c(\mathcal{M}^{\otimes n}),\frac{n-1}{n}Q_{ss}(\mathcal{M})\right\}<Q_{ss}(\mathcal{M})=Q(\mathcal{N}).
\end{align*}
\end{proof}
\end{document}